\documentclass[11pt]{article}

\usepackage[utf8]{inputenc}
\usepackage[T1]{fontenc}
\usepackage{tikz}
\usepackage{tikz-3dplot}
\usetikzlibrary{arrows,arrows.meta,automata,calc,patterns,positioning}
\usepackage[a4paper,margin=25mm]{geometry}
\usepackage{microtype}
\usepackage{lmodern}
\usepackage{xcolor}
\usepackage{bigints}
\usepackage{setspace}
\usepackage{amssymb}
\usepackage{amsmath}
\usepackage{amsthm}
\usepackage{mathtools}
\usepackage{graphicx}
\usepackage{array}

\usepackage{subcaption}
\usepackage{verbatim}
\usepackage[round,authoryear]{natbib}
\usepackage{bbm, dsfont}
\usepackage{relsize}
\usepackage{enumerate}
\usepackage{booktabs}
\usepackage{siunitx}
\usepackage{placeins}
\newcommand{\cupdot}{\mathbin{\dot{\cup}}}
\usepackage{algpseudocode}
\usepackage{algorithm}
\usepackage{hyperref}
\usepackage{tabularx}
\usepackage{wasysym}
\usepackage{makecell}
\usepackage{multirow}
\usepackage{rotating}
\usepackage{float}
\usepackage[normalem]{ulem}
\usepackage{subdepth}
\usepackage{fontawesome5}
\usepackage{paralist}

\usepackage[edges]{forest}

\tikzset{mystyle/.style={-}}
\usepackage[inline]{enumitem}
\makeatletter
\newcommand{\inlineitem}[1][]{%
  \ifnum\enit@type=\tw@
    {\descriptionlabel{#1}}%
    \hspace{\labelsep}%
  \else
    \ifnum\enit@type=\z@
      \refstepcounter{\@listctr}%
    \fi
    \quad\@itemlabel\hspace{\labelsep}%
  \fi}
\makeatother

\definecolor{forestgreen(web)}{rgb}{0.13, 0.55, 0.13}
\newtheorem{theorem}{Theorem}[section]
\newtheorem{corollary}[theorem]{Corollary}
\newtheorem{lemma}[theorem]{Lemma}
\newtheorem{proposition}[theorem]{Proposition}

\theoremstyle{definition}
\newtheorem{definition}[theorem]{Definition}
\newtheorem{example}[theorem]{Example}

\theoremstyle{remark}
\newtheorem{remark}[theorem]{Remark}

\numberwithin{equation}{section}

\newcommand{\treeset}{\mathfrak{T}}
\newcommand{\pen}{\operatorname{pen}}
\newcommand{\indep}{\perp \!\!\! \perp}

\newcommand{\Unif}{\operatorname{Unif}}

\newcommand{\expec}{\operatorname{\mathsf{E}}}
\newcommand{\CV}{\operatorname{CV}}

\newcommand{\diag}{\operatorname{diag}}
\newcommand{\indicator}{\operatorname{\mathbbm{1}}}

\newcommand{\argmin}{\operatornamewithlimits{\arg\min}}
\newcommand{\pa}{\operatorname{pa}}
\newcommand{\adm}{\operatorname{adm}}

\newcommand{\pat}{\operatorname{path}}
\renewcommand{\path}{\operatorname{path}}
\newcommand{\his}{\operatorname{H}}
\newcommand{\res}{\operatorname{R}}
\newcommand{\nei}{\operatorname{N}}
\newcommand{\sep}{\operatorname{S}}

\newcommand{\ITRE}{\operatorname{ITRE}}
\newcommand{\SHD}{\operatorname{SHD}}
\newcommand{\EDRD}{\operatorname{EDRD}}

\newcommand{\Var}{\operatorname{Var}}
\newcommand{\mst}{\operatorname{mst}}

\DeclareMathOperator\symdif{\triangle}

\makeatletter
\newcommand*\bigcdot{\mathpalette\bigcdot@{.5}}
\newcommand*\bigcdot@[2]{%
  \mathbin{\vcenter{\hbox{\scalebox{#2}{$\m@th#1\bullet$}}}}%
}
\makeatother

\newcommand{\bV}{\boldsymbol{V}}

\newcommand{\bw}{\boldsymbol{w}}
\newcommand{\bW}{\boldsymbol{W}}
\newcommand{\bx}{\boldsymbol{x}}
\newcommand{\bc}{\boldsymbol{c}}
\newcommand{\bX}{\boldsymbol{X}}
\newcommand{\bM}{\boldsymbol{M}}
\newcommand{\by}{\boldsymbol{y}}
\newcommand{\bY}{\boldsymbol{Y}}
\newcommand{\bz}{\boldsymbol{z}}
\newcommand{\bZ}{\boldsymbol{Z}}

\newcommand{\bN}{\boldsymbol{N}}

\newcommand{\bo}[1]{\boldsymbol{#1}}
\newcommand{\binfty}{\boldsymbol{\infty}}
\newcommand{\bzero}{\boldsymbol{0}}
\newcommand{\bone}{\boldsymbol{1}}

\newcommand{\cC}{\mathcal{C}}
\newcommand{\cD}{\mathcal{D}}

\newcommand{\cG}{\mathcal{G}}

\newcommand{\borel}{\mathcal{B}}

\newcommand{\EE}{\mathbb{E}}

\newcommand{\reals}{\mathbb{R}}

\renewcommand{\emptyset}{\varnothing}

\newcommand{\hisT}{\his (\Tilde{C})}
\newcommand{\resT}{\res (\Tilde{C})}
\newcommand{\sepT}{\sep (\Tilde{C})}

\DeclarePairedDelimiterX{\norma}[1]{\lVert}{\rVert}{#1}

\newcommand{\bigar}{R}

\newcommand{\point}{\,\cdot\,}

\newcommand{\pr}{\operatorname{\mathsf{P}}}
\newcommand{\diff}{\,\mathrm{d}}

\newcommand{\eps}{\epsilon}

\newcommand{\cbr}[1]{\left\{ {#1} \right\}}
\newcommand{\rbr}[1]{\left( {#1} \right)}
\newcommand{\sbr}[1]{\left[ {#1} \right]}
\newcommand{\TGICS}{\ensuremath{\mathcal{T}_{\mathrm{GICS}}}}
\newcommand{\MSTa}{\ensuremath{\hat{\mathcal{T}}_{0.015}}}
\newcommand{\MSTb}{\ensuremath{\hat{\mathcal{T}}_{0.15}}}
\newcommand{\HR}{Hüsler--Reiss}
\newcommand{\FR}{Fréchet}

\newcommand{\wrto}{w.r.t.\ }

\renewcommand{\ge}{\geqslant}
\renewcommand{\geq}{\geqslant}
\renewcommand{\le}{\leqslant}
\renewcommand{\leq}{\leqslant}

\newcounter{estimstep}
\newcommand{\estimstep}[1]{\refstepcounter{estimstep}\paragraph{Step~\theestimstep: #1}}

\title{Not everything breaks at once: graphical models for multivariate tails with multiple extreme directions}
\author{Anas Mourahib\thanks{Department of Mathematics, Eindhoven University of Technology, a.mourahib@tue.nl. Corresponding author. Supported by the \emph{Fonds de la Recherche Scientifique – FNRS} (grant number T.0203.21).} \and Sebastian Engelke \thanks{Research Institute for Statistics and Information Science, University of Geneva, sebastian.engelke@unige.ch.} \and Johan Segers\thanks{Department of Mathematics, KU Leuven, and LIDAM/ISBA, UCLouvain, jjjsegers@kuleuven.be.}}

\date{\today}

\hypersetup{
    breaklinks=true,
    colorlinks=false,
    linkbordercolor={1 1 1},
    citebordercolor={1 1 1},
    urlbordercolor={1 1 1},
    pdfborder={0 0 0}
}

\begin{document}

\pagestyle{plain}

\maketitle

\begin{abstract}%
Extremal graphical models offer a flexible framework for modeling the tail of the joint distribution of risk factors, achieving sparsity through conditional independence relations. However, most existing constructions assume that all variables become large simultaneously---an assumption that is violated when an extreme event may affect only some of the variables, and not always the same ones. In this paper, we propose a novel methodology for building extremal graphical models that seamlessly accommodates both (i) scenarios in which a subset of variables, called an extreme direction, is extreme while others are not, and (ii) genuine extremal independence between certain variables. As a concrete instance, we introduce the mixture H\"{u}sler--Reiss graphical model, which extends the H\"{u}sler--Reiss model. We then leverage this construction to develop an efficient algorithm for learning forest-structured extremal graphical models and for identifying extreme directions in multivariate risk data. In an application to daily losses of 15 financial assets traded on US markets, the fitted model distinguishes market-wide from local shocks and, compared with a classical H\"{u}sler--Reiss tree model, assigns substantially higher probabilities to local failures observed in a later test period.
\end{abstract}

\noindent%

\tableofcontents

\section{Introduction}

A central objective of multivariate extreme-value theory is to estimate the probabilities of rare events involving several variables. In many applications, interest lies not only in the probability that a collection of variables takes extreme values simultaneously, but also in the probability that some variables become extreme while others do not. In finance, for instance, extreme shocks may affect the entire market, as during the 2007--2008 financial crisis, or remain confined to specific sectors, as during the collapse of oil prices in the second half of 2014 \citep{baumeister2016understanding}. Distinguishing between such local and global extreme events is essential for assessing the exposure of financial institutions, the benefits of diversification, and the propagation of extreme shocks throughout a system. Similar questions arise in climate science and hydrology, where extreme events may affect geographical regions of varying spatial extent.

Estimating the probabilities of such events becomes particularly challenging in high dimensions. On the one hand, the number of possible subsets of variables that can become extreme together grows exponentially with the dimension. On the other hand, observations of extreme events are scarce, limiting the complexity of the dependence models that can be reliably estimated. These challenges call for statistical models that are both sufficiently flexible to capture different scenarios of joint extremes and sufficiently parsimonious to remain tractable in high dimensions.

Extremal graphical models provide a promising framework for addressing the second challenge. As in classical graphical models \citep{lauritzen1996graphical}, variables are associated with the vertices of a graph, and missing edges encode conditional independence relations. Within the framework of multivariate Pareto distributions \citep{R18,rootzen2006multivariate}, \citet{engelke2020graphical} introduced a notion of extremal conditional independence that allows a high-dimensional extremal dependence structure to be represented through lower-dimensional components. By exploiting graphical sparsity, this approach substantially reduces model complexity and facilitates statistical inference in high dimensions.

A limitation of the original framework of \citet{engelke2020graphical}, however, is that all variables are assumed to become extreme simultaneously, in the sense that they remain on the same asymptotic scale during an extreme event. This is notably the case for the classical Hüsler--Reiss distribution, which underlies a large part of the literature on extremal graphical models. Although this assumption may be reasonable for a small collection of strongly dependent variables, it becomes increasingly restrictive as the dimension grows and more heterogeneous risk factors are included. In particular, such models cannot assign positive limiting probabilities to extreme events in which only a strict subset of variables is of extreme magnitude while the remaining variables are negligible on that scale. Consequently, they may substantially underestimate the probabilities of severe but localized extremes.

A complementary approach to multivariate extremes focuses on identifying the subsets of variables that can become extreme together while the remaining variables are not. These subsets are referred to as extreme directions or concomitant extremes \citep{goix2017JMVA,simpson2020determining,mourahib2024multivariate}. More precisely, let $V=\{1,\ldots,d\}$ and let $\bY=(Y_j:j\in V)$ be a multivariate Pareto random vector describing the extremal behavior of suitably standardized observations, conditional on at least one component being extreme. A non-empty subset $J\subset V$ is an extreme direction if
\[
\pr\left(
Y_j > 0 \;\forall j \in J,\;
Y_k = 0 \;\forall k \notin J
\right) > 0.
\]
The direction $J=V$ is called the standard extreme direction, whereas directions $J\neq V$ are called non-standard extreme directions. The latter describe scenarios in which only a subset of variables contributes to the extreme event. While models with multiple extreme directions, such as the mixture models of \citet{mourahib2024multivariate}, offer considerable flexibility in describing such scenarios, their complexity may grow rapidly with the dimension in the absence of additional structural assumptions.

The main contribution of this paper is to combine extremal graphical models with the modeling of multiple extreme directions. The resulting framework exploits two complementary forms of sparsity: sparsity in the dependence structure, encoded by the graph through extremal conditional independence, and sparsity in the occurrence of extremes, encoded by the extreme directions. This combination allows us to construct parsimonious high-dimensional models that assign positive limiting probabilities to both localized and system-wide extreme events. Rather than specifying all possible extreme directions and their associated dependence structures directly in high dimensions, we show how these can be obtained from lower-dimensional models associated with the cliques of a graph. This makes it possible to extend extremal graphical modeling to high-dimensional systems in which not all variables necessarily become extreme together.

\begin{figure}[tb!]
\centering
\begin{tikzpicture}[
    every node/.style={font=\small},
    extdir/.style={fill=extdircol},
    extedge/.style={draw=extdircol, line width=1.4pt},
    nonedge/.style={draw=gray!55, line width=0.6pt},
    extvertex/.style={circle, fill=extdircol, inner sep=0pt, minimum size=7pt},
    nonvertex/.style={circle, draw=gray!55, fill=white, line width=0.6pt, inner sep=0pt, minimum size=7pt},
    extlabel/.style={text=extdircol},
    nonlabel/.style={text=gray},
    pinline/.style={draw=extdircol!70, line width=0.4pt},
]
\definecolor{extdircol}{rgb}{0.08,0.27,0.48}

\coordinate (L1) at (0,0);
\coordinate (L2) at (3.64,2.1);
\coordinate (L3) at (3.64,-2.1);
\coordinate (R2) at (6.4,2.1);
\coordinate (R3) at (6.4,-2.1);
\coordinate (R4) at (10.04,0);

\fill[extdircol!10] (L1) -- (L2) -- (L3) -- cycle;
\fill[extdircol!10] (R2) -- (R3) -- (R4) -- cycle;

\draw[nonedge] (L1) -- (L3);
\draw[nonedge] (L2) -- (L3);
\draw[extedge] (L1) -- (L2);
\draw[nonedge] (R2) -- (R3);
\draw[extedge] (R2) -- (R4);
\draw[extedge] (R3) -- (R4);

\foreach \p in {{(barycentric cs:L1=0.393,L2=0.324,L3=0.283)}, {(barycentric cs:L1=0.334,L2=0.225,L3=0.440)}, {(barycentric cs:L1=0.449,L2=0.410,L3=0.141)}, {(barycentric cs:L1=0.119,L2=0.217,L3=0.665)},
    {(barycentric cs:L1=0.412,L2=0.119,L3=0.469)}, {(barycentric cs:L1=0.193,L2=0.193,L3=0.613)}, {(barycentric cs:L1=0.306,L2=0.345,L3=0.348)}, {(barycentric cs:L1=0.062,L2=0.245,L3=0.693)},
    {(barycentric cs:L1=0.115,L2=0.429,L3=0.457)}, {(barycentric cs:L1=0.535,L2=0.213,L3=0.252)}, {(barycentric cs:L1=0.120,L2=0.268,L3=0.613)}, {(barycentric cs:L1=0.334,L2=0.100,L3=0.566)},
    {(barycentric cs:L1=0.325,L2=0.162,L3=0.512)}, {(barycentric cs:L1=0.376,L2=0.429,L3=0.195)}, {(barycentric cs:L1=0.193,L2=0.402,L3=0.405)}, {(barycentric cs:L1=0.412,L2=0.315,L3=0.272)},
    {(barycentric cs:L1=0.038,L2=0.123,L3=0.838)}, {(barycentric cs:L1=0.220,L2=0.478,L3=0.302)}, {(barycentric cs:L1=0.501,L2=0.340,L3=0.158)}, {(barycentric cs:L1=0.226,L2=0.492,L3=0.281)},
    {(barycentric cs:L1=0.053,L2=0.406,L3=0.542)}, {(barycentric cs:L1=0.458,L2=0.464,L3=0.079)}, {(barycentric cs:L1=0.643,L2=0.227,L3=0.130)}, {(barycentric cs:L1=0.425,L2=0.348,L3=0.226)},
    {(barycentric cs:L1=0.333,L2=0.373,L3=0.294)}, {(barycentric cs:L1=0.426,L2=0.343,L3=0.231)}, {(barycentric cs:L1=0.282,L2=0.578,L3=0.140)}, {(barycentric cs:L1=0.193,L2=0.486,L3=0.321)},
    {(barycentric cs:L1=0.511,L2=0.345,L3=0.145)}, {(barycentric cs:L1=0.293,L2=0.413,L3=0.293)}}
  \fill[extdir] \p circle (1.6pt);
\foreach \p in {{(barycentric cs:L1=0.425,L2=0.575)}, {(barycentric cs:L1=0.750,L2=0.250)}, {(barycentric cs:L1=0.705,L2=0.295)}, {(barycentric cs:L1=0.475,L2=0.525)},
    {(barycentric cs:L1=0.606,L2=0.394)}, {(barycentric cs:L1=0.401,L2=0.599)}, {(barycentric cs:L1=0.267,L2=0.733)}, {(barycentric cs:L1=0.652,L2=0.348)},
    {(barycentric cs:L1=0.860,L2=0.140)}, {(barycentric cs:L1=0.192,L2=0.808)}, {(barycentric cs:L1=0.729,L2=0.271)}, {(barycentric cs:L1=0.469,L2=0.531)},
    {(barycentric cs:L1=0.868,L2=0.132)}, {(barycentric cs:L1=0.832,L2=0.168)}, {(barycentric cs:L1=0.628,L2=0.372)}, {(barycentric cs:L1=0.983,L2=0.017)},
    {(barycentric cs:L1=0.125,L2=0.875)}, {(barycentric cs:L1=0.907,L2=0.093)}, {(barycentric cs:L1=0.695,L2=0.305)}, {(barycentric cs:L1=0.396,L2=0.604)},
    {(barycentric cs:L1=0.394,L2=0.606)}, {(barycentric cs:L1=0.196,L2=0.804)}, {(barycentric cs:L1=0.843,L2=0.157)}, {(barycentric cs:L1=0.526,L2=0.474)},
    {(barycentric cs:L1=0.580,L2=0.420)}}
  \fill[extdir] \p circle (1.6pt);
\foreach \p in {{(barycentric cs:R2=0.551,R3=0.269,R4=0.180)}, {(barycentric cs:R2=0.403,R3=0.340,R4=0.257)}, {(barycentric cs:R2=0.204,R3=0.569,R4=0.226)}, {(barycentric cs:R2=0.225,R3=0.495,R4=0.280)},
    {(barycentric cs:R2=0.372,R3=0.294,R4=0.334)}, {(barycentric cs:R2=0.194,R3=0.389,R4=0.417)}, {(barycentric cs:R2=0.334,R3=0.473,R4=0.194)}, {(barycentric cs:R2=0.595,R3=0.167,R4=0.238)},
    {(barycentric cs:R2=0.125,R3=0.150,R4=0.725)}, {(barycentric cs:R2=0.542,R3=0.332,R4=0.127)}, {(barycentric cs:R2=0.668,R3=0.137,R4=0.195)}, {(barycentric cs:R2=0.284,R3=0.398,R4=0.318)},
    {(barycentric cs:R2=0.194,R3=0.593,R4=0.213)}, {(barycentric cs:R2=0.407,R3=0.100,R4=0.493)}, {(barycentric cs:R2=0.054,R3=0.141,R4=0.805)}, {(barycentric cs:R2=0.290,R3=0.500,R4=0.210)},
    {(barycentric cs:R2=0.134,R3=0.631,R4=0.235)}, {(barycentric cs:R2=0.455,R3=0.393,R4=0.152)}, {(barycentric cs:R2=0.267,R3=0.563,R4=0.170)}, {(barycentric cs:R2=0.364,R3=0.529,R4=0.108)},
    {(barycentric cs:R2=0.501,R3=0.056,R4=0.443)}, {(barycentric cs:R2=0.370,R3=0.201,R4=0.430)}, {(barycentric cs:R2=0.231,R3=0.089,R4=0.680)}, {(barycentric cs:R2=0.622,R3=0.144,R4=0.233)},
    {(barycentric cs:R2=0.369,R3=0.439,R4=0.193)}, {(barycentric cs:R2=0.540,R3=0.313,R4=0.147)}, {(barycentric cs:R2=0.328,R3=0.266,R4=0.407)}, {(barycentric cs:R2=0.434,R3=0.438,R4=0.128)},
    {(barycentric cs:R2=0.587,R3=0.284,R4=0.129)}, {(barycentric cs:R2=0.258,R3=0.574,R4=0.168)}}
  \fill[extdir] \p circle (1.6pt);
\foreach \p in {{(barycentric cs:R2=0.256,R4=0.744)}, {(barycentric cs:R2=0.510,R4=0.490)}, {(barycentric cs:R2=0.792,R4=0.208)}, {(barycentric cs:R2=0.433,R4=0.567)},
    {(barycentric cs:R2=0.759,R4=0.241)}, {(barycentric cs:R2=0.159,R4=0.841)}, {(barycentric cs:R2=0.338,R4=0.662)}, {(barycentric cs:R2=0.501,R4=0.499)},
    {(barycentric cs:R2=0.057,R4=0.943)}, {(barycentric cs:R2=0.890,R4=0.110)}, {(barycentric cs:R2=0.514,R4=0.486)}, {(barycentric cs:R2=0.263,R4=0.737)},
    {(barycentric cs:R2=0.484,R4=0.516)}, {(barycentric cs:R2=0.590,R4=0.410)}, {(barycentric cs:R2=0.518,R4=0.482)}, {(barycentric cs:R2=0.388,R4=0.612)},
    {(barycentric cs:R2=0.484,R4=0.516)}, {(barycentric cs:R2=0.905,R4=0.095)}, {(barycentric cs:R2=0.630,R4=0.370)}, {(barycentric cs:R2=0.380,R4=0.620)}}
  \fill[extdir] \p circle (1.6pt);
\foreach \p in {{(barycentric cs:R3=0.190,R4=0.810)}, {(barycentric cs:R3=0.835,R4=0.165)}, {(barycentric cs:R3=0.472,R4=0.528)}, {(barycentric cs:R3=0.354,R4=0.646)},
    {(barycentric cs:R3=0.064,R4=0.936)}, {(barycentric cs:R3=0.369,R4=0.631)}, {(barycentric cs:R3=0.245,R4=0.755)}, {(barycentric cs:R3=0.168,R4=0.832)},
    {(barycentric cs:R3=0.787,R4=0.213)}, {(barycentric cs:R3=0.565,R4=0.435)}, {(barycentric cs:R3=0.203,R4=0.797)}, {(barycentric cs:R3=0.753,R4=0.247)},
    {(barycentric cs:R3=0.178,R4=0.822)}, {(barycentric cs:R3=0.647,R4=0.353)}, {(barycentric cs:R3=0.360,R4=0.640)}, {(barycentric cs:R3=0.583,R4=0.417)},
    {(barycentric cs:R3=0.315,R4=0.685)}, {(barycentric cs:R3=0.410,R4=0.590)}, {(barycentric cs:R3=0.197,R4=0.803)}, {(barycentric cs:R3=0.260,R4=0.740)}}
  \fill[extdir] \p circle (1.6pt);

\node[nonvertex] at (L1) {};
\node[extvertex] at (L2) {};
\node[extvertex] at (L3) {};
\node[extvertex] at (R2) {};
\node[nonvertex] at (R3) {};
\node[nonvertex] at (R4) {};

\node[nonlabel, left=4pt] at (L1) {$\cbr{1}$};
\node[extlabel, above=4pt] at (L2) {$\cbr{2}$};
\node[extlabel, below=4pt] at (L3) {$\cbr{3}$};
\node[extlabel, above=4pt] at (R2) {$\cbr{2}$};
\node[nonlabel, below=4pt] at (R3) {$\cbr{3}$};
\node[nonlabel, right=4pt] at (R4) {$\cbr{4}$};

\node[extlabel, above left=2pt] at ($(L1)!0.35!(L2)$) {$\cbr{1,2}$};
\node[nonlabel, below left=2pt] at ($(L1)!0.5!(L3)$) {$\cbr{1,3}$};
\node[nonlabel, right=2pt] at ($(L2)!0.5!(L3)$) {$\cbr{2,3}$};
\node[nonlabel, left=2pt] at ($(R2)!0.5!(R3)$) {$\cbr{2,3}$};
\node[extlabel, above right=2pt] at ($(R4)!0.35!(R2)$) {$\cbr{2,4}$};
\node[extlabel, below right=2pt] at ($(R3)!0.5!(R4)$) {$\cbr{3,4}$};

\draw[pinline] (barycentric cs:L1=0.2,L2=0.5,L3=0.3) -- (-0.1,2.3)
    node[extlabel, left] {$C_1 = \cbr{1,2,3}$};
\draw[pinline] (barycentric cs:R2=0.5,R3=0.3,R4=0.2) -- (10.54,2.3)
    node[extlabel, right] {$C_2 = \cbr{2,3,4}$};

\begin{scope}[
    gnode/.style={circle, draw=black, fill=white, line width=0.5pt, inner sep=0pt,
        minimum size=11pt, font=\scriptsize},
    gedge/.style={draw=black, line width=0.5pt},
]
\coordinate (G1) at (4.22,1.45);
\coordinate (G2) at (5.02,2.15);
\coordinate (G3) at (5.02,0.75);
\coordinate (G4) at (5.82,1.45);
\fill[gray!15] (G1) -- (G2) -- (G3) -- cycle;
\fill[gray!30] (G2) -- (G3) -- (G4) -- cycle;
\draw[gedge] (G1) -- (G2) -- (G4) -- (G3) -- (G1);
\draw[gedge] (G2) -- (G3);
\node[font=\scriptsize] at (barycentric cs:G1=1,G2=1,G3=1) {$C_1$};
\node[font=\scriptsize] at (barycentric cs:G2=1,G3=1,G4=1) {$C_2$};
\node[gnode] at (G1) {1};
\node[gnode] at (G2) {2};
\node[gnode] at (G3) {3};
\node[gnode] at (G4) {4};
\end{scope}
\end{tikzpicture}
\caption{Geometric representation of the extreme directions associated with the two cliques $C_1=\{1,2,3\}$ (left) and $C_2=\{2,3,4\}$ (right) of a four-dimensional decomposable graph (center). Each vertex, open edge and interior of a triangle corresponds to a subset $J$ of variables that may become extreme simultaneously while the remaining variables are negligible on the same scale. Extreme directions are shown in blue and illustrated by simulated points; the other subsets are shown in gray.
}
\label{fig:angular_simu}
\end{figure}
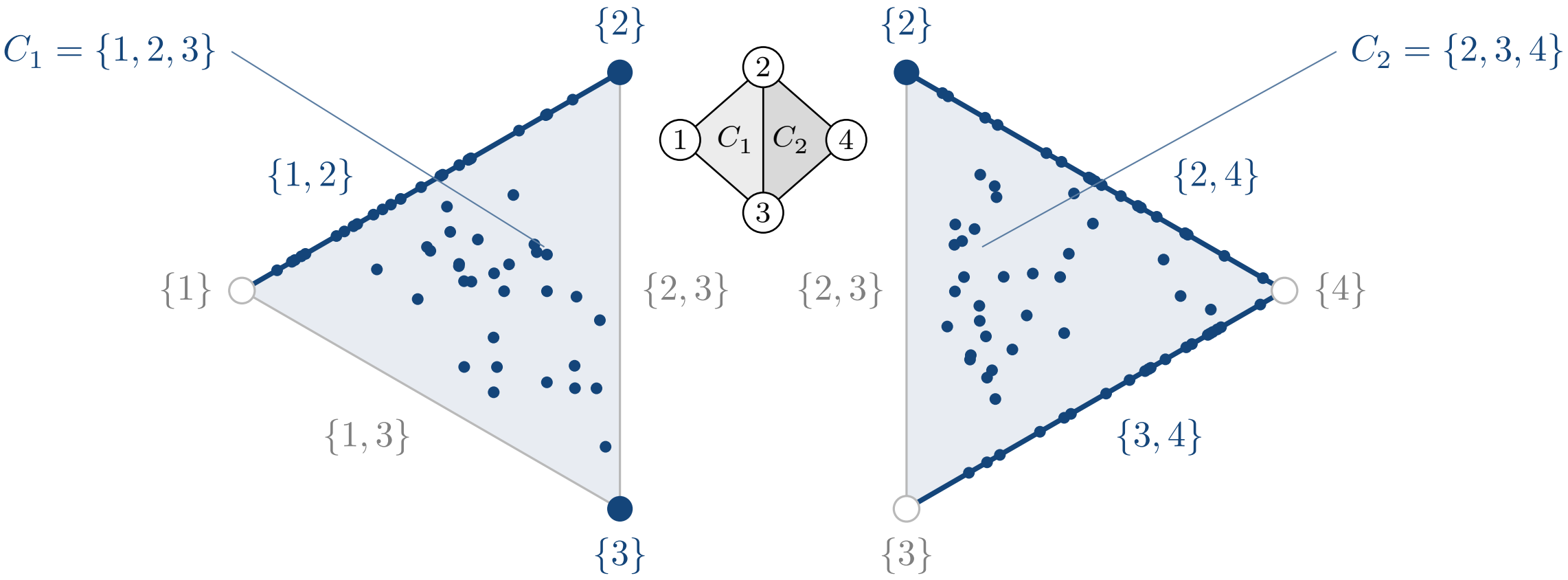

Figure~\ref{fig:angular_simu} illustrates the interplay between the graphical structure and the extreme directions in the case of a four-dimensional graph with two cliques. Within each clique, the relative magnitudes of the components of a multivariate Pareto random vector can be represented on the unit simplex by normalizing the vector by the sum of its components. The vertices, edges and interior of each triangle thus correspond to scenarios in which one, two or three variables become extreme, respectively. One of the main results of this paper establishes how the extreme directions of the full four-dimensional model can be deduced from those of the two clique-specific models.

First, Theorem~\ref{th:main} provides a general construction of extremal graphical models with multiple extreme directions on decomposable graphs. Building on the Hammersley--Clifford-type factorization of \citet{engelke2025graphical}, we show how a high-dimensional extremal graphical model can be constructed from compatible models on the cliques of a graph. In particular, the extreme directions of the resulting model are completely determined by the graph and the extreme directions of its clique-specific models. Example~\ref{example:4d_extremal_graph} illustrates this construction on a four-dimensional graph with two cliques. Our construction extends that of \citet[Corollary~1]{engelke2020graphical} to multiple extreme directions and to disconnected graphs, thereby allowing for asymptotic independence between groups of variables. For tree graphs, our framework complements the tail tree constructions of \citet{segers2020one} and \citet{engelke2022structure} by providing an explicit graphical characterization of their extreme directions and a factorization of their dependence structure.

Second, we introduce mixture \HR~graphical models, extending the classical \HR~graphical models in \citet{engelke2020graphical} and \citet{hentschel2024statistical} to multiple extreme directions. These models distinguish between two aspects of extremal dependence: which subsets of variables can become extreme together, and how the magnitudes of the extreme variables depend on one another within each such subset. Under suitable conditions, Theorem~\ref{Th:mixture_HR_graph} shows that the resulting graphical model belongs to the mixture \HR~family and that its parameters can be recovered from those of its clique-specific models. This extends existing matrix-completion results for classical \HR~graphical models to the setting of multiple extreme directions. In the particular case of tree graphs, the resulting model admits a remarkably simple parameterization, with only two parameters per edge: a parameter governing the propagation of extremes along the edge and a variogram parameter governing the strength of dependence when such propagation occurs. Hence, the estimation of a high-dimensional mixture \HR~tree model reduces to a collection of bivariate estimation problems.

Third, we develop a structure-learning procedure for mixture \HR~forest models that jointly identifies the underlying graph and the extreme directions from data. The procedure extends the tree-learning methodology of \citet{engelke2022structure} to settings with multiple extreme directions and asymptotic independence between groups of variables. We establish consistency for the recovery of both the forest structure and the extreme directions in Corollary~\ref{cor:forest_recovery}. A simulation study in Appendix~\ref{sec:simu} investigates the performance of the procedure across different sample sizes and dimensions.

Finally, we demonstrate the practical relevance of our methodology in an application to daily losses of 15 financial assets traded on US markets, comprising the S\&P~500 index, several sectors and individual companies. The estimated graphical structures reflect the organization of the financial market, while the identified extreme directions distinguish between different scenarios of joint extreme losses. In particular, we show that the proposed mixture \HR~forest model assigns substantially higher probabilities than a classical \HR~tree model to previously unseen local failures observed during the test period. This illustrates the practical importance of accounting for multiple extreme directions when extrapolating the probabilities of rare events in high-dimensional systems.

\section{Background}
\label{sec:background3}

\paragraph{Notation.} Let $d$ be a positive integer and write $V = \cbr{1,\ldots,d}$. Throughout, bold symbols will refer to multivariate quantities. A $d$-dimensional vector $\bo{x}$ will be written as $\bx=(x_1,\ldots,x_d)$ and for a non-empty set $I \subset \cbr{1,\ldots,d}$,  write $\bx_I=(x_i)_{i \in I}$. Let $\bzero_I$ and $\bone_I$ denote the vectors in $\reals^I$ of zeroes and ones, respectively, with $\bzero_d = \bzero_V$ and $\bone_d = \bone_V$. Inequalities between vectors of the same dimension are meant componentwise: for $\bo{a}, \bo{b} \in \reals^I$, we write $\bo{a} \leq \bo{b}$ if $a_i \leq b_i$ for all $i \in I$, $\bo{a} < \bo{b}$ if $a_i < b_i$ for all $i \in I$, and $\bo{a} \not\leq \bo{b}$ if $a_i > b_i$ for some $i \in I$; similarly for $\geq$ and $>$.

We also fix notation for some sets that will be used throughout the paper. Let $I \subset V$ be a non-empty set and write $\EE_I= [0,\infty)^{ I }$.
For a set $E$ and $A \subset E$, let $A^c= E \setminus A$.
Let $\mathbb{R}^{+}= [0,\infty)$. For an integer $p>0$ and a set $\mathbb{E} \subset \reals^{p}$, let $\mathbb{E}^{*}= \mathbb{E} \setminus \cbr{\bzero_p}$. For a collection of sets $\mathcal{S}$, let $\mathcal{S}^{*}$ denote the non-empty elements of $\mathcal{S}$. For two integers $d_1,\, d_2 >0$ and a set $\mathbb{S}  \subset [0, \infty]$, let $\mathcal{M}_{d_1, \, d_2}(\mathbb{S})$ denote the set of $d_1 \times d_2$ matrices with entries in $\mathbb{S}$. For two non-empty subsets $I_1  \subset V_1=\cbr{1,\ldots, d_1}$ and $I_2 \subset V_2=\cbr{1,\ldots, d_2}$ and a matrix $M \in \mathcal{M}_{d_1 , d_2}(\mathbb{S})$, let $M_{I_1 , I_2} \in \mathcal{M}_{i_1,i_2}(\mathbb{S})$ be the submatrix of $M$ obtained by selecting only the rows from $I_1$ and the columns from $I_2$, where $i_1= \lvert I_1 \rvert$ and $i_2 = \lvert I_2 \rvert$. We also write $M_{I_1,\cdot}= M_{I_1, V_2}$ and $M_I = M_{I,I}$ if $I_1 = I_2 = I$.
For non-empty sets $J \subset I \subset V$, let
\begin{equation}\label{eq:AVJ_intro}
\mathbb{A}_{I,J}
:=
\left\{
\bx\in[0,\infty)^I:
x_j>0 \text{ iff } j\in J
\right\}.
\end{equation}
For fixed $I$, the collection $\{\mathbb{A}_{I,J} : \emptyset \neq J  \subset I\}$ is a partition of $\EE_I^{*}$. For non-empty $I \subset V$, let $\mu_I$ be the product measure on $\EE_I$ given by
\begin{equation}
    \label{equa:muI}
        \mu_{I}(\diff \bx_I)
        := \bigotimes_{j \in I} \mu_0(\diff x_j)
        := \bigotimes_{j \in I} \rbr{\diff x_j+ \delta_{0} (\diff x_j)},
\end{equation}
where $\delta_0$ is the unit point mass at $0$.

\paragraph{Multivariate extreme value theory.}
\label{sec:mevt}
Let $\bX = (X_1,\ldots,X_d)$ be a random vector with continuous margins, standardized to the unit-Pareto distribution, $\pr(X_j > x) = 1/x$ for $x \geq 1$; in practice, this standardization uses the estimated marginal distributions. We assume that $\bX$ is in the max-domain of attraction of a max-stable random vector $\bM$ with unit-\FR~margins, that is, $\pr(\bM \leq \bx) = \exp\{-\Lambda(\bx)\}$ for $\bx \in \EE_V^{*}$, where $\Lambda$ is the \emph{exponent measure}, a Borel measure on $\EE_V^{*}$, and $\Lambda(\bx) := \Lambda([\bzero_d, \bx]^c)$ with $[\bzero_d,\bx] = \prod_{j \in V}[0,x_j]$. Equivalently, $u\{1 - \pr(\bX \leq u\bx)\} \to \Lambda(\bx)$ as $u \to \infty$ for all $\bx > \bzero_d$ \citep[Proposition~5.17]{resnick2008extreme}, and the threshold exceedances of $\bX$ converge to a \emph{multivariate Pareto random (mpr) vector} $\bY$ \citep{R18}:
\begin{equation}
\label{equa:mgp_Y_exponentmeasure}
\pr(\bY \leq \by)
:= \lim_{u \to \infty} \pr\rbr{\bX/u \leq \by \mid \max(\bX) > u}
= \frac{\Lambda(\by \wedge \bone) - \Lambda(\by)}{\Lambda(\bone_d)},
\qquad \by > \bzero_d.
\end{equation}
The mpr vector $\bY$ has support in $\mathcal{L} = \cbr{\bz \in \EE_V : \max(\bz) > 1}$. If $\Lambda$ has a density $\lambda$ with respect to $\mu_V$ in~\eqref{equa:muI}, then $\bY$ has density $\lambda(\by)/\Lambda(\bone_d)$ on $\mathcal{L}$ with respect to the restriction of $\mu_V$ \citep[Section~3.2]{mourahib2024multivariate}. We call $\lambda$ the exponent measure density of $\bY$; the models in this paper are constructed for $\lambda$, which implicitly defines $\bY$.

\subsection{Extreme directions and mixture model}
\label{subsec:extrm_dir_mix}
Following \citet{simpson2020determining}, a non-empty set $J \subset V$ is an \emph{extreme direction} of $\bX$ or $\Lambda$ if $\Lambda(\mathbb{A}_{V,J}) > 0$, with $\mathbb{A}_{V,J}$ as in~\eqref{eq:AVJ_intro}: the variables in $J$ can be extreme together while the others are not. We write $\mathcal{J}(\Lambda)$ for the set of extreme directions of $\Lambda$ and call $J \in \mathcal{J}(\Lambda)$ \emph{non-standard} if $J \neq V$; popular parametric models, such as the \HR{} and logistic models, only have the standard extreme direction $V$. The \emph{mixture model} of \citet{mourahib2024multivariate}, a smoothed variant of the max-linear model~\citep{Ei12}, allows for non-standard extreme directions.

\begin{definition}[\citet{mourahib2024multivariate}]
\label{def:mixture3}
Let $r$ be a positive integer, $R = \{1,\ldots,r\}$, and $A = (a_{jk})_{j \in V;\, k \in R} \in \mathcal{M}_{d,r}([0,1])$ a coefficient matrix with unit row sums and positive column sums. For $k \in R$, let $J_k = \cbr{j \in V : a_{jk} > 0}$ be the $k$-th \emph{signature} of $A$, and let $\bZ^{(1)}_{J_1}, \ldots, \bZ^{(r)}_{J_r}$ be independent max-stable random vectors with unit-\FR~margins whose exponent measures $\Lambda^{(k)}$ are concentrated on $(0,\infty)^{J_k}$, with the convention $a_{jk} Z^{(k)}_j = 0$ for $j \notin J_k$. The $d$-variate random vector
\begin{equation}
  \label{mixturemodel3}
    \bM
    = (M_1, \ldots, M_d)
    = \left(\max_{k \in \bigar}\{a_{1k} Z_{1}^{(k)}\}, \ldots, \max_{k \in \bigar}\{a_{dk} Z_{d}^{(k)}\}\right)
\end{equation}
is the $(d \times r)$ \emph{mixture model} with coefficient matrix $A$ and factors $\bZ^{(1)}_{J_1}, \ldots, \bZ^{(r)}_{J_r}$.
\end{definition}

By \citet[Theorem~4.4 and Proposition~4.5]{mourahib2024multivariate}, $\bM$ is max-stable with unit-\FR~margins, and its extreme directions are the signatures of $A$: the variables in $J_k$ can be extreme together while the others are not, through the factor $\bZ^{(k)}_{J_k}$. If every $\Lambda^{(k)}$ has a density $\lambda^{(k)}$ with respect to the Lebesgue measure, then $\Lambda$ has a density with respect to $\mu_V$ in~\eqref{equa:muI}, given for $\mu_V$-almost all $\by \in \EE_V^{*}$ by
\begin{equation}
\label{equa:mix_HR_density}
    \lambda(\by)= \sum_{k \in R} \indicator \cbr{\by \in \mathbb{A}_{V,J_k}} \lambda^{(k)} \rbr{\rbr{y_j/a_{jk}}_{j  \in J_k}} \prod_{j \in J_k} (1/a_{jk}),
\end{equation}
which we call a \emph{mixture exponent measure density}; for $d = 1$, $\lambda(y) = y^{-2}$. For a non-empty set $I \subset V$, the marginal density of $\lambda = \lambda_V$ on $\EE_I^{*}$ is
\begin{equation}
\label{equa:marginal_density}
    \lambda_{V \to I}(\by_{I})
    =\int_{\EE_{V\setminus I }} \lambda_V(\by_V) \, \diff \mu_{V \setminus I}(\by_{V \setminus I}),
\end{equation}
which is again a mixture exponent measure density (Appendix~\ref{sec:mix_HR_model}).

\subsection{Conditional independence}
\label{section:conditional independence}
Since the support $\mathcal{L}$ of the mpr vector $\bY$ is not a product space, \citet{engelke2020graphical} define extremal conditional independence through the vectors $\bY^{(j)} = \bY \mid Y_j > 1$, which live on the product spaces $\cbr{\bz \in \mathcal{L} : z_j > 1}$: for disjoint $A, B, C \subset V$ with $A, C \neq \emptyset$, $\bY_A \indep_\text{e} \bY_C \mid \bY_B$ if $\bY_A^{(j)} \indep \bY_C^{(j)} \mid \bY_B^{(j)}$ for all $j \in A \cup B \cup C$, unconditionally if $B = \emptyset$ \citep[Definition~8.4]{engelke2025graphical}. Let $\cG = (V,E)$ be an undirected graph (Appendix~\ref{sec:graphtheory}). As for classical graphical models~\citep{lauritzen1996graphical}, $\bY$ is an \emph{extremal graphical model} with respect to $\cG$ if it satisfies the global Markov property: $\bY_A \indep_{\text{e}} \bY_C \mid \bY_B$ whenever $B$, possibly empty, separates $A$ from $C$ in $\cG$ \citep[Definition~6.1]{engelke2025graphical}.

For decomposable graphs, this property is characterized by a factorization of the exponent measure density, in analogy with the Hammersley--Clifford theorem \citep[Theorem~3.9]{lauritzen1996graphical}. Let $\cG$ be decomposable (Appendix~\ref{sec:Decomposable graphical models}), with set of cliques $\mathcal{C}$ and multiset of separators $\mathcal{D}$---the sets $C_i \cap (C_1 \cup \cdots \cup C_{i-1})$, $i = 2, \ldots, m$, for an ordering $C_1, \ldots, C_m$ of the cliques with the running intersection property, so that the same set may occur several times---and let $\mathcal{D}^{*} = \cbr{D \in \mathcal{D} : D \neq \emptyset}$ be the multiset of non-empty separators. Suppose that $\Lambda$ has a density $\lambda$ with respect to $\mu_V$, and for $I \in \mathcal{C} \cup \mathcal{D}^{*}$ let $\lambda_I = \lambda_{V \to I}$ as in~\eqref{equa:marginal_density}, extended to $\EE_I$ by
\begin{equation}
\label{eq:lambdabar}
    \bar{\lambda}_I(\by_I) = \lambda_I(\by_I) \text{ if } \by_I \in \EE_I^{*}, \qquad \bar{\lambda}_I(\bzero_I) = 1,
\end{equation}
and $\bar{\lambda}_{\emptyset} = 1$. By \citet[Theorem~6.4]{engelke2025graphical}, $\bY$ satisfies the global Markov property with respect to $\cG$ if and only if
\begin{align}
    &\bar{\lambda}(\by) \prod_{D \in \mathcal{D}} \bar{\lambda}_D(\by_D) = \prod_{C \in \mathcal{C}} \bar{\lambda}_C(\by_C), \qquad \by \notin \mathcal{Z}(\cG), \quad \text{with} \nonumber \\
    &\mathcal{Z}(\cG) = \bigcup_{\substack{s,\, t \in V,\ D \in \mathcal{D}: \\ \text{$D$ separates $s$ and $t$}}} \cbr{\by \in \EE_V : y_s > 0,\, y_t > 0,\, \by_D = \bzero_D}. \label{equa:separator_constraints}
\end{align}
We call $\mathcal{Z}(\cG)$ the \emph{zero set} of $\cG$; if $s$ and $t$ lie in different connected components, $\emptyset$ separates them and the corresponding set is $\cbr{\by \in \EE_V : y_s > 0,\, y_t > 0}$. Finally, the \emph{safe set}
\begin{equation}
    \label{equa:safeset}
    \mathcal{S}(\cG, \lambda) = \EE_V \setminus \bigcup_{D \in \mathcal{D}^{*}} \cbr{\by \in \EE_V : \by_D \neq \bzero_D,\ \lambda_D(\by_D) = 0}
\end{equation}
contains the points that do not violate the positivity conditions imposed by the separators.

\section{Model construction}
\label{sec:construction3}

Theorem~\ref{th:main} below constructs extremal graphical models in which some variables can be extreme without the others. The construction is based on the exponent measure density.

Let $\cG=(V,E)$ be a decomposable undirected graph, not necessarily connected, with set of cliques $\mathcal{C}$ and multiset of non-empty separators $\mathcal{D}^{*}$ as in Section~\ref{section:conditional independence}; disconnected graphs allow for extremal independence between groups of variables, see Remark~\ref{remark:extremal_independence}. Let $\{\lambda_I : I \in \mathcal{C} \cup \mathcal{D}^{*} \}$ be a collection of mixture exponent measure densities as in~\eqref{equa:mix_HR_density} satisfying the \emph{clique-to-separator constraints}
\begin{equation}
\label{equa:clique_to_separator} \lambda_D(\by_D) = \lambda_{C\to D}(\by_D), \qquad D\subset C,\quad C\in\mathcal{C},\quad D\in\mathcal{D}^{*},
\tag{As1}
\end{equation}
where we recall the marginal density $\lambda_{C \to D}$ in~\eqref{equa:marginal_density}; that is, the clique and separator densities agree where they overlap. Section~\ref{subsec:mar_const} presents methods to construct such consistent collections of exponent measure densities. Since all margins are unit \FR, \eqref{equa:clique_to_separator} holds automatically for singleton separators; in particular, it holds for every block graph, in which all separators are singletons.

For $I \in \mathcal{C} \cup \mathcal{D}^{*}$, let $\Lambda_I$ denote the exponent measure with density $\lambda_I$ with respect to the dominating measure $\mu_I$ in \eqref{equa:muI} and thereafter. Recall the collection of extreme directions $\mathcal{J}(\Lambda_I) $ as in Section~\ref{subsec:extrm_dir_mix}. Throughout, we assume that each density $\lambda_I$ is positive on every sub-face $\mathbb{A}_{I,J}$ that corresponds to an extreme direction $J \in \mathcal{J}(\Lambda_I)$, where $\mathbb{A}_{I,J}$ is as in~\eqref{eq:AVJ_intro} with $V$ replaced by $I$, that is, the part of $\EE_I$ where exactly the coordinates in $J$ are positive:
\begin{equation}
\label{equa:positivity}
    \text{
        for all $I\in\mathcal{C}\cup\mathcal{D}^{*}$ and all $J\in\mathcal{J}(\Lambda_I)$:
        $\lambda_I(\by)>0$ for all $\by\in\mathbb{A}_{I,J}$.
    }
    \tag{As2}
\end{equation}
This property holds for most known parametric exponent measure density models, including the mixture \HR~and mixture logistic models \citep[Section~4]{mourahib2024multivariate}.

Given densities $\{\lambda_I : I \in \mathcal{C} \cup \mathcal{D}^{*} \}$ satisfying \eqref{equa:clique_to_separator} and~\eqref{equa:positivity}, define $\lambda_{V} : \EE_{V}^{*} \to [0, \infty)$ by
\begin{equation}
\lambda_{V}(\by) =
\begin{dcases}
    \prod_{C \in \mathcal{C}} \bar{\lambda}_{C}(\by_C) \Big/ \prod_{D \in \mathcal{D}^{*}} \bar{\lambda}_D(\by_D), & \text{if } \by \in \mathcal{S}(\cG, \lambda) \setminus \mathcal{Z}(\cG), \\
    0, & \text{otherwise},
\end{dcases}
\label{eq:local-lambda}
\end{equation}
with $\mathcal{Z}(\cG)$ and $\mathcal{S}(\cG, \lambda)$ as in~\eqref{equa:separator_constraints} and~\eqref{equa:safeset}, and $\bar{\lambda}_I$ the extension of $\lambda_I$ in~\eqref{eq:lambdabar}. Empty separators do not contribute a factor to~\eqref{eq:local-lambda}; they enter only through the zero set $\mathcal{Z}(\cG)$. \citet[Corollary~1]{engelke2020graphical} construct such a density for a connected decomposable graph $\cG$ and clique densities $\lambda_C$ whose only extreme direction is $C$. Theorem~\ref{th:main} extends this to clique densities with non-standard extreme directions, so that some variables can be extreme without the others.

\begin{theorem}
\label{th:main}
The density $\lambda_V$ in~\eqref{eq:local-lambda} is the density with respect to $\mu_V$ in \eqref{equa:muI} of an exponent measure of a $d$-variate max-stable random vector with unit-Fréchet margins (Section~\ref{sec:lemmas_homogeneity}). Moreover, the mpr vector $\bY$ with exponent measure density $\lambda_V$ has the following properties:
\begin{itemize}
    \item $\bY$ is an extremal graphical model \wrto $\cG$, meaning that it satisfies the global Markov property \wrto $\cG$ as discussed in Section~\ref{section:conditional independence};
    \item The set of extreme directions $\mathcal{J}(\Lambda_V)$ associated with $\bY$, or equivalently with its exponent measure $\Lambda_V$, is equal to the collection of non-empty sets $J \subset V$ with the following two properties: (1) the subgraph $\cG_J$ is connected and (2) for every clique $C$ intersecting $J$, the set $J \cap C$ is an extreme direction of the exponent measure $\Lambda_C$.
\end{itemize}
\end{theorem}

The extreme directions of $\bY$ are obtained by gluing extreme directions of the cliques along the graph: extremes spread through $\cG$ only as far as the cliques allow. In the application of Section~\ref{Application to US financial markets}, for instance, none of the ten extreme directions in Figure~\ref{fig:extreme_directions_common} contains both stocks and safe-haven assets, as the two blocks are only weakly linked. The Hammersley--Clifford-type factorization~\eqref{eq:local-lambda} also carries over to the individual sub-faces: for every $J \in \mathcal{J}(\Lambda_V)$, the restriction of $\Lambda_V$ to $\mathbb{A}_{V,J}$ has a density with respect to the $\lvert J \rvert$-dimensional Lebesgue measure, given by the product of the clique densities divided by the product of the separator densities, each evaluated with zeros at the coordinates outside~$J$ (Proposition~\ref{propo:density_subface} in Appendix~\ref{app:density_subface}).
In the following, we refer to the pair $(\mathbf Y,\mathcal G)$ as an \emph{extremal graphical model} with exponent measure $\Lambda_V$ and set of extreme directions $\mathcal J(\Lambda_V)$.

\begin{example}
\label{example:4d_extremal_graph}
Let $\cG$ be the graph
\begin{equation}
\label{eq:graph_example}
\begin{tikzpicture}[baseline={([yshift=-0.6ex]current bounding box.center)},
    vertex/.style={circle, draw, fill=white, minimum size=5mm, inner sep=0pt, font=\small}]
  \coordinate (g1) at (0,0);
  \coordinate (g2) at (1.2,0.6);
  \coordinate (g3) at (1.2,-0.6);
  \coordinate (g4) at (2.4,0);
  \draw (g1) -- (g2) -- (g3) -- (g1);
  \draw (g2) -- (g4) -- (g3);
  \node[font=\scriptsize] at (0.8,0) {$C_1$};
  \node[font=\scriptsize] at (1.6,0) {$C_2$};
  \foreach \i in {1,...,4} \node[vertex] at (g\i) {$\i$};
\end{tikzpicture}
\end{equation}
consisting of two triangles, the cliques $C_1=\cbr{1,2,3}$ and $C_2=\cbr{2,3,4}$, which share the separator $D=\cbr{2,3}$. Variables $1$ and $4$ are not adjacent, so that they are conditionally independent in the tail given variables $2$ and $3$.
Let $J_1=\cbr{1,2,3,4}$, $J_2=\cbr{3,4}$, $J_3=\cbr{1,2,4}$ and $J_4=\cbr{2}$, and let the matrix $M \in \mathcal{M}_{4,4}([0,1])$ have entries
\begin{equation}
\label{equa:matrix_M}
m_{jk} = \frac{\indicator\cbr{j \in J_k}}{c_j},
\qquad
c_j = \sum_{l=1}^{4} \indicator\cbr{j \in J_l},
\qquad j, k \in \cbr{1, \ldots, 4}.
\end{equation}
Here, $c_1 = c_3 = 2$ and $c_2 = c_4 = 3$. Each row of $M$ sums to one, with equal non-zero entries, which ensures unit \FR~margins. Each column $k$ of $M$ can be thought of as a mechanism that generates extremes: the variables in $J_k$, which are the rows with a non-zero entry in column $k$, are extreme together. For $i=1,2$, let $\lambda_{C_i}$ be the mixture exponent measure density~\eqref{equa:mix_HR_density} with coefficient matrix $M_{C_i,\cdot}$, the submatrix of $M$ formed by the rows in $C_i$ (Section~\ref{sec:background3}), and, for instance, logistic factors with dependence parameter $\alpha\in(0,1)$ \citep{mourahib2024multivariate}. Each clique sees only its own rows of $M$, so that its extreme directions are the intersections of the groups $J_k$ with the clique: $\mathcal{J}_1=\cbr{\cbr{1,2,3},\cbr{3},\cbr{1,2},\cbr{2}}$ and $\mathcal{J}_2=\cbr{\cbr{2,3,4},\cbr{3,4},\cbr{2,4},\cbr{2}}$.
Since both clique densities are built from the same matrix $M$, they agree on the separator, so that~\eqref{equa:clique_to_separator} holds (Section~\ref{subsec:mar_const}); \eqref{equa:positivity} holds by \citet[Section~4]{mourahib2024multivariate}.
The zero set $\mathcal{Z}(\cG)$ consists of the points $\by$ with $y_1,y_4>0$ and $y_2=y_3=0$: as $D$ separates variables $1$ and $4$, these can only be extreme together if variable $2$ or $3$ is extreme too. The separator imposes no further restrictions: each of $\cbr{2}$, $\cbr{3}$ and $\cbr{2,3}$ is an extreme direction of $\lambda_D$, so that $\lambda_D>0$ on $\EE_D^{*}$ and $\mathcal{S}(\cG,\lambda)=\EE_V$. The density~\eqref{eq:local-lambda} thus becomes
\begin{equation}
\label{eq:example_factorized_density}
\lambda_V(\by) = \frac{ \bar{\lambda}_{C_1}(\by_{C_1}) \, \bar{\lambda}_{C_2}(\by_{C_2}) }{ \bar{\lambda}_{D}(\by_{D}) }, \qquad \by\in\EE_V^{*}\setminus\mathcal{Z}(\cG).
\end{equation}
By Theorem~\ref{th:main}, the mpr vector $\bY$ with exponent measure density $\lambda_V$ is an extremal graphical model with respect to $\cG$, with the six extreme directions $\mathcal{J}(\Lambda_V)=\{\cbr{1,2,3,4},\allowbreak\cbr{1,2,4},\allowbreak\cbr{1,2},\allowbreak\cbr{2,4},\allowbreak\cbr{3,4},\allowbreak\cbr{2}\}$. They illustrate three features of the construction:
\begin{itemize}
    \item \emph{Gluing.} The set $\cbr{1,2,4}$ is an extreme direction of neither clique. It arises by combining $\cbr{1,2}\in\mathcal{J}_1$ with $\cbr{2,4}\in\mathcal{J}_2$, which match on the separator, where only variable $2$ is extreme.
    \item \emph{Blocking.} The set $\cbr{3}$ is an extreme direction of $C_1$ but not of $\bY$: in $C_2$, variable $3$ cannot be extreme without variable $4$. Of the two, only $\cbr{3,4}$ remains.
    \item \emph{New directions.} The model has six extreme directions, whereas $M$ has only four columns. The sets $\cbr{1,2}$ and $\cbr{2,4}$ arise because, given the separator, the two cliques combine freely: $\cbr{1,2}$, for instance, combines $\cbr{1,2}\in\mathcal{J}_1$ with $\cbr{2}\in\mathcal{J}_2$. In particular, $\bY$ is not the mixture model with coefficient matrix $M$; for \HR~factors, Example~\ref{example:4d_mixture_HR_graph} gives the coefficient matrix of $\bY$, with one column for each of the six extreme directions.
\end{itemize}
\end{example}

When $\cG=\mathcal{T}=(V,E)$ is a tree, its cliques are the edges and its separators are single nodes, so that~\eqref{equa:clique_to_separator} holds automatically: Theorem~\ref{th:main} builds an \emph{extremal tree model} from any edge densities $\lambda_{\cbr{i,j}}$ satisfying~\eqref{equa:positivity}. Such models also appear in \citet{segers2020one} and \citet{engelke2022structure}; Theorem~\ref{th:main} adds the factorization of the density over the edges, which makes the extreme directions explicit: $\mathcal J(\Lambda_V)$ consists of the non-empty sets $J\subset V$ such that $\mathcal T_J$ is connected and such that for every edge $\cbr{i,j}\in E$ intersecting $J$, the intersection $J\cap\cbr{i,j}$ belongs to the collection $\mathcal J_{\cbr{i,j}}$ of extreme directions of $\lambda_{\cbr{i,j}}$. This factorization is also the key ingredient of the mixture \HR~trees in Section~\ref{sec:mix_HR_graph}.

\begin{example}
\label{example:tree}
Consider the star-shaped tree $\mathcal{T}$ with central node $1$ and leaves $2$, $3$ and $4$, that is, $E=\cbr{\cbr{1,2},\cbr{1,3},\cbr{1,4}}$, and edge densities with extreme directions $\mathcal{J}_{\cbr{1,2}}=\cbr{\cbr{1,2},\cbr{1},\cbr{2}}$, $\mathcal{J}_{\cbr{1,3}}=\cbr{\cbr{1,3}}$ and $\mathcal{J}_{\cbr{1,4}}=\cbr{\cbr{1,4}}$. Since the separator $\cbr{1}$ occurs twice in $\mathcal{D}^{*}$, the density~\eqref{eq:local-lambda} is
\[
\lambda_V(\by) = \frac{ \bar{\lambda}_{\cbr{1,2}}(y_1 , y_2)\, \bar{\lambda}_{\cbr{1,3}}(y_1, y_3)\, \bar{\lambda}_{\cbr{1,4}}(y_1 , y_4)}{\bar{\lambda}_{\cbr{1}}(y_1)^{2}}, \qquad \by\in\EE_V^{*}\setminus\mathcal{Z}(\mathcal T),
\]
with $\bar{\lambda}_{\cbr{1}}(y_1) = y_1^{-2}$ for $y_1 > 0$. Here $\mathcal{S}(\mathcal{T},\lambda) = \EE_V$, and $\mathcal{Z}(\mathcal{T})$ consists of the points with $y_1 = 0$ and at least two positive coordinates among $y_2, y_3, y_4$: two leaves can only be extreme together through the central node. By Theorem~\ref{th:main}, $\mathcal{J}(\Lambda_V) = \cbr{\cbr{2},\cbr{1,3,4},\cbr{1,2,3,4}}$: variable $2$ can be extreme alone, and variables $1$, $3$ and $4$ together while $2$ is not, but variable $1$ cannot be extreme without $3$ and $4$.
\end{example}

\begin{remark}
\label{remark:extremal_independence}
Theorem~\ref{th:main} also covers graphs that are not connected, in particular, forests. Let $V_1, \ldots, V_p$ be the node sets of the connected components of $\cG$, and let $\lambda_{V_i}$ be the density~\eqref{eq:local-lambda} on $\EE_{V_i}^{*}$ built from the cliques and separators of $\cG_{V_i}$. Since the empty set separates nodes in different components, the zero set $\mathcal{Z}(\cG)$ contains all points with positive coordinates in two different components; as $\bar{\lambda}_I(\bzero_I) = 1$, the density~\eqref{eq:local-lambda} reduces to
\begin{equation}
    \label{equa:constr_density}
    \lambda_V(\by)
    =
    \begin{dcases}
        \lambda_{V_i}(\by_{V_i})
        & \text{if $\by_{V \setminus V_i} = \bzero_{V \setminus V_i}$ for some $i \in \cbr{1, \ldots, p}$,} \\
        0 & \text{otherwise.}
    \end{dcases}
\end{equation}
Hence, the sub-vectors $\bY_{V_1}, \ldots, \bY_{V_p}$ are mutually extremally independent: every extreme direction lies within a single component, so that variables in different components are never extreme together (Appendix~\ref{app:disconnected}).
\end{remark}

\section{Mixture \HR~graphical models}
\label{sec:mix_HR_graph}

The \HR~exponent measure density $\lambda_\Gamma$ in~\eqref{equa:HR_density} is parameterized by a variogram matrix $\Gamma \in \mathcal{V}_d$ as in~\eqref{equa:variogram_matrix}, that is, a matrix of squared Euclidean distances between $d$ affinely independent points in $\reals^{d-1}$. Its exponent measure is concentrated on $(0,\infty)^d$, so that its only extreme direction is $V$. Its precision matrix $\Theta = (\Pi(-\Gamma/2)\Pi)^{+}$, with $\Pi = I_d - d^{-1}\bone\bone^\top$ and $^{+}$ the Moore--Penrose inverse, encodes extremal conditional independence: $\Theta_{st} = 0$ if and only if $Y_s \indep_\text{e} Y_t \mid \bY_{V \setminus \cbr{s,t}}$ \citep[Definition~3.1 and Proposition~3.2]{hentschel2024statistical}. A \emph{mixture \HR~density} is a mixture exponent measure density~\eqref{equa:mix_HR_density} with \HR~factors.

We construct mixture \HR~graphical models by applying Theorem~\ref{th:main} with the mixture \HR~densities defined below assigned to the cliques and separators. Let \(\cG=(V,E)\) be a connected decomposable graph with cliques \(\mathcal C\) and separators \(\mathcal D\); all separators are non-empty, since $\cG$ is connected. The construction extends naturally to disconnected graphs via~\eqref{equa:constr_density} allowing asymptotic independence; see also Remark~\ref{remark:extensions_mixHR} for the underlying parameters in this case. Let \(\Gamma\in\mathcal V_d\) be a variogram matrix such that the \HR~model with variogram matrix \(\Gamma\) respects the conditional independence relations implied by \(\cG\), that is, \(\Theta_{st}=0\) for all non-adjacent \(s,t\in V\). Let \(M\in\mathcal M_{d,r_M}([0,1])\), \(r_M>0\), be a matrix with unit row sums and positive column sums, that is, satisfying the conditions imposed on the coefficient matrix $A$ in Definition~\ref{def:mixture3}. The matrix $M$ is the input of the construction; the coefficient matrix $A$ of the resulting model follows from it, see Theorem~\ref{Th:mixture_HR_graph}. For \(I\in\mathcal C\cup\mathcal D\), set \(M^I:=M_{I,\cdot}\) and let $\lambda_I$ be the mixture exponent measure density~\eqref{equa:mix_HR_density} on $I$ with coefficient matrix given by the non-zero columns of $M^I$ and, for each such column $k$, a \HR~factor with variogram matrix $\Gamma_{J^I_k}$, that is, $\lambda^{(k)} = \lambda_{\Gamma_{J^I_k}}$ in~\eqref{equa:mix_HR_density}, where $J^I_k=\cbr{j\in I: m_{jk}>0}$ (Appendix~\ref{sec:mix_HR_model}).

\begin{proposition}
\label{propo:mixture_HR_graph}
The densities \(\{\lambda_I:I\in\mathcal C\cup\mathcal D\}\) satisfy the clique-to-separator constraints~\eqref{equa:clique_to_separator} and~\eqref{equa:positivity}. Consequently, the density \(\lambda_V\) in~\eqref{eq:local-lambda} defines an extremal graphical model \((\bY,\cG)\). Its set of extreme directions \( \mathcal{J}(\Lambda_V) \) consists precisely of the non-empty subsets \( J \subset V \) such that (1) the subgraph \( \cG_J \) is connected and (2) for every clique \( C \in \mathcal{C} \) such that \( C \cap J \neq \emptyset \), the set \( C \cap J \) is a signature of the matrix \( M^C \).
\end{proposition}

Proposition~\ref{propo:mixture_HR_graph} is Theorem~\ref{th:main} applied to the clique densities above, whose extreme directions are the signatures of $M^C$. We call $(\bY,\cG)$ a mixture \HR~graphical model.

Under an additional condition on $M$, a mixture \HR~graphical model is itself a mixture \HR~model, with an explicit coefficient matrix. Suppose that there exist weights \(w_1,\ldots,w_{r_M}>0\) such that, in each row of \(M\), the nonzero entries are proportional to the weights of their columns:
    \begin{equation}
    \label{equa:same_rows}
        m_{jk}
        =
        \frac{w_k \, \indicator\cbr{m_{jk}>0}}{c_j},
        \qquad
        c_j = \sum_{l=1}^{r_M} w_l \, \indicator\cbr{m_{jl}>0},
        \qquad j \in V,\ k \in \cbr{1,\ldots,r_M}.
        \tag{As3}
    \end{equation}

In the mixture model~\eqref{mixturemodel3} with coefficient matrix $M$, Assumption~\eqref{equa:same_rows} means that $M_j = \max_{k :\, m_{jk} > 0} (w_k/c_j) \, Z_j^{(k)}$ for $j \in V$. The $k$-th factor can thus be seen as a shock that hits all components in its signature $J_k = \cbr{j \in V : m_{jk}>0}$ with the same scale $w_k$, after which the $j$-th component is divided by $c_j$ to return to unit-\FR~margins. This common scale is what makes the construction a mixture \HR~model (see the proof of Theorem~\ref{Th:mixture_HR_graph}). Assumption~\eqref{equa:same_rows} holds with equal weights if the nonzero entries of each row of $M$ are equal, as in Example~\ref{example:4d_extremal_graph}, and with $c_j = 1$ for all $j$ if the nonzero entries of each column of $M$ are equal.

For a non-empty set $J \subset V$ such that $\cG_J$ is connected, let $\Gamma^{(J)} \in \mathcal{V}_{\lvert J \rvert}$ denote the \HR~completion of $\Gamma_J$ with respect to $\cG_J$, that is, the variogram matrix that agrees with $\Gamma$ on the edges of $\cG_J$ and whose \HR~model satisfies the conditional independences of $\cG_J$. It exists and is unique by \citet[Proposition~4.6]{hentschel2024statistical}, since $\Gamma_J \in \mathcal{V}_{\lvert J \rvert}$ is itself a variogram matrix that agrees with $\Gamma$ on these edges. In general, $\Gamma^{(J)} \neq \Gamma_J$; see Example~\ref{example:4d_mixture_HR_graph}.
Further, let $\mathcal{C}_J = \cbr{C \in \mathcal{C} : C \cap J \neq \emptyset}$ and $\mathcal{D}_J = \cbr{D \in \mathcal{D} : D \cap J \neq \emptyset}$ denote the cliques and separators that meet $J$. For $I \in \mathcal{C} \cup \mathcal{D}$ and a non-empty set $L \subset I$, let $w^I_L = \sum_{k=1}^{r_M} w_k \, \indicator\cbr{J^I_k = L}$ be the total weight of the columns of $M^I$ with signature $L$.

\begin{theorem}
\label{Th:mixture_HR_graph}
Assume~\eqref{equa:same_rows}. Then the density \(\lambda_V\) of the mixture \HR~graphical model in Proposition~\ref{propo:mixture_HR_graph} is the mixture exponent measure density~\eqref{equa:mix_HR_density} with coefficient matrix \(A\in\mathcal M_{d,r}([0,1])\), where \(r=\lvert\mathcal J(\Lambda_V)\rvert\), whose signatures are precisely the elements of \(\mathcal J(\Lambda_V)\). The column \(\bo a_{\cdot J}\) of \(A\) associated with \(J\in\mathcal J(\Lambda_V)\) has entries
    \[
        a_{jJ}
        =
        \frac{a_J}{c_j} \, \indicator\cbr{j \in J},
        \quad j \in V,
        \qquad
        a_J
        =
        \frac{\prod_{C \in \mathcal{C}_J} w^C_{C \cap J}}{\prod_{D \in \mathcal{D}_J} w^D_{D \cap J}},
    \]
and its factor is a \HR~factor with variogram matrix \(\Gamma^{(J)}\).
\end{theorem}

In the shock interpretation of~\eqref{equa:same_rows}, $w^C_L$ is the total intensity of the shocks whose trace on the clique $C$ is $L$, that is, which hit exactly the variables in $L$ among those in $C$. Likewise, $a_J$ is the intensity of the shocks of $\bY$ that hit exactly $J$, and $a_{jJ} = a_J/c_j$ is the probability that a shock hitting $j$ hits exactly $J$. The numerator of $a_J$ collects the intensities of the traces of $J$ on the cliques, and the denominator corrects for the separators, on which the traces of adjacent cliques overlap. A shock that passes through a separator remembers only its trace on the separator, not the column of $M$ it came from, so that traces of different columns can be glued together; this is how new extreme directions such as $\cbr{1,2}$ in Example~\ref{example:4d_mixture_HR_graph} arise (Appendix~\ref{sec:interpretation_aJ}). For trees, this is the percolation interpretation of~\eqref{equa:matrixA} below.

\begin{example}
\label{example:4d_mixture_HR_graph}
In the setting of Example~\ref{example:4d_extremal_graph}, let $\lambda_{C_1}$ and $\lambda_{C_2}$ be the mixture \HR~densities defined at the start of this section, with $M$ in~\eqref{equa:matrix_M} and variogram matrix
\begin{equation}
\label{equa:matrix_Gamma}
\Gamma = \rbr{\gamma_{\lvert i-j \rvert}}_{i,j=1}^{4},
\qquad
\gamma_0 = 0, \quad \gamma_1 = 0.2, \quad \gamma_2 = 0.6, \quad \gamma_3 = 1.1.
\end{equation}
The \HR~precision matrix of $\Gamma$ vanishes at the non-adjacent pair $\cbr{1,4}$, as required. By Proposition~\ref{propo:mixture_HR_graph}, $(\bY,\cG)$ is a mixture \HR~graphical model, with the six extreme directions of Example~\ref{example:4d_extremal_graph}. Since $M$ satisfies~\eqref{equa:same_rows} with unit weights, Theorem~\ref{Th:mixture_HR_graph} shows that $\lambda_V$ is the mixture exponent measure density~\eqref{equa:mix_HR_density} with \HR~factors with variogram matrices $\Gamma^{(J)}$ and coefficient matrix
\begin{equation}
\label{eq:example_global_coefficient_matrix}
A = \frac{1}{12}
\begin{pmatrix}
 6 & 3 & 3 & 0 & 0 & 0 \\
 4 & 2 & 2 & 2 & 0 & 2 \\
 6 & 0 & 0 & 0 & 6 & 0 \\
 4 & 2 & 0 & 2 & 4 & 0
\end{pmatrix},
\end{equation}
whose columns correspond to the extreme directions $\cbr{1,2,3,4}$, $\cbr{1,2,4}$, $\cbr{1,2}$, $\cbr{2,4}$, $\cbr{3,4}$ and $\cbr{2}$. For instance, $a_{\cbr{1,2}} = w^{C_1}_{\cbr{1,2}} \, w^{C_2}_{\cbr{2}} / w^{D}_{\cbr{2}} = 1 \cdot 1/2$: on the separator, variable $2$ is extreme alone through two columns of $M$, but in each clique through only one.
We have $\Gamma^{(J)} = \Gamma_J$ for $J = V$, by Corollary~\ref{cor:mixture_HR_block}, and for $J \in \cbr{\cbr{1,2},\cbr{2,4},\cbr{3,4},\cbr{2}}$, since $\cG_J$ is complete. For $J = \cbr{1,2,4}$, however, the separator $D = \cbr{2,3}$ meets $J$ without being contained in it: $\cG_J$ is the path $1 - 2 - 4$, and $\Gamma^{(J)}$ is the variogram matrix~\eqref{equa:varioij} of a \HR~tree on this path, with $\Gamma^{(J)}_{14} = \Gamma_{12} + \Gamma_{24} = 0.8 \neq 1.1 = \Gamma_{14}$.
The coefficients also give the relative frequencies of the extreme directions. Since each factor has unit-\FR~margins and the rows of $A$ sum to one, the exponent measure $\Lambda_V$ of $\bY$ satisfies
\[
    \frac{\Lambda_V\bigl(\mathbb{A}_{V,J} \cap \cbr{\by : y_1 + \cdots + y_d > 1}\bigr)}{\Lambda_V\bigl(\cbr{\by : y_1 + \cdots + y_d > 1}\bigr)}
    = \frac{1}{d} \sum_{j \in J} a_{jJ},
\]
the share of the extreme events, in the sense of a large sum of the standardized variables, in which exactly the variables in $J$ are extreme. For the six extreme directions, in the order of the columns of $A$, these shares are $5/12$, $7/48$, $5/48$, $1/12$, $5/24$ and $1/24$: fewer than half of the extreme events involve all four variables. The probabilities of the patterns in the financial case study in Section~\ref{sec:probs_local_failure} are of a similar nature, but they are computed at finite thresholds and given that the maximum, rather than the sum, is large.
\end{example}

\begin{corollary}
\label{cor:mixture_HR_block}
Under the conditions of Theorem~\ref{Th:mixture_HR_graph}, let \(J \in \mathcal J(\Lambda_V)\) be such that every separator that meets \(J\) is contained in \(J\), that is, \(D \subset J\) for all \(D \in \mathcal{D}_J\). Then \(\Gamma^{(J)} = \Gamma_J\). In particular, if \(\cG\) is a block graph, that is, if all its separators are singletons, for instance a tree, then \(\Gamma^{(J)} = \Gamma_J\) for every \(J \in \mathcal J(\Lambda_V)\), and \(\lambda_V\) is the mixture \HR~density in~\eqref{equa:mix_HR_density2} with variogram matrix \(\Gamma\) and coefficient matrix \(A\).
\end{corollary}

For a block graph, the coefficients $a_J$ in Theorem~\ref{Th:mixture_HR_graph} simplify as well. Every separator that meets $J$ is then a singleton $\cbr{v}$ with $v \in J$, for which $w^{\cbr{v}}_{\cbr{v}} = c_v$, and it occurs $n_v - 1$ times in $\mathcal{D}$, where $n_v$ is the number of cliques that contain $v$. Hence
\[
    a_J = \frac{\prod_{C \in \mathcal{C}_J} w^C_{C \cap J}}{\prod_{v \in J} c_v^{\,n_v - 1}}.
\]
In the interpretation above, a shock that reaches a cut vertex $v$ starts afresh in every other clique $C \ni v$: there, its trace is $L \ni v$ with probability $w^C_L/c_v$, as for a shock that hits $v$ first, independently of the other cliques. For a tree with clique-specific matrices as in Remark~\ref{remark:extensions_mixHR}, $c_v = 1$, and the formula reduces to~\eqref{equa:matrixA} below.

\begin{remark}
\label{remark:extensions_mixHR}
Proposition~\ref{propo:mixture_HR_graph}, Theorem~\ref{Th:mixture_HR_graph} and Corollary~\ref{cor:mixture_HR_block} extend, with their proofs, in three ways. First, $M$ can be replaced by clique-specific matrices $M^C$ that satisfy the compatibility condition~\eqref{equa:compatibility_matrix} and Assumption~\eqref{equa:same_rows} with constants $c_j$ common to all cliques containing $j$, as for the mixture \HR~trees below. Second, $\Gamma$ needs to be specified only on the edges of $\cG$, provided that its restriction to each clique is a variogram matrix; $\Gamma^{(J)}$ is then the completion of these entries over $\cG_J$. Third, if $\cG$ is disconnected, $A$ is block diagonal, with one block per connected component; if all components are block graphs, the variogram coefficients between components are infinite, reflecting asymptotic independence.
\end{remark}

We now apply Corollary~\ref{cor:mixture_HR_block} to a tree $\mathcal{T} = (V,E)$, whose cliques are its edges. Following Remark~\ref{remark:extensions_mixHR}, we specify the model only through a mixture \HR~density on each edge $(s,t) \in E$, with mixture coefficient $0 < m_{st} \leq 1$ and variogram coefficient $\Gamma_{st}>0$:
\begin{equation}
\label{eq:HRd2}
    \lambda_{st}(y_s, y_t)
    =
    \begin{dcases}
        \rbr{1-m_{st}} y_s^{-2} & \text{if $y_s > 0 = y_t$,} \\
        \rbr{1-m_{st}} y_t^{-2} & \text{if $y_s = 0 < y_t$,} \\
        m_{st} \, \lambda_{\Gamma_{st}}(y_s, y_t) & \text{if $y_s > 0$ and $y_t > 0$,}
    \end{dcases}
\end{equation}
where $\lambda_{\Gamma_{st}}$ is the bivariate \HR~exponent measure density~\eqref{equa:HR_density} with variogram coefficient $\Gamma_{st}$. If $m_{st} = 1$, then $\lambda_{st} = \lambda_{\Gamma_{st}}$: variables $s$ and $t$ can only be extreme together, and the only extreme direction is $\{s,t\}$. If $0 < m_{st} < 1$, each of them can also be extreme while the other is not, so that the extreme directions are $\{s,t\}$, $\{s\}$ and $\{t\}$.
Let $\lambda_V$ be the density~\eqref{eq:local-lambda} constructed from these edge densities.

\begin{proposition}
\label{propo:tree_ext_indep1}

The density \(\lambda_V\) constructed above is the mixture \HR~density~\eqref{equa:mix_HR_density2} with variogram matrix \(\Gamma=(\Gamma_{st})_{s,t\in V}\) given by
    \begin{equation}
    \label{equa:varioij}
        \Gamma_{st}=\sum_{(i,j)\in\pat(s,t)}\Gamma_{ij},
        \qquad s,t\in V,
    \end{equation}
and with one column \(\bo a_{\cdot J}\) of the coefficient matrix \(A\) for each extreme direction \(J\). The extreme directions are the non-empty sets \(J\subset V\) such that \(\mathcal T_J\) is connected and
    \begin{equation}
    \label{equa:cond_tree_ext}
        \text{
            for every $(s,t)\in E$
            such that $\{s,t\}\cap J\neq\emptyset$:
            $m_{st}=1
            \implies
            \{s,t\}\subset J$,
        }
    \end{equation}
and the column \(\bo a_{\cdot J}\) has entries \(a_{jJ} = a_J \, \indicator\cbr{j \in J}\), where
    \begin{equation}
    \label{equa:matrixA}
        a_J
        =
        \prod_{\substack{(s,t)\in E\\\{s,t\}\subset J}}m_{st}
        \prod_{\substack{(s,t)\in E\\|\{s,t\}\cap J|=1}}(1-m_{st}).
    \end{equation}
\end{proposition}

We call the resulting graphical model \((\bY,\mathcal T)\) a mixture \HR~tree. Mixture \HR~trees extend the \HR~tree models of \citet{engelke2020graphical} and coincide with the construction of \citet{engelke2025graphical}; by Remark~\ref{remark:extensions_mixHR}, \(\Gamma\) in~\eqref{equa:varioij} is the variogram completion for trees in \citet{asenova2021inference} and \citet{hentschel2024statistical}. A \emph{mixture \HR~forest} $(\bY,\mathcal F)$ consists of mutually extremally independent mixture \HR~trees on the connected components of a forest $\mathcal F = (V,E)$ (Remark~\ref{remark:extremal_independence}).
The coefficients in~\eqref{equa:matrixA} have a simple interpretation: if each edge $(s,t)$ is independently \emph{open} with probability $m_{st}$, then $a_{jJ}$ is the probability that the nodes connected to $j$ by open edges are exactly $J$. An extreme shock at $j$ thus spreads along open edges; in the GICS tree \TGICS{} of Section~\ref{Application to US financial markets}, for instance, the edge between the S\&P~500 and government bonds has only $\hat{m}_{st} = 0.08$, so that market crashes rarely spread to bonds. Lemma~\ref{lemma:tail_tree} in Appendix~\ref{subsec:failure_event} turns this interpretation into a representation of the exponent measure through the tail tree of \citet{segers2020one}, whose multiplicative increment along an edge is zero if the edge is closed; we use it to compute probabilities of failure events, and it shows why local failures receive more mass than under a \HR~tree (Remark~\ref{remark:local_failures}).
For instance, for the star of Example~\ref{example:tree} with $m_{12} \in (0,1)$ and $m_{13} = m_{14} = 1$, the variogram matrix adds the edge coefficients along paths, as in $\Gamma_{24} = \Gamma_{12} + \Gamma_{14}$. Since the edges $(1,3)$ and $(1,4)$ are always open, a shock stays in its direction $\cbr{2}$ or $\cbr{1,3,4}$ with probability $1-m_{12}$ and reaches all variables otherwise; the rows of variables $1$, $3$ and $4$ in $A$ thus coincide. Appendix~\ref{app:tree_mixture_HR} gives both matrices.

The tree $\mathcal{T}$ can be recovered from the bivariate margins of $\Lambda_V$, which is the basis of the structure learning step in Section~\ref{sec:estimation}. For distinct $s,t \in V$, let $\chi_{st} = 2 - \ell_{st}(1,1)$ be the extremal correlation, with $\ell_{st}$ the stdf of the bivariate margin of $\Lambda_V$ on $\cbr{s,t}$ (Appendix~\ref{sec:bi_stdf}). Proposition~\ref{propo:tree_mst} extends a result of \citet{engelke2022structure} for \HR~trees.

\begin{proposition}
\label{propo:tree_mst}
Let $(\bY, \mathcal{T})$ be a mixture \HR~tree with edge parameters $m_{ij} \in (0, 1]$ and $\Gamma_{ij} > 0$ for $(i,j) \in E$. For distinct $s, t \in V$, the bivariate margin of $\Lambda_V$ on $\cbr{s,t}$ is a bivariate mixture \HR~exponent measure with variogram coefficient $\Gamma_{st}$ in~\eqref{equa:varioij} and mixture coefficient $\prod_{(i,j) \in \pat(s,t)} m_{ij}$. In particular,
\begin{equation}
\label{equa:chi_tree}
    \chi_{st}
    = 2 \cbr{1 - \Phi\rbr{\sqrt{\Gamma_{st}}/2}} \prod_{(i,j) \in \pat(s,t)} m_{ij}
    \in (0, 1).
\end{equation}
Moreover, $\mathcal{T}$ is the unique minimum spanning tree on $V$ with respect to the costs $\rho_{st} = h(\Gamma_{st})$ and with respect to the costs $\rho_{st} = g(\chi_{st})$, for any strictly increasing function $h : (0, \infty) \to \reals$ and any strictly decreasing function $g : (0, 1) \to \reals$.
\end{proposition}
The proof of Proposition~\ref{propo:tree_mst} is given in Appendix~\ref{sec:proof:tree_mst}; formula~\eqref{equa:chi_tree} also appears in \citet[Example~8.8]{engelke2025graphical}. The key property is that $\chi_{st}$ strictly decreases and $\Gamma_{st}$ strictly increases when an edge is added to the path between $s$ and $t$. Examples of costs are $\rho_{st}$ equal to $\Gamma_{st}$, $1 - \exp(-\Gamma_{st})$, $-\log \chi_{st}$ or $1 - \chi_{st}$; all are finite, since all pairs of variables are asymptotically dependent: $\chi_{st} > 0$ and $\Gamma_{st} < \infty$. For a mixture \HR~forest, the proposition applies to each connected component separately.

\section{Estimation of a mixture \HR~forest}
\label{sec:HR_forest}
\label{sec:estimation}

\subsection{Methodology}
\label{subsec:estimation_algo}

Let $(\bY,\mathcal F)$ be a mixture \HR~forest as in Section~\ref{sec:mix_HR_graph}, with $\mathcal F = (V,E)$, and let $\Lambda_V$ denote its exponent measure. Suppose we observe independent copies $\bX_1, \dots, \bX_n$ of a $d$-dimensional random vector $\bX$ that lies in the max-domain of attraction of a max-stable distribution $G$ with unit-\FR~margins and exponent measure $\Lambda_V$. To learn the forest and the extreme directions of $\bY$ jointly, we proceed in three steps; Algorithm~\ref{alg:forest_estim} and Table~\ref{table:method&params} in Appendix~\ref{sec:algo_forest} summarize the procedure and its tuning parameters. The learning procedure for more general decomposable graphs is left for future work.

\estimstep{Spanning tree.}\label{step:est_tree}\label{p:steps123}%
Estimate a minimum spanning tree $\hat{\mathcal{T}} = (V, \hat{E}^{(0)})$, following \citet{engelke2022structure}. By Proposition~\ref{propo:tree_mst}, the tree of a mixture \HR~tree model is the unique minimum spanning tree with respect to costs that are increasing functions of the pairwise variogram coefficients $\Gamma_{st}$ or decreasing functions of the pairwise extremal correlations $\chi_{st}$, such as $\rho_{st} = 1 - \chi_{st}$ or $\rho_{st} = 1 - \exp(-\Gamma_{st})$. Since minimum spanning trees depend on the costs only through their ordering, these costs yield the same trees as $-\log \chi_{st}$ and $\Gamma_{st}$, but they remain finite for asymptotically independent pairs, for which $\chi_{st} = 0$ and $\Gamma_{st} = \infty$. The tree $\hat{\mathcal{T}}$ is computed from empirical versions $\hat{\rho}_{st}$ of these costs, based on the empirical extremal correlations or extremal variograms with tail fraction $k_{\text{tree}}/n$; see the paragraph on minimum spanning trees in Appendix~\ref{sec:Decomposable graphical models}. If the true graph is a forest rather than a tree, the spanning tree necessarily contains edges between different connected components; these edges are removed in Step~\ref{item:step_extr_dir_constr}.

\estimstep{Bivariate fits.}\label{step:bi_estim_pseudoalg}
For each edge $(s, t) \in \hat{E}^{(0)}$, fit a bivariate mixture \HR~model with parameters $(m_{st}, \Gamma_{st})$ as in~\eqref{eq:HRd2}, allowing for the possibility that $m_{st} = 0$ or $m_{st} = 1$. Writing $\bX_{i, st}$ for the bivariate $\cbr{s,t}$-margin of $\bX_i$, we use the penalized least-squares estimator (PLS) proposed in \citet{mourahib2025penalized}:
\begin{equation}
    \label{equa:estimator}
    (\widehat{m}_{st}, \widehat{\Gamma}_{st}) \in \argmin_{0\leq m  \leq 1, \, 0 \le \Gamma \le \Gamma_+} \sum_{l=1}^q \left(\widehat{\ell}_{n,k, st}(\bo{c}_l) - \ell_{st}(\bo{c}_l; m,\Gamma)\right)^2 + \beta \cdot \cbr{m^{\alpha} +(1-m)^{\alpha}  }^{1/ \alpha}.
\end{equation}
Here, $\widehat{\ell}_{n,k, st}$ is the empirical stable tail dependence function (stdf) of $\bX_{1,st}, \ldots, \bX_{n,st}$ with tail fraction $k/n$, where $k = k_{\text{pair}}$ \citep[Eq.~(3.1)]{Ei12}, and $\ell_{st}(\point\,; m, \Gamma)$ is the bivariate mixture \HR~stdf in~\eqref{equa:bi_HR_stdf}, extended by continuity to $\Gamma = 0$ as $\ell_{st}(\bx; m, 0) = m \max(x_1, x_2) + (1-m)(x_1 + x_2)$. The tuning parameters are the evaluation points $\bo{c}_1, \ldots, \bo{c}_q \in (0,\infty)^2$, the penalization exponent $0 < \alpha < 1$, the penalization coefficient $\beta > 0$ and the upper bound $\Gamma_+ > 0$; see \citet[Section~3.1]{mourahib2025penalized}.

The penalty $\cbr{m^\alpha + (1-m)^\alpha}^{1/\alpha}$ attains its minimum value one at $m \in \cbr{0, 1}$ and has infinite slope there, so that it can pull the estimate exactly onto the boundary. This is essential, since edges with $\hat{m}_{st} = 0$ are removed and edges with $\hat{m}_{st} = 1$ determine which extreme directions are present (Step~\ref{item:step_extr_dir_constr}). The coefficient $\beta$ is selected by $K$-fold cross-validation over a grid $\cbr{\beta_1, \ldots, \beta_g}$, and if $0 < \hat{m}_{st} < 1$, the estimate is recomputed with $\beta = 0$, which removes the shrinkage (Algorithms~\ref{alg:cross_validation_1} and~\ref{alg:bi_estim_2} in Appendix~\ref{sec:sub_alg_1}).

The estimator sees the data only through the values of the empirical stdf in the points $\bo{c}_1, \ldots, \bo{c}_q$. We say that these points \emph{identify the parameters} $(m, \Gamma)$ if, for all $(m_1,\Gamma_1), (m_2,\Gamma_2) \in [0, 1] \times [0,\infty)$, we have
\begin{equation}
    \label{eq:identparam}
    \begin{split}
    &\ell_{st}(\bo{c}_l; m_1, \Gamma_1) = \ell_{st}(\bo{c}_l; m_2, \Gamma_2)
    \text{ for all } l \in \cbr{1, \ldots, q} \\
    &\qquad \implies
    \text{$m_1 = m_2 = 0$, or $m_1 = m_2 > 0$ and $\Gamma_1 = \Gamma_2$},
    \end{split}
\end{equation}
the case $m_1 = m_2 = 0$ being special because $\Gamma$ then drops out of the model. By Proposition~\ref{propo:identpairs}, this holds if and only if there are two points $\bo{c}_j$ and $\bo{c}_k$ such that $\bo{c}_k$ lies neither on the ray through $\bo{c}_j$ nor on the ray through its mirror image $(c_{j2}, c_{j1})$; for instance, the two points $(1,1)$ and $(2,1)$ suffice. Finally, the upper bound $\Gamma_+$ is needed because $\ell_{st}(\point\,; m, \Gamma)$ converges to the independence stdf $x_1 + x_2$ as $\Gamma \to \infty$, uniformly in $m \in [0, 1]$, so that $m$ is not identifiable when $\Gamma$ is unbounded. In practice, the bound hardly matters: for $\Gamma \ge 100$, say, the \HR~stdf is indistinguishable from the one of independence.

\estimstep{Forest and extreme directions.}\label{item:step_extr_dir_constr}
Obtain the estimated forest $\hat{\mathcal{F}}$ by removing from $\hat{\mathcal{T}}$ every edge $(s,t)$ with $\hat{m}_{st} = 0$. On each connected component of $\hat{\mathcal{F}}$, compute the extreme directions from its edges and their estimated mixture coefficients via~\eqref{equa:cond_tree_ext}, as in Algorithm~\ref{alg:EDC}; the set $\hat{\mathcal{J}}$ of estimated extreme directions is their union (Remark~\ref{remark:extensions_mixHR}).

\subsection{Consistent recovery of the forest and its extreme directions}
\label{sec:algo_theoretical_guarantees}

The procedure can go wrong in two ways: the spanning tree in Step~\ref{step:est_tree} may miss an edge of the true forest, and the bivariate fits in Step~\ref{step:bi_estim_pseudoalg} may misjudge whether a mixture coefficient $m_{st}$ is zero, lies strictly between zero and one, or is one. Only these three cases matter, since edges with $\hat{m}_{st} = 0$ are removed and the extreme directions depend on the other coefficients only through the edges with $\hat{m}_{st} = 1$. We treat both sources of error in turn and combine them in Corollary~\ref{cor:forest_recovery}; all proofs are in Appendix~\ref{appendix:proofs_consistency}.

For a mixture \HR~forest $\mathcal{F} = (V, E)$, the costs $\rho_{st} = 1 - \chi_{st}$ and $\rho_{st} = 1 - \exp(-\Gamma_{st})$ are equal to one between different connected components and, by Proposition~\ref{propo:tree_mst}, strictly smaller than one within them. Every minimum spanning tree with respect to these costs therefore consists of the edges in $E$ together with edges linking the components (Lemma~\ref{lem:MST_blocks}). If the estimated costs converge in probability to $\rho$, for instance $\hat{\rho}_{n,st} = 1 - \hat{\chi}_{st}$ with $\hat{\chi}_{st}$ the empirical extremal correlation and a tail fraction $k_{\text{tree}}/n$ tending to zero at an appropriate rate \citep{engelke2022structure}, then a stability property of minimum spanning trees (Proposition~\ref{corollary:stability_MST} in Appendix~\ref{appendix:proofs_MST}) yields $\lim_{n \to \infty} \pr(E \subset \hat{E}^{(0)}) = 1$.

For the bivariate fits, fix a pair $(s,t)$ of distinct nodes, not necessarily an edge. By Lemma~\ref{lemma:densityst}, the bivariate margin $\Lambda_{st}$ of $\Lambda_V$ is a mixture \HR~exponent measure, with parameters $m_{st} \in [0, 1]$ and $\Gamma_{st} > 0$, say; these are given in terms of the edge parameters in Proposition~\ref{propo:tree_mst} if $s$ and $t$ lie in the same connected component, while $m_{st} = 0$ otherwise, in which case the value of $\Gamma_{st}$ does not matter. For the theory, we let the tuning parameters depend on the sample size, $k = k_n$ and $\beta = \beta_n$, write $(\widehat{m}_{n,st}, \widehat{\Gamma}_{n,st})$ for the estimator~\eqref{equa:estimator}, and assume $\Gamma_+ \ge \Gamma_{st}$ if $m_{st} > 0$. Consistency of $\widehat{m}_{n,st}$ does not guarantee that $\widehat{m}_{n,st}$ is exactly equal to $m_{st}$ if $m_{st} \in \cbr{0, 1}$. This requires the penalty to be sufficiently strong and the empirical stdf to converge at the usual rate:
\begin{equation}
    \label{equa:stdf_rate}
    \sqrt{k_n} \, \cbr{ \widehat{\ell}_{n,k_n,st}(\bo{c}_l) - \ell_{st}(\bo{c}_l; m_{st}, \Gamma_{st}) } = O_{\pr}(1),
    \qquad n \to \infty, \quad l \in \cbr{1, \ldots, q}.
\end{equation}
This holds if $k_n$ grows slowly enough, given a second-order condition on the speed of convergence in the domain of attraction \citep[Theorem~4.6]{Ei12}.

\begin{proposition}[Consistency and sparsistency]
    \label{prop:consistency}
    Let $(s,t)$ be a pair of distinct nodes. Let $\beta_n \to 0$ and let $k_n$ be an intermediate sequence, i.e., $k_n \to \infty$ and $k_n / n \to 0$. Assume the points $\bo{c}_1,\ldots,\bo{c}_q$ identify the parameters in the sense of~\eqref{eq:identparam}.
    \begin{enumerate}[label=(\roman*)]
        \item If $m_{st} > 0$, then $\widehat{m}_{n,st} \xrightarrow{\pr} m_{st}$ and $\widehat{\Gamma}_{n,st} \xrightarrow{\pr} \Gamma_{st}$ as $n\to\infty$.
        \item If $m_{st} = 0$, then $\widehat{m}_{n,st} \xrightarrow{\pr} 0$ as $n\to\infty$.
        \item If, moreover, $\beta_n > 0$, the rate~\eqref{equa:stdf_rate} holds, and
        \begin{equation}
        \label{equa:penalization_assumption}
            \liminf_{n\to\infty} \sqrt{k_n} \beta_n > 0,
        \end{equation}
        then, for $m_{st} \in \cbr{0,1}$, we have $\lim_{n\to\infty} \pr\sbr{\widehat{m}_{n,st} = m_{st}} = 1$.
    \end{enumerate}
\end{proposition}

Parts~(i) and~(ii) are the counterpart for the bivariate estimator~\eqref{equa:estimator} of \citet[Theorem~3.4]{mourahib2025penalized}, extended to the case $m_{st} = 0$, in which $\Gamma_{st}$ is not identifiable; in particular, if $0 < m_{st} < 1$, then $\pr\sbr{0 < \widehat{m}_{n,st} < 1} \to 1$. As for part~(iii), near $m = 0$ and $m = 1$, the derivative with respect to $m$ of the least-squares term in~\eqref{equa:estimator} is of the order $1/\sqrt{k_n}$ of the estimation error of the empirical stdf, while the penalty has infinite slope. Condition~\eqref{equa:penalization_assumption} ensures that the penalty then dominates and pushes the estimate onto the boundary, while $\beta_n \to 0$ ensures that it does not introduce any asymptotic bias. Combining these results yields that the procedure recovers both the forest and the extreme directions with probability tending to one.

\begin{corollary}[Recovery of the forest and its extreme directions]
    \label{cor:forest_recovery}
    Let $\bY$ be a mixture \HR~forest with forest $\mathcal{F} = (V, E)$ whose connected components have node sets $V_1, \ldots, V_p$. Suppose that the tree $\hat{\mathcal{T}}$ in Step~\ref{step:est_tree} is a minimum spanning tree with respect to random costs $\hat{\rho}_n$ that converge in probability to the costs $\rho_{st} = 1 - \chi_{st}$ or to the costs $\rho_{st} = 1 - \exp(-\Gamma_{st})$. Suppose further that the estimators $(\widehat{m}_{st}, \widehat{\Gamma}_{st})$ in Step~\ref{step:bi_estim_pseudoalg} are given by~\eqref{equa:estimator}, with $\Gamma_+ \ge \max\cbr{\Gamma_{st} : (s,t) \in E}$ and with tuning parameters satisfying the conditions of Proposition~\ref{prop:consistency}(iii) for every pair $(s,t)$ of distinct nodes. Then
    \[
        \lim_{n \to \infty} \pr\sbr{ \hat{\mathcal{F}} = \mathcal{F} \text{ and } \hat{\mathcal{J}} = \mathcal{J}(\Lambda_V)} = 1.
    \]
\end{corollary}

The empirical extremal correlations yield costs $\hat\rho_{st} = 1 - \hat\chi_{st}$ as required in Corollary~\ref{cor:forest_recovery}. The empirical extremal variogram in Appendix~\ref{par:mst} does not: if $m_{st} < 1$, it diverges instead of converging to $\Gamma_{st}$. The corollary extends to the refit and to the cross-validated $\beta$ if all $\beta_j$ are multiples of $k_n^{-1/2}$ (Remark~\ref{remark:refit_cv}).

\section{Application to US financial markets}
\label{Application to US financial markets}

\FloatBarrier

\subsection{Data and preprocessing}

We consider $d=15$ financial assets traded on US markets: the S\&P~500 index; five sector ETFs (Technology, Energy, Financials, Health care, Consumer staples); five companies, Microsoft (MSFT), ExxonMobil (XOM), Halliburton (HAL), Johnson \& Johnson (JNJ) and Biogen (BIIB), and the regional banks ETF (KRE); and three safe-haven assets, long-term US Treasury bonds (TLT), Gold and the gold miner Newmont (NEM); see Table~\ref{tab:data} for details.
Daily prices are obtained from Yahoo Finance using
the R package \emph{quantmod}~\citep{quantmod}.
The dataset comprises $5092$ daily observations from
July 5, 2006, to September 30, 2026, split into a training
period (2006--2021; $n_{\text{train}}=3902$) and a test
period (2022--2026; $n_{\text{test}}=1190$).

Following \citet{kiriliouk2024tail}, we account for volatility
clustering by filtering the negative log-returns
$\bX_t=-100\log(\bo{P}_t/\bo{P}_{t-1})$ using componentwise
GARCH(1,1)-type models, selected by BIC among $12$
specifications (Table~\ref{tab:garch}).
Our analysis is based on the standardized residuals
$\bZ_t=(\bX_t-\bo{\mu}_t)/\bo{\sigma}_t$, where
$\bo{\mu}_t$ and $\bo{\sigma}_t$ denote the fitted
conditional means and standard deviations.
The GARCH parameters are estimated on the training period
and kept fixed during the test period.

\subsection{Graphical modeling}
\label{sec:application_graphical_modeling}

The hierarchical structure of financial markets suggests
a tree linking the market index, sectors and individual
companies.
We complement this structure with a safe-haven branch
connecting the market index to TLT, Gold and NEM.
The resulting tree, denoted by \TGICS{}, is named after
the Global Industry Classification Standard~\citep{gics2024}.

Alternatively, we estimate a minimum spanning tree from
the empirical extremal variograms at tail fraction
$k_{\text{tree}}/n_{\text{train}}$, following
Section~\ref{subsec:estimation_algo}, and indicate this
fraction as a subscript.
The tree is the same for all fractions between $0.03$
and $0.20$ and differs from \TGICS{} only in the
attachment of the safe-haven block (Figure~\ref{fig:trees}).
We take \MSTb{} in this range
(Appendix~\ref{app:tuning_casestudy}) and, as a robustness
check, \MSTa{} (Appendix~\ref{app:figures_casestudy}).

We fit a mixture \HR~forest to each tree, fixing
$\alpha=0.4$ as in \citet{mourahib2025penalized} and
selecting $\beta$ by cross-validation.
The tail fractions used for the bivariate fits are $0.053$
for \TGICS{}, $0.045$ for \MSTa{} and $0.138$ for \MSTb{}.
Details of the tuning procedure are provided in
Appendix~\ref{app:tuning_casestudy}.
Estimation uncertainty is assessed using $100$ bootstrap
samples of the training residual vectors, keeping the
tree and tail fraction fixed.

\begin{figure}[t]
  \centering
  \includegraphics[width=0.49\textwidth]{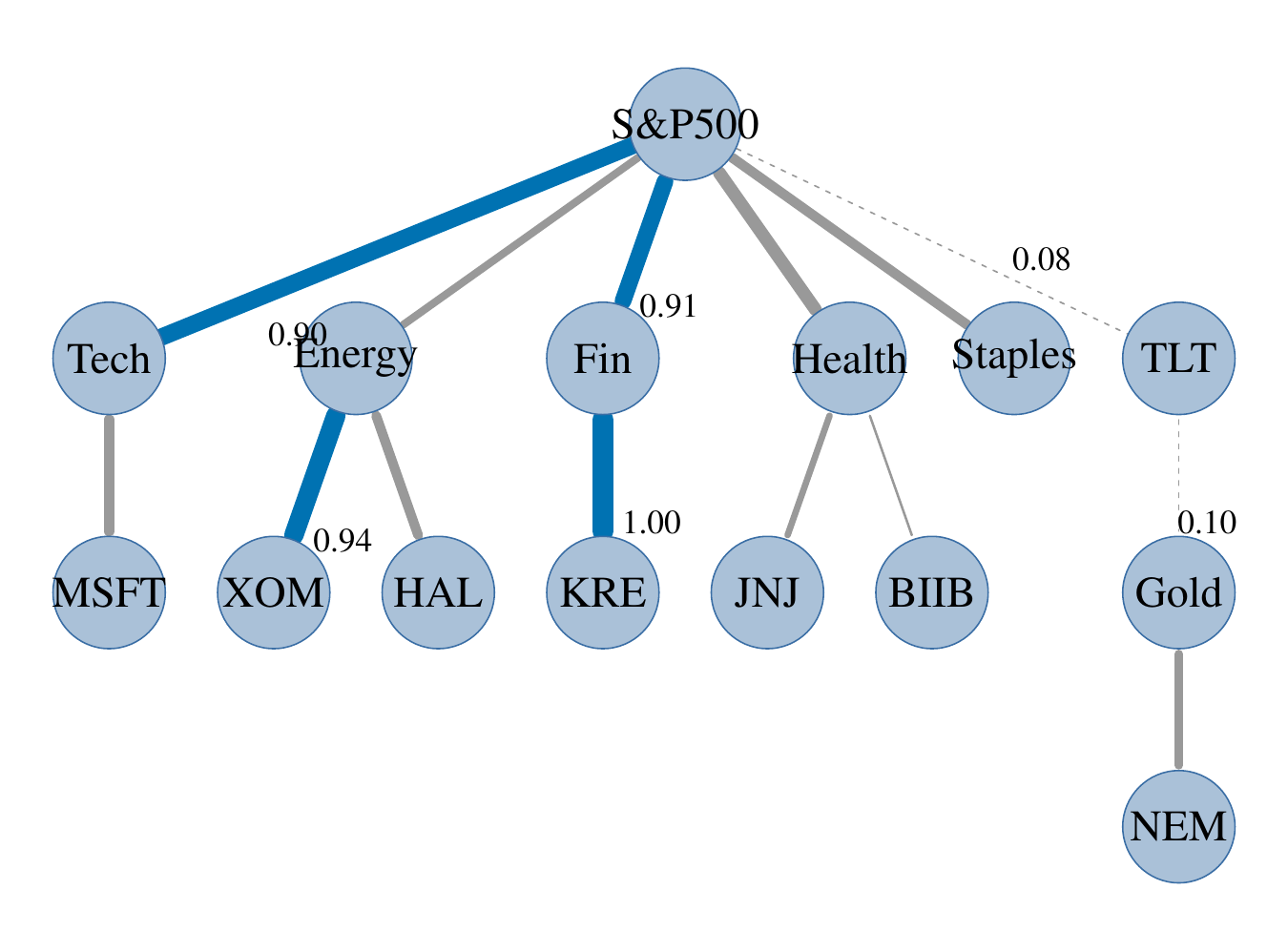}\hfill
  \includegraphics[width=0.49\textwidth]{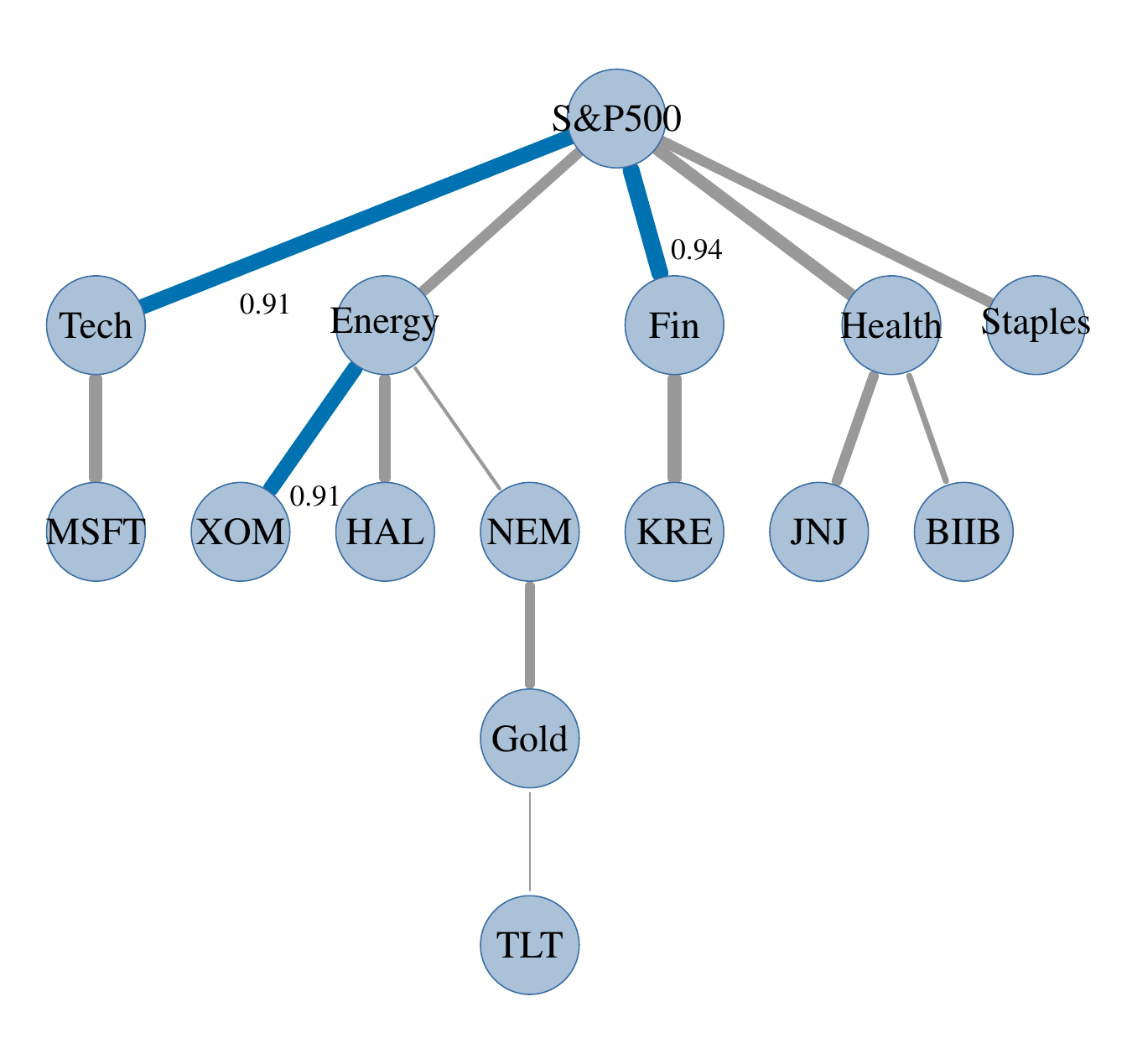}
\caption{Bootstrap summary ($B = 100$) of estimated forests for \TGICS{} (left) and \MSTb{} (right): edge width is proportional to the cubed bootstrap mean of $\hat{m}_{st}$; blue and dashed gray edges have full-sample estimates $\hat{m}_{st}\geq 0.9$ and $\leq 0.1$ (values shown; see Table~\ref{tab:a_per_edge}).}
  \label{fig:forests}
\end{figure}

The fitted models exhibit similar extremal dependence
structures (Figure~\ref{fig:forests}).
The strongest links are S\&P500--Tech, S\&P500--Fin,
Energy--XOM and Fin--KRE, with estimates $\hat{m}_{st}$
close to or above $0.9$ for both trees.
The weakest links involve TLT, with estimates between
$0.08$ and $0.23$.
These findings indicate weak extremal dependence between
government bonds and equities, consistent with the
flight-to-quality phenomenon
\citep{baur2009flights}.

\begin{figure}[!htbp]
    \centering
    \includegraphics[width=0.85\linewidth]{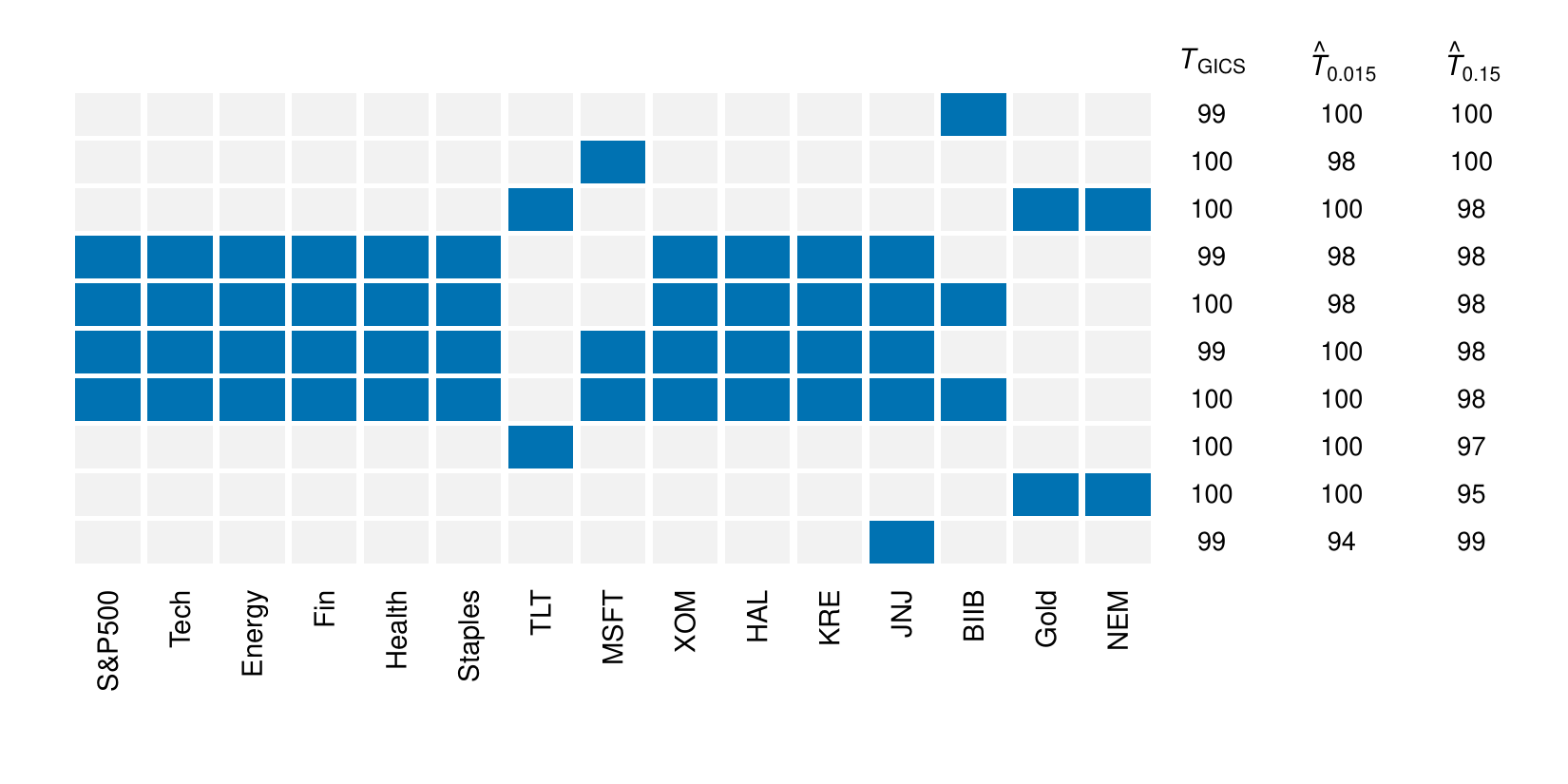}
    \caption{The ten most stable of the $16$ extreme directions found in at least
    $90$ of the $100$ bootstrap samples for each of the three
    trees. Blue cells mark the components of each direction;
    the rightmost columns give its bootstrap frequency for each tree.
    Directions are ordered by decreasing minimum frequency
    across trees, ties broken by increasing size.}
    \label{fig:extreme_directions_common}
\end{figure}

Figure~\ref{fig:extreme_directions_common} shows the ten most
stable of the $16$ extreme directions appearing in at least $90$ of the $100$
bootstrap samples for each of the three trees.
Four directions correspond to market-wide shocks, involving
the market index, all five sectors and most companies,
and differ only in the inclusion of MSFT and BIIB.
The remaining six directions correspond to local shocks:
three company-specific directions (MSFT, BIIB and JNJ)
and three safe-haven directions,
$\{\text{TLT}\}$, $\{\text{Gold},\text{NEM}\}$ and
$\{\text{TLT},\text{Gold},\text{NEM}\}$.
None of these ten directions combines equity and safe-haven
components; of the other six, only $V$ and $V \setminus \{\text{MSFT}\}$
do, with median bootstrap weights $a_J$ of at most $0.012$,
reinforcing the evidence of weak extremal
dependence between the two blocks.

The mixture \HR~forest thus distinguishes market-wide,
company-specific and safe-haven shocks within a single
parametric model, with results that are robust to the
choice of the underlying tree.

\subsection{Probabilities of local failure events}
\label{sec:probs_local_failure}

We compare the fitted models through the probabilities they assign to local failures in the test period. Let $\hat{F}_j$ be the empirical distribution function of the training residuals of component $j$, with denominator $n_{\text{train}} + 1$, and let $z^*_{t,j} = 1/\{1 - \hat{F}_j(z_{t,j})\}$ be the residual of day $t$ on the unit-Pareto scale of the training period. Since the $p$-quantile of the unit-Pareto distribution is $1/(1-p)$, the levels $100$ and $20$ on this scale are the $0.99$- and $0.95$-quantiles of the training residuals. A day $t$ in the test period is a failure day if $\max(\bz^*_t) \geq 100$, that is, if at least one component exceeds its $0.99$-quantile estimated from the training period.
Among the 1190 days in the test period, 132 are failure days.
For non-empty $J \subset V$, a failure day is said to exhibit the footprint
$J$ if $\bz^*_t \in B_J$, where
\begin{equation}
B_J = \bigl\{ \bx \in [1, \infty)^{d} : \text{$x_j \geq 100$ for all $j \in J$ and $x_j \leq 20$ for all $j \in V \setminus J$} \bigr\},
\label{equa:B_J}
\end{equation}
so that the components in $J$ are extreme while all others are moderate. Since the sets $B_J$ are disjoint for different non-empty $J$, a failure day exhibits at most one footprint; it exhibits none, and is then called ambiguous, if $20 < z^*_{t,j} < 100$ for some $j$. Writing
\begin{equation*}
B_{\mathrm{amb}} = \cbr{\bx \in [1, \infty)^d : \max(\bx) \geq 100} \setminus \textstyle\bigcup_{\emptyset \neq J \subset V} B_J
\end{equation*}
for the set of ambiguous failures, the sets $B_J$, $J \in \mathcal{P} = \cbr{J : \emptyset \neq J \subset V} \cup \cbr{\mathrm{amb}}$, partition the failure region $\cbr{\bx \in [1, \infty)^d : \max(\bx) \geq 100}$, and every failure day $t$ belongs to exactly one class $J_t \in \mathcal{P}$, namely the one with $\bz^*_t \in B_{J_t}$.
Of the 132 failure days in the test period, 94 are ambiguous; the remaining 38 exhibit 17 distinct footprints.
For each $J \in \mathcal{P}$, we compare the model probability $\hat{p}_J$ of the class $J$ given a failure with its frequency $\hat{\pi}_J$ among the failure days of the test period, where
\begin{equation}\label{eq:pJ_piJ}
\hat{p}_J = \pr\bigl(\bZ^* \in B_J \mid \max(\bZ^*) \geq 100\bigr), \qquad \hat{\pi}_J = \frac{\#\cbr{t \text{ in the test period} : \bz^*_t \in B_J}}{\#\cbr{t \text{ in the test period} : \max(\bz^*_t) \geq 100}}.
\end{equation}
For the three fitted models, the \HR{}~tree and the mixture \HR{}~forest on \MSTb{} and the mixture \HR{}~model without graph of \citet{mourahib2025penalized}, $\hat{p}_J$ is computed by Monte Carlo simulation (Appendix~\ref{subsec:failure_event}), and $\hat{p}_{\mathrm{amb}} = 1 - \sum_{\emptyset \neq J \subset V} \hat{p}_J$.

\begin{figure}
    \centering
    \includegraphics[width=\linewidth]{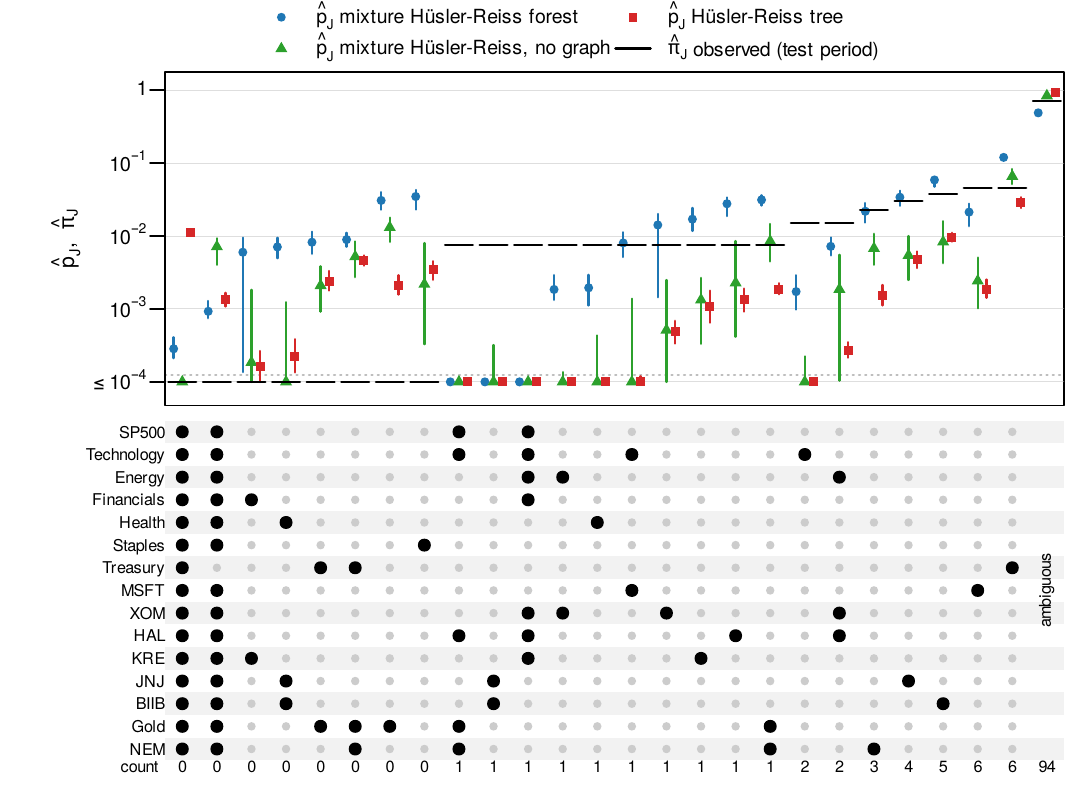}
    \includegraphics[width=\linewidth]{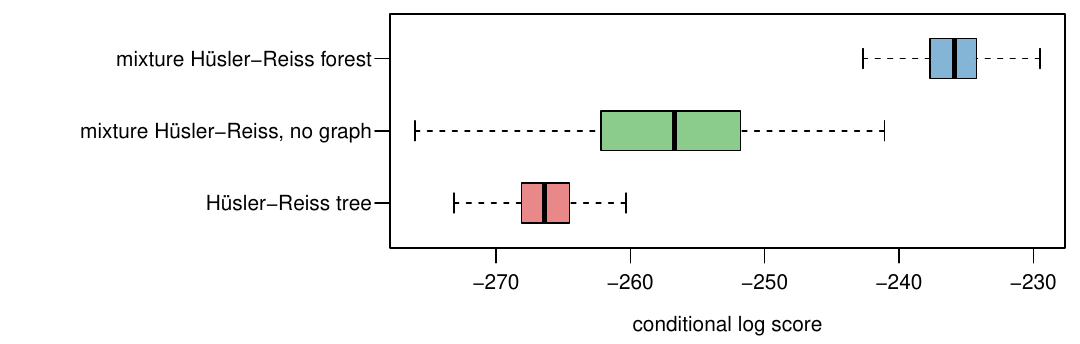}
    \caption{Top: probability of each footprint $J$, and of an ambiguous failure, given a failure (log scale): $\hat{p}_J$ in~\eqref{eq:pJ_piJ} (bootstrap median and $5\%$--$95\%$ quantiles) and $\hat{\pi}_J$; below, the components in $J$ and the number of failure days with footprint $J$ in the test period. Shown are the footprints observed or with $\hat{p}_J \geq 0.005$ under one of the models. Bottom: conditional log score over the bootstrap samples. Tree models on \MSTb{}.}
    \label{fig:failure_patterns}
\end{figure}

Figure~\ref{fig:failure_patterns} (top) shows the results. The footprints observed in the test period are local, most of them involving one to three components. Fourteen of the $17$ have $\hat{p}_J > 10^{-4}$ under at least one of the fitted models. For thirteen of these, the mixture \HR~forest is within a factor of $4.2$ of $\hat{\pi}_J$; the exception is Technology alone (factor $9$). The \HR~tree underestimates all fourteen, eleven of them by a factor of more than $5$ and Technology by more than $1000$. The mixture \HR~model without graph underestimates twelve, nine of them by a factor of more than $5$, but is closer to $\hat{\pi}_J$ than the \HR~tree for thirteen. Its bootstrap variability is larger, since all entries of $A$ and $\Gamma$ must be estimated rather than two parameters per edge. The three remaining footprints receive a probability below $10^{-4}$ under all three models; under the two tree models, this is because two of them are not connected in $\MSTb{}$ and the third requires seven components to be extreme at once.

The probability assigned to footprints that did not occur in the test period is missing from the classes that did occur. It totals about $0.15$ for the mixture \HR~forest, including $0.03$ each for Staples alone and Gold alone, which occur on $2$ and $4$ of the $328$ training failure days; $0.05$ for the model without graph; and $0.03$ for the \HR~tree, including $0.011$ for the event that all components are extreme ($3 \times 10^{-4}$ under the forest).
The conditional log score $\sum_t \log \hat{p}_{J_t}$ over the $132$ test failure days, a strictly proper scoring rule \citep{gneiting2007strictly}, summarizes this comparison (Figure~\ref{fig:failure_patterns}, bottom); estimates of $\hat{p}_{J_t}$ below $10^{-6}$, including zero, are replaced by $10^{-6}$ (Appendix~\ref{subsec:failure_event}). Its bootstrap median and $5\%$--$95\%$ quantiles are $-236$ $[-242, -232]$ for the mixture \HR~forest, $-257$ $[-272, -243]$ for the model without graph and $-266$ $[-271, -261]$ for the \HR~tree; the forest scores higher than the \HR~tree in all $100$ bootstrap samples, and in $74$ and $94$ of them for \TGICS{} and \MSTa{} (Appendix~\ref{app:figures_casestudy}).

\section*{Disclosure statement}
\addcontentsline{toc}{section}{Disclosure statement}

The authors report there are no competing interests to declare.

\section*{Declaration of generative AI use}
\addcontentsline{toc}{section}{Declaration of generative AI use}

The authors used Claude (Anthropic) to edit and check the paper, including the appendices, and to assist with the code, for accuracy and readability. The authors reviewed all output and take full responsibility for the content.

\section*{Data availability statement}
\addcontentsline{toc}{section}{Data availability statement}

The data are daily prices of the $15$ assets listed in Table~\ref{tab:data}, downloaded from Yahoo Finance (\url{https://finance.yahoo.com}, accessed 26 October 2026) with the R package \emph{quantmod}.
Code to download the data and to reproduce all results is available at \url{https://github.com/AnasMourahib/Extreme-graphical-models-with-multiple-extreme-directions}.

\appendix
\section{Complements to Section~\ref{sec:construction3} }

\subsection{Clique-to-separator constraints}
\label{subsec:mar_const}
The construction of extremal graphical models in Section~\ref{sec:construction3} requires a collection of exponent measure densities $\{\lambda_I : I \in \mathcal{C} \cup \mathcal{D}^{*}\}$ that satisfy the clique-to-separator marginalization constraints in~\eqref{equa:clique_to_separator}. In this section, we provide a recipe to construct such a collection of densities.

\paragraph{Simplification.} As noted in Section~\ref{sec:construction3}, when the underlying graph is a block graph—such as a forest—the separators reduce to singletons or the empty set. In this case, the constraints in~\eqref{equa:clique_to_separator} are automatically satisfied. Consequently, the construction below is needed only for graphs with separators of size at least two.

Recall $d \geq 1$, $V = \{1, \ldots, d\}$. Let $\mathcal{G} = (V, E)$ be a decomposable undirected graph with cliques $\mathcal{C}$, separators $\mathcal{D}$, and let $\mathcal{D}^*$ denote the multiset of non-empty separators of $\mathcal{G}$ (Section~\ref{section:conditional independence}). In the following, for a matrix $A$ possibly having zero columns, let $\tilde{A}$ denote the submatrix obtained by removing all zero columns from $A$, preserving the original order of the non-zero columns.

Recall that a mixture model, as in Definition~\ref{def:mixture3}, requires a coefficient matrix with unit row sums and strictly positive column sums. For brevity, we will refer to these as the conditions of Definition~\ref{def:mixture3}.

 Let $\{M^C : C \in \mathcal{C}\}$
 be a collection of coefficient matrices, one for each clique in $\mathcal{G}$. For each $C \in \mathcal{C}$, assume that the matrix $M^C = (m_{jk}^C)_{j \in C,\; k \in \{1, \ldots, r_C\}}$,
 for some integer $r_C \ge 1$, satisfies the conditions of Definition~\ref{def:mixture3}. We further assume that these coefficient matrices are \emph{compatible} in the following sense: for every two cliques whose intersection is neither empty nor a singleton, the corresponding submatrices on the common variables coincide up to removal of zero columns and a permutation of the remaining columns. Specifically,
\begin{equation}
    \label{equa:compatibility_matrix}
    M^{C'}_{C' \cap C'',\, \cdot} \sim M^{C''}_{C' \cap C'',\, \cdot},
    \qquad
    \forall C', C'' \in \mathcal{C},
    \qquad
    \lvert C' \cap C'' \rvert \geq 2,
\end{equation}
where, for a clique $C \in \mathcal{C}$ and a subset $J \subset C$, we write $M^C_{J,\, \cdot} = (m^C_{jk})_{j \in J, \; k \in \{1, \ldots, r_C\}}$; for two matrices $A, B$ having the same number of rows, we write $A \sim B$ if (i) the two matrices have the same number of non-zero columns and (ii) the submatrices $\tilde{A}$ and $\tilde{B}$ are equal up to a permutation of columns, where we recall that $\tilde{A}$ and $\tilde{B}$ are the matrices $A$ and $B$ with zero columns removed.

\begin{example}
\label{example:compatibility}
Consider the $4$-dimensional induced subgraph $\mathcal{G}_S$ with $S = \{1,2,3,4\}$ from Figure~\ref{fig:decomposable}. This is a decomposable graph with cliques $C' = \{1,2,3\}$ and $C'' = \{2,3,4\}$. Consider the two matrices
\begin{align*}
M^{C'} &=
\begin{pmatrix}
m^{C'}_{11} & 0 & m^{C'}_{13} & m^{C'}_{14} \\
m^{C'}_{21} & 0 & m^{C'}_{23} & 0  \\
m^{C'}_{31} & m^{C'}_{32} & 0 & 0 \\
\end{pmatrix},
\qquad
M^{C''} =
\begin{pmatrix}
0 & m^{C''}_{22} & m^{C''}_{23} \\
m^{C''}_{31} & m^{C''}_{32} & 0  \\
0 & m^{C''}_{42} & m^{C''}_{43} \\
\end{pmatrix},
\end{align*}
where the rows are indexed by the variables in $C'$ and $C''$, respectively.

The choices $m^{C'}_{21} = m^{C''}_{22}$, $m^{C'}_{31} = m^{C''}_{32}$, $m^{C'}_{32} = m^{C''}_{31}$ and $m^{C'}_{23}= m^{C''}_{23}$ ensure that $M^{C'}_{C' \cap C'',\, \cdot} \sim M^{C''}_{C' \cap C'',\, \cdot}$, where
\begin{equation*}
M^{C'}_{C' \cap C'',\, \cdot} =
\begin{pmatrix}
m^{C'}_{21} & 0 & m^{C'}_{23} & 0  \\
m^{C'}_{31} & m^{C'}_{32} & 0 & 0  \\
\end{pmatrix},
\qquad
M^{C''}_{C' \cap C'',\, \cdot} =
\begin{pmatrix}
0 & m^{C''}_{22} & m^{C''}_{23}  \\
m^{C''}_{31} & m^{C''}_{32} & 0 \\
\end{pmatrix}.
\end{equation*}
\end{example}

For a collection $\{M^C : C \in \mathcal{C}\}$ of matrices satisfying~\eqref{equa:compatibility_matrix} and for a non-empty separator $D \in \mathcal{D}^{*}$, let $M^D:= \Tilde{M}^{C}_{D , \, \cdot \, }$, for any choice of $C \in \mathcal{C}$ such that $D \subset C$. If $\lvert D \rvert \geq 2$, then~\eqref{equa:compatibility_matrix} implies that this choice affects $M^D$ only up to a permutation of its columns, which leaves the corresponding mixture model unchanged. If $\lvert D \rvert = 1$, then every mixture exponent measure density on a single variable equals $y \mapsto y^{-2}$, whatever the choice of $C$.

\begin{proposition}
\label{proposition:margin_const}
    Let $\tilde{\lambda}$ be the exponent measure density of a max-stable random vector with unit-\FR~margins whose exponent measure is concentrated on $(0,\infty)^{d}$. Let $\{M^C : C \in \mathcal{C}\}$ be a collection of matrices over the cliques of $\cG$ satisfying~\eqref{equa:compatibility_matrix} and the conditions of Definition~\ref{def:mixture3}. For every $I \in \mathcal{C} \cup \mathcal{D}^{*}$, consider the mixture exponent measure density $\lambda_I$ as in~\eqref{equa:mix_HR_density} with coefficient matrix $M^{I}$ in which, for each column $k$ of $M^I$ with signature $J^I_k$, the factor has exponent measure density $\lambda^{(k)} = \tilde{\lambda}_{J^I_k}$, the margin of $\tilde{\lambda}$ on $J^I_k$ as in~\eqref{equa:marginal_density}. The exponent measure densities $\cbr{\lambda_I : \, I \in \mathcal{C} \cup \mathcal{D}^{*}}$ satisfy the clique-to-separator constraints in~\eqref{equa:clique_to_separator}.
\end{proposition}
\begin{proof}[Proof of Proposition~\ref{proposition:margin_const}]
Let $D \subset C$, with $C \in \mathcal{C}$ and $D \in \mathcal{D}^{*}$. Recall the mixture exponent measure density $\lambda_C$ from~\eqref{equa:mix_HR_density}, with coefficient matrix $M^C = (m_{jk})_{j \in C, \, k \in \cbr{1, \ldots, r_C}}$. For each $k \in \cbr{1,\ldots, r_C}$, let $J_k$ denote the $k$-th signature of $M^C$ as in Definition~\ref{def:mixture3}; the $k$-th factor has exponent measure density $\tilde{\lambda}_{J_k}$, the margin of $\tilde{\lambda}$ on $J_k$. For $I \in \cbr{C \setminus D, D}$, define
\[
J_{k,I} := I \cap J_k, \qquad \mathbb{A}_{I, J_k} := \mathbb{A}_{I, I \cap J_k},
\]
where for $J \subset I$, $\mathbb{A}_{I,J}$ is given in~\eqref{eq:AVJ_intro}. Fix $\by_D \neq \bzero_D$ and $k \in \cbr{1,\ldots, r_C}$. Assume $D \cap J_k \neq \emptyset$.
\begin{itemize}
    \item \textbf{Case $\by_D \in \mathbb{A}_{D , J_k}$}. Note that in this case, $(\by_D , \by_{C \setminus D} )  \in \mathbb{A}_{C , J_k}$ if and only if $\by_{C \setminus D} \in \mathbb{A}_{C \setminus D , J_k}$. Therefore, we obtain
  \begin{align}
    &\int_{\by \in \EE_{C \setminus D}}
    \indicator \cbr{\by_C \in \mathbb{A}_{C , J_k}}
    \tilde{\lambda}_{J_k} \rbr{ (y_j / m_{jk})_{j \in J_k} } \prod_{j \in J_k}(m_{jk})^{-1} \diff  \mu_{C \setminus D} (\by_{C \setminus D})
    \nonumber\\
    &= \prod_{j \in J_k}(m_{jk})^{-1} \cdot
    \int_{\by \in \EE_{C \setminus D}}
    \indicator \cbr{\by_{C \setminus D} \in \mathbb{A}_{C \setminus D , J_k}}
    \tilde{\lambda}_{J_k} \rbr{ (y_j / m_{jk})_{j \in J_k} }  \diff  \mu_{C \setminus D} (\by_{C \setminus D})\nonumber\\
    &= \prod_{j \in J_k}(m_{jk})^{-1} \cdot
        \int_{\by_{J_{k, C \setminus D}} >\bzero}
          \tilde{\lambda}_{J_k} \rbr{ (y_j / m_{jk})_{j \in J_k} } \otimes_{j \in J_{k , C \setminus D}} \diff y_j \times \nonumber \\
    &\int_{\by_{(C \setminus D) \setminus J_k} =\, \bzero}
    \indicator \cbr{\by_{C \setminus D} \in \mathbb{A}_{C \setminus D , J_k}}
     \otimes_{j \in (C \setminus D) \setminus J_k} \diff \delta_{0}(y_j)
    \nonumber\\
    &=\prod_{j \in J_k}(m_{jk})^{-1} \cdot
        \int_{\by_{J_{k, C \setminus D}} >\bzero}
          \tilde{\lambda}_{J_k} \rbr{ (y_j / m_{jk})_{j \in J_k} }
    \otimes_{j \in J_{k , C \setminus D}} \diff y_j\nonumber\\
    &= \prod_{j \in J_{k,D}}(m_{jk})^{-1}
    \tilde{\lambda}_{J_{k,D}}\rbr{ (y_j / m_{jk})_{j \in J_{k,D}} },\nonumber
  \end{align}
  where the last equality follows by change of variables and since the margin of $\tilde{\lambda}_{J_k}$ on $J_{k,D}$ is $\tilde{\lambda}_{J_{k,D}}$, the margin of $\tilde{\lambda}$ on $J_{k,D}$; for simplicity, we write $\bzero$ for a zero vector of appropriate dimension.

    \item \textbf{Case $\by_D \notin \mathbb{A}_{D, J_k}$.} In this case, $(\by_D, \by_{C \setminus D}) \notin \mathbb{A}_{C, J_k}$ for all $\by_{C \setminus D} \in \EE_{C \setminus D}$. Thus, the integral above evaluates to zero.
\end{itemize}

Additionally, observe that when $D \cap J_k = \emptyset$, the integral is zero. Summing over all $k \in \cbr{1,\ldots, r_C}$, we conclude that $\lambda_{C \to D}$ as defined in~\eqref{equa:marginal_density} coincides exactly with the mixture exponent measure density $\lambda_D$ with coefficient matrix $M^D$, in which the factor of the column with signature $J_{k,D} = D \cap J_k$ has exponent measure density $\tilde{\lambda}_{J_{k,D}}$, as in the statement.

Finally, note that the choice of the clique $C \supset D$ is not essential. If $\lvert D \rvert = 1$, every mixture exponent measure density on $D$ equals $y \mapsto y^{-2}$. Otherwise, if $D \subset C' \cap C''$ with $C', C'' \in \mathcal{C}$, then $\lvert C' \cap C'' \rvert \geq 2$, and~\eqref{equa:compatibility_matrix} gives $M^{C'}_{C' \cap C'',\,\cdot} \sim M^{C''}_{C' \cap C'',\,\cdot}$. Restricting the rows to $D$ preserves the relation $\sim$: if the non-zero columns of two matrices $A$ and $B$ agree up to a permutation, then so do their restrictions to the rows in $D$, and the non-zero columns of $A_{D,\cdot}$ and $B_{D,\cdot}$ are the non-zero ones among these restrictions. Hence $M^{C'}_{D,\,\cdot} \sim M^{C''}_{D,\,\cdot}$, and the submatrices $\tilde{M}^{C'}_{D,\,\cdot}$ and $\tilde{M}^{C''}_{D,\,\cdot}$ differ at most by a permutation of their columns. Since mixture models are invariant under permutations of columns in the associated coefficient matrix, the choice between $\tilde{M}^{C'}_{D,\,\cdot}$ or $\tilde{M}^{C''}_{D,\,\cdot}$ as $M^D$ does not matter.
\end{proof}
We apply Proposition~\ref{proposition:margin_const} to show the clique-to-separator constraints in~\eqref{equa:clique_to_separator} for the parametric graphical models discussed in Sections~\ref{sec:construction3} and~\ref{sec:mix_HR_graph}.
\begin{corollary}
\label{corollary:cts,hr,log}
Let $\{M^C : C \in \mathcal{C}\}$ be as in Proposition~\ref{proposition:margin_const}, and let $\tilde{\lambda}$ be either the logistic exponent measure density with dependence parameter $\alpha\in(0,1)$ or the \HR~exponent measure density $\lambda_\Gamma$ with variogram matrix $\Gamma\in\mathcal{V}_d$. Then every $\lambda_I$, $I \in \mathcal{C} \cup \mathcal{D}^{*}$, in Proposition~\ref{proposition:margin_const} is, respectively, a mixture logistic density with logistic factors with dependence parameter $\alpha$, or a mixture \HR~density with factors $\lambda_{\Gamma_{J^I_k}}$, and the densities $\cbr{\lambda_I : \, I \in \mathcal{C} \cup \mathcal{D}^{*}}$ satisfy the clique-to-separator constraints in~\eqref{equa:clique_to_separator}. This applies to the mixture logistic model in Example~\ref{example:4d_extremal_graph} and to the mixture \HR~graphical models in Section~\ref{sec:mix_HR_graph}.
\end{corollary}
\begin{proof}
Both choices of $\tilde{\lambda}$ are exponent measure densities of max-stable random vectors with unit-\FR~margins whose exponent measures are concentrated on $(0,\infty)^d$. The margin on a non-empty set $J \subset V$ of the logistic exponent measure density with parameter $\alpha$ is the logistic exponent measure density on $J$ with the same parameter $\alpha$, and the margin of $\lambda_\Gamma$ on $J$ is $\lambda_{\Gamma_J}$ \citep{engelke2015estimation}. The first statement follows, and Proposition~\ref{proposition:margin_const} yields the second one.

It remains to check that Example~\ref{example:4d_extremal_graph} and Section~\ref{sec:mix_HR_graph} fit this framework. In both cases, the clique and separator densities are built from a single matrix $M$ with unit row sums and positive column sums: for $I \in \mathcal{C} \cup \mathcal{D}^{*}$, the coefficient matrix of $\lambda_I$ is $\tilde{M}_{I,\cdot}$, the matrix $M_{I,\cdot}$ with its zero columns removed (in Example~\ref{example:4d_extremal_graph}, $M_{C_i,\cdot}$ has no zero columns, $i = 1, 2$). Set $M^C := \tilde{M}_{C,\cdot}$ for $C \in \mathcal{C}$; these matrices satisfy the conditions of Definition~\ref{def:mixture3}. For $C \in \mathcal{C}$ and $S \subset C$, removing the zero columns from $M^{C}_{S,\cdot}$ gives $\tilde{M}_{S,\cdot}$, whatever $C$. Taking $S = C' \cap C''$ for $C', C'' \in \mathcal{C}$ shows that~\eqref{equa:compatibility_matrix} holds, and taking $S = D \in \mathcal{D}^{*}$ shows that $M^D = \tilde{M}_{D,\cdot}$, so that the densities $\lambda_I$ of Proposition~\ref{proposition:margin_const} are those of Example~\ref{example:4d_extremal_graph} and Section~\ref{sec:mix_HR_graph}.
\end{proof}

\subsection{Disconnected graphs}
\label{app:disconnected}

We give the details of Remark~\ref{remark:extremal_independence}. Let $V = V_1 \cupdot \cdots \cupdot V_p$ be the partition of the node set into the node sets of the connected components $\cG_{V_1}, \ldots, \cG_{V_p}$ of $\cG$. Each component $\cG_{V_i}$ is a connected decomposable graph (Section~\ref{sec:Decomposable graphical models}); let $\mathcal{C}_i$ and $\mathcal{D}_i^{*}$ denote its cliques and its non-empty separators. Every clique and every non-empty separator of $\cG$ is contained in a single component, and the cliques and non-empty separators of $\cG$ are those of its components: $\mathcal{C} = \mathcal{C}_1 \cup \cdots \cup \mathcal{C}_p$ and, as multisets, $\mathcal{D}^{*} = \mathcal{D}_1^{*} \cup \cdots \cup \mathcal{D}_p^{*}$. Hence, conditions~\eqref{equa:clique_to_separator} and~\eqref{equa:positivity} hold for $\cG$ if and only if they hold for every component $\cG_{V_i}$, so that the densities $\lambda_{V_i}$ obtained by applying~\eqref{eq:local-lambda} to $\cG_{V_i}$ are well defined.

In~\eqref{equa:constr_density}, the index $i$ in the first case is unique, since $\by \ne \bzero_V$. As explained in Remark~\ref{remark:extremal_independence}, \eqref{equa:constr_density} follows from~\eqref{eq:local-lambda} applied to $\cG$: points $\by$ with non-zero coordinates in two different components belong to the zero set $\mathcal{Z}(\cG)$, since the empty set separates the two components, while for $\by$ with $\by_{V \setminus V_i} = \bzero_{V \setminus V_i}$, all factors $\bar{\lambda}_I(\by_I)$ with $I \not\subset V_i$ are equal to one, since $\bar{\lambda}_I(\bzero_I) = 1$; moreover, $\by \in \mathcal{S}(\cG, \lambda) \setminus \mathcal{Z}(\cG)$ if and only if $\by_{V_i} \in \mathcal{S}(\cG_{V_i}, \lambda) \setminus \mathcal{Z}(\cG_{V_i})$.

The conclusions of Theorem~\ref{th:main} continue to hold, with the obvious modifications. First, $\lambda_V$ is a valid $d$-dimensional exponent measure density whose marginal density on $V_i$ is $\lambda_{V \to V_i} = \lambda_{V_i}$. The exponent measure $\Lambda_V$ is concentrated on the union of the sets $\cbr{\by \in \EE_V^{*} : \, \by_{V \setminus V_i} = \bzero_{V \setminus V_i}}$ for $i = 1, \ldots, p$, and it is the sum of the exponent measures $\Lambda_{V_i}$, each embedded into $\EE_V$ by setting the coordinates outside $V_i$ equal to zero. Second, the mpr vector $\bY$ with exponent measure density $\lambda_V$ is an extremal graphical model with respect to $\cG$, since the factorization property~\ref{item:factorization} and the whole-to-clique marginalization property~\ref{item:marginalization}, which are sufficient for the global Markov property (Appendix~\ref{app:proof_main_theorem}), hold for $\cG$. Third, the extreme directions of $\Lambda_V$ are characterized as in Theorem~\ref{th:main}. Since $\cG_J$ can only be connected if $J$ is contained in a single component, we have $\mathcal{J}(\Lambda_V) = \mathcal{J}(\Lambda_{V_1}) \cup \cdots \cup \mathcal{J}(\Lambda_{V_p})$.

The new feature is extremal independence between the components. Let $A, C \subset V$ be non-empty and disjoint, and suppose that no component of $\cG$ intersects both $A$ and $C$. Then the empty set separates $A$ from $C$ in $\cG$, and the global Markov property yields $\bY_A \indep_{\text{e}} \bY_C$, that is, extremal conditional independence given the empty set. By \citet[Proposition~5.1]{engelke2025graphical}, this means that $\Lambda_V$ puts no mass on points $\by$ with $\by_A \ne \bzero_A$ and $\by_C \ne \bzero_C$, so that the variables in $A$ are asymptotically independent of those in $C$. In particular, $\bY_{V_1}, \ldots, \bY_{V_p}$ are mutually extremally independent, and the max-stable random vector $\bM$ with exponent measure $\Lambda_V$ has independent sub-vectors $\bM_{V_1}, \ldots, \bM_{V_p}$, since $\Lambda_V(\cbr{\by \in \EE_V : \, \by \not\le \bx}) = \sum_{i=1}^p \Lambda_{V_i}(\cbr{\by_{V_i} \in \EE_{V_i} : \, \by_{V_i} \not\le \bx_{V_i}})$ for $\bx \in (0, \infty)^d$. In the extreme case where $\cG$ has no edges, $\bM$ has independent components and every singleton $\cbr{j}$, $j \in V$, is an extreme direction, and there are no others.

\section{Decomposable graphs }
\label{sec:graphtheory}
\subsection{Background}

\label{sec:Decomposable graphical models}
We provide a brief overview of graph theory concepts used in the paper. For more detailed information, refer to \citet{cowell2007probabilistic} and \citet{lauritzen1996graphical}.
Recall the integer $d \geq 1$. A graph \( \cG = (V, E) \) consists of a set of nodes \( V = \{1, \dots, d\} \) and a set of edges \( E \subset V \times V \), where each edge is a pair of distinct nodes. The graph \( \mathcal{G} \) is called undirected if, for every two nodes \( s, t \in V \), the presence of an edge \( (s, t) \in E \) implies that \( (t, s) \in E \) as well. For notational convenience, edges \( (s, t) \) and \( (t, s) \) will be identified and represented in increasing order of node indices, meaning \( (s, t) \) if \( t > s \) and \( (t, s) \) if \( s > t \). When counting the number of edges, each edge is considered only once. A path between two nodes $s,t \in V$ in a graph, denoted as $\pat(s,t)$, is a sequence of edges leading from one node to the other. It consists of a series of connected nodes, where each step moves along an edge linking two nodes directly.
The graph \( \mathcal{G} \) is called connected if there exists a $\pat(s,t)$ between $s$ and $t$, for every pair of nodes \( s, t \in V \). Otherwise, \( \mathcal{G} \) is said to be disconnected. For a disconnected graph, nodes can be partitioned into subsets, where each subset induces a subgraph called a connected component, in which every two nodes are connected by a path, but there is no path between nodes in different components. Finally the graph $\cG$ is called complete if it is fully connected, meaning that there exists an edge $(s,t) \in E$ for every pair of distinct nodes $s$ and $t$ from $V$.

For a non-empty set $C \subset V$, the subgraph $\mathcal{G}_C=(C , E_C)$ is the graph whose node set is $C$ and whose edge set $E_C$ consists of all the edges in $E$ that have both endpoints in $C$, that is, $E_C= E \cap \rbr{C \times C}$. A set $C$ is said to be a clique if the subgraph $\cG_C$ is complete and $C$ is maximal in the sense that it cannot be properly contained within any other non-empty $\bar{C}\subset V$ such that $\cG_{\bar{C}}$ is complete. A subset $D \subset V$ separates $\cG$ if at least two nodes in the same connected component of $\cG$ are in two distinct connected components of $\cG_{V \setminus D}$. Note that in the case where $\cG$ is connected, a subset $D$ separates $\cG$ if and only if $\cG_{V \setminus D}$ is no longer connected.

    The class of \emph{decomposable graphs} \citep{lauritzen1996graphical} holds significant utility within the realm of extremal graphical models, as elucidated by \citet{engelke2020graphical} and \citet{engelke2025graphical}. These graphs serve as a foundational framework for constructing extreme value models across the entirety of a graph $\mathcal{G}$ by leveraging lower-dimensional extreme value models, as detailed in \citet[Section~5]{engelke2020graphical}. Next, we will formally define the class of decomposable graphs and present the relevant results that are essential for our discussion in this paper. A partition $(A,B,C)$ of $V$ is said to form a decomposition of the graph $\cG$ if $B$ separates $A$ from $C$, meaning that all paths from elements from $A$ to elements from $C$ intersect $B$, and the subgraph $\cG_B$ is complete.
    This decomposition is proper if $A$ and $C$ are both non-empty. When this is the case, we say that $(A,B,C)$ separates $\cG$ into the subgraphs $\cG_{A \cup B}$ and $\cG_{B \cup C}$. A graph is \emph{prime} if no proper decomposition exists.

The graph \( \mathcal{G} \) is called \emph{decomposable} if it is complete or if there exists a proper decomposition \( (A,B,C) \) into decomposable subgraphs \( \mathcal{G}_{A \cup B} \) and \( \mathcal{G}_{B \cup C} \). This definition is recursive; in particular, \( \mathcal{G} \) is decomposable if and only if every maximal prime subgraph of \( \mathcal{G} \) forms a complete graph. Here, a ``maximal prime subgraph'' refers to a prime subgraph of $\cG$ that is not strictly contained within any larger prime subgraph of \( \mathcal{G} \). In other words, it is as large as possible while still maintaining its property of being prime. Finally, remark that a graph $\cG$ is decomposable if and only if its connected components are also decomposable. See Appendix~\ref{sec:ex_graphs} for an example of a decomposable graph.

We introduce now some results from the literature about decomposable graphs that will be useful throughout the paper. For more clarity, all the concepts are illustrated through examples in Section~\ref{sec:ex_graphs}. In the following, let $\cG=(V,E)$ be a fixed decomposable graph with cliques $\mathcal{C}$.

A \emph{junction tree} associated with a decomposable graph $\mathcal{G}$ is a tree\footnote{A tree is an undirected graph in which every two nodes are connected by exactly one path.} $\mathcal{T} = \rbr{\mathcal{C} , E_{\mathcal{T}}}$
whose node set is $\mathcal{C}$ and satisfies the \emph{path intersection property}:
\begin{equation}
\label{equa:pip}
    \forall C_s, \, C_t \in \mathcal{C},
    \quad \forall C \in \pat\rbr{C_s, C_t}:
    \qquad C_s \cap C_t \subset C,
\end{equation}
where $\pat \rbr{C_s,C_t}$ here should be seen as the node-cliques that appear in the unique path between $C_s$ and $C_t$ in $\mathcal{T}$. \citet[Proposition~2.27]{lauritzen1996graphical} establishes that the existence of such a tree is both a necessary and sufficient condition for a graph to be decomposable. However, a junction tree is not unique.

An ordering $\{C_1, \dots, C_m\}$ of $\mathcal{C}$ satisfies the \emph{running intersection property} if, for every $i = 2, \dots, m$, there exists an index $k < i$ such that
\begin{equation}
\label{rip}
D_i := C_i \cap \bigcup_{j=1}^{i-1} C_j \subset C_k.
\end{equation}
\citet[Proposition~2.17]{lauritzen1996graphical} shows that such an ordering always exists for decomposable graphs, although it is not unique. Note that the multiset \(\mathcal{D} = \cbr{D_2, \ldots, D_m}\) may contain duplicate elements. \citet[Theorem~1]{dirac1961rigid} established that the multiset \(\mathcal{D}\) is uniquely determined up to ordering. Henceforth, we refer to \(\mathcal{D}\) as the separators of \(\mathcal{G}\). Finally, observe that \(\mathcal{D}\) contains the empty set if and only if \(\mathcal{G}\) is disconnected.

A \emph{depth-first traversal} (DFT) of an oriented tree \citep[Chapter~3]{even2011graph} is a tree traversal algorithm that explores each branch of the tree as deeply as possible before backtracking to explore the next branch.

\paragraph{Minimum spanning tree.}\label{par:mst} The minimum spanning tree is one of the best-known approaches in tree structure learning. Each pair $(s,t) \in V \times V$ is assigned a cost $\rho_{st}$. The idea is to choose the tree $\mathcal{T}_{\mst}$ that minimizes the sum of these weights along its edges. More precisely
\begin{equation*}
    \mathcal{T}_{\mst}= \argmin_{\mathcal{T}=(V,E)} \sum_{(s,t) \in E}
    \rho_{st}.
\end{equation*}

Let $\bX_1,\ldots, \bX_n$ be a $d$-variate sample with underlying graph structure $\mathcal{T}$. Let $k_{\text{tree}} \in \cbr{1, \ldots, n}$, so that $k_{\text{tree}}/n$ is the \emph{tail fraction}, depending on the sample size $n$.  Consider the empirical extremal correlation in~\eqref{equa:emp_corr} and the empirical extremal variogram (for any fixed $u \in V$) in~\eqref{equa:emp_vario}
\begin{gather}
    \hat{\chi}_{st}
    = \frac{1}{k_{\text{tree}}} \sum_{i=1}^n \indicator \cbr{
    \hat{F}_{s}(X_{is}) > 1 - k_{\text{tree}}/n , \, \hat{F}_{t}(X_{it}) > 1 - k_{\text{tree}}/n
    }\label{equa:emp_corr},\\
    \tilde{\Gamma}_{st}
    = \widehat{\Var}\sbr{  \log \rbr{ 1 - \hat{F}_s (X_{is}) } - \log \rbr{ 1 - \hat{F}_t (X_{it}) } : \,  \hat{F}_u (X_{iu}) \geq 1 - k_{\text{tree}}/n },
    \label{equa:emp_vario}
\end{gather}
where $\hat{F}_j$ denotes the empirical cumulative distribution function associated with $X_{1j},\ldots, X_{nj}$. For an \HR~tree, under certain conditions, the choice of the cost
\begin{equation*}
    \rho_{st}= \tilde{\Gamma}_{st},   \qquad \text{ or, } \qquad  \rho_{st} = -\log(\hat{\chi}_{st})
\end{equation*}
guarantees consistency results on the associated minimum spanning tree $\widehat{\mathcal{T}}_{\mst}$, meaning that
\begin{equation*}
  \pr(\widehat{\mathcal{T}}_{\mst} = \mathcal{T})  \to 1 , \qquad n \to \infty .
\end{equation*}
For more details about the empirical extremal correlation, the empirical extremal variogram and the consistency result of the minimum spanning tree, see \citet{engelke2022structure} and \citet{hu2024modeling}. For a mixture \HR~tree, the extremal variogram of an edge $(s,t)$ with $m_{st} < 1$ is infinite, since then $Y_t = 0$ with positive probability, and $\tilde\Gamma_{st}$ diverges as $k_{\text{tree}}/n \to 0$; the consistency of the minimum spanning tree then rests on the empirical extremal correlations (Corollary~\ref{cor:forest_recovery}). The empirical extremal variogram nevertheless performed well in our simulations (Appendix~\ref{sec:simu}). Clipping the lower tail before taking moments, as in \citet{hu2026clipped}, yields variograms that remain finite; whether minimum spanning trees based on them recover the forest of a mixture \HR~model remains to be studied.

\subsection{Results}
In this section, we show results about decomposable graphs that will be used for the proofs of Theorems~\ref{th:main} and~\ref{Th:mixture_HR_graph}. Recall the definitions from Section~\ref{sec:Decomposable graphical models}.
Throughout this section, let $V=\cbr{1,\ldots,d}$ and \( \mathcal{G} = (V,E) \) be a decomposable, undirected, non-complete graph with cliques \( \mathcal{C} \), separators \( \mathcal{D} \), and an associated junction tree \( \mathcal{T}=(\mathcal{C} , E_{\mathcal{T}}) \).
\begin{lemma}
\label{lemma:depth_traverssal}
     Select a clique $C^{*} \in \mathcal{C}$ as the root of $\mathcal{T}$ and establish the natural orientation of $\mathcal{T}$ emanating from this root. Consider the ordering $\{C_1 = C^{*}, C_2, \ldots, C_m\}$ of the cliques in $\mathcal{C}$ induced by any DFT of $\mathcal{T}$. This ordering satisfies the running intersection property in~\eqref{rip}. Moreover, the separators $\mathcal{D}=\cbr{D_2,\ldots, D_m}$ of $\cG$ as defined in~\eqref{rip} satisfy the \emph{separator property},
    \begin{equation}
    \label{eq:Dst}
        \mathcal{D} = \{ C_s \cap C_t : (C_s, C_t) \in E_{\mathcal{T}} \}.
    \end{equation}
\end{lemma}

\begin{proof}[Proof of Lemma~\ref{lemma:depth_traverssal}]
    Let $i \in \{2,\ldots,m\}$ and let $C_i$ be the $i$-th clique from $\{C_1,\ldots, C_m\}$. Denote by $\pa(C_i)$ the parent of the clique $C_i$ in $\mathcal{T}$ with respect to its natural orientation. Since a depth-first traversal lists every clique before its descendants, no $C_j$ with $j < i$ is a descendant of $C_i$, so that the path from $C_i$ to $C_j$ in $\mathcal{T}$ passes through $\pa(C_i)$. The path intersection property in~\eqref{equa:pip} therefore implies that $C_i \cap C_j \subset \pa(C_i)$ for every $j < i$. Consequently, we have $C_i \cap \bigcup_{j=1}^{i-1} C_j \subset C_i \cap \pa(C_i) \subset \pa(C_i)$, which establishes the running intersection property in~\eqref{rip} with $C_k = \pa(C_i)$.

    Applying the same reasoning and noting that also $C_i \cap \pa(C_i) \subset C_i \cap \bigcup_{j=1}^{i-1} C_j$ and thus $C_i \cap \pa(C_i) = C_i \cap \bigcup_{j=1}^{i-1} C_j$, we obtain
    \begin{equation}
    \label{equa:pr_21}
        \mathcal{D} = \cbr{ C_i \cap \bigcup_{j=1}^{i-1} C_j : i \in \{2,\ldots, m\} }
        = \cbr{C_{s} \cap C_{t} : (C_s,C_t) \in E_{\mathcal{T}} },
    \end{equation}
    where the first equality in~\eqref{equa:pr_21} follows from the fact that the ordering $\{C_1 , \ldots,C_m \}$ satisfies the running intersection property.
\end{proof}
For the following lemma, consider two adjacent cliques $C^{*}$ and $C^{**}$ in the junction tree $\mathcal{T}$. Note that removing the edge $(C^{*}, C^{**})$ partitions $\mathcal{T}$ into two disjoint subtrees, denoted by $\mathcal{T}^{*}$ and $\mathcal{T}^{**}$.

\begin{lemma}
\label{lemma:seps}
     Let $V^{*}$ and $V^{**}$ be the sets of nodes corresponding to the union of the cliques in $\mathcal{T}^{*}$ and $\mathcal{T}^{**}$, respectively. Then, the
    separator $D = C^{*} \cap C^{**}$ separates $V^{*} \setminus D$ and $V^{**} \setminus D$ in $\mathcal{G}$.
\end{lemma}

\begin{proof}
    See \citet[Proof of Theorem~4.6]{cowell2007probabilistic}.
\end{proof}

\begin{lemma}
\label{lemma:adj_cliques}
    Let $J \subset V$ be a non-empty set such that $\cG_J$ is connected. Let $\mathcal{C}_J = \{C \in \mathcal{C} : C \cap J \neq \emptyset\}$. Then the subgraph $\mathcal{T}_{\mathcal{C}_J}$ is connected. Moreover, $C^{*} \cap C^{**} \cap J \neq \emptyset$ for every edge $(C^{*}, C^{**})$ of $\mathcal{T}_{\mathcal{C}_J}$.
\end{lemma}

\begin{proof}
    Suppose that $\mathcal{T}_{\mathcal{C}_J}$ is disconnected. Then, there exist two cliques $C', C'' \in \mathcal{C}_J$ and a clique $C^{*} \notin \mathcal{C}_J$ such that $C^{*}$ separates $C'$ and $C''$ in $\mathcal{T}$. Let $C^{**}$ be an adjacent clique to $C^{*}$ in the path between $C^{*}$ and $C'$ (or $C''$) (possibly $C'$ or $C''$). Removing the edge $(C^{*}, C^{**})$ partitions $\mathcal{T}$ into two disjoint subtrees and $C', C''$ are not in the same subtree. Consider $D^{*} = C^{*} \cap C^{**}$. On the one hand, $D^{*} \cap J  = \emptyset$, and on the other hand, Lemma~\ref{lemma:seps} shows that $D^{*}$ separates $C' \cap J $ and $C'' \cap J$ in $\mathcal{G}$. This contradicts the assumption that $\mathcal{G}_J$ is connected.

Let \((C^*,C^{**})\) be an edge in \(\mathcal{T}_{\mathcal{C}_J}\) such that \((C^*\cap C^{**})\cap J=\emptyset\). It follows that \(C^*\cap J\) and \(C^{**}\cap J\) are nonempty and disjoint. Moreover, the same reasoning as above shows that \(C^*\cap C^{**}\) separates \(C^*\cap J\) and \(C^{**}\cap J\). Hence there exist two elements of \(J\) separated by the set \(I=C^*\cap C^{**}\) with \(I\cap J=\emptyset\), contradicting the connectivity of \(\mathcal{G}_J\).
\end{proof}

For two different cliques $C', C'' \in \mathcal{C}$, let $\pat(C', C'')$ denote the cliques and $\mathcal{D}_{C'C''}$ the separators in the unique path between $C'$ and $C''$ in $\mathcal{T}$. More precisely,
\begin{align}
    \pat(C', C'')
    &= \cbr{C' , C''} \cup \cbr{C \in \mathcal{C}  : C \text{ separates } C' \text{ and } C'' \text{ in } \mathcal{T} }, \label{equa:path}
    \\
    \mathcal{D}_{C'C''}
    &= \cbr{ C^{*} \cap C^{**} : \, (C^{*} , C^{**}) \in E_{\mathcal{T}} , \, C^{*}, C^{**} \in \pat (C' , C'')}. \label{equa:sep_path}
\end{align}

In the following, for a non-empty set $J \subset V$, let $\mathcal{D}_J = \cbr{D \in \mathcal{D}: \, D \cap J \neq \emptyset}$ and recall $\mathcal{C}_J$ as defined in Lemma~\ref{lemma:adj_cliques}.
\begin{lemma}
\label{lemma:cardinalJ}
    Let $J \subset V$ such that $\cG_J$ is connected. We have
    \begin{equation}
    \label{cardinalJ}
        \lvert J \rvert = \sum_{C \in   \mathcal{C}_J} \lvert J \cap C \rvert - \sum_{D \in \mathcal{D}_J} \lvert J \cap D \rvert.
    \end{equation}
\end{lemma}
\begin{proof}
    Lemma~\ref{lemma:adj_cliques} shows that $\mathcal{T}_{\mathcal{C}_J}$ is connected and, together with the separator property~\eqref{eq:Dst} in Lemma~\ref{lemma:depth_traverssal}, that
    \begin{equation}
    \label{equa:DJ}
            \mathcal{D}_J =  \cbr{C_s \cap C_t: \, (C_s , C_t) \in E_{\mathcal{T}} , \, C_s , C_t \in \mathcal{C}_J}.
    \end{equation}
    Let $q = \lvert \mathcal{C}_J \rvert$ and let $\cbr{C_1,\ldots, C_q}$ be the order of the cliques in $\mathcal{C}_J$ induced by a DFT of $\mathcal{T}_{\mathcal{C}_J}$. Note that this is a continuous traversal of $\mathcal{T}_{\mathcal{C}_J}$ in the sense that for $k \leq q$, the graph $\mathcal{T}_k$ induced by the node-cliques $C_1,\ldots, C_k$ is connected. The inclusion-exclusion principle shows
    \begin{equation*}
        \lvert J \cap \rbr{C_1 \cup C_2} \rvert =
        \lvert J \cap C_1 \rvert +  \lvert J \cap C_2 \rvert
        - \lvert J \cap (C_1 \cap C_2) \rvert.
    \end{equation*}
    Let $k \leq q$ and denote by $E_{k-1}$ the edges of $\mathcal{T}_{k-1}$. Suppose
    \begin{equation}
    \label{equa:Pk}
        \big\lvert J \cap \bigcup_{j=1}^{k-1} C_j   \big\rvert
        = \sum_{j=1}^{k-1} \lvert J \cap C_j \rvert
        - \sum_{\substack{1 \leq j_1 <j_2 \leq k-1\\(C_{j_1}, C_{j_2}) \in E_{k-1}} } \lvert J \cap (C_{j_1} \cap C_{j_2} ) \rvert.
    \end{equation}
    Consider now the sub-tree $\mathcal{T}_k$ and let $\nei(C_{k}) \in \cbr{C_1,\ldots, C_{k-1}}$ be the unique adjacent node-clique of $C_{k}$ in $\mathcal{T}_k$. The path intersection property in~\eqref{equa:pip} shows that $C_i \cap C_{k} \subset \nei(C_{k}) $, for every $i\leq k-1$. The inclusion-exclusion principle, followed by~\eqref{equa:Pk} yield
    \begin{align}
        \lvert J \cap \bigcup_{j=1}^k  C_j \rvert
        &= \lvert J \cap \bigcup_{j=1}^{k-1} C_j \rvert + \lvert J \cap C_{k} \rvert
        - \bigg\lvert \rbr{J \cap \bigcup_{j=1}^{k-1} C_j} \cap \rbr{J \cap C_{k}} \bigg\rvert \nonumber\\
        &= \sum_{j=1}^k \lvert J \cap C_j \rvert -
        \sum_{\substack{1 \leq j_1 <j_2 \leq k-1\\(C_{j_1}, C_{j_2}) \in E_{k-1}} } \lvert J \cap (C_{j_1} \cap C_{j_2} ) \rvert  -\lvert J \cap \nei(C_k) \cap C_k  \rvert \nonumber \\
        &=  \sum_{j=1}^k \lvert J \cap C_j \rvert - \sum_{\substack{1 \leq j_1 <j_2 \leq k\\(C_{j_1}, C_{j_2}) \in E_{k}} } \lvert J \cap (C_{j_1} \cap C_{j_2} ) \rvert.\label{equa:Pk+1}
    \end{align}
    In particular, Equation~\eqref{equa:Pk+1} for $k=q$, followed by~\eqref{equa:DJ} show~\eqref{cardinalJ}.
\end{proof}
\subsection{Examples and Figures}
\label{sec:ex_graphs}
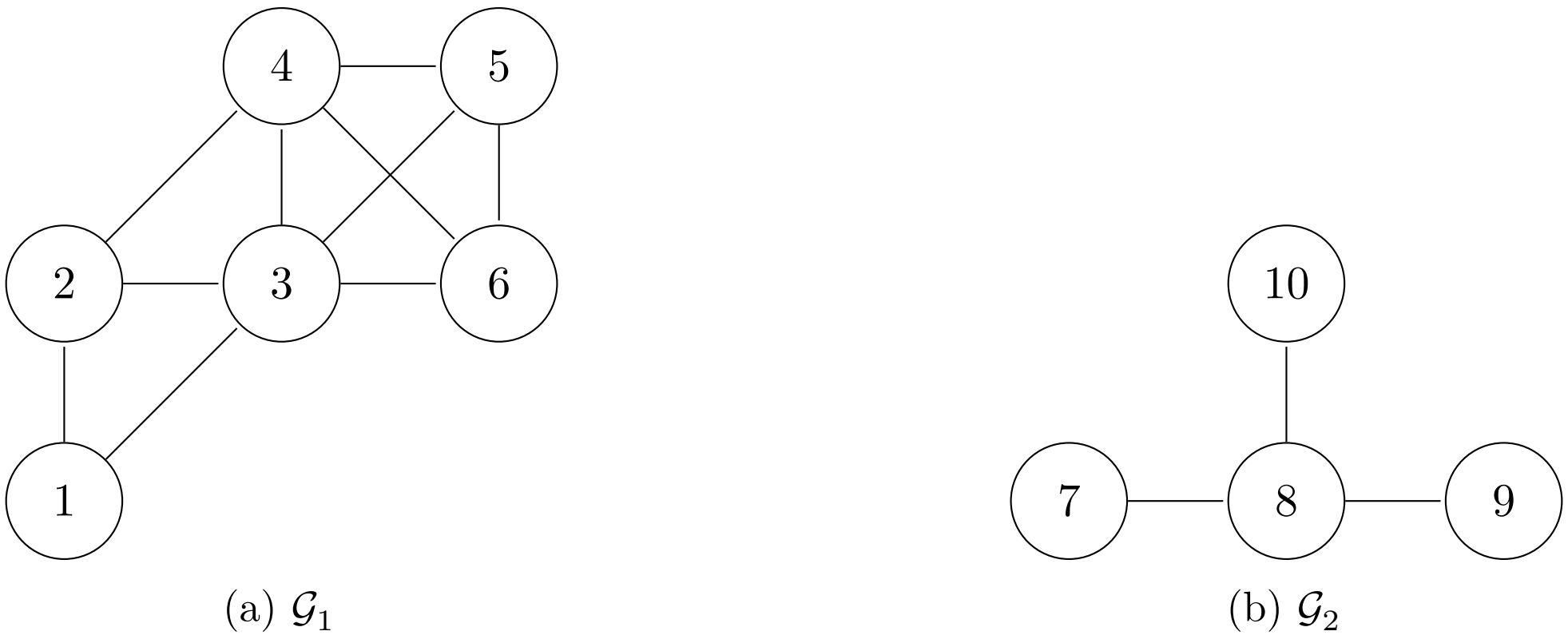
\begin{figure}[H]
\centering
\begin{subfigure}[b]{0.48\textwidth}
\centering
\begin{tikzpicture}[>=stealth',shorten >=1pt,node distance=1.8cm,on grid,initial/.style={}]
  \node[state] (1) {$1$};
  \node[state] (2) [above=of 1] {$2$};
  \node[state] (3) [right=of 2] {$3$};
  \node[state] (4) [above=of 3] {$4$};
  \node[state] (5) [right=of 4] {$5$};
  \node[state] (6) [right=of 3] {$6$};
  \path[-]
    (1) edge (2)
    (1) edge (3)
    (2) edge (3)
    (2) edge (4)
    (3) edge (4)
    (3) edge (5)
    (5) edge (6)
    (3) edge (6)
    (4) edge (6)
    (4) edge (5);
\end{tikzpicture}
\caption{$\mathcal{G}_1$}
\label{fig:decomposable_G1}
\end{subfigure}
\hfill
\begin{subfigure}[b]{0.48\textwidth}
\centering
\begin{tikzpicture}[>=stealth',shorten >=1pt,node distance=1.8cm,on grid,initial/.style={}]
  \node[state] (7) {$7$};
  \node[state] (8) [right=of 7] {$8$};
  \node[state] (9) [right=of 8] {$9$};
  \node[state] (10) [above=of 8] {$10$};
  \path[-]
    (7) edge (8)
    (8) edge (9)
    (8) edge (10);
\end{tikzpicture}
\caption{$\mathcal{G}_2$}
\label{fig:decomposable_G2}
\end{subfigure}
\caption{\label{fig:decomposable} A decomposable graph with two connected components: (a) $\mathcal{G}_1$, the subgraph induced by the node set $N_1 = \{1, \dots, 6\}$, and (b) $\mathcal{G}_2$, the subgraph induced by the node set $N_2 = \{7, \dots, 10\}$.}
\end{figure}

Consider the decomposable graph in Figure~\ref{fig:decomposable}. Let $\mathcal{G}_1$ and $\mathcal{G}_2$ denote the connected components associated with the node sets $N_1 = \{1, \dots, 6\}$ and $N_2 = \{7, \dots, 10\}$, respectively. We illustrate the background of graph theory in Section~\ref{sec:Decomposable graphical models} with examples.
\begin{itemize}
    \item The subgraphs $\mathcal{G}_1$ and $\mathcal{G}_2$ are both decomposable, with cliques $\mathcal{C}_1, \mathcal{C}_2$ and separators $\mathcal{D}_1, \mathcal{D}_2$, given by:
    \begin{align*}
        \mathcal{C}_1 &= \big\{ \{1,2,3\}, \{2,3,4\}, \{3,4,5,6\} \big\}, &
        \mathcal{C}_2 &= \big\{ \{7,8\}, \{8,9\}, \{8,10\} \big\}, \\
        \mathcal{D}_1 &= \big\{ \{2,3\}, \{3,4\} \big\}, &
        \mathcal{D}_2 &= \big\{ \{8\}, \{8\} \big\}.
    \end{align*}

    \item For the subgraph $\mathcal{G}_1$, the order $C_1 = \{2,3,4\}, \, C_2 = \{1,2,3\}, \, C_3 = \{3,4,5,6\}$ satisfies the running intersection property in~\eqref{rip}.
    \item For the subgraph $\mathcal{G}_2$, the element $\{8\}$ appears twice in $\mathcal{D}_2$ as a duplicate.

    \item Let $\mathcal{D}$ denote the set of separators of $\mathcal{G}$. Note that $\mathcal{D} = \mathcal{D}_1 \cup \mathcal{D}_2 \cup \{\emptyset\}$.
\end{itemize}

\section{\HR~and mixture \HR~models}

\subsection{\HR~model}

\HR~parametric models received increasing interest in recent literature \citep{engelke2020graphical, hentschel2024statistical}. In the following, we briefly give some background about this model. The well-known family of \HR~exponent measure densities is parameterized by symmetric conditionally negative definite matrices, denoted by $\Gamma$ in this paper and called variogram matrices:
\begin{equation}
     \label{equa:variogram_matrix}
         \mathcal{V}_d= \cbr{\Gamma \in \mathcal{M}_{d,d}(\reals^{+}): \, \Gamma = \Gamma^{\scalebox{0.7}{\rotatebox[origin=c]{180}{$\perp$}}} , \, \diag(\Gamma)=0 , \, \bo{v}^{\scalebox{0.7}{\rotatebox[origin=c]{180}{$\perp$}}} \Gamma \bo{v}<0 ,  \,  \forall \,\, \bzero_d \neq \bo{v} \perp \bo{1} }.
\end{equation}
The \HR~model is closely related to the Gaussian model. Notably, given a variogram matrix $\Gamma \in \mathcal{V}_d$ and $j \in V$, the matrix defined in \citet{engelke2020graphical} by
\begin{equation*}
\Tilde{\varphi}^{(j)} \rbr{\Gamma}
:=\Tilde{\Sigma}^{(j)}
:= \tfrac{1}{2} \rbr{\Gamma_{sj} + \Gamma_{tj} -\Gamma_{st}}_{s,t \in V} \in \mathcal{M}_{d,d}(\reals),
\end{equation*}
is a covariance matrix, i.e., symmetric and positive semi-definite.
By construction, the $j$-th row and column of $\Tilde{\Sigma}^{(j)}$ are identically zero. Let $\varphi^{(j)}(\Gamma)  \in \mathcal{M}_{d-1, d-1}(\mathbb{R})$ denote the matrix with these entries removed.

\begin{definition}
\label{def:HR_density}
    Let $\Gamma \in \mathcal{V}_d$ be a variogram matrix, $j  \in V$, and $\Sigma^{(j)} = \varphi^{(j)}(\Gamma)$. The $d$-variate \emph{\HR~exponent measure density} with variogram matrix $\Gamma$ is given by
    \begin{equation}
    \label{equa:HR_density}
        \lambda\rbr{\by, \Gamma}
        = y_j^{-2} \prod_{i \neq j} y_i^{-1} \phi_{d-1} \rbr{\Tilde{\by}_{V \setminus \cbr{j}} ;  \Sigma^{(j)}},
        \qquad
        \by \in (0,\infty)^d,
    \end{equation}
    where $\phi_{p}(\,\cdot\, ; \Sigma)$ is the density of the centered $p$-dimensional normal distribution with covariance $\Sigma$ and $\Tilde{\by}= \cbr{\log(y_i/y_j) + \Gamma_{ij} /2}_{i=1,\ldots,d}$.
\end{definition}

The representation of the density in~\eqref{equa:HR_density} appears to depend on the choice of \(j\), but in reality, the value of the right-hand side of this equation is independent of \(j\) \citep{engelke2015estimation}.
The \HR~exponent measure is concentrated on $(0,\infty)^d = \mathbb{A}_{V,V}$, and we set $\lambda(\by, \Gamma) = 0$ for $\by \in \EE_V^{*} \setminus (0,\infty)^d$. Finally, note that $\lambda(\by, \Gamma) > 0$ for every $\by \in (0,\infty)^d$. This remark will be useful later in the paper, for instance to verify~\eqref{equa:positivity}.

\subsection{Mixture \HR~model}
\label{sec:mix_HR_model}
Recall the mixture exponent measure density $\lambda$ in~\eqref{equa:mix_HR_density}. Setting the density $\lambda^{(k)}$ to a \HR~exponent measure density as in~\eqref{equa:HR_density} with some variogram matrix $\Gamma^{(k)} \in \mathcal{M}_{\lvert J_k \rvert , \lvert J_k \rvert}(\reals^{+})$, for every $k \in R$, yields what we call a \emph{mixture \HR~density}.
In the following sections, we will consider a simplified case where all matrices \( \Gamma^{(k)} \) are derived from the same \( d \times d \) variogram matrix. Note that this is exactly the case for the mixture \HR~densities considered on the cliques in Theorem~\ref{Th:mixture_HR_graph}.
Specifically, let $A$ be a matrix as in Definition~\ref{def:mixture3} and let \( \Gamma \in \mathcal{V}_d \) be a variogram matrix as defined in~\eqref{equa:variogram_matrix}. By construction, $\Gamma_J \in \mathcal{V}_{\lvert J \rvert}$, for every non-empty set $J \subset V$. More generally, we allow a \emph{generalized variogram matrix}: a symmetric matrix $\Gamma$ with entries in $[0,\infty]$ for which there is a partition $V = V_1 \cupdot \cdots \cupdot V_p$ such that $\Gamma_{V_i} \in \mathcal{V}_{\lvert V_i \rvert}$ for every $i$ and $\Gamma_{st} = \infty$ for $s$ and $t$ in different blocks, provided that every signature $J_k$ of $A$ lies within one block. Then $\Gamma_{J_k}$ is again a variogram matrix for every $k \in R$. This is the case for a mixture \HR~forest, with the connected components as blocks (Remark~\ref{remark:extensions_mixHR}). Therefore, for every \( k \in R \), set \( \Gamma^{(k)} = \Gamma_{J_k} \) and define the \emph{mixture \HR~density} with variogram matrix $\Gamma$ and coefficient matrix $A$, given by
\begin{equation}
\label{equa:mix_HR_density2}
    \lambda_V(\by)= \sum_{k \in R} \indicator \cbr{\by \in \mathbb{A}_{V,J_k}} \lambda_{ \Gamma_{J_k}} \rbr{\rbr{y_j/a_{jk}}_{j  \in J_k}} \prod_{j \in J_k} (1/a_{jk}).
 \end{equation}
This assumption ensures that any two fixed components from different factors, \( \bZ^{(k)} \) and \( \bZ^{(k')} \), share the same variogram coefficient. This property will be particularly useful in Section~\ref{sec:mix_HR_graph}, where it helps to ensure that certain marginalization constraints are satisfied. The mixture \HR~graphical models of Theorem~\ref{Th:mixture_HR_graph} are, in general, mixture \HR~densities with column-specific variogram matrices $\Gamma^{(k)}$ that are not all submatrices of a single variogram matrix; see the mixture \HR~density constructed in Theorem~\ref{Th:mixture_HR_graph}. Note that for a non-empty set $I \subset V$, the marginal density \( \lambda_{V \to I} \) in~\eqref{equa:marginal_density}, remains a mixture \HR~density with coefficient matrix \( A_{I , K_{A , I}} \), with
\begin{equation*}
        K_{A,I}= \cbr{k \in R: \, J_{k} \cap I \neq \emptyset}
\end{equation*}
the indices of the columns of $A$ whose signatures intersect $I$, and (generalized) variogram matrix \(\Gamma_{I} \).

\begin{lemma}
\label{lemma:densityst}
    Let $\lambda_V$ be a mixture \HR~density as in~\eqref{equa:mix_HR_density2} with variogram matrix $\Gamma$ and a coefficient matrix $A$ whose columns $\bo{a}_{\cdot J}$, indexed by their signatures $J \in \mathcal{J}(\Lambda_V)$, satisfy $a_{jJ} = a_J$ for all $j \in J$, for instance a mixture \HR~tree as in Proposition~\ref{propo:tree_ext_indep1} or a mixture \HR~forest. Let $s, t \in V$. We have
    \begin{equation}
        \lambda_{V \to \cbr{s,t}} (y_s , y_t)
        = \lambda_{\Gamma_{\cbr{s,t}}} (y_s , y_t)
        \sum_{J \in \mathcal{J}_{s,t}(\Lambda_V)} a_J, \qquad
        y_s , y_t >0,
    \end{equation}
    where $\mathcal{J}_{s,t}(\Lambda_V)= \cbr{J \in \mathcal{J}(\Lambda_V) : \, \cbr{s,t} \subset J}$.
\end{lemma}

\begin{proof}
By~\eqref{equa:mix_HR_density2}, $\Lambda_V = \sum_{J \in \mathcal{J}(\Lambda_V)} \Lambda_{(J)}$, where $\Lambda_{(J)}$ is the image of the \HR~exponent measure with variogram matrix $\Gamma_J$, which is concentrated on $(0,\infty)^{J}$, under the map that multiplies the coordinates in $J$ by $a_J$ and sets the other coordinates to zero. The $\cbr{s,t}$-margin of $\Lambda_{(J)}$ charges $(0,\infty)^2$ only if $\cbr{s,t} \subset J$. In that case, since the bivariate margins of a \HR~exponent measure are \HR~exponent measures with the corresponding variogram coefficient \citep{engelke2015estimation}, it is the image of the \HR~exponent measure with variogram coefficient $\Gamma_{st}$ under the map $(y_s, y_t) \mapsto (a_J y_s, a_J y_t)$. Since $\lambda_{\Gamma_{\cbr{s,t}}}$ is homogeneous of order $-3$, the density of this image on $(0,\infty)^2$ is $a_J^{-2} \lambda_{\Gamma_{\cbr{s,t}}}(y_s/a_J, y_t/a_J) = a_J \, \lambda_{\Gamma_{\cbr{s,t}}}(y_s, y_t)$. Summing over $J \in \mathcal{J}_{s,t}(\Lambda_V)$ gives the claim.
\end{proof}

\subsection{Bivariate mixture \HR~stable tail dependence function}
\label{sec:bi_stdf}
The stable tail dependence function (stdf) associated with a $d$-variate max-stable random vector $\bM$ with unit \FR~margins and exponent measure $\Lambda_V$ is given by
\begin{equation}
     \ell(\bx)
     = \Lambda_V\rbr{\EE_V \setminus [\bzero_d,\bone/\bx]}
    , \qquad \bx \in [\bzero_d,\binfty).
\end{equation}
See \citet{Be04} and \citet{coles2001introduction} for more details about the stdf. \citet[Section~4]{mourahib2024multivariate} express the stdf when $\Lambda_V$ is a mixture \HR~exponent measure. In the bivariate case, $\Lambda_V$ has two parameters: the mixture coefficient $0 \leq m \leq 1$ and the variogram coefficient $\Gamma>0$. The bivariate mixture \HR~stdf is then given for $\bx=(x_1 , x_2)\geq \bzero_2$  by
\begin{equation}
\label{equa:bi_HR_stdf}
    \begin{split}
    \ell(\bx\, ; \, m, \Gamma )
  &= m  x_1 \Phi\rbr{ \frac{\log(x_1 / x_2) } {\sqrt{\Gamma}} + \sqrt{\Gamma}/ 2  } +
   m  x_2 \Phi\rbr{ \frac{\log(x_2 / x_1) } {\sqrt{\Gamma}} + \sqrt{\Gamma}/ 2  }
   \\
  &+  (1 - m) (x_1 + x_2),
    \end{split}
\end{equation}
where $\Phi$ is the standard Gaussian cumulative distribution function. Equation~\eqref{equa:bi_HR_stdf} will be useful for the estimation procedure in Section~\ref{sec:estimation}.

\subsection{Mixture \HR~tree on the tree of Example~\ref{example:tree}}
\label{app:tree_mixture_HR}
For the tree of Example~\ref{example:tree}, with edge parameters $\Gamma_{12},\Gamma_{13},\Gamma_{14}>0$, $m_{12}\in(0,1)$ and $m_{13}=m_{14}=1$, Proposition~\ref{propo:tree_ext_indep1} gives
\begin{subequations}
\label{equa:tree_mixture_HR_matrices}
\begin{align}
\label{equa:tree_mixture_HR_Gamma}
\Gamma &=
\begin{pmatrix}
0 & \Gamma_{12} & \Gamma_{13} & \Gamma_{14} \\
\Gamma_{12} & 0 & \Gamma_{12}+\Gamma_{13} & \Gamma_{12}+\Gamma_{14} \\
\Gamma_{13} & \Gamma_{12}+\Gamma_{13} & 0 & \Gamma_{13}+\Gamma_{14} \\
\Gamma_{14} & \Gamma_{12}+\Gamma_{14} & \Gamma_{13}+\Gamma_{14} & 0
\end{pmatrix},
\\[1ex]
\label{equa:tree_mixture_HR_A}
A &=
\begin{pmatrix}
0        & 1-m_{12} & m_{12} \\
1-m_{12} & 0        & m_{12} \\
0        & 1-m_{12} & m_{12} \\
0        & 1-m_{12} & m_{12}
\end{pmatrix}.
\end{align}
\end{subequations}
The columns of $A$ correspond, respectively, to the extreme directions $\cbr{2}$, $\cbr{1,3,4}$ and $\cbr{1,2,3,4}$.

\section{Proof of Theorem~\ref{th:main}}
\label{app:proof_main_theorem}

By \citet[Theorem~6.4]{engelke2025graphical}, the exponent measure $\Lambda_V$ with density $\lambda_V$ in~\eqref{eq:local-lambda} with respect to $\mu_V$ in~\eqref{equa:muI} satisfies the global Markov property with respect to $\cG$ if $\lambda_V$ has the following two properties:
\begin{enumerate}[label=(P\arabic*)]
  \item  \label{item:factorization} \textbf{factorization property with respect to \( \cG \)}, meaning that for \( \mu_V \)-almost all \( \by \notin \mathcal{Z}(\cG) \), we have
\begin{equation}
\label{equa:density_facto_in_G}
\bar{\lambda}(\by) \prod_{D \in \mathcal{D}}  \bar{\lambda}_D(\by_D)
= \prod_{C \in \mathcal{C}} \bar{\lambda}_{C}(\by_C);
\end{equation}
    \item \label{item:marginalization} \textbf{whole-to-clique marginalization property}, meaning that for each clique $C \in \mathcal{C}$,
    \begin{equation}
    \label{equa:whole_to_clique}
    \lambda_{C}(\by_C) = \lambda_{V \to C}(\by_C) := \int_{\EE_{V \setminus C}} \lambda_V(\by_V) \, \diff \mu_{V \setminus C}(\by_{V \setminus C}), \quad \by_C \neq \bzero,
\end{equation}
\end{enumerate}
where we recall the zero set $\mathcal{Z}(\cG)$ in \eqref{equa:separator_constraints} and for every $I \in \mathcal{C} \cup \mathcal{D}^{*}$, the extension $\bar{\lambda}_I$ of the exponent measure density $\lambda_I$ in~\eqref{eq:lambdabar}.
In the characterization in Section~\ref{section:conditional independence}, the factorization involves the marginal densities $\lambda_{V \to I}$ of $\lambda_V$, whereas~\eqref{equa:density_facto_in_G} involves the given densities $\lambda_I$, $I \in \mathcal{C} \cup \mathcal{D}^{*}$. These coincide. For cliques, this is~\ref{item:marginalization}. For a separator $D \in \mathcal{D}^{*}$ and a clique $C \in \mathcal{C}$ with $D \subset C$, Fubini's theorem, \ref{item:marginalization} and~\eqref{equa:clique_to_separator} give
\begin{equation}
\label{equa:whole_to_separator}
    \lambda_{V \to D}(\by_D)
    = \int_{\EE_{C \setminus D}} \lambda_{V \to C}(\by_C) \, \diff \mu_{C \setminus D}(\by_{C \setminus D})
    = \lambda_{C \to D}(\by_D)
    = \lambda_D(\by_D),
    \quad \by_D \neq \bzero_D.
\end{equation}
Hence~\ref{item:factorization} and~\ref{item:marginalization} together yield the factorization in Section~\ref{section:conditional independence}. Moreover, $\lambda_V$ vanishes on $\mathcal{Z}(\cG)$ by construction, as it must for a globally Markov exponent measure \citep[Remark~6.5]{engelke2025graphical}.

The proof of Theorem~\ref{th:main} is lengthy and relies on several auxiliary results.  For clarity, we split the argument into three main parts:
\begin{compactenum}
     \item \label{item:markovproperty}
    prove that the associated multivariate Pareto vector $\bY$ satisfies the global Markov property with respect to the graph~$\cG$, that is~\ref{item:factorization} and~\ref{item:marginalization};
      \item \label{item:extreme_directions}
    characterize the extreme directions $\mathcal{J}$ of $\bY$ as stated in Theorem~\ref{th:main};
  \item \label{item:homogeneity}
    verify that $\lambda_V$ defines a valid exponent-measure density.
\end{compactenum}
The lemmas and propositions needed for Part~\ref{item:markovproperty} appear in Section~\ref{sec:lemmas_Markovproperty}, those for Part~\ref{item:extreme_directions} in Section~\ref{sec:extreme_directions}, and the argument for Part~\ref{item:homogeneity} is carried out in Section~\ref{sec:lemmas_homogeneity}. In the following, we will use the same notation as in Section~\ref{sec:construction3}.

\subsection{Markov property}
\label{sec:lemmas_Markovproperty}
\subsubsection{Factorization with respect to \texorpdfstring{$\cG$}{G}}
We will prove Theorem~\ref{th:main} for a decomposable graph $\cG$ (not necessarily connected). Recall the partition $V = V_1 \cupdot \ldots \cupdot V_p$ inducing the connected components of $\cG$.
First note that the zero set in~\eqref{equa:separator_constraints} can be written as
\begin{multline}
\label{equa:ZG}
    \mathcal{Z}(\cG)=
    \cbr{\by \in \EE_V : \by_{V_{i_1}} \neq \bzero_{V_{i_1}} , \, \by_{V_{i_2} }\neq \bzero_{V_{i_2}} \text{ for some } i_1 \neq i_2  }
    \cup\\
    \bigcup_{i=1}^p \cbr{\by \in \EE_V: \, \by_{V_i} \in \mathcal{Z}(\cG_{V_i})}.
\end{multline}
By construction of $\lambda_V$ in~\eqref{equa:constr_density}, it follows that $\lambda_V(\by)=0$, for every $\by \in \mathcal{Z}(\cG)$.

Next, let $\by \in \EE_V \setminus \mathcal{Z}(\cG)$. If $\by = \bzero_V$, all factors in~\eqref{equa:density_facto_in_G} are equal to one by~\eqref{eq:lambdabar}. Otherwise, \eqref{equa:ZG} shows that there exists a unique $i \leq p$ such that $\by_{V_i} \neq \bzero_{V_i}$. If $\by_{V_{i}} \in \mathcal{S}(\cG_{V_i}, \, \lambda)$, then~\eqref{equa:density_facto_in_G} is straightforward. Otherwise, if $\by_{V_{i}} \notin \mathcal{S}(\cG_{V_i}, \, \lambda)$, then there exists a separator $D \subset V_i$ such that $\by_{D} \neq \bzero_D$ and $\lambda_{D}(\by_D) =0$. Consider a clique $C \subset V_i$ that contains $D$. We claim that, for all $D \in \mathcal{D}^{*}$ and $C \in \mathcal{C}$ with $D \subset C$,
\begin{equation}
\label{equa:sep_zero_clique_zero}
    \lambda_C(\by_C) = 0 \quad \text{for all } \by_C \in \EE_C \text{ with } \by_D \neq \bzero_D \text{ and } \lambda_D(\by_D) = 0.
\end{equation}
Note that~\eqref{equa:clique_to_separator} alone only gives $\lambda_C(\by_D, \cdot) = 0$ almost everywhere, since $\lambda_D(\by_D)$ is an integral of $\lambda_C(\by_D, \cdot)$. To prove~\eqref{equa:sep_zero_clique_zero}, let $J = \cbr{j \in D : y_j > 0}$, so that $\by_D \in \mathbb{A}_{D,J}$, and $J \notin \mathcal{J}(\Lambda_D)$ by~\eqref{equa:positivity}. Suppose that $\lambda_C(\by_C) > 0$. By the form~\eqref{equa:mix_HR_density} of $\lambda_C$, the point $\by_C$ then lies in $\mathbb{A}_{C,K}$ for a signature $K$ of the coefficient matrix of $\lambda_C$, that is, for some $K \in \mathcal{J}(\Lambda_C)$, and $K \cap D = J$. By~\eqref{equa:clique_to_separator}, $\Lambda_D$ is the $D$-margin of $\Lambda_C$, that is, $\Lambda_D(B) = \Lambda_C(\cbr{\bx \in \EE_C : \bx_D \in B})$ for Borel sets $B \subset \EE_D^{*}$. Since $\bx_D \in \mathbb{A}_{D,J}$ for every $\bx \in \mathbb{A}_{C,K}$, we get $\Lambda_D(\mathbb{A}_{D,J}) \geq \Lambda_C(\mathbb{A}_{C,K}) > 0$, so that $J \in \mathcal{J}(\Lambda_D)$, a contradiction. By~\eqref{equa:sep_zero_clique_zero}, $\lambda_C(\by_C)= 0$, and therefore both the left- and right-hand sides of~\eqref{equa:density_facto_in_G} are equal to zero.

\subsubsection{Whole-to-clique constraints }
\label{subsec:WTCConstrains}
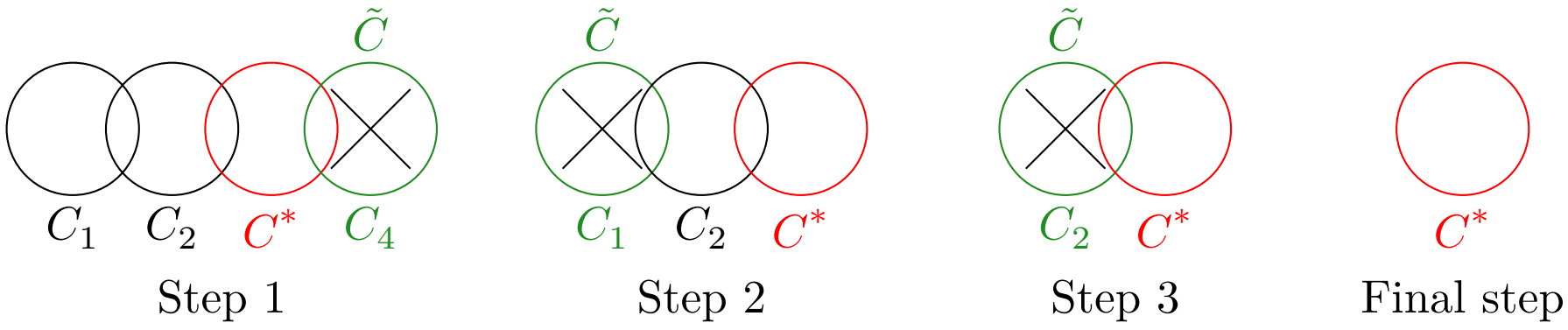
\begin{figure}[htbp]
\centering
\begin{tikzpicture}[clq/.style={circle, draw, minimum size=1cm, inner sep=0pt}, lab/.style={font=\small}]
\def\cross(#1){\draw ($(#1)+(-0.3,0.3)$)--($(#1)+(0.3,-0.3)$); \draw ($(#1)+(-0.3,-0.3)$)--($(#1)+(0.3,0.3)$);}
\foreach \x/\n/\col in {0/C_1/black, 0.75/C_2/black, 1.5/C^{*}/red, 2.25/C_4/forestgreen(web)} {
  \node[clq, draw=\col] at (\x,0) {};
  \node[lab, text=\col] at (\x,-0.75) {$\n$};
}
\node[lab, text=forestgreen(web)] at (2.25,0.75) {$\Tilde{C}$};
\cross(2.25,0)
\node[lab] at (1.125,-1.3) {Step 1};
\foreach \x/\n/\col in {4/C_1/forestgreen(web), 4.75/C_2/black, 5.5/C^{*}/red} {
  \node[clq, draw=\col] at (\x,0) {};
  \node[lab, text=\col] at (\x,-0.75) {$\n$};
}
\node[lab, text=forestgreen(web)] at (4,0.75) {$\Tilde{C}$};
\cross(4,0)
\node[lab] at (4.75,-1.3) {Step 2};
\foreach \x/\n/\col in {7.5/C_2/forestgreen(web), 8.25/C^{*}/red} {
  \node[clq, draw=\col] at (\x,0) {};
  \node[lab, text=\col] at (\x,-0.75) {$\n$};
}
\node[lab, text=forestgreen(web)] at (7.5,0.75) {$\Tilde{C}$};
\cross(7.5,0)
\node[lab] at (7.875,-1.3) {Step 3};
\node[clq, draw=red] at (10.5,0) {};
\node[lab, text=red] at (10.5,-0.75) {$C^{*}$};
\node[lab] at (10.5,-1.3) {Final step};
\end{tikzpicture}
\caption{Idea of the proof of~\ref{item:marginalization} for a graph with four cliques $C_1$, $C_2$, $C^{*}$, $C_4$ forming a chain. At each step, an exterior clique $\Tilde{C} \neq C^{*}$ (green) is integrated out (crossed), until only $C^{*}$ (red) remains.}
\label{fig:proof_whole_to_clique}
\end{figure}

 For a fixed clique $C^{*} \in \mathcal{C}$, our goal is to prove the constraint~\ref{item:marginalization}. The idea of the proof is as follows: at each step, we start by selecting a clique $\color{forestgreen(web)}\Tilde{C} \color{black}\neq \color{red} C^{*}$ that includes nodes (at least one) not present in any other clique. We then perform integration with respect to these nodes; see Figure~\ref{fig:proof_whole_to_clique}.

Given the form of $\lambda_V$ in~\eqref{equa:constr_density}, it is sufficient to show Condition \ref{item:marginalization} for each connected component of the graph $\cG$. Thus, we suppose that the graph $\cG$ is connected.
In the following, suppose that $\cG$ is not complete and let $m \ge 2$ be its number of cliques (otherwise, there is nothing to prove in \ref{item:marginalization}). Let $C^{*} \in \mathcal{C}$ be a fixed clique for which we aim to prove the marginalization condition in \ref{item:marginalization}. Let $\mathcal{T}$ be a fixed junction tree of $\cG$. Nodes of $\mathcal{T}$ will be referred to as node-cliques. From basic graph theory, we know that every non-trivial tree has at least two nodes of degree $1$. Indeed, among all paths of a tree, we can choose a path $P$ with a maximum number of edges. The initial and the final nodes of the path $P$ must be nodes of degree $1$. Hence the junction tree $\mathcal{T}$ admits at least two node-cliques of degree $1$; see also \citet[Corollary~4.7]{cowell2007probabilistic}.

\begin{definition}[Exterior clique, history, separator, residual]
\label{def:ext_clique}
    An exterior clique $\Tilde{C}$ of $\cG$ with respect to $\mathcal{T}$ is a node-clique of degree $1$ in $\mathcal{T}$. For such a clique,  we define the history $\hisT$, the separator $\sepT$, and the residual $\resT$ of $\Tilde{C}$ as
\begin{equation}
\label{equa:history,residual}
    \hisT= \bigcup_{C \neq \Tilde{C}} C,
    \qquad
    \sepT= \Tilde{C} \cap \hisT,
    \qquad
    \resT= \Tilde{C} \setminus \sepT.
\end{equation}
\end{definition}

\begin{example}
   Consider the $6$-dimensional decomposable graph illustrated in Figure~\ref{fig:decomposable}\subref{fig:decomposable_G1}. A possible junction tree $\mathcal{T}$ is given in Figure~\ref{fig:junction_tree}.

    \begin{figure}
\centering
    \begin{tikzpicture}[
  node distance=2.5cm,
  every node/.style={draw, rounded corners, minimum height=1cm, inner sep=6pt}
]
  \node (n1) {$\{1,2,3\}$};
  \node (n2) [right=of n1] {$\{2,3,4\}$};
  \node (n3) [right=of n2] {$\{3,4,5,6\}$};

  \draw (n1) -- (n2) -- (n3);
\end{tikzpicture}
\caption{\label{fig:junction_tree} A junction tree associated with the $6$-dimensional graph in Figure~\ref{fig:decomposable}\subref{fig:decomposable_G1}.}
    \end{figure}
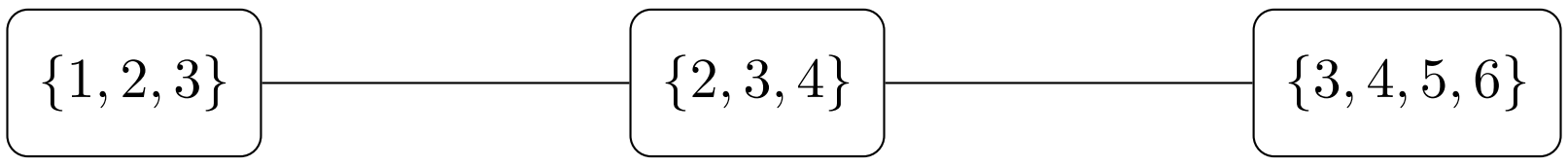

The clique $\Tilde{C}=\cbr{1,2,3}$ is an exterior clique of $\cG$ with respect to $\mathcal{T}$. We have
\begin{equation*}
    \his(\Tilde{C})= \cbr{2,\ldots, 6},
    \qquad
    \sepT = \cbr{2,3},
    \qquad
    \resT= \cbr{1}.
\end{equation*}
\end{example}

From now on, let $\Tilde{C} \neq C^{*}$ be a fixed exterior clique of $\cG$ with respect to $\mathcal{T}$. For simplicity, since the graph $\cG$ and the junction tree $\mathcal{T}$ are fixed, we will call $\Tilde{C}$ simply an exterior clique.

\begin{lemma}
\label{lemma:subgraph}
    We have $\sep (\Tilde{C}) \in \mathcal{D}$ and $\res(\Tilde{C})\neq \emptyset$. Moreover, the subgraph $\cG_{V_{m-1}}$, where $V_{m-1}=\his(\Tilde{C})$, is a decomposable connected graph with cliques $\mathcal{C}_{m-1}= \mathcal{C}\setminus \{\Tilde{C}\}$ and separators $\mathcal{D}_{m-1}= \mathcal{D} \setminus \{\sep(\Tilde{C})\}$, where the latter notation should be understood as the removal of one instance of $\sep(\Tilde{C})$ from the multiset $\mathcal{D}$.
\end{lemma}

\begin{proof}[Proof of Lemma~\ref{lemma:subgraph}]
 The path intersection in~\eqref{equa:pip} shows that
 $\sepT=\Tilde{C} \cap \nei(\Tilde{C})$, where $\nei(\Tilde{C})$ is the unique adjacent clique of $\Tilde{C}$ in $\mathcal{T}$. The separator property~\eqref{eq:Dst} shows that $\sepT \in \mathcal{D}$. Moreover, $\resT \neq \emptyset$, otherwise $\Tilde{C} \subset \nei(\Tilde{C})$.

  Consider now the induced subgraph $\cG_{V_{m-1}}$, where $V_{m-1}=\hisT$. Let $C \in \mathcal{C}_{m-1}$ and $a, b \in C$. On the one hand, $(a,b) \in E_{V_{m-1}}:= E \cap(V_{m-1} \times V_{m-1})$, implying that $C$ is complete in $\cG_{V_{m-1}}$. On the other hand, $E_{V_{m-1}} \subset E$ and thus $C$ is maximal complete in $\cG_{V_{m-1}}$, that is, a clique in $\cG_{V_{m-1}}$. Conversely, let $K$ be a clique of $\cG_{V_{m-1}}$. Since $K$ is complete in $\cG$, it is contained in a clique of $\cG$, which either belongs to $\mathcal{C}_{m-1}$ or equals $\Tilde{C}$; in the latter case, $K \subset \Tilde{C} \cap V_{m-1} = \sepT \subset \nei(\Tilde{C}) \in \mathcal{C}_{m-1}$. Thus $K \subset C$ for some $C \in \mathcal{C}_{m-1}$, and $K = C$ by maximality of $K$, since $C$ is complete in $\cG_{V_{m-1}}$. Hence $\mathcal{C}_{m-1}$ is the set of cliques of $\cG_{V_{m-1}}$. Since the node-clique $\Tilde{C}$ is of degree $1$ in the junction tree $\mathcal{T}$, it follows that the subtree $\mathcal{T}_{\mathcal{C}_{m-1}}$ with the clique $\Tilde{C}$ removed is still a tree of cliques $\mathcal{C}_{m-1}$ for $\cG_{V_{m-1}}$. The path intersection property clearly holds for $\mathcal{T}_{\mathcal{C}_{m-1}}$, so that $\mathcal{T}_{\mathcal{C}_{m-1}}$ is a junction tree of $\cG_{V_{m-1}}$. \citet[Proposition~2.27]{lauritzen1996graphical} shows that $\cG_{V_{m-1}}$ is decomposable with cliques $\mathcal{C}_{m-1}$. Finally, the separator property in~\eqref{eq:Dst} shows that the set of separators of $\cG_{V_{m-1}}$ is $\mathcal{D}_{m-1}$, which implies that $\cG_{V_{m-1}}$ is still connected since $\emptyset \notin \mathcal{D}_{m-1}$.
\end{proof}

\begin{lemma}
\label{lemma:separation}
    The set $\sepT$ separates $\resT$ and $\hisT \setminus \sepT$ in $\cG$.
\end{lemma}

\citet[Lemma~2.11]{lauritzen1996graphical} shows a similar result for the last clique $C_m$ in an order $\cbr{C_1,\ldots,C_m}$ of $\mathcal{C}$ that satisfies the running intersection property in \eqref{rip}.

\begin{proof}[Proof of Lemma~\ref{lemma:separation}]
Suppose there exists a path between $\resT$ and $\hisT \setminus \sepT$ that avoids $\sepT$. Then, there exists necessarily an edge $(a,b)$ between $a \in \resT$ and $b \in C \setminus \sepT$ for some $C \neq \Tilde{C}$. Then $(a,b)$ must be an edge from some clique of $\cG$. This cannot be $\Tilde{C}$, since $b \notin \Tilde{C}$ and it cannot be $C$ for some $C \neq \Tilde{C}$, since $a \notin C$. Such an edge can therefore not exist and thus $\sepT$ separates $\resT$ and $\hisT \setminus \sepT$.
\end{proof}

\begin{lemma}
\label{lemma:excelsior}
    Let $a,\, b \in V$. If $S \subset V$ separates $a$ and $b$, then there exists a separator $D \in \mathcal{D}$ such that $D \subset S$ and $D$ separates $a$ and $b$.
\end{lemma}

\begin{proof}
    Let $C_a$ and $C_b$ be cliques of $\cG$ containing $a$ and $b$, respectively. Note that $C_a  \neq C_b$. Recall $\pat(C_a, C_b)$ between $C_a$ and $C_b$ in the junction tree $\mathcal{T}$ as in~\eqref{equa:path} and the intermediate separators $\mathcal{D}_{C_aC_b}$ as in~\eqref{equa:sep_path}. Suppose that $D \setminus S \neq \emptyset$ for every $D \in  \mathcal{D}_{C_aC_b}$ (Note that here $\cG$ is connected and thus every $D \in \mathcal{D}$ is non-empty). Construct the path between $a$ and $b$ in $\cG$ starting from $a$ in $C_a$ and going to the next clique in $\pat(C_a, C_b)$ by visiting $D \setminus S $. We have therefore constructed a path from $a$ to $b$ that avoids $S$ which contradicts the separation between $a$ and $b$ by $S$. It follows that there exists a separator $D \in \mathcal{D}_{C_aC_b}$ such that $D \subset S$. Since $D$ lies on the path between $C_a$ and $C_b$ in $\mathcal{T}$ and $a, b \notin D \subset S$, Lemma~\ref{lemma:seps} shows that $D$ separates $a$ and $b$.
\end{proof}

In the following, we define the admissible set $\mathcal{A}(\cG)= \EE_V \setminus \mathcal{Z}(\cG)$.

\begin{definition}
The admissible and safe sets with respect to the exterior clique $\tilde C$ are defined, respectively, by
\begin{align*}
    \mathcal{A}_{\Tilde{C}}
    &=\cbr{\by \in [0,\infty)^{\lvert \Tilde{C} \rvert}: \ \by_{\sepT}=\bzero_{\sepT} \implies  \by_{\resT}=\bzero_{\resT} },\\
    \mathcal{S}_{\Tilde{C}}
    &= \cbr{\by \in [0,\infty)^{\lvert \sep(\Tilde{C}) \rvert}: \ \by_{\sepT} \neq \bzero_{\sepT} \implies \lambda_{\sepT}(\by_{\sepT})>0}.
\end{align*}
\end{definition}

The following lemma expresses the admissible and safe sets of the subgraph induced by removing $\resT$ in terms of the admissible and safe sets of the original graph. In the following, define $\EE_{V, \cbr{\by_{C^{*}} \neq  \bzero_{C^{*}}}}= \EE_{V} \setminus \cbr{\by_{C^{*}}= \bzero_{C^{*}}}$.
\begin{lemma}
\label{lemma:safe_admissible_sets}
We have
    \begin{align}
        \mathcal{A}(\cG) \cap \EE_{V, \cbr{\by_{C^{*}} \neq  \bzero_{C^{*}}}}
        &= \cbr{\by \in \EE_{V, \cbr{\by_{C^{*}} \neq  \bzero_{C^{*}}}}: \ \by_{\his(\Tilde{C})} \in \mathcal{A}(\cG_{\his(\Tilde{C})}), \ \by_{\Tilde{C}} \in \mathcal{A}_{\Tilde{C}}}, \label{equa:admissible}\\
        \mathcal{S}(\cG, \lambda) \cap \EE_{V, \cbr{\by_{C^{*}} \neq  \bzero_{C^{*}}}}
        &= \cbr{\by \in \EE_{V, \cbr{\by_{C^{*}} \neq  \bzero_{C^{*}}}}: \ \by_{\his(\Tilde{C})} \in \mathcal{S}(\cG_{\his(\Tilde{C})}, \lambda), \ \by_{\sep(\Tilde{C})} \in \mathcal{S}_{\Tilde{C}}} \label{equa:safe}.
    \end{align}
\end{lemma}
Recall that Lemma~\ref{lemma:subgraph} shows that $\cG_{\hisT}$ is decomposable. Let $\mathcal{D}_{m-1}$ denote the set of its separators.
\begin{proof}
Equality~\eqref{equa:safe} is straightforward. Let us show Equality~\eqref{equa:admissible}.

        Let $\by$ be in the left-hand side set of \eqref{equa:admissible}. Separation in Lemma~\ref{lemma:separation} and $\by_{C^{*}} \neq \bzero_{C^{*}}$ show that $\by_{\Tilde{C}} \in \mathcal{A}_{\Tilde{C}}$. Next, let $a, b \in \hisT$ and let $D \in \mathcal{D}_{m-1}$ separate $a$ and $b$ in $\cG_{\hisT}$.

         \textbf{Separation in $\cG_{\hisT}$ implies separation in $\cG$.} Suppose $D$ does not separate $a$ and $b$ in $\cG$. There exists then a path $\tau=(n_1=a,\ldots, n_l=b)$ that does not intersect $D$, and a node $n_k \in \resT$ from $\tau$. By Lemma~\ref{lemma:separation}, $\tau$ intersects $\sepT$ in at least two nodes. Let $n_i$ and $n_j$ be the first and last nodes, respectively, where $\tau$ intersects $\sepT$. The set $\sepT$ is complete and we consider the sub-path $\eta_{\setminus \sepT}= (n_1=a,\ldots, n_{i},n_{j},\ldots,n_l=b) $. Therefore, $\eta_{\setminus \sepT}$ is a path in $\cG_{\hisT}$ that does not intersect $D$, leading to a contradiction. Therefore, we deduce that $D$ separates $a$ and $b$ in $\cG$, implying $ \by_D=\bzero_D \implies (y_a=0 \text{ or } y_b=0)$. It follows that $\by_{\hisT} \in \mathcal{A} (\cG_{\his (\Tilde{C})})$.

    Conversely, let now $\by$ be in the right-hand side set of \eqref{equa:admissible}. Let $a, b \in V$ and let $S \in \mathcal{D}$ separate $a$ and $b$ in $\cG$. We need to show that $\by_S = \bzero_S$ implies $y_a = 0$ or $y_b = 0$.
\begin{enumerate}
    \item \textbf{Case 1.} Let $a, b \in \hisT$. On the one hand, we know that $\mathcal{D}_{m-1}$ consists of all separators of $\cG _{\hisT}$. On the other hand, $S \subset \hisT$ separates $a$ and $b$ in $\cG_{\hisT}$. Lemma~\ref{lemma:excelsior} implies that there exists $D \in \mathcal{D}_{m-1}$ such that $D \subset S$ and $D$ separates $a$ and $b$ in $\mathcal{G}_{\hisT}$.  Therefore, $\by_{\hisT} \in \mathcal{A} (\cG_{\his (\Tilde{C})})$ yields that $\by_{S}=\bzero_{S} \implies \by_D=\bzero_{D} \implies (y_a=0 \text{ or } y_b=0)$.
    \item \textbf{Case 2.} Otherwise, one of $a$ and $b$ lies in $\resT$, say $b$ by symmetry. Since $a$ and $b$ are separated, they are not adjacent, and since $\Tilde{C}$ is complete, $a \notin \Tilde{C}$. Hence $a \in \hisT \setminus \Tilde{C}$.
    \begin{enumerate}
        \item \textbf{Case 2.1.} If $\sepT \subset S$, then $\by_{S}= \bzero_S \implies \by_{\sepT}=\bzero_{\sepT} \implies y_{b}=0$.
        \item \textbf{Case 2.2.} If $\sepT \setminus S \neq \emptyset$, then $S$ separates $\sepT \setminus S$ and $\{a\}$; otherwise, there exists a path $\tau=(n_1=a,\ldots, n_l=e)$ for some $e \in \sepT \setminus S$ that does not intersect $S$. Let $(e,b)$ be the edge in $\Tilde{C}$ (the latter is complete by definition), then $\tau_{+}=(n_1=a,\ldots,n_{l}=e,n_{l+1}=b)$ does not intersect $S$, a contradiction. For every $e \in \sepT \setminus S$, Case~1 applied to the pair $a, e \in \hisT$ therefore shows that $\by_S = \bzero_S$ implies $y_a = 0$ or $y_e = 0$. Suppose now that $\by_S = \bzero_S$ and $y_a \neq 0$. Then $y_e = 0$ for all $e \in \sepT \setminus S$, and also for all $e \in \sepT \cap S$, so that $\by_{\sepT} = \bzero_{\sepT}$, and $y_b = 0$ since $\by_{\Tilde{C}} \in \mathcal{A}_{\Tilde{C}}$. \qedhere
    \end{enumerate}
\end{enumerate}
\end{proof}

We are now ready to prove
the marginalization constraint \ref{item:marginalization} for the clique $C^{*}$. Suppose first that $m>2$. Let $\by_{C^{*}} \neq \bzero_{C^{*}}$. Lemma~\ref{lemma:safe_admissible_sets} shows that
\begin{align}
        &I=\int_{[0,\infty)^{\lvert V \setminus C^{*} \rvert }} \lambda_V(\by) \, \diff \mu_{V \setminus C^{*}} (\by_{V \setminus C^{*}})
        =\int_{[0,\infty)^{\lvert V_{m-1} \setminus C^{*} \rvert}} \frac{\prod_{C \in \mathcal{C}_{m-1}} \bar{\lambda}_{C} \rbr{\by_C}}{\prod_{D \in \mathcal{D}_{m-1}} \bar{\lambda}_{D} \rbr{\by_D}}\times \nonumber\\
        &\indicator \cbr{\by_{V_{m-1}} \in \mathcal{A} \rbr{\cG_{V_{m-1}}} \cap \mathcal{S}(\cG_{V_{m-1}}, \lambda)} \times \indicator\cbr{\by_{\sep(\Tilde{C})} \in \mathcal{S}_{\Tilde{C}}} \times  \frac{1}{ \bar{\lambda}_{\sep(\Tilde{C})} (\by_{\sep(\Tilde{C})}) } \times \nonumber\\
        &\underbrace{\int_{[0,\infty)^{\lvert \res(\Tilde{C}) \rvert}}
        \bar{\lambda}_{\Tilde{C}} \rbr{\by_{\Tilde{C}}}
        \indicator\cbr{\by_{\Tilde{C}} \in \mathcal{A}_{\Tilde{C}}}
         \, \diff \mu_{\res(\Tilde{C})} (\by_{\res(\Tilde{C})})}_{I(\res(\Tilde{C}))}\,
         \diff \mu_{V_{m-1} \setminus C^{*}} (\by_{V_{m-1} \setminus C^{*}}). \label{equa:I(RTC)}
    \end{align}
Here and below, we use the convention $0 \cdot (1/0) = 0$: a factor $1/\bar{\lambda}_D(\by_D)$ with $\bar{\lambda}_D(\by_D) = 0$ only occurs together with a vanishing indicator. Let $\by_{V_{m-1} \setminus C^{*}}\in  [0,\infty)^{ \lvert V_{m-1} \setminus C^{*}  \rvert}$. First, the clique-to-separator constraints in \eqref{equa:clique_to_separator} show that $I(\res(\Tilde{C}))= \bar{\lambda}_{\sep(\Tilde{C})}(\by_{\sep(\Tilde{C})})$; note that $I(\resT)= \bar{\lambda}_{\sepT}(\by_{\sepT})=1$ for the case where  $\by_{\sepT}=\bzero_{\sepT}$. Next, if $\by_{\sep(\Tilde{C})} \in \mathcal{S}_{\Tilde{C}}$, then $\indicator\cbr{\by_{\sep(\Tilde{C})} \in \mathcal{S}_{\Tilde{C}}}=1$. Otherwise, $\by_{\sepT} \neq \bzero_{\sepT}$ and $\lambda_{\sepT}(\by_{\sepT}) = 0$, and there exists a clique $C \in \mathcal{C}_{m-1}$ such that $\sep(\Tilde{C}) \subset C$, so that $\bar{\lambda}_C(\by_C)=0$ by~\eqref{equa:sep_zero_clique_zero}. It follows that
\begin{multline}
    I =\int_{[0,\infty)^{\lvert V_{m-1} \setminus C^{*} \rvert}} \frac{\prod_{C \in \mathcal{C}_{m-1}} \bar{\lambda}_{C} \rbr{\by_C}}{\prod_{D \in \mathcal{D}_{m-1}} \bar{\lambda}_{D} \rbr{\by_D}}\\\times
        \indicator \cbr{\by_{V_{m-1}} \in \mathcal{A} \rbr{\cG_{V_{m-1}}} \cap \mathcal{S}(\cG_{V_{m-1}}, \lambda)}
         \diff \mu_{V_{m-1} \setminus C^{*}} (\by_{V_{m-1} \setminus C^{*}}). \label{equa:int3}
\end{multline}
The integrand in~\eqref{equa:int3} factorizes with respect to the cliques, separators, admissible and safe set of the graph $\cG_{V_{m-1}}$. By induction, we repeat the same reasoning $m-1$ times, where each time we obtain a decomposable connected graph (Lemma~\ref{lemma:subgraph}) and choose an exterior clique different from $C^{*}$. We finally obtain $I=\lambda_{C^{*}}(\by_{C^{*}})$.

In the case where $m=2$, the proof is similar but simpler. There are only two cliques, $C^*$ and $\Tilde{C}$, and one separator, $\sep(\Tilde{C}) = C^* \cap \Tilde{C}$. Since $C^*$ is complete, we have $\mathcal{Z}(\cG_{C^*}) = \emptyset$, so
\begin{align*}
    I
    &= \int_{[0,\infty)^{|V\setminus C^*|}} \lambda_V(\by) \diff \mu_{V \setminus C^{*}} (\by_{V \setminus C^{*}}) \\
    &=     \indicator \cbr{\by_{C^*} \in \mathcal{S}(\cG_{C^*}, \lambda)} \times
    \indicator \cbr{\by_{\sep(\Tilde{C})} \in \mathcal{S}_{\Tilde{C}}}\times
     \frac{ \bar{\lambda}_{C^*}(\by_{C^*})}{\bar{\lambda}_{\sep(\Tilde{C})}(\by_{\sep(\Tilde{C})})} \times \\
    &\underbrace{ \int_{[0,\infty)^{|\Tilde{C} \setminus C^*|}}
    \bar{\lambda}_{\Tilde{C}}(\by_{\Tilde{C}})
    \indicator \cbr{\by_{\Tilde{C}} \in \mathcal{A}_{\Tilde{C}}}
    \diff \mu_{\Tilde{C} \setminus C^{*}} (\by_{\Tilde{C} \setminus C^{*}})}_{I(\res(\Tilde{C}))}.
\end{align*}
The indicator $\indicator \cbr{\by_{C^*} \in \mathcal{S}(\cG_{C^*}, \lambda)}$ is equal to $1$ since $ \mathcal{S}(\cG_{C^*}, \lambda) = \EE_{C^{*}}$. Next, if $\by_{\sep(\Tilde{C})} \notin \mathcal{S}_{\Tilde{C}}$, then $\by_{\sep(\Tilde{C})} \neq \bzero_{\sep(\Tilde{C})}$ and $\lambda_{\sep(\Tilde{C})}(\by_{\sep(\Tilde{C})}) = 0$. By~\eqref{equa:sep_zero_clique_zero} with $C = C^{*}$ and $D = \sep(\Tilde{C})$, we get $\lambda_{C^{*}}(\by_{C^{*}})=0$. It follows that the indicator $\indicator \cbr{\by_{\sep(\Tilde{C})} \in \mathcal{S}_{\Tilde{C}}}$ does not matter. Finally, similarly to above, the clique-to-separator constraint from $\Tilde{C}$ to $\sepT$ yields that $I(\resT)$ is equal to $\bar{\lambda}_{\sep(\Tilde{C})}(\by_{\sep(\Tilde{C})})$ where we note that $I(\resT)= \bar{\lambda}_{\sepT}(\by_{\sepT})=1$ for the case where  $\by_{\sepT}=\bzero_{\sepT}$.

\subsection{Extreme directions}
\label{sec:extreme_directions}
In the following, let $\mathcal{J}_{\adm}$ be the collection of non-empty sets $J \subset V$ satisfying (1) and (2) from Theorem~\ref{th:main}. Recall that $\Lambda_V$ is the exponent measure associated with $\lambda_V$ and $\mathcal{J}(\Lambda_V)$ is the set of extreme directions of $\Lambda_V$. In this section, we suppose that $\lambda_V$ satisfies \ref{item:factorization} and \ref{item:marginalization}. For a non-empty set $J \subset V$, recall that $\mathcal{C}_J$ and $\mathcal{D}_J$ denote the cliques and separators, respectively, intersecting $J$.
\begin{lemma}
\label{neces_cond_ext_dir}
    If $J \in \mathcal{J}(\Lambda_V)$, then $J \cap I  \in \mathcal{J}(\Lambda_I)$ for every $I \in \mathcal{C}_J \cup \mathcal{D}_J$.
\end{lemma}
\begin{proof}[Proof of Lemma~\ref{neces_cond_ext_dir}]
    Suppose there exists $I \in \mathcal{C}_J \cup \mathcal{D}_J$  such that $I \cap J \notin \mathcal{J}(\Lambda_I)$. If $\by \in \mathbb{A}_{V,J}$, then $\by_I \in \mathbb{A}_{I, I \cap J}$. It follows that
   \begin{align}
        \Lambda_V\rbr{\mathbb{A}_{V,J}}
        &=\int_{\EE_V} \lambda_V(\by) \indicator \cbr{\by \in \mathbb{A}_{V,J}} \,
        \diff \mu_{V}(\by)\nonumber
        \nonumber  \\
        &\leq \int_{\EE_I} \indicator \cbr{\by_I \in \mathbb{A}_{I, I \cap J}} \cdot \rbr{\int_{\EE_{V \setminus I}} \lambda_V \rbr{\by} \,  \diff \mu_{V \setminus I} (\by_{V \setminus I})} \,   \diff \mu_{I} (\by_{ I})\nonumber \\
        &=\int_{\EE_I} \indicator \cbr{\by_I \in \mathbb{A}_{I,I \cap J}} \lambda_I(\by_I) \,\diff \mu_{I} (\by_I) \label{equa:lambdaC},
    \end{align}
by~\ref{item:marginalization} if $I$ is a clique and by~\eqref{equa:whole_to_separator} if $I$ is a separator.
Since $I \cap J \notin \mathcal{J}(\Lambda_I)$, the integrand in \eqref{equa:lambdaC} is equal to zero for $\mu_I$-almost all $\by_I \in \EE_I$. This contradicts $J \in \mathcal{J}(\Lambda_V)$.
\end{proof}

\begin{lemma}
\label{lemma:necessarycondition}
We have $\mathcal{J}(\Lambda_V) \subset \mathcal{J}_{\adm}$.
\end{lemma}

\begin{proof}[Proof of Lemma~\ref{lemma:necessarycondition}]
Let $J \in \mathcal{J}(\Lambda_V)$. We verify conditions (1) and (2) in Theorem~\ref{th:main}, and thus $J \in \mathcal{J}_{\adm}$ by definition.

(1) Suppose that $\cG_J$ is disconnected and let $\by \in \mathbb{A}_{V,J}$, so that $y_j > 0$ if and only if $j \in J$. Since $\cG_J$ is disconnected, there exist $a, b \in J$ that are not connected by any path in $\cG_J$. If $a$ and $b$ belong to different connected components of $\cG$, then $\by \in \mathcal{Z}(\cG)$ since $D= \emptyset$ separates $a$ and $b$. Otherwise, $a, b \in V_i$ for some $i \leq p$. Every path from $a$ to $b$ in $\cG$ lies in $V_i$ and contains a node outside $J$, since otherwise it would be a path in $\cG_J$; hence $V_i \setminus J$ separates $a$ and $b$ in $\cG_{V_i}$. Since $\cG_{V_i}$ is connected and decomposable, Lemma~\ref{lemma:excelsior} yields a separator $D \in \mathcal{D}$ with $D \subset V_i \setminus J$ that separates $a$ and $b$. Since $D \cap J = \emptyset$, we have $\by_D = \bzero_D$, while $y_a > 0$ and $y_b > 0$, so that $\by \in \mathcal{Z}(\cG)$ by definition. In both cases, $\lambda_V(\by) = 0$ by construction of $\lambda_V$. Since this holds for every $\by \in \mathbb{A}_{V,J}$, we get $\Lambda_{V}(\mathbb{A}_{V,J}) = 0$, which contradicts $J \in \mathcal{J}(\Lambda_V)$.

(2) Lemma~\ref{neces_cond_ext_dir} shows (2) of Theorem~\ref{th:main}.
\end{proof}

\begin{lemma}
\label{lemma:sufficient_conditions}
    We have $\mathcal{J}_{\adm} \subset \mathcal{J}(\Lambda_V)$.
\end{lemma}
\begin{proof}
 Recall the partition $V =V_1 \cupdot \cdots \cupdot V_p$ inducing the connected components of $\cG$. Let $J \in \mathcal{J}_{ \adm}$. Since $\cG_J$ is connected, then there exists $i(J)\leq p$ such that $J \subset V_J:= V_{i(J)}$. Thus,
  \begin{align}
         \Lambda_{V}(\mathbb{A}_{V,J})
         &= \int_{ \by \in  \mathbb{A}_{V,J}}
         \lambda_V(\by) \, \diff \mu_V(\by)\nonumber\\
         &=\int_{ \by \in \mathbb{A}_{V,J}} \frac{\prod_{C \in \mathcal{C}_{J}}  \lambda_C (\by_{C \cap J}, \bzero_{C \setminus J}) }{\prod_{D \in \mathcal{D}_{J}}  \lambda_D (\by_{D \cap J} , \bzero_{D \setminus J}) }
         \indicator\cbr{ \by_{V_{J}} \in \mathcal{S}(\cG_{V_{J}  }, \lambda) \setminus \mathcal{Z}(\cG_{V_{J}  })  } \, \diff \mu_{V}(\by_{V}).
         \label{equa:density_on_each_face0}
     \end{align}
 Let $\by \in \mathbb{A}_{V,J}$. First, since $\cG_J$ is connected, then $\by \notin \mathcal{Z}(\cG_{V_{J}  })$. Next, suppose $\by \notin \mathcal{S}(\cG_{V_{J}  }, \lambda)$. It follows that there exists $D \in \mathcal{D}_J$ such that $\lambda_D(\by_D)=0$. Hence the clique-to-separator constraint in~\eqref{equa:clique_to_separator} and~\eqref{equa:positivity} show that there exists $C \in \mathcal{C}_J$ such that $C \cap J \notin \mathcal{J}(\Lambda_C)$ which contradicts $J$ being admissible. Finally, the integrand in~\eqref{equa:density_on_each_face0} is strictly positive and thus $J \in \mathcal{J}(\Lambda_V)$.
\end{proof}

\subsection{Validity}
\label{sec:lemmas_homogeneity}
The density $\lambda_V$ is a valid exponent measure density with respect to $\mu_V$ as soon as it satisfies the following two conditions:
\begin{itemize}
    \item normalized margins, meaning that
    \begin{equation}
    \label{equa:unit_FR}
        \int_{y_j >1} \lambda_V(\by)\,  \diff \mu_V(\by) = 1, \qquad j \in V;
    \end{equation}
    \item the measure $\Lambda_V$ associated with $\lambda_V$ with respect to $\mu_V$ is $(-1)$-homogeneous, meaning $\Lambda_V(rB)= r^{-1}\Lambda_V(B)$, for every $r > 0$ and $B \in \borel(\EE_V^{*})$.
\end{itemize}
In this section, we suppose that $\lambda_V$ satisfies \ref{item:factorization} and \ref{item:marginalization}.
\begin{lemma}
\label{lemma:homogeneity}
    The density $\lambda_V$  satisfies Equation~\eqref{equa:unit_FR}.
\end{lemma}

\begin{proof}
    Let $j \in V$ and let $C \in \mathcal{C}$ such that $j \in C$. Marginalization constraint \ref{item:marginalization} for the clique $C$ yields
\begin{align}
    \int_{y_j >1} \lambda_V(\by)\, \diff \mu_{V}(\by)
    &= \int_{\cbr{ \by_C \in \EE_C : \, y_j > 1 } }
    \int_{\by_{V \setminus C}\, \in \, \EE_{V \setminus C}} \lambda_V(\by )\,  \diff \mu_{V \setminus C} (\by_{V \setminus C})\,  \diff \mu_{C} (\by_C) \nonumber\\
    &=\int_{y_j >1} \lambda_{C}(\by_C) \,  \diff \mu_{C} (\by_C) .
    \label{equa:int}
\end{align}
   Finally, $\lambda_{C}$ is the exponent measure density of the random vector $\mathbf{M}$ (Definition~\ref{def:mixture3}) with respect to the measure $\mu_{C}$, and by construction $\mathbf{M}$ has unit Fréchet margins. It follows that \eqref{equa:int} is equal to $1$.
\end{proof}

\begin{lemma}
\label{lemma:EquivalenceHomogeneity}
    If the density $h_{J}$ in~\eqref{equa:sub_density} (Proposition~\ref{propo:density_subface} in Appendix~\ref{app:density_subface}) is $-\rbr{\lvert J \rvert +1}$-homogeneous for every $J \in \mathcal{J}(\Lambda_V)$, then $\Lambda_V$ is $(-1)$-homogeneous.
\end{lemma}
\begin{proof}
Let $r>0$ and $B \in \borel \rbr{\EE_{V}^{*}}$. The change of variable $\bo{v}= \bo{y}/r$ on the appropriate dimensions, and the $-(\lvert J \rvert+1)$-homogeneity of $h_{J}$ for each $J \in \mathcal{J}(\Lambda_V)$ yield that
    \begin{align*}
        &\Lambda_V \rbr{rB}
        = \sum_{J  \in \mathcal{J}(\Lambda_V)} \Lambda_V (rB \cap  \mathbb{A}_{V,J})
        =  \sum_{J \in \mathcal{J}(\Lambda_V)} \Lambda_{V,J} (\pi_J (rB \cap  \mathbb{A}_{V,J})   )\\
        &=\sum_{J \in \mathcal{J}(\Lambda_V)} \int_{\by \in r \pi_J(B \cap  \mathbb{A}_{V,J})} h_{J} \rbr{\by} \,   \diff \bo{y}
        =\sum_{J \in \mathcal{J}(\Lambda_V)} \int_{\bo{v} \in \pi_J(B\cap  \mathbb{A}_{V,J})} h_{J} \rbr{r\bo{v}} r^{\lvert J \rvert}  \,   \diff \bo{v}\\
        &=r^{-1} \sum_{J \in \mathcal{J}(\Lambda_V)} \int_{\bo{v} \in \pi_J(B\cap  \mathbb{A}_{V,J})} h_{J} \rbr{\bo{v}}
         \,   \diff \bo{v}
        =r^{-1}\Lambda_V \rbr{B}.
        &\qedhere
        \end{align*}
\end{proof}

\begin{lemma}
\label{Homogeneity_On_Sub_Faces}
    The density $h_J$ in~\eqref{equa:sub_density} is $-\rbr{\lvert J \rvert +1}$-homogeneous for every $J \in \mathcal{J}(\Lambda_V)$.
\end{lemma}
\begin{proof}
  Let $J \in \mathcal{J}(\Lambda_V)$ and $I \in \mathcal{C}_J \cup \mathcal{D}_J$. On the one hand, Lemma~\ref{neces_cond_ext_dir} shows that $I \cap J$ is an extreme direction of $\Lambda_I$. On the other hand, $\lambda_I$ is a mixture exponent measure density and has the form~\eqref{equa:mix_HR_density}. It follows that $ \lambda_{  I \cap J } : \EE_{I \cap J } \to \reals^{+} , \ \bz
  \mapsto \lambda_{I} \rbr{\bz, \bzero_{I \setminus J}}$ is homogeneous of order $-\rbr{\lvert I \cap J \rvert +1}$. We get, $\lambda_{I}(r\by_{I \cap J},\bzero_{I \setminus J} )
    = r^{- \rbr{\lvert I \cap J \rvert +1} } \lambda_{I}(\by_{I \cap J},\bzero_{I \setminus J} )$, for every $\by \in \mathbb{A}_{I, I \cap J}$. By~\eqref{equa:sub_density}, it follows that
\begin{equation*}
    h_J(r\by_J)
    = \frac{\prod_{C \in \mathcal{C}_J } r^{-\rbr{\lvert C \cap J \rvert +1 }} }{\prod_{D \in \mathcal{D}_J } r^{-\rbr{\lvert D \cap J \rvert +1 }} }  h_J(\by_J)
    = r^{-e} \, h_J(\by_J), \qquad r > 0,
\end{equation*}
with $e = \sum_{C \in \mathcal{C}_J} \lvert C \cap J \rvert - \sum_{D \in \mathcal{D}_J} \lvert D \cap J \rvert + \lvert \mathcal{C}_J \rvert - \lvert \mathcal{D}_J \rvert$. By Lemma~\ref{lemma:necessarycondition}, the graph $\cG_J$ is connected. Lemma~\ref{lemma:cardinalJ} then shows that the two sums together equal $\lvert J \rvert$. Moreover, by Lemma~\ref{lemma:adj_cliques} and~\eqref{equa:DJ}, the node-cliques in $\mathcal{C}_J$ induce a subtree of the junction tree $\mathcal{T}$, and the separators in $\mathcal{D}_J$ correspond to its edges, so that $\lvert \mathcal{D}_J \rvert = \lvert \mathcal{C}_J \rvert - 1$. Hence $e = \lvert J \rvert + 1$.
\end{proof}

By Lemmas~\ref{lemma:homogeneity}, \ref{lemma:EquivalenceHomogeneity} and~\ref{Homogeneity_On_Sub_Faces}, $\lambda_V$ satisfies both conditions above, so that it is a valid exponent measure density. This completes the proof of Theorem~\ref{th:main}.

\section{Density of the exponent measure on a sub-face}
\label{app:density_subface}

The sub-faces $\mathbb{A}_{V,J}$, $\emptyset \neq J \subset V$, in~\eqref{eq:AVJ_intro} partition $\EE_V^{*}$, and by the definition of the set $\mathcal{J}(\Lambda_V)$ of extreme directions, $\Lambda_V(\mathbb{A}_{V,J}) = 0$ for $J \notin \mathcal{J}(\Lambda_V)$. The exponent measure $\Lambda_V$ is thus concentrated on the disjoint union of the sub-faces $\mathbb{A}_{V,J}$, $J \in \mathcal{J}(\Lambda_V)$. For every $J \in \mathcal{J}(\Lambda_V)$, let $\Lambda_{V, J}$ be the measure $\Lambda_V$ projected into $\mathbb{A}_{V , J}$, that is,
\begin{equation}
\label{equa:proj_exp}
    \Lambda_{V , J}(B) = \Lambda_V \rbr{\pi_{V,J}^{-1} (B ) \cap \mathbb{A}_{V,J} },
    \qquad B \in \borel(\EE_J),
\end{equation}
where $\borel(\EE_J)$ denotes the Borel sets of $\EE_J$ and, for non-empty sets $J \subset I \subset V$, $\pi_{I , J} : \EE_{I} \to \EE_J$ is the projection $\bx \mapsto \bx_{J}$; we write $\pi_J$ in place of $\pi_{I,J}$ when $I$ is clear from context.

\begin{proposition}
\label{propo:density_subface}
    For every $J \in \mathcal{J}(\Lambda_V)$, the measure $\Lambda_{V,J}$ defined in~\eqref{equa:proj_exp} admits a density $h_J$ with respect to the $\lvert J \rvert$-dimensional Lebesgue measure given by
    \begin{equation}
        \label{equa:sub_density}
        h_{J}(\by)=
         \frac{\prod_{C \in \cC_J} \lambda_C\big(\by_{C \cap J},    \bzero_{C \setminus J}\big)}
        {\prod_{D \in \cD_J} \lambda_D\big(\by_{D \cap J}, \bzero_{D \setminus J}\big)} ,
        \qquad
        \by \in \EE_J,
    \end{equation}
    where $\mathcal{C}_J$ denotes the set of cliques in $\mathcal{C}$ and $\mathcal{D}_J$ the multiset of separators in $\mathcal{D}^{*}$ intersecting $J$.
\end{proposition}

Proposition~\ref{propo:density_subface} is used in the proof of Theorem~\ref{th:main}, through Lemma~\ref{lemma:EquivalenceHomogeneity} in Appendix~\ref{app:proof_main_theorem}. Its proof relies only on properties~\ref{item:factorization} and~\ref{item:marginalization} and on Lemmas~\ref{neces_cond_ext_dir} and~\ref{lemma:necessarycondition}, not on Theorem~\ref{th:main} itself.

\begin{proof}[Proof of Proposition~\ref{propo:density_subface}.]
     Recall the partition $V =V_1 \cupdot \cdots \cupdot V_p$ inducing the connected components of $\cG$. Let $J  \in \mathcal{J}(\Lambda_V)$ and consider $B \in \borel(\EE_J)$. Lemma~\ref{lemma:necessarycondition} shows that there exists $i(J) \leq p$ such that $J \subset V_J:= V_{i(J)}$. Hence, we obtain $\cbr{j \in  V :\, y_j >0} \subset V_{J}$ for every $\by \in \mathbb{A}_{V, J}$. We get
       \begin{align}
         \Lambda_{V,J}(B)
         &= \int_{ \by \in \pi_{J}^{-1}(B ) \cap \mathbb{A}_{V,J}}
         \lambda_V(\by) \, \diff \mu_V(\by)\nonumber\\
         &=\int_{ \by \in \pi_{J}^{-1}(B ) \cap \mathbb{A}_{V,J}} \frac{\prod_{C \in \mathcal{C}_{J}}  \bar{\lambda}_C (\by_C) }{\prod_{D \in \mathcal{D}_{J}}  \bar{\lambda}_D (\by_D) }
         \indicator\cbr{ \by_{V_{J}} \in \mathcal{S}(\cG_{V_{J}  }, \lambda) \setminus \mathcal{Z}(\cG_{V_{J}  })  } \, \diff \mu_{V}(\by_{V}).
         \label{equa:density_on_each_face1}
     \end{align}
     Let $\by \in \mathbb{A}_{V , J }$ and $D \in \mathcal{D}_{J}$ such that $\by_D \neq \bzero_D$. On the one hand, $\by \in \mathbb{A}_{V,J}$ yields that $\by_D \in \mathbb{A}_{D , J \cap D}$. On the other hand, Lemma~\ref{neces_cond_ext_dir} shows that $D \cap J \in \mathcal{J}(\Lambda_D)$. \eqref{equa:positivity} shows that $\lambda_D(\by_D)>0$. Hence $\by_{V_J} \in \mathcal{S}(\cG_{V_{J}  }, \lambda) $. Next, note that $\by \in \mathbb{A}_{V, J}$ and that $\cG_J$ is connected by Lemma~\ref{lemma:necessarycondition}. It follows that $\by \notin \mathcal{Z}(\cG_{V_{J}  })$. Hence, the indicator function on the integrand in \eqref{equa:density_on_each_face1} can be removed.

     Finally, $\pi_J^{-1}(B) \cap \mathbb{A}_{V,J} = \cbr{\by \in \EE_V : \by_J \in B \cap (0,\infty)^{J}, \ \by_{V \setminus J} = \bzero_{V \setminus J}}$, and on this set, the measure $\mu_V$ in~\eqref{equa:muI} is the product of the Lebesgue measure on $(0,\infty)^{J}$ and the unit point mass at $\bzero_{V \setminus J}$. Moreover, for $\by$ in this set, $\by_C = (\by_{C \cap J}, \bzero_{C \setminus J})$ with $\by_{C \cap J} \neq \bzero_{C \cap J}$ for $C \in \mathcal{C}_J$, and similarly for $D \in \mathcal{D}_J$, so that $\bar{\lambda}_C$ and $\bar{\lambda}_D$ reduce to $\lambda_C$ and $\lambda_D$. Since $B \setminus (0,\infty)^{J}$ is a Lebesgue null set, \eqref{equa:density_on_each_face1} yields
    \begin{equation}
    \label{equa:integral_on_product_sets1}
        \Lambda_{V,J}(B)
        = \int_{B} \frac{\prod_{C \in \mathcal{C}_J} \lambda_{C}(\by_{C \cap J},\bzero_{C \setminus J} )}{\prod_{D \in \mathcal{D}_J} \lambda_{D}(\by_{D \cap J},\bzero_{D \setminus J} )} \,\diff \by_{J}
        = \int_B h_J(\by_J) \, \diff \by_J
    \end{equation}
    for every $B \in \borel(\EE_J)$.
\end{proof}

\section{Proofs of Section~\ref{sec:mix_HR_graph} }
\subsection{Proof of Proposition~\ref{propo:mixture_HR_graph} }
\label{sec:proof4.1}
For $I \in \mathcal{C} \cup \mathcal{D}$, the density $\lambda_I$ is, by construction, the mixture \HR~density on $I$ determined by $M_{I,\cdot}$ and $\Gamma_I$ only. For $D \subset C$ with $C \in \mathcal{C}$ and $D \in \mathcal{D}$, the marginal $\lambda_{C \to D}$ in~\eqref{equa:marginal_density} of $\lambda_C$ is again a mixture \HR~density, with the non-zero columns of $M_{D,\cdot}$ and \HR~factors $\Gamma_{J^D_k}$, since the margin of a \HR~density with variogram matrix $\Gamma_{J^C_k}$ on $J^C_k \cap D = J^D_k$ is the \HR~density with variogram matrix $\Gamma_{J^D_k}$. Hence $\lambda_{C \to D} = \lambda_D$, which is~\eqref{equa:clique_to_separator}. Condition~\eqref{equa:positivity} holds by construction, since each $\lambda_I$ is a mixture of \HR~densities, each positive on the face of its signature. Theorem~\ref{th:main} then shows that $\lambda_V$ defines an extremal graphical model $(\bY, \cG)$ and gives its extreme directions $\mathcal{J}(\Lambda_V)$ in terms of those of the cliques. Finally, for each $C \in \mathcal{C}$, the extreme directions of $\Lambda_C$ are exactly the signatures $J^C_k$ of the non-zero columns of $M^C$ \citep[Proposition~4.5]{mourahib2024multivariate}, which yields the description of $\mathcal{J}(\Lambda_V)$ in Proposition~\ref{propo:mixture_HR_graph}.

\subsection{Proof of Theorem~\ref{Th:mixture_HR_graph}}
\label{sec:proof:mix_HR_graph2}
Let us first recall and fix some notation. For $I \in \mathcal{C} \cup \mathcal{D}$ and a non-empty set $L \subset I$, recall $w^I_L = \sum_{k=1}^{r_M} w_k \, \indicator\cbr{J^I_k = L}$, the total weight of the columns of $M^I$ with signature $L$. For $L \subset V$, let $\bar{c}_{L} = \prod_{j \in L} c_j$. For two vectors $\bo{a} , \bo{b} \in [0, \infty)^L$, write $\bo{a} \odot \bo{b} = (a_j b_j)_{j \in L}$.

Let $J \in \mathcal{J}(\Lambda_V)$. We first order the cliques in $\mathcal{C}_J=\{C\in\mathcal{C}:\,C\cap J\neq\emptyset\}$ so that each clique meets the union of the previous ones in a single separator; this allows us to compute $\lambda_V$ on $\mathbb{A}_{V,J}$ by adding one clique at a time. Let $\mathcal{T}$ be a junction tree of $\cG$, and recall $\mathcal{D}_J=\{D\in\mathcal{D}: \,D\cap J\neq\emptyset\}$. Since $J$ is an extreme direction, $\cG_J$ is connected, and Lemma~\ref{lemma:adj_cliques} shows that $\mathcal{T}_{\mathcal{C}_J}$ is connected and that $C' \cap C'' \cap J \neq \emptyset$ for every edge $(C', C'')$ of $\mathcal{T}_{\mathcal{C}_J}$. A depth-first traversal of $\mathcal{T}_{\mathcal{C}_J}$ from some root gives an ordering $\mathcal{C}_J = \cbr{C_1, \ldots, C_q}$ in which each $C_i$, $i \geq 2$, is adjacent to a clique $C_{p(i)}$ with $p(i) < i$; set $D_i = C_i \cap C_{p(i)}$, so that $\mathcal{D}_J = \cbr{D_2, \ldots, D_q}$ by~\eqref{equa:DJ} and $D_i \cap J \neq \emptyset$. Lemma~\ref{lemma:depth_traverssal} shows that this ordering satisfies~\eqref{rip}. Let $S_i = \bigcup_{l=1}^{i} (C_l \cap J)$, so that $S_{i} \cap (C_{i+1} \cap J) = D_{i+1} \cap J$ by~\eqref{rip} and $S_q = J$, since every $j \in J$ belongs to some clique, which then lies in $\mathcal{C}_J$. The sets $C_i \cap J$ are complete in $\cG_J$, every edge of $\cG_J$ lies in one of them (an edge $\cbr{s,t} \subset J$ lies in some clique $C$, which meets $J$), and they satisfy the running intersection property. Hence \citet[Lemma~2.11]{lauritzen1996graphical}, applied to $\cG_J$, shows that $D_{i+1} \cap J$ separates $S_{i} \setminus D_{i+1}$ and $(C_{i+1} \cap J) \setminus D_{i+1}$ in $\cG_J$, $i = 1, \ldots, q-1$.

Let $\by \in \mathbb{A}_{V,J}$ and $I \in \mathcal{C}_J \cup \mathcal{D}_J$. Note that $\by_I \in \mathbb{A}_{I , I \cap J}$. We first compute $\lambda_I(\by_I)$. Let $\cbr{J_k^I:\, k =1 , \ldots , s}$ denote the signatures of the matrix $M_{I,\cdot }$ as in Definition~\ref{def:mixture3}. Since $m_{jk} = w_k /c_{j}$ for every $k \in \cbr{1 , \ldots , s}$ and $j \in J_k^{I}$ and the \HR~exponent measure density $\lambda_{\Gamma_{I \cap J}}$ is $-(\lvert I \cap J \rvert +1)$-homogeneous, we get
\begin{align}
    \lambda_I(\by_I)
    &= \sum_{k=1}^{r_M} \indicator\cbr{J_k^I = I \cap J} \, \lambda_{\Gamma_{I \cap J}}\rbr{\rbr{y_j/m_{jk}}_{j \in I \cap J}} \prod_{j \in I \cap J} \frac{1}{m_{jk}} \nonumber \\
    &= \sum_{k=1}^{r_M} \indicator\cbr{J_k^I = I \cap J} \, \lambda_{\Gamma_{I \cap J}}\rbr{\by_{I \cap J} \odot \bo{c}_{I \cap J} / w_k} \, \bar{c}_{I \cap J} \, w_k^{-\lvert I \cap J \rvert} \nonumber \\
    &= \sum_{k=1}^{r_M} \indicator\cbr{J_k^I = I \cap J} \, w_k^{\lvert I \cap J \rvert + 1} \, \lambda_{\Gamma_{I \cap J}}\rbr{\by_{I \cap J} \odot \bo{c}_{I \cap J}} \, \bar{c}_{I \cap J} \, w_k^{-\lvert I \cap J \rvert} \nonumber \\
    &= \lambda_{\Gamma_{I \cap J}}\rbr{\by_{I \cap J} \odot \bo{c}_{I \cap J}} \, \bar{c}_{I \cap J} \sum_{k=1}^{r_M} \indicator\cbr{J_k^I = I \cap J} \, w_k \nonumber \\
    &= w^I_{I \cap J} \, \bar{c}_{I \cap J} \, \lambda_{\Gamma_{I \cap J}}\rbr{\by_{I \cap J} \odot \bo{c}_{I \cap J}}. \label{equa:lambda_I_IcapJ}
\end{align}

We will compute the density $\lambda_V(\by)$ by induction. For $i = 1$,~\eqref{equa:lambda_I_IcapJ} and $S_1 = C_1 \cap J$ being complete show
\begin{equation*}
    \lambda_{C_1}(\by_{C_1}) = a_{1} \bar{c}_{S_1} \lambda_{\Gamma^{(S_1)}}\rbr{\by_{S_1} \odot \bo{c}_{S_1}}.
\end{equation*}
Now assume that, for some $1 \leq i < q$,
\begin{equation}
\label{equa:stepk-1}
    \frac{\prod_{l=1}^{i} \lambda_{C_l}(\by_{C_l})}{\prod_{l=2}^{i} \lambda_{D_l}(\by_{D_l})}
    = a_{i} \; \bar{c}_{S_i} \; \lambda_{\Gamma^{(S_i)}}\rbr{\by_{S_i} \odot \bo{c}_{S_i}},
    \qquad \text{with} \qquad
    a_{i} = \frac{\prod_{l=1}^{i} w^{C_l}_{C_l \cap J}}{\prod_{l=2}^{i} w^{D_l}_{D_l \cap J}},
\end{equation}
where $\Gamma^{(S_i)}$ is the completion of $\Gamma_{S_i}$ with respect to $\mathcal{G}_{S_i}$ and $S_i$ is connected. We show that~\eqref{equa:stepk-1} holds with $i$ replaced by $i+1$. Splitting off the factors of $C_{i+1}$ and $D_{i+1}$, then applying the induction hypothesis~\eqref{equa:stepk-1} and~\eqref{equa:lambda_I_IcapJ} with $I = C_{i+1}$ and $I = D_{i+1}$, and finally rearranging the factors, gives
\begin{align}
    \frac{\prod_{l=1}^{i+1} \lambda_{C_l}(\by_{C_l})}{\prod_{l=2}^{i+1} \lambda_{D_l}(\by_{D_l})}
    &= \frac{\prod_{l=1}^{i} \lambda_{C_l}(\by_{C_l})}{\prod_{l=2}^{i} \lambda_{D_l}(\by_{D_l})} \times \frac{\lambda_{C_{i+1}}(\by_{C_{i+1}})}{\lambda_{D_{i+1}}(\by_{D_{i+1}})} \nonumber \\
    &= a_{i} \, \bar{c}_{S_{i}} \, \lambda_{\Gamma^{(S_i)}}\rbr{\by_{S_{i}} \odot \bo{c}_{S_{i}}} \times \frac{\lambda_{\Gamma_{C_{i+1} \cap J}}\rbr{\by_{C_{i+1} \cap J} \odot \bo{c}_{C_{i+1} \cap J}} \, \bar{c}_{C_{i+1} \cap J} \, w^{C_{i+1}}_{C_{i+1} \cap J}}{\lambda_{\Gamma_{D_{i+1} \cap J}}\rbr{\by_{D_{i+1} \cap J} \odot \bo{c}_{D_{i+1} \cap J}} \, \bar{c}_{D_{i+1} \cap J} \, w^{D_{i+1}}_{D_{i+1} \cap J}} \nonumber \\
    &= \frac{a_{i} \, w^{C_{i+1}}_{C_{i+1} \cap J}}{w^{D_{i+1}}_{D_{i+1} \cap J}} \times \frac{\bar{c}_{S_{i}} \, \bar{c}_{C_{i+1} \cap J}}{\bar{c}_{D_{i+1} \cap J}} \times \frac{\lambda_{\Gamma^{(S_i)}}\rbr{\by_{S_{i}} \odot \bo{c}_{S_{i}}} \, \lambda_{\Gamma_{C_{i+1} \cap J}}\rbr{\by_{C_{i+1} \cap J} \odot \bo{c}_{C_{i+1} \cap J}}}{\lambda_{\Gamma_{D_{i+1} \cap J}}\rbr{\by_{D_{i+1} \cap J} \odot \bo{c}_{D_{i+1} \cap J}}}. \label{equa:induction_step}
\end{align}
The first factor equals $a_{i+1}$ by definition. Since $C_{i+1} \cap \bigcup_{l=1}^{i} C_l = D_{i+1}$ by the running intersection property, we have $S_i \cap (C_{i+1} \cap J) = D_{i+1} \cap J$ and $S_{i+1} = S_i \cup (C_{i+1} \cap J)$, so that the second factor equals $\bar{c}_{S_{i+1}}$. It remains to show that the last term in~\eqref{equa:induction_step} is $\lambda_{\Gamma^{(S_{i+1})}}\rbr{\by_{S_{i+1}} \odot \bo{c}_{S_{i+1}}}$. First, note that since $S_i$ is connected by the induction assumption and $C_{i+1} \cap J$ is connected and intersects $S_{i}$ in $D_{i+1} \neq \emptyset$, then $S_{i+1}$ is also connected and hence the completion $\Gamma^{(S_{i+1})}$ exists.

Write  $G_{i+1} = \Gamma^{(S_{i+1})}$ and, for $L \subset S_{i+1}$, let $(G_{i+1})_L$ denote the block of $G_{i+1}$ on $L$. Let $\tilde{\bY} = (\tilde{Y}_j)_{j \in S_{i+1}}$ be a \HR~multivariate Pareto vector with variogram matrix $G_{i+1}$. For $L \subset S_{i+1}$, the margin $\tilde{\bY}_L$ is a \HR~multivariate Pareto vector with variogram matrix $(G_{i+1})_L$ \citep[Example~7]{engelke2020graphical}. By definition of the completion, $\tilde{\bY}$ satisfies the pairwise Markov property with respect to $\cG_{S_{i+1}}$, and hence the global one \citep[Theorem~1]{engelke2020graphical}.

As shown at the beginning of the proof, $D_{i+1} \cap J$ separates $(C_{i+1} \cap J) \setminus D_{i+1}$ and $S_i \setminus D_{i+1}$ in $\cG_J$. Since every path in $\cG_{S_{i+1}}$ is a path in $\cG_J$, the same separation holds in $\cG_{S_{i+1}}$. The global Markov property of $\tilde{\bY}$ then gives $\tilde{\bY}_{S_i \setminus D_{i+1}} \indep_{\text{e}} \tilde{\bY}_{(C_{i+1} \cap J) \setminus D_{i+1}} \mid \tilde{\bY}_{D_{i+1} \cap J}$, so that \citep{engelke2020graphical}
\begin{equation*}
    \lambda_{G_{i+1}}(\bx)
    = \frac{\lambda_{(G_{i+1})_{S_i}}(\bx_{S_i}) \, \lambda_{(G_{i+1})_{C_{i+1} \cap J}}(\bx_{C_{i+1} \cap J})}{\lambda_{(G_{i+1})_{D_{i+1} \cap J}}(\bx_{D_{i+1} \cap J})},
    \qquad \bx \in (0,\infty)^{S_{i+1}}.
\end{equation*}

We now identify the three blocks. Since $C_{i+1} \cap J$ is complete in $\cG_J$, every pair of its nodes is an edge of $\cG_{S_{i+1}}$, on which $G_{i+1}$ agrees with $\Gamma$ by definition of the completion; hence $(G_{i+1})_{C_{i+1} \cap J} = \Gamma_{C_{i+1} \cap J}$ and, since $D_{i+1} \cap J \subset C_{i+1} \cap J$, also $(G_{i+1})_{D_{i+1} \cap J} = \Gamma_{D_{i+1} \cap J}$.

It remains to show that $(G_{i+1})_{S_i} = \Gamma^{(S_i)}$. Since every edge of $\cG_{S_i}$ is an edge of $\cG_{S_{i+1}}$, both matrices agree with $\Gamma$ on the edges of $\cG_{S_i}$. By uniqueness of the completion \citep[Proposition~4.6]{hentschel2024statistical}, it therefore suffices to show that the \HR~multivariate Pareto vector $\tilde{\bY}_{S_i}$, whose variogram matrix is $(G_{i+1})_{S_i}$, satisfies $\tilde{Y}_s \indep_{\text{e}} \tilde{Y}_t \mid \tilde{\bY}_{S_i \setminus \cbr{s,t}}$ for all $s, t \in S_i$ that are not adjacent in $\cG_{S_i}$. By the global Markov property of $\tilde{\bY}$ with respect to $\cG_{S_{i+1}}$, it suffices to show that $S_i \setminus \cbr{s,t}$ separates $s$ and $t$ in $\cG_{S_{i+1}}$.

Suppose not. Then there is a path $s = v_0, v_1, \ldots, v_m = t$ in $\cG_{S_{i+1}}$ whose interior vertices lie outside $S_i$, that is, in $S_{i+1} \setminus S_i = (C_{i+1} \cap J) \setminus D_{i+1}$, and $m \geq 2$ since $s$ and $t$ are not adjacent. Since $D_{i+1} \cap J$ separates $S_i \setminus D_{i+1}$ and $(C_{i+1} \cap J) \setminus D_{i+1}$, no node of $S_i \setminus D_{i+1}$ is adjacent to a node of $(C_{i+1} \cap J) \setminus D_{i+1}$. As $s$ is adjacent to $v_1$ and $t$ to $v_{m-1}$, it follows that $s, t \in D_{i+1} \cap J$. Since $D_{i+1} \cap J$ is complete, $s$ and $t$ are adjacent, a contradiction.

Hence $(G_{i+1})_{S_i} = \Gamma^{(S_{i})}$, and the factorization above with $\bx = \by_{S_{i+1}} \odot \bo{c}_{S_{i+1}}$ shows that the last term in~\eqref{equa:induction_step} equals $\lambda_{\Gamma^{(S_{i+1})}}\rbr{\by_{S_{i+1}} \odot \bo{c}_{S_{i+1}}}$. It follows that
\begin{equation*}
    \frac{\prod_{l=1}^{i+1} \lambda_{C_l}(\by_{C_l})}{\prod_{l=2}^{i+1} \lambda_{D_l}(\by_{D_l})}
    = a_{i+1} \, \bar{c}_{S_{i+1}} \, \lambda_{\Gamma^{(S_{i+1})}}\rbr{\by_{S_{i+1}} \odot \bo{c}_{S_{i+1}}},
\end{equation*}
which is~\eqref{equa:stepk-1} with $i$ replaced by $i+1$. Taking $i = q$ in~\eqref{equa:stepk-1} and using $S_q = J$, we obtain, for $\by \in \mathbb{A}_{V , J}$,
\begin{align}
    \lambda_V(\by)
    =\frac{\prod_{C \in \mathcal{C}_J}
    \lambda_{C}(\by_C)}
    {\prod_{D \in \mathcal{D}_J}
    \lambda_{D}(\by_D)}
    = a_J \; \bar{c}_J \; \lambda_{\Gamma^{(J)}}\rbr{\bo{y}_J \odot \bo{c}_J},
    \qquad
        a_J
= \frac{\prod_{C \in \mathcal{C}_J} w_{C \cap J}^{C}}{\prod_{D \in \mathcal{D}_J} w^{D}_{D \cap J}}.
\label{equa:coeffaJ}
\end{align}

 Define the column $\bo{a}_{\cdot J}$ by $a_{jJ} = a_J / c_j$ for $j \in J$ and $a_{jJ} = 0$ for $j \notin J$. Then $y_j / a_{jJ} = c_j y_j / a_J$ and $\prod_{j \in J} 1/a_{jJ} = \bar{c}_J \, a_J^{-\lvert J \rvert}$, and the $-(\lvert J \rvert + 1)$-homogeneity of $\lambda_{\Gamma^{(J)}}$ yields
\begin{equation*}
    \lambda_{\Gamma^{(J)}}\rbr{\rbr{y_j/a_{jJ}}_{j \in J}} \prod_{j \in J} \frac{1}{a_{jJ}}
    = \bar{c}_J \, a_J^{-\lvert J \rvert} \, a_J^{\lvert J \rvert + 1} \, \lambda_{\Gamma^{(J)}}\rbr{\bo{y}_J \odot \bo{c}_J}
    = a_J \; \bar{c}_J \; \lambda_{\Gamma^{(J)}}\rbr{\bo{y}_J \odot \bo{c}_J}.
\end{equation*}
Next, let $\by \in \mathbb{A}_{V,J}$ for a non-empty set $J \notin \mathcal{J}(\Lambda_V)$. If $\cG_J$ is disconnected, then $\by \in \mathcal{Z}(\cG)$ by the proof of Lemma~\ref{lemma:necessarycondition}, so that $\lambda_V(\by) = 0$. Otherwise, there exists a clique $C \in \mathcal{C}_J$ such that $C \cap J$ is not a signature of $M^{C}$, so that no column of $M^{C}$ contributes to $\lambda_C(\by_C)$ in~\eqref{equa:mix_HR_density2} and $\lambda_V(\by) = 0$. It follows that
\begin{equation*}
    \lambda_V(\by) =
    \sum_{J \in \mathcal{J}(\Lambda_V) } \indicator \cbr{\by \in \mathbb{A}_{V  , J}}
    \lambda_{\Gamma^{(J)}}\rbr{\rbr{y_j/a_{jJ}}_{j \in J}} \prod_{j \in J} \frac{1}{a_{jJ}},
    \qquad
    \by \in \EE_V^{*},
\end{equation*}
which is the mixture \HR~density in~\eqref{equa:mix_HR_density} with coefficient matrix $A$ whose columns are $\bo{a}_{\cdot J}$, $J \in \mathcal{J}(\Lambda_V)$, and with variogram matrix $\Gamma^{(J)}$ for the column $\bo{a}_{\cdot J}$.

Finally, note that the matrix $A$ satisfies the conditions of Definition~\ref{def:mixture3}. For the column sums, let $C \in \mathcal{C}_J$; since $C \cap J$ is a signature of $M^C$, there is a column $k$ with $J^C_k = C \cap J$, so that $w^C_{C \cap J} \geq w_k > 0$. For $D \in \mathcal{D}_J$, choose $C \in \mathcal{C}_J$ with $D \subset C$ and such a column $k$; then $J^D_k = J^C_k \cap D = D \cap J \neq \emptyset$, so that $w^D_{D \cap J} \geq w_k > 0$. Hence $a_J \in (0,\infty)$ and the column $\bo{a}_{\cdot J}$ has positive sum. For the row sums, fix $j \in V$. Since $\Lambda_V$ has unit-\FR~margins (Theorem~\ref{th:main}) and density $\lambda_V$ with respect to $\mu_V$, we have $1 = \Lambda_V(\cbr{\by : y_j > 1}) = \sum_{J \in \mathcal{J}(\Lambda_V),\, J \ni j} \Lambda_{\Gamma^{(J)}}(\cbr{\bx : x_j > 1/a_{jJ}})$, by the substitution $x_i = y_i / a_{iJ}$, $i \in J$, on each face $\mathbb{A}_{V,J}$; faces with $j \notin J$ do not contribute, since $y_j = 0$ there. By the $(-1)$-homogeneity of $\Lambda_{\Gamma^{(J)}}$ and its unit margins, each term equals $a_{jJ}$, so that $\sum_{J} a_{jJ} = 1$, and in particular $a_{jJ} \in [0,1]$.
\qed

\subsection{Proof of Corollary~\ref{cor:mixture_HR_block}}
Let $J \in \mathcal{J}(\Lambda_V)$ be such that $D \subset J$ for every $D \in \mathcal{D}_J = \cbr{D \in \mathcal{D}: \, D \cap J \neq \emptyset}$, let $\mathcal{T}$ be a junction tree of $\cG$, and let $\Gamma^{(J)}$ be the completion of the entries of $\Gamma_J$ on the edges of $\cG_J$. We show that $\Gamma^{(J)} = \Gamma_J$.

By construction, $\Gamma^{(J)}_{ij} = (\Gamma_J)_{ij}$ for all $(i,j) \in E_J$, where $E_J = \cbr{(i,j) \in E : i, j \in J}$ is the edge set of $\cG_J$. Let $\tilde{\bY}$ be a \HR~multivariate Pareto vector with variogram matrix $\Gamma$. It follows that $\Tilde{\bY}_J$ is a \HR~multivariate Pareto vector with variogram matrix $\Gamma_J$; see \citep[Example~7]{engelke2020graphical}. If this model is Markov with respect to $\cG_J$, then $\Gamma_J$ satisfies the graph structure of $\cG_J$, and the uniqueness of the completion \citep{hentschel2024statistical} yields $\Gamma^{(J)} = \Gamma_J$.

It remains to show that this model is Markov with respect to $\cG_J$. Since pairwise and global Markov properties are equivalent for \HR~models \citep{engelke2020graphical}, it suffices to show $\Tilde{Y}_s \indep_{\text{e}} \Tilde{Y}_t \mid \Tilde{\bY}_{J \setminus \cbr{s,t}}$ for all $s, t \in J$ not adjacent in $\cG_J$. Let $s,t$ be such nodes; since $\cG_J$ is an induced subgraph, they are not adjacent in $\cG$, so that no clique contains both of them. The cliques containing $s$ and those containing $t$ therefore form two disjoint subtrees of $\mathcal{T}$. On the path in $\mathcal{T}$ from the first subtree to the second, let $C'$ be the last clique containing $s$ and $C''$ the next one, and let $D = C' \cap C''$. Then $s, t \notin D$, and by Lemma~\ref{lemma:seps}, $D$ separates $s$ and $t$ in $\cG$. Since $\cG_J$ is connected, a path between $s$ and $t$ in $\cG_J$ meets $D$, so that $D \cap J \neq \emptyset$, and hence $D \subset J \setminus \cbr{s,t}$ by assumption. Consequently, $J \setminus \cbr{s,t}$ separates $s$ and $t$ in $\cG$, and the global Markov property of the \HR~model with variogram matrix $\Gamma$ with respect to $\cG$ yields $\Tilde{Y}_s \indep_{\text{e}} \Tilde{Y}_t \mid \Tilde{\bY}_{J \setminus \cbr{s,t}}$. Finally, note that a block graph, for instance, a tree, is a decomposable graph such that every separator is a singleton. Therefore if $J \in \mathcal{J}(\Lambda_V)$ is such that $J \cap D \neq \emptyset$ for some separator $D \in \mathcal{D}_J$, then $D \subset J$ and hence $\Gamma^{(J)} = \Gamma_J$.

\subsection{Proof of Proposition~\ref{propo:tree_ext_indep1}}
First, note that on each edge $(i,j) \in E$, the density $\lambda_{ij}$ in~\eqref{eq:HRd2} is the mixture \HR~density on $\cbr{i,j}$ with variogram coefficient $\Gamma_{ij}$ and coefficient matrix
\begin{equation*}
    M^{\cbr{i,j}} =
    \begin{pmatrix}
        m_{ij} & 1 - m_{ij} & 0 \\
        m_{ij} & 0 & 1 - m_{ij}
    \end{pmatrix},
\end{equation*}
where the last two columns are removed if $m_{ij} = 1$. Following Remark~\ref{remark:extensions_mixHR}, the model is thus specified by the clique-specific matrices $\cbr{M^{\cbr{i,j}} : (i,j) \in E}$ and by the coefficients $\cbr{\Gamma_{ij} : (i,j) \in E}$. The compatibility condition~\eqref{equa:compatibility_matrix} is void, since two edges share at most one node. The clique-to-separator constraint~\eqref{equa:clique_to_separator} is directly verified, since the separators are singletons: for $(i,j) \in E$, the marginal of $\lambda_{ij}$ on $\cbr{i}$ is $(1 - m_{ij}) \, y_i^{-2} + m_{ij} \, y_i^{-2} = y_i^{-2}$, the unit-\FR~density, since $\lambda_{\Gamma_{ij}}$ has unit-\FR~margins. Similarly, \eqref{equa:positivity} holds, since $\lambda_{ij}$ is positive on $(0,\infty)^2$, and also on $\cbr{y_i > 0 = y_j}$ and $\cbr{y_i = 0 < y_j}$ whenever $m_{ij} < 1$. Finally, Assumption~\eqref{equa:same_rows} is satisfied by each matrix $M^{\cbr{i,j}}$ with weights $w_1 = m_{ij}$ and $w_2 = w_3 = 1 - m_{ij}$, and therefore $c_i = c_j = m_{ij} + (1 - m_{ij}) = 1$, a constant common to all edges containing $i$, respectively $j$.

By Proposition~\ref{propo:mixture_HR_graph} and Remark~\ref{remark:extensions_mixHR}, a non-empty set $J \subset V$ is an extreme direction if and only if $\mathcal{T}_J$ is connected and, for every edge $(s,t) \in E$ such that $\cbr{s,t} \cap J \neq \emptyset$, the set $\cbr{s,t} \cap J$ is a signature of $M^{\cbr{s,t}}$. The signatures of $M^{\cbr{s,t}}$ are $\cbr{s,t}$, $\cbr{s}$ and $\cbr{t}$ if $m_{st} < 1$, and only $\cbr{s,t}$ if $m_{st} = 1$, so that this condition is~\eqref{equa:cond_tree_ext}.

Since a tree is a block graph, Remark~\ref{remark:extensions_mixHR}, Corollary~\ref{cor:mixture_HR_block} and Theorem~\ref{Th:mixture_HR_graph} yield that the density $\lambda_V$ is a mixture \HR~density as in~\eqref{equa:mix_HR_density2} with variogram matrix $\Gamma$, the completion of $(\Gamma_{ij})_{(i,j) \in E}$ on the tree $\mathcal{T}$, which is~\eqref{equa:varioij} \citep{asenova2021inference}.

Next, for $J \in \mathcal{J}(\Lambda_V)$, Theorem~\ref{Th:mixture_HR_graph} gives
\begin{equation*}
    a_J = \frac{\prod_{C \in \mathcal{C}_J} w^C_{C \cap J}}{\prod_{D \in \mathcal{D}_J} w^D_{D \cap J}}.
\end{equation*}
For an edge $C = \cbr{s,t} \in \mathcal{C}_J$, if $\lvert C \cap J \rvert = 2$, then the only column of $M^{C}$ with signature $C \cap J = \cbr{s,t}$ is the first one, so that $w^C_{C \cap J} = w_1 = m_{st}$. If $\lvert C \cap J \rvert = 1$, say $C \cap J = \cbr{s}$, then $m_{st} < 1$ by~\eqref{equa:cond_tree_ext}, and the only column of $M^C$ with signature $\cbr{s}$ is the second one, so that $w^C_{C \cap J} = w_2 = 1 - m_{st}$. For $D = \cbr{v} \in \mathcal{D}_J$, every non-zero column of $M^C_{\cbr{v}, \cdot}$, for an edge $C \ni v$, has signature $\cbr{v}$, so that $w^D_{D \cap J} = c_v = 1$. Hence $a_J$ is as in~\eqref{equa:matrixA}, and hence $a_{jJ} = a_J / c_j = a_J$ for $j \in J$. \qed

\subsection{Proof of Proposition~\ref{propo:tree_mst}}
\label{sec:proof:tree_mst}

\emph{Bivariate margins.} Let $s, t \in V$ be distinct and let $P = \pat(s,t)$ be the set of edges on the path between $s$ and $t$ in $\mathcal{T}$. The bivariate margin of $\Lambda_V$ on $\cbr{s,t}$ is a mixture \HR~exponent measure with variogram coefficient $\Gamma_{st}$ (see the paragraph preceding Lemma~\ref{lemma:densityst}). Since its margins are unit-\FR, it is determined by its density on $(0,\infty)^2$, which, by Lemma~\ref{lemma:densityst}, is $\lambda_{\Gamma_{st}}$ multiplied by $\sum_{J \in \mathcal{J}_{s,t}(\Lambda_V)} a_J$. It remains to show that this sum is equal to $\prod_{(i,j) \in P} m_{ij}$.

By Proposition~\ref{propo:tree_ext_indep1}, for $J \in \mathcal{J}(\Lambda_V)$, the coefficient $a_J$ is equal to the right-hand side of~\eqref{equa:matrixA}. For a nonempty set $J \subset V$ such that $\mathcal{T}_J$ is connected but $J \not\in \mathcal{J}(\Lambda_V)$, condition~\eqref{equa:cond_tree_ext} fails, so there is an edge $(i,j) \in E$ with $m_{ij} = 1$ and $\lvert \cbr{i,j} \cap J \rvert = 1$; the right-hand side of~\eqref{equa:matrixA} is then zero. Hence,
\[
    \sum_{J \in \mathcal{J}_{s,t}(\Lambda_V)} a_J
    = \sum_{J} \;
    \prod_{\substack{(i,j) \in E\\\cbr{i,j} \subset J}} m_{ij}
    \prod_{\substack{(i,j) \in E\\ \lvert \cbr{i,j} \cap J \rvert = 1}} (1 - m_{ij}),
\]
the sum being over all $J \subset V$ containing $s$ and $t$ such that $\mathcal{T}_J$ is connected. This sum has a probabilistic interpretation. Let $(B_e)_{e \in E}$ be independent Bernoulli random variables with $\pr(B_e = 1) = m_e$, and call an edge $e$ open if $B_e = 1$. Let $C$ be the set of nodes connected to $s$ by a path of open edges. Since $\mathcal{T}$ is a tree, for any $J \ni s$ such that $\mathcal{T}_J$ is connected, the event $\cbr{C = J}$ occurs if and only if all edges of $\mathcal{T}_J$ are open and all edges with exactly one endpoint in $J$ are closed, and its probability is equal to the summand above. Therefore, the sum is equal to $\pr(t \in C)$. As the only path between $s$ and $t$ in $\mathcal{T}$ is $P$, we have $t \in C$ if and only if all edges in $P$ are open, and thus
\[
    \sum_{J \in \mathcal{J}_{s,t}(\Lambda_V)} a_J = \pr(t \in C) = \prod_{(i,j) \in P} m_{ij}.
\]

\emph{Extremal correlation.} Write $\bar{m}_{st} = \prod_{(i,j) \in P} m_{ij}$. By~\eqref{equa:bi_HR_stdf}, we have $\ell_{st}(1,1) = 2 \bar{m}_{st} \Phi(\sqrt{\Gamma_{st}}/2) + 2 (1 - \bar{m}_{st})$, so that $\chi_{st} = 2 - \ell_{st}(1,1)$ is given by~\eqref{equa:chi_tree}. Since $0 < \bar{m}_{st} \le 1$ and $1/2 < \Phi(\sqrt{\Gamma_{st}}/2) < 1$, we have $0 < \chi_{st} < 1$.

\emph{Strict cycle property.} Let $\rho$ be one of the cost functions in the statement. We show that, for any pair $(s,t)$ of distinct nodes that is not an edge of $\mathcal{T}$ and for any edge $(u,v)$ on the path $P$ between $s$ and $t$, we have $\rho_{st} > \rho_{uv}$. Since $(s,t) \not\in E$, the path $P$ contains at least one edge besides $(u,v)$. First, by~\eqref{equa:varioij}, $\Gamma_{st}$ is equal to $\Gamma_{uv}$ plus the edge variograms of the other edges in $P$, which are positive, so that $\Gamma_{st} > \Gamma_{uv}$ and thus $h(\Gamma_{st}) > h(\Gamma_{uv})$. Second, $\bar{m}_{st} \le m_{uv} = \bar{m}_{uv}$, since the other factors of $\bar{m}_{st}$ lie in $(0,1]$, while $1 - \Phi(\sqrt{\Gamma_{st}}/2) < 1 - \Phi(\sqrt{\Gamma_{uv}}/2)$. By~\eqref{equa:chi_tree}, we find $\chi_{st} < \chi_{uv}$ and thus $g(\chi_{st}) > g(\chi_{uv})$.

\emph{Uniqueness.} Let $\mathcal{T}' = (V, E')$ be a tree on $V$ different from $\mathcal{T}$. As both trees have $d-1$ edges, there is an edge $(s,t) \in E' \setminus E$. Removing $(s,t)$ from $\mathcal{T}'$ splits it into two connected components, one containing $s$ and the other one containing $t$. The path $P$ between $s$ and $t$ in $\mathcal{T}$ contains an edge $(u,v)$ joining these two components. Adding $(u,v)$ yields a tree $\mathcal{T}''$ with edge set $(E' \setminus \cbr{(s,t)}) \cup \cbr{(u,v)}$, whose total cost is strictly smaller than the one of $\mathcal{T}'$, since $\rho_{uv} < \rho_{st}$ by the strict cycle property. Hence, $\mathcal{T}'$ is not a minimum spanning tree. As a minimum spanning tree exists, it must be $\mathcal{T}$. \qed

\section{Interpretation of the coefficients \texorpdfstring{$a_J$}{aJ}: an example}
\label{sec:interpretation_aJ}

This section illustrates on Example~\ref{example:4d_mixture_HR_graph} the interpretation of the coefficients $a_J$ given after Theorem~\ref{Th:mixture_HR_graph}: a shock is built clique by clique, and the separator forgets the column of $M$ that the shock came from.

Consider the graph $\cG$ in~\eqref{eq:graph_example}, with cliques $C_1 = \cbr{1,2,3}$ and $C_2 = \cbr{2,3,4}$ and separator $D = \cbr{2,3}$, and the matrix $M$ in~\eqref{equa:matrix_M} of Examples~\ref{example:4d_extremal_graph} and~\ref{example:4d_mixture_HR_graph}, which satisfies Assumption~\eqref{equa:same_rows} with unit weights. Its four columns have the signatures $J_1 = \cbr{1,2,3,4}$, $J_2 = \cbr{3,4}$, $J_3 = \cbr{1,2,4}$ and $J_4 = \cbr{2}$, with traces
\[
  \begin{array}{ccccc}
    \toprule
    k & J_k & J_k \cap C_1 & J_k \cap D & J_k \cap C_2 \\
    \midrule
    1 & \cbr{1,2,3,4} & \cbr{1,2,3} & \cbr{2,3} & \cbr{2,3,4} \\
    2 & \cbr{3,4} & \cbr{3} & \cbr{3} & \cbr{3,4} \\
    3 & \cbr{1,2,4} & \cbr{1,2} & \cbr{2} & \cbr{2,4} \\
    4 & \cbr{2} & \cbr{2} & \cbr{2} & \cbr{2} \\
    \bottomrule
  \end{array}
\]
Hence $w^D_{\cbr{2}} = 2$, since the columns $3$ and $4$ have the same trace $\cbr{2}$ on the separator, and all other non-zero $w^I_L$ with $I \in \cbr{C_1, C_2, D}$ are equal to one.

\begin{figure}[ht]
\centering
\begin{tikzpicture}[
    st/.style={draw, rounded corners, font=\small, inner sep=3pt, fill=white},
    res/.style={font=\small, anchor=west},
    pr/.style={font=\footnotesize, fill=white, inner sep=1pt}]
  \node[st] (root) at (0,0) {shock at $2$};
  \node[st, fill=blue!12] (a) at (3.4,1.5) {$C_1$: $\cbr{1,2,3}$};
  \node[st, fill=blue!12] (b) at (3.4,0) {$C_1$: $\cbr{1,2}$};
  \node[st, fill=blue!12] (c) at (3.4,-1.5) {$C_1$: $\cbr{2}$};
  \node[st, fill=red!12] (a1) at (7.4,1.5) {$C_2$: $\cbr{2,3,4}$};
  \node[st, fill=red!12] (b1) at (7.4,0.4) {$C_2$: $\cbr{2,4}$};
  \node[st, fill=red!12] (b2) at (7.4,-0.4) {$C_2$: $\cbr{2}$};
  \node[st, fill=red!12] (c1) at (7.4,-1.1) {$C_2$: $\cbr{2,4}$};
  \node[st, fill=red!12] (c2) at (7.4,-1.9) {$C_2$: $\cbr{2}$};
  \draw[->] (root) -- node[pr] {$1/3$} (a);
  \draw[->] (root) -- node[pr] {$1/3$} (b);
  \draw[->] (root) -- node[pr] {$1/3$} (c);
  \draw[->] (a) -- node[pr] {$1$} (a1);
  \draw[->] (b) -- node[pr] {$1/2$} (b1);
  \draw[->] (b) -- node[pr] {$1/2$} (b2);
  \draw[->] (c) -- node[pr] {$1/2$} (c1);
  \draw[->] (c) -- node[pr] {$1/2$} (c2);
  \node[res] at (8.7,1.5) {$\cbr{1,2,3,4}$: $1/3$};
  \node[res] at (8.7,0.4) {$\cbr{1,2,4}$: $1/6$};
  \node[res] at (8.7,-0.4) {$\cbr{1,2}$: $1/6$};
  \node[res] at (8.7,-1.1) {$\cbr{2,4}$: $1/6$};
  \node[res] at (8.7,-1.9) {$\cbr{2}$: $1/6$};
\end{tikzpicture}
\caption{A shock at variable $2$ in Example~\ref{example:4d_mixture_HR_graph}, built from $C_1$ to $C_2$. The last column gives the set $S$ of variables hit and its probability $a_{2S}$.}
\label{fig:aJ_shock}
\end{figure}
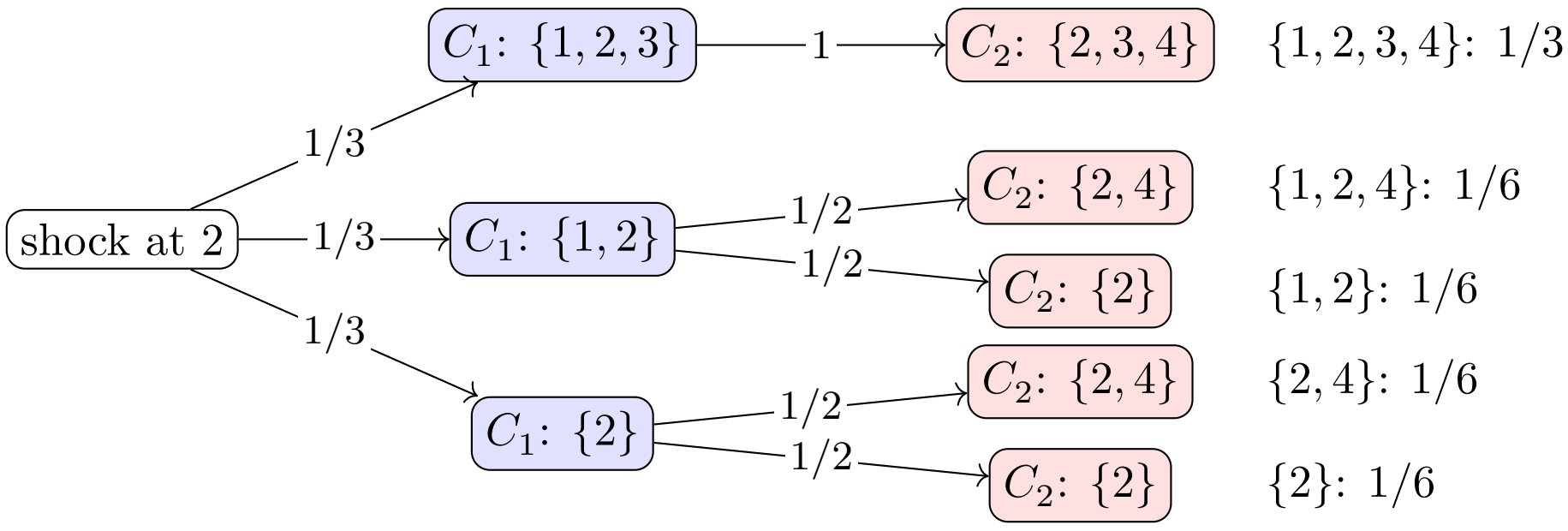

\paragraph{A shock at variable $2$.} Start in $C_1$ and draw a column of $M$ from row $2$, that is, one of the columns $1$, $3$ and $4$, with probability $1/3$ each, and take its trace on $C_1$: $\cbr{1,2,3}$, $\cbr{1,2}$ or $\cbr{2}$. The trace on $D$ is then $\cbr{2,3}$, $\cbr{2}$ or $\cbr{2}$. In $C_2$, draw a column among those with the same trace on $D$, with probability proportional to its weight, and take its trace on $C_2$. If the trace on $D$ is $\cbr{2,3}$, the only such column is column $1$, and the shock continues as $\cbr{2,3,4}$. If it is $\cbr{2}$, the columns $3$ and $4$ qualify, and the shock continues as $\cbr{2,4}$ or as $\cbr{2}$, with probability $1/2$ each. The probability tree in Figure~\ref{fig:aJ_shock} shows the result: $S$ is $\cbr{1,2,3,4}$ with probability $1/3$ and $\cbr{1,2,4}$, $\cbr{1,2}$, $\cbr{2,4}$ or $\cbr{2}$ with probability $1/6$ each. This is row $2$ of the coefficient matrix $A$ in~\eqref{eq:example_global_coefficient_matrix}. Starting in $C_2$ gives the same distribution.

\paragraph{The separator forgets the column.} Once the shock passes into $C_2$, it remembers only its trace on $D$, not the column it came from. A shock that started as column $3$ in $C_1$, with trace $\cbr{1,2}$, continues as column $3$ or as column $4$ in $C_2$, with probability $1/2$ each, and so does a shock that started as column $4$. This explains the three features listed in Example~\ref{example:4d_extremal_graph}.
\begin{itemize}
  \item \emph{Gluing.} The direction $\cbr{1,2,4}$ is the trace $\cbr{1,2}$ on $C_1$ glued to the trace $\cbr{2,4}$ on $C_2$; it is an extreme direction of neither clique.
  \item \emph{New directions.} The direction $\cbr{1,2}$ is column $3$ in $C_1$ followed by column $4$ in $C_2$, and $\cbr{2,4}$ is column $4$ in $C_1$ followed by column $3$ in $C_2$. Neither is a signature of $M$.
  \item \emph{Blocking.} A shock at variable $3$ that takes the trace $\cbr{3}$ on $C_1$, that is, column $2$, has the trace $\cbr{3}$ on $D$, which in $C_2$ belongs only to column $2$, with trace $\cbr{3,4}$. The shock thus always reaches variable $4$, and $\cbr{3}$ is not an extreme direction of $\bY$, although it is one of the clique $C_1$.
\end{itemize}

\paragraph{Intensities.} Theorem~\ref{Th:mixture_HR_graph} gives $a_J = w^{C_1}_{C_1 \cap J} \, w^{C_2}_{C_2 \cap J} / w^D_{D \cap J}$: the numerator counts the traces on both cliques, and the denominator corrects for the separator, on which the two traces overlap. Hence $a_J = 1$ for $J = \cbr{1,2,3,4}$ and $J = \cbr{3,4}$, and $a_J = 1/2$ for $J = \cbr{1,2,4}$, $\cbr{1,2}$, $\cbr{2,4}$ and $\cbr{2}$. The columns $1$ and $2$ of $M$ keep their intensities, since their traces on $D$ are not shared with other columns. The total intensity $2$ of the columns $3$ and $4$, which share the trace $\cbr{2}$ on $D$, is spread evenly over the four combinations of a trace on $C_1$ and a trace on $C_2$ that agree on $D$. The total intensity of the shocks that hit variable $j$ is still $c_j$, and dividing by $c_j$ gives the matrix $A$ in~\eqref{eq:example_global_coefficient_matrix}.

\section{Proofs for Section~\ref{sec:algo_theoretical_guarantees}}
\label{appendix:proofs_consistency}

\subsection{Maximum spanning trees}
\label{appendix:proofs_MST}

Given a cost function $\rho = (\rho_{st} : \cbr{s, t} \subset V, s \ne t)$, there may be several minimum spanning trees on $V$ if the costs have ties; we write $\treeset_\rho$ for the collection of all of them. The following stability property is used in Section~\ref{sec:algo_theoretical_guarantees}.

\begin{proposition}[Stability of minimum spanning trees]
\label{corollary:stability_MST}
    Let $\rho = (\rho_{st} : \cbr{s, t} \subset V, s \ne t)$ be a real cost function on unordered pairs of distinct elements of $V$ and let $\hat{\rho}_n = \rbr{\hat{\rho}_{n,st}}_{s,t}$ be a sequence of random such cost functions. Assume that $\hat{\rho}_n$ converges to $\rho$ in probability, i.e., for all $s, t \in V$ with $s \ne t$ we have $\hat{\rho}_{n,st} \to \rho_{st}$ in probability as $n \to \infty$. Then the collections of minimum spanning trees $\treeset_{\hat{\rho}_n}$ and $\treeset_{\rho}$ satisfy
    \[
        \lim_{n\to\infty} \pr( \treeset_{\hat{\rho}_n} \subset \treeset_{\rho}) = 1.
    \]
\end{proposition}

Let $V$ be a finite set with $d = \lvert V \rvert \ge 2$ elements. All graphs considered here are undirected, and an edge is an unordered pair $\cbr{s,t} \subset V$ of distinct nodes, written $st$, which is thus the same as $ts$. A weight function $w$ assigns a real number $w_{st} = w_{ts}$ to every such unordered pair. For a tree $\mathcal{T} = (V, E)$ on $V$, write $w(\mathcal{T}) = \sum_{st \in E} w_{st}$ for its edge weight sum. We write $\treeset^{\max}_w$ for the collection of maximum spanning trees on $V$ with respect to $w$, that is, the trees $\mathcal{T}$ on $V$ that maximize $w(\mathcal{T})$.

\emph{Warning:} in contrast to Proposition~\ref{corollary:stability_MST} and Section~\ref{sec:algo_theoretical_guarantees}, which are formulated in terms of minimum spanning trees with respect to costs $\rho$, we work in this subsection with maximum spanning trees with respect to weights $w$, since the block structure~\eqref{eq:wab} below is more naturally expressed in these terms. The two points of view are equivalent: a tree is a minimum spanning tree with respect to $\rho$ if and only if it is a maximum spanning tree with respect to $w = c - \rho$, for any constant $c \in \reals$, that is, $\treeset_\rho = \treeset^{\max}_{c - \rho}$.

Let $V_1,\ldots,V_p$ be a partition of $V$ and assume that the weight function $w$ satisfies
\begin{equation}
    \label{eq:wab}
    w_{st}
    \begin{dcases}
        = 0 & \text{if $s$ and $t$ do not belong to the same piece $V_i$ of the partition,} \\
        > 0 & \text{if there exists $i \in \cbr{1,\ldots,p}$ such that $s,t \in V_i$.}
    \end{dcases}
\end{equation}
The example to be kept in mind is the extremal correlation, $w_{st} = \chi_{st}$, corresponding to the costs $\rho_{st} = 1 - \chi_{st}$, of a mixture \HR~forest whose connected components have node sets $V_1,\ldots,V_p$.

\begin{lemma}
    \label{lem:MST_blocks}
    A tree $\mathcal{T} = (V, E)$ is a maximum spanning tree on $V$ with respect to a weight function~$w$ satisfying \eqref{eq:wab} if and only if, for each $i \in \cbr{1,\ldots,p}$, the subgraph $\mathcal{T}_{V_i}$ is a maximum spanning tree on $V_i$ with respect to the restriction of $w$ to $V_i$.
    Equivalently, if $\rho$ is a cost function and $c \in \reals$ is such that $\rho_{st} = c$ if $s$ and $t$ belong to different pieces of the partition and $\rho_{st} < c$ otherwise, then a tree $\mathcal{T}$ is a minimum spanning tree on $V$ with respect to $\rho$ if and only if, for each $i \in \cbr{1,\ldots,p}$, the subgraph $\mathcal{T}_{V_i}$ is a minimum spanning tree on $V_i$ with respect to the restriction of $\rho$ to $V_i$.
\end{lemma}

\begin{proof}
    The statement on minimum spanning trees follows from the one on maximum spanning trees applied to the weights $w = c - \rho$, which satisfy~\eqref{eq:wab}.

    If $p = 1$, there is nothing to show, so let us assume $p \ge 2$.

    Let $\mathcal{T}$ be a tree on $V$. Assume first that there exists $i \in \cbr{1,\ldots,p}$ such that the subgraph $\mathcal{T}_{V_i}$ is not a tree. We show that $\mathcal{T}$ is not a maximum spanning tree by constructing another tree with a larger edge weight sum. Since $\mathcal{T}_{V_i}$ cannot have any cycles (otherwise $\mathcal{T}$ would have a cycle too), the assumption that $\mathcal{T}_{V_i}$ is not a tree means that $\mathcal{T}_{V_i}$ is not connected. Let $s, t \in V_i$ be such that there is no path between $s$ and $t$ in $\mathcal{T}_{V_i}$. Since $\mathcal{T}$ is a tree, there exists a (unique) path $(u_1=s,u_2,\ldots,u_r=t)$ from $s$ to $t$ in $\mathcal{T}$. By assumption, this path leaves $V_i$ at some point. Let $u_j$, for $j \in \cbr{2,\ldots,r-1}$, be the first node on the path that does not lie in $V_i$, that is, $u_1,\ldots,u_{j-1} \in V_i$ but $u_j \not\in V_i$. We modify the tree $\mathcal{T}$ to the graph $\mathcal{T}'$ by removing the edge $u_{j-1}u_j$ and adding the edge $st$. The edge weight sum of $\mathcal{T}'$ is strictly larger than the one of $\mathcal{T}$: we have removed the zero-weight edge $u_{j-1}u_j$ and replaced it by an edge with a strictly positive weight. It remains to show that $\mathcal{T}'$ is a tree as well. Since $\mathcal{T}'$ has the same number of edges as $\mathcal{T}$, namely $d-1$, it suffices to show that $\mathcal{T}'$ is connected. Let $x,y \in V$ be two distinct nodes. We need to find a path between $x$ and $y$ in $\mathcal{T}'$.
    \begin{itemize}
        \item If the path between $x$ and $y$ in $\mathcal{T}$ does not contain the edge $u_{j-1}u_j$, then that path also connects $x$ and $y$ in $\mathcal{T}'$.
        \item If the path between $x$ and $y$ in $\mathcal{T}$ contains the edge $u_{j-1}u_j$, then this path does no longer exist in $\mathcal{T}'$, but we can find a new path between $x$ and $y$ in $\mathcal{T}'$ by linking $u_{j-1}$ and $u_j$ in a different way. Indeed, $u_{j-1}$ and $u_j$ are still connected in $\mathcal{T}'$, as $u_{j-1}$ is connected to $s$ (via the path $u_{j-1},\ldots,u_1$), $s$ is connected to $t$ (via the new edge), and $t$ is connected to $u_j$ (via the path $u_r,\ldots,u_j$).
    \end{itemize}

    Next, let $\mathcal{T}$ be a tree on $V$ and assume there exists $i \in \cbr{1,\ldots,p}$ such that the subgraph $\mathcal{T}_{V_i}$ is a tree but not a maximum spanning tree on $V_i$. We show that $\mathcal{T}$ cannot be a maximum spanning tree on $V$ either. To do so, we modify the tree $\mathcal{T}$ to a new graph $\mathcal{T}'$ by replacing all $\lvert V_i \rvert-1$ edges of $\mathcal{T}_{V_i}$ by the same number of edges of a maximum spanning tree $\mathcal{T}_i'$ on $V_i$. The new graph $\mathcal{T}'$ has a strictly higher edge weight sum, so it is sufficient to show that it is a tree too. Since $\mathcal{T}'$ has $d-1$ edges too, it is sufficient to show it is connected. Let $x, y$ be two distinct nodes in $V$ and let $\pi$ be the path between $x$ and $y$ in $\mathcal{T}$.
    \begin{itemize}
        \item If $\pi$ does not contain any edge in $V_i$, then $\pi$ also connects $x$ and $y$ in $\mathcal{T}'$.
        \item If $\pi$ contains one or more edges in $V_i$, then these edges must themselves line up to a single subpath in $V_i$ (otherwise, since $\mathcal{T}_{V_i}$ is connected, there would be a cycle in $\mathcal{T}$). We can replace this subpath by a path in $\mathcal{T}_i'$ connecting the first and last nodes on this subpath. With this modification, the new path $\pi'$ connects $x$ and $y$ in $\mathcal{T}'$.
    \end{itemize}

    Now consider the collection
    \begin{multline*}
        \treeset' =
        \{ \mathcal{T} :
        \text{$\mathcal{T}$ is a tree on $V$ and, for all $i \in \cbr{1,\ldots,p}$,} \\
        \text{$\mathcal{T}_{V_i}$ is a maximum spanning tree on $V_i$}\}.
    \end{multline*}
    By the first two paragraphs, any maximum spanning tree on $V$ belongs to $\treeset'$, that is, $\treeset^{\max}_w \subset \treeset'$. Moreover, since edges between different pieces of the partition have zero weight, the edge weight sum of any $\mathcal{T} \in \treeset'$ is equal to
    \[
        \sum_{i=1}^p \sum_{st \in E_i} w_{st}
    \]
    with $E_i$ the edge set of $\mathcal{T}_{V_i}$. This quantity is the same for all trees in $\treeset'$, since each inner sum is equal to the maximum edge weight sum over all trees on $V_i$. As $\treeset^{\max}_w$ is nonempty and contained in $\treeset'$, any member of $\treeset'$ is a maximum spanning tree on $V$ with respect to $w$. We conclude that $\treeset^{\max}_w = \treeset'$.
\end{proof}

\begin{lemma}
    \label{lem:weps}
    Let $w$ be a real weight function on unordered pairs of distinct elements in a finite set $V$. There exists $\eps > 0$ such that for all other such weight functions $w'$ that satisfy
    \begin{equation}
        \label{eq:wabeps}
        \sum_{\cbr{s,t} \subset V: s \ne t} \lvert w_{st}' - w_{st} \rvert \le \eps,
    \end{equation}
    the collection of maximum spanning trees on $V$ with respect to $w'$ is contained in that with respect to $w$, that is, $\treeset^{\max}_{w'} \subset \treeset^{\max}_w$.
\end{lemma}

\begin{proof}
    Let $w_{\max} = w(\mathcal{T})$ for $\mathcal{T} \in \treeset^{\max}_w$ be the maximum edge weight sum. If $\treeset^{\max}_w$ contains all trees on $V$ there is nothing to show, so suppose not all trees on $V$ are maximum spanning trees with respect to $w$. Define
    \[
        \eps = \frac{1}{3} \min \cbr{w_{\max} - w(\mathcal{T}) : \text{$\mathcal{T}$ is a tree on $V$ but $\mathcal{T} \not\in \treeset^{\max}_w$}},
    \]
    the minimum being over all trees on $V$ that are \emph{not} maximum spanning trees with respect to $w$. By definition, $\eps > 0$.

    Let $w'$ be another weight function on $V$ and suppose that \eqref{eq:wabeps} holds for the $\eps$ just constructed. Let $\mathcal{T}'$ be a maximum spanning tree on $V$ with respect to $w'$. We need to show that $\mathcal{T}'$ is also a maximum spanning tree on $V$ with respect to $w$. For any tree $\mathcal{T} = (V, E)$, we have, in view of~\eqref{eq:wabeps},
    \begin{align*}
        \lvert w'(\mathcal{T}) - w(\mathcal{T}) \rvert
        &= \Bigl\lvert \sum_{st \in E} w'_{st} - \sum_{st \in E} w_{st} \Bigr\rvert \\
        &\le \sum_{st \in E} \lvert w'_{st} - w_{st} \rvert
        \le \sum_{\cbr{s,t} \subset V: s \ne t} \lvert w'_{st} - w_{st} \rvert
        \le \eps.
    \end{align*}
    As a consequence, for any $\mathcal{T} \in \treeset^{\max}_w$, since $w(\mathcal{T}) = w_{\max}$ and $w'(\mathcal{T}) \le w'(\mathcal{T}')$, we have
    \begin{align*}
        w_{\max} - w(\mathcal{T}')
        &= w(\mathcal{T}) - w(\mathcal{T}') \\
        &\le w'(\mathcal{T}) + \eps - w'(\mathcal{T}') + \eps \\
        &\le 2 \eps \\
        &< \min \cbr{w_{\max} - w(\mathcal{T}'') : \text{$\mathcal{T}''$ is a tree on $V$ but $\mathcal{T}'' \not\in \treeset^{\max}_w$}}.
    \end{align*}
    It follows that $\mathcal{T}' \in \treeset^{\max}_w$, i.e., $\mathcal{T}'$ is a maximum spanning tree on $V$ with respect to $w$.
\end{proof}

\begin{proof}[Proof of Proposition~\ref{corollary:stability_MST}]
    Put $w = -\rho$ and $\hat{w}_n = -\hat{\rho}_n$, so that $\treeset_\rho = \treeset^{\max}_w$ and $\treeset_{\hat{\rho}_n} = \treeset^{\max}_{\hat{w}_n}$. By Lemma~\ref{lem:weps}, there exists $\eps > 0$ (depending on $w$) such that the event $\cbr{\treeset^{\max}_{\hat{w}_n} \subset \treeset^{\max}_{w}}$ contains the event
    \[
        \Bigl\{ \sum_{\cbr{s,t} \subset V : s \ne t} \lvert \hat{\rho}_{n,st} - \rho_{st} \rvert \le \eps \Bigr\}.
    \]
    The probability of the latter event tends to one by assumption, since the sum has finitely many terms.
\end{proof}

\subsection{Consistency and sparsistency of the bivariate estimators}
\label{appendix:proofs_PLS}

\paragraph{Notation.}
Throughout this subsection, we fix a pair $(s,t)$ of distinct nodes and drop the subscript $st$ from the notation. The true values of the parameters of the bivariate stdf of $(X_s, X_t)$ are denoted by $m_\star = m_{st} \in [0, 1]$ and $\Gamma_\star = \Gamma_{st} \in (0, \Gamma_+]$; if $m_\star = 0$, the value of $\Gamma_\star$ does not matter. Further, $(\widehat{m}_n, \widehat{\Gamma}_n) = (\widehat{m}_{n,st}, \widehat{\Gamma}_{n,st})$ denotes the estimator in~\eqref{equa:estimator}. For $\bx = (x_1, x_2) \in [0, \infty)^2$, consider the stdfs
\begin{align*}
    \ell_\Gamma(\bx)
    &= x_1 \, \Phi\!\rbr{ \frac{\log(x_1 / x_2) } {\sqrt{\Gamma}} + \frac{\sqrt{\Gamma}}{2}  } +
    x_2 \, \Phi\!\rbr{ \frac{\log(x_2 / x_1) } {\sqrt{\Gamma}} + \frac{\sqrt{\Gamma}}{2}  }
    && \text{\HR,}\\
    \ell_\perp(\bx) &= x_1 + x_2 && \text{independence,} \\
    \ell_{m,\Gamma}(\bx)
    &= m \cdot \ell_{\Gamma}(\bx) + (1-m) \cdot \ell_{\perp}(\bx) && \text{mixture,}
\end{align*}
so that $\ell_{m,\Gamma} = \ell_{st}(\point\,; m, \Gamma)$ in~\eqref{equa:bi_HR_stdf}, with $\ell_0(\bx) = \max(x_1, x_2)$ by continuity. Write $\widehat{\ell}_n = \widehat{\ell}_{n,k_n,st}$ for the empirical stdf and, for $l \in \cbr{1,\ldots,q}$, abbreviate $\ell_{m,\Gamma,l} = \ell_{m,\Gamma}(\bo{c}_l)$, $\ell_{\Gamma,l} = \ell_{\Gamma}(\bo{c}_l)$, $\ell_{\perp,l} = \ell_{\perp}(\bo{c}_l)$ and $\widehat{\ell}_{n,l} = \widehat{\ell}_n(\bo{c}_l)$. Since any bivariate stdf satisfies $\max(x_1,x_2) \le \ell(x_1,x_2) \le x_1+x_2$, we have $0 \le \ell_{\perp,l} - \ell_{\Gamma,l} \le \ell_{\perp,l}$.

The objective function to be minimized in~\eqref{equa:estimator} is
\[
    Q_n(m,\Gamma)
    = \sum_{l=1}^q \rbr{\widehat{\ell}_{n,l} - \ell_{m,\Gamma,l}}^2 + \beta_n \pen(m),
    \qquad
    \pen(m) = \cbr{m^\alpha + (1-m)^\alpha}^{1/\alpha},
\]
for $(m, \Gamma) \in [0, 1] \times [0, \Gamma_+]$. If $\beta_n \to 0$ as $n \to \infty$, then, by the consistency of the empirical stdf, the objective function converges in probability to
\[
    Q(m,\Gamma)
    = \sum_{l=1}^q \rbr{\ell_{m_\star,\Gamma_\star,l} - \ell_{m,\Gamma,l}}^2.
\]

\paragraph{Consistency.}
The sparsistency proof relies on the consistency of the estimator, which holds under weaker conditions: neither the rate~\eqref{equa:stdf_rate} nor the condition~\eqref{equa:penalization_assumption} on the penalization coefficient is needed. In the notation of this subsection, the claims of Proposition~\ref{prop:consistency}(i)--(ii) are that $(\widehat{m}_n, \widehat{\Gamma}_n) \xrightarrow{\pr} (m_\star, \Gamma_\star)$ if $m_\star > 0$ and $\widehat{m}_n \xrightarrow{\pr} 0$ if $m_\star = 0$.

\begin{proof}[Proof of Proposition~\ref{prop:consistency}(i)--(ii)]
    For every $l \in \cbr{1,\ldots,q}$, we have $\widehat{\ell}_{n,l} \xrightarrow{\pr} \ell_{m_\star,\Gamma_\star,l}$ by weak consistency of the empirical stdf. Since $0 \le \ell_{m,\Gamma,l} \le \ell_{\perp,l}$, $\sup_{0\le m \le 1} \pen(m) < \infty$ and $\beta_n \to 0$, we obtain uniform convergence
    \begin{equation}
        \label{eq:Muniformconvergence}
        \sup_{m,\Gamma} \lvert Q_n(m,\Gamma) - Q(m,\Gamma) \rvert \xrightarrow{\pr} 0, \qquad n \to \infty.
    \end{equation}
    The function $Q$ is continuous as a function of $(m, \Gamma)$ and satisfies $Q(m_\star, \Gamma_\star) = 0$.

    (i) Suppose $m_\star > 0$. Then $Q(m, \Gamma) > 0$ whenever $(m, \Gamma) \ne (m_\star, \Gamma_\star)$, since, by assumption, the points $\bo{c}_1,\ldots,\bo{c}_q$ identify the parameters $(m, \Gamma)$ in the sense of~\eqref{eq:identparam}. Fix $\eps > 0$ and put
    \[
        \Delta_\eps = \cbr{
            (m, \Gamma) :
            0 \le m \le 1,
            0 \le \Gamma \le \Gamma_+,
            \lvert m-m_\star \rvert \vee \lvert \Gamma-\Gamma_\star \rvert \ge \eps
        }.
    \]
    By continuity of $Q$ and compactness of $\Delta_\eps$, the function $Q$ reaches its infimum on $\Delta_\eps$ and thus
    \[
        Q_- := \min_{(m,\Gamma) \in \Delta_\eps} Q(m, \Gamma) > 0.
    \]
    By the uniform convergence in \eqref{eq:Muniformconvergence}, it follows that
    \begin{align*}
        \pr\sbr{\rbr{\widehat{m}_n, \widehat{\Gamma}_n} \in \Delta_\eps}
        &\le \pr\sbr{
            \min_{(m,\Gamma) \in \Delta_\eps} Q_n(m, \Gamma) \le Q_n(m_\star, \Gamma_\star)
        } \\
        &= \pr\sbr{Q_- + o_{\pr}(1) \le 0 + o_{\pr}(1)}
        \to 0, \qquad n \to \infty.
    \end{align*}
    Since $\eps$ was arbitrary, we conclude that $\widehat{m}_n \xrightarrow{\pr} m_\star$ and $\widehat{\Gamma}_n \xrightarrow{\pr} \Gamma_\star$ as $n\to\infty$.

    (ii) Suppose $m_\star = 0$. Then $Q(m, \Gamma) > 0$ whenever $m \ne 0$, since the points $\bo{c}_1,\ldots,\bo{c}_q$ identify the parameters $(m, \Gamma)$ in the sense of~\eqref{eq:identparam}. Fix $\eps > 0$ and put
    \[
        \Delta_\eps = [\eps,1] \times [0, \Gamma_+].
    \]
    By continuity of $Q$ and compactness of $\Delta_\eps$, the function $Q$ reaches its infimum on $\Delta_\eps$, and thus
    \[
        Q_- := \min_{(m,\Gamma) \in \Delta_\eps} Q(m, \Gamma) > 0.
    \]
    As in (i), we obtain that
    \[
        \pr\sbr{\widehat{m}_n \ge \eps}
        = \pr\sbr{\rbr{\widehat{m}_n, \widehat{\Gamma}_n} \in \Delta_\eps}
        \to 0, \qquad n \to \infty,
    \]
    from which $\widehat{m}_n \xrightarrow{\pr} 0$ as $n \to \infty$.
\end{proof}

\paragraph{Sparsistency.}

\begin{proof}[Proof of Proposition~\ref{prop:consistency}(iii)]
    From Proposition~\ref{prop:consistency}(i)--(ii), we already know that $\widehat{m}_n \xrightarrow{\pr} m_\star$ as $n \to \infty$. Consider
    \begin{align}
        \nonumber
        \lefteqn{
        Q_n'(m, \Gamma)
        := \frac{\partial}{\partial m} Q_n(m, \Gamma)
        } \\
        \nonumber
        &= \frac{\partial}{\partial m} \rbr{
            \sum_{l=1}^q
                \rbr{
                    \rbr{\widehat{\ell}_{n,l} - \ell_{\perp,l}} +
                    m \rbr{\ell_{\perp,l} - \ell_{\Gamma,l}}
                }^2
            + \beta_n \pen(m)
        } \\
        \label{eq:Mndiffa}
        &= \sum_{l=1}^q 2m \rbr{\ell_{\perp,l} - \ell_{\Gamma,l}}^2
        + \sum_{l=1}^q 2 \rbr{\widehat{\ell}_{n,l} - \ell_{\perp,l}} \rbr{\ell_{\perp,l} - \ell_{\Gamma,l}}
        + \beta_n \pen'(m)
    \end{align}
    for $0 < m < 1$, where
    \begin{align*}
        \pen'(m)
        = \frac{\mathrm{d}}{\mathrm{d} m} \pen(m)
        = \cbr{m^\alpha + (1-m)^\alpha}^{1/\alpha-1}
        \rbr{m^{\alpha-1} - (1-m)^{\alpha-1}}.
    \end{align*}
    Since $0 < \alpha < 1$, we have $\pen'(m) \to +\infty$ as $m \downarrow 0$ and $\pen'(m) \to -\infty$ as $m \uparrow 1$: the penalty has infinite slope at both endpoints.

    \noindent\underline{\emph{Case $m_\star=0$}.}
    Let $\eps \in (0, 1/2]$. If $0 \le \widehat{m}_n \le \eps$, then $\widehat{m}_n = 0$ provided that, for all $\Gamma \in [0, \Gamma_+]$, the map $m \mapsto Q_n(m, \Gamma)$ is strictly increasing in $m \in [0, \eps]$. It follows that
    \begin{align}
        \nonumber
        \pr\sbr{\widehat{m}_n = 0}
        &\ge \pr\sbr{\widehat{m}_n \le \eps \text{ and } \forall \Gamma \in [0,\Gamma_+], \forall m \in (0, \eps]: Q_n'(m, \Gamma) > 0} \\
        \label{eq:sparsistency:1}
        &\ge \pr\sbr{\forall \Gamma \in [0,\Gamma_+], \forall m \in (0, \eps]: Q_n'(m, \Gamma) > 0}
        - \pr\sbr{\widehat{m}_n > \eps}.
    \end{align}
    By~\eqref{equa:stdf_rate}, we have
    \begin{equation}
        \label{eq:empiricalstdfrate}
        \forall l \in \cbr{1,\ldots,q}: \qquad
        \widehat{\ell}_{n,l} = \ell_{m_\star,\Gamma_\star,l} + O_{\pr}\rbr{1/\sqrt{k_n}},
        \qquad n \to \infty.
    \end{equation}
    Since $\ell_{m_\star,\Gamma_\star} = \ell_{\perp}$ (because $m_\star = 0$) and $0 \le \ell_{\perp,l} - \ell_{\Gamma,l} \le \ell_{\perp,l}$, we find
    \[
        \sqrt{k_n} \inf_{m \in (0, \eps], \Gamma \in [0, \Gamma_+]} Q_n'(m,\Gamma)
        \ge - R_n + \sqrt{k_n} \beta_n \inf_{m \in (0, \eps]} \pen'(m)
    \]
    with
    \[
        R_n = 2\sqrt{k_n} \sum_{l=1}^q \lvert \widehat{\ell}_{n,l} - \ell_{\perp,l} \rvert \, \ell_{\perp,l} = O_{\pr}(1),
        \qquad n \to \infty.
    \]
    By~\eqref{equa:penalization_assumption}, there exist $n_0 \in \mathbb{N}$ and $\delta > 0$ such that $\sqrt{k_n} \beta_n \ge \delta$ for all $n \ge n_0$. Since $\pen'(m) > 0$ for $0 < m < 1/2$, we find, for $n \ge n_0$,
    \begin{equation}
    \label{eq:sparsistency:2}
        \pr\sbr{\forall \Gamma \in [0,\Gamma_+], \forall m \in (0, \eps]: Q_n'(m, \Gamma) > 0}
        \ge \pr\sbr{- R_n + \delta \inf_{m \in (0, \eps]} \pen'(m) > 0}.
    \end{equation}
    Since $\lim_{n\to\infty} \pr\sbr{\widehat{m}_n > \eps} = 0$ by Proposition~\ref{prop:consistency}(ii), it follows from~\eqref{eq:sparsistency:1} and~\eqref{eq:sparsistency:2} that
    \[
        \liminf_{n\to\infty} \pr\sbr{\widehat{m}_n = 0}
        \ge \liminf_{n\to\infty}
        \pr\sbr{R_n < \delta \inf_{m \in (0, \eps]} \pen'(m)}.
    \]
    The latter inequality is valid for every $\eps \in (0, 1/2]$, so we can take the limit of the right-hand side as $\eps \to 0$. Since $R_n = O_{\pr}(1)$ and $\pen'(m) \to +\infty$ as $m \downarrow 0$, we conclude that $\liminf_{n\to\infty} \pr\sbr{\widehat{m}_n = 0} \ge 1$ and thus $\pr\sbr{\widehat{m}_n = 0} \to 1$ as $n \to \infty$.
    \medskip

    \noindent\underline{\emph{Case $m_\star=1$}.}
    Write $\widehat{\bo{\ell}}_n = (\widehat{\ell}_{n,l})_{l=1}^q$ and similarly $\bo{\ell}_{\perp}$, $\bo{\ell}_{\Gamma}$ and $\bo{\ell}_{m,\Gamma}$. Further, put $\bo{\Delta}_n = \widehat{\bo{\ell}}_n - \bo{\ell}_{\Gamma_\star}$, which by~\eqref{eq:empiricalstdfrate} is $O_{\pr}\rbr{1/\sqrt{k_n}}$ as $n\to\infty$.

    Writing $\lVert \point \rVert$ for the Euclidean norm, we have, by definition of the penalized least-squares criterion,
    \[
        Q_n(m, \Gamma)
        = \bigl\lVert \widehat{\bo{\ell}}_{n} - \bo{\ell}_{m,\Gamma} \bigr\rVert^2 + \beta_n \pen(m),
    \]
    and thus, by the definition~\eqref{equa:estimator} of the penalized least-squares estimator,
    \begin{align}
        \nonumber
        \lVert \bo{\Delta}_n \rVert^2 + \beta_n \pen(1)
        &= Q_n(1, \Gamma_\star) \\
        \nonumber
        &\ge Q_n(\widehat{m}_n, \widehat{\Gamma}_n) \\
        \label{eq:sparsistency:11}
        &= \bigl\lVert \bo{\ell}_{\Gamma_\star} + \bo{\Delta}_n - \bo{\ell}_{\widehat{m}_n, \widehat{\Gamma}_n} \bigr\rVert^2 + \beta_n \pen(\widehat{m}_n) \\
        \label{eq:sparsistency:12}
        &\ge \beta_n \pen(\widehat{m}_n).
    \end{align}
    Since $\liminf_{n\to\infty} \sqrt{k_n} \beta_n > 0$ and $\lVert \bo{\Delta}_n \rVert^2 = O_{\pr}(1/k_n)$ as $n \to \infty$, it follows from~\eqref{eq:sparsistency:12} that
    \[
        \pen(\widehat{m}_n) - \pen(1)
        \le \frac{1}{\beta_n} \lVert \bo{\Delta}_n \rVert^2 = O_{\pr}\rbr{1/\sqrt{k_n}},
        \qquad n \to \infty.
    \]
    From Proposition~\ref{prop:consistency}(i), we have $\widehat{m}_n \xrightarrow{\pr} 1$ as $n \to \infty$, while l'H\^opital's rule and the assumption $0 < \alpha < 1$ give
    \[
        \lim_{m \uparrow 1} \frac{\pen(m)-\pen(1)}{(1-m)^\alpha} = \frac{1}{\alpha}.
    \]
    The last two displayed equations yield
    \begin{equation}
    \label{eq:alphahatrate}
        1 - \widehat{m}_n = O_{\pr}\rbr{k_n^{-1/(2\alpha)}}, \qquad n \to \infty,
    \end{equation}
    which already shows that the convergence rate of $\widehat{m}_n$ is faster than $1/\sqrt{k_n}$.

    By definition of the \HR~mixture model,
    \[
        \bo{\ell}_{m,\Gamma}
        = m \bo{\ell}_\Gamma + (1-m) \bo{\ell}_{\perp}
        = \bo{\ell}_{\Gamma} + (1-m) \rbr{\bo{\ell}_{\perp}-\bo{\ell}_{\Gamma}}
    \]
    and thus
    \begin{align*}
        \bo{\ell}_{\Gamma_\star} + \bo{\Delta}_n - \bo{\ell}_{\widehat{m}_n, \widehat{\Gamma}_n}
        &= \bo{\ell}_{\Gamma_\star} - \bo{\ell}_{\widehat{\Gamma}_n} + \bo{\eps}_n
        \qquad \text{where} \\
        \bo{\eps}_n
        &= \bo{\Delta}_n - (1-\widehat{m}_n) \rbr{\bo{\ell}_{\perp} - \bo{\ell}_{\widehat{\Gamma}_n}}
        = O_{\pr}\rbr{k_n^{-1/2}}, \qquad n \to \infty.
    \end{align*}
    The triangle inequality implies
    \begin{equation}
        \label{eq:sparsistency:13}
        \bigl\lVert \bo{\ell}_{\Gamma_\star} + \bo{\Delta}_n - \bo{\ell}_{\widehat{m}_n, \widehat{\Gamma}_n} \bigr\rVert
        = \bigl\lVert \bo{\ell}_{\Gamma_\star} - \bo{\ell}_{\widehat{\Gamma}_n} + \bo{\eps}_n \bigr\rVert
        \ge \Bigl\lvert \bigl\lVert \bo{\ell}_{\Gamma_\star} - \bo{\ell}_{\widehat{\Gamma}_n} \bigr\rVert - \lVert \bo{\eps}_n \rVert \Bigr\rvert.
    \end{equation}
    From~\eqref{eq:sparsistency:11} and~\eqref{eq:sparsistency:13} together with $\pen(m) \ge \pen(1)$ for all $m \in [0, 1]$, we find
    \[
        \lVert \bo{\Delta}_n \rVert^2
        \ge \bigl\lVert \bo{\ell}_{\Gamma_\star} + \bo{\Delta}_n - \bo{\ell}_{\widehat{m}_n, \widehat{\Gamma}_n} \bigr\rVert^2
        \ge \rbr{\bigl\lVert \bo{\ell}_{\Gamma_\star} - \bo{\ell}_{\widehat{\Gamma}_n} \bigr\rVert - \lVert \bo{\eps}_n \rVert}^2,
    \]
    from which
    \begin{equation}
        \label{eq:ellGammahatrate}
        \bigl\lVert \bo{\ell}_{\Gamma_\star} - \bo{\ell}_{\widehat{\Gamma}_n} \bigr\rVert
        \le \lVert \bo{\Delta}_n \rVert + \lVert \bo{\eps}_n \rVert
        = O_{\pr}\rbr{k_n^{-1/2}}, \qquad n \to \infty.
    \end{equation}

    From~\eqref{eq:Mndiffa} and~\eqref{eq:empiricalstdfrate} we find, uniformly in $(m, \Gamma)$,
    \begin{align*}
        Q_n'(m,\Gamma)
        &= \sum_{l=1}^q 2m \rbr{\ell_{\perp,l} - \ell_{\Gamma,l}}^2
        + \sum_{l=1}^q 2 \rbr{\ell_{\Gamma_\star,l} - \ell_{\perp,l}} \rbr{\ell_{\perp,l} - \ell_{\Gamma,l}} \\
        &\qquad \null + \beta_n \pen'(m) + O_{\pr}\rbr{k_n^{-1/2}} \\
        &= - \sum_{l=1}^q 2(1-m) \rbr{\ell_{\perp,l} - \ell_{\Gamma,l}}^2
        + \sum_{l=1}^q 2 \rbr{\ell_{\Gamma_\star,l} - \ell_{\Gamma,l}} \rbr{\ell_{\perp,l} - \ell_{\Gamma,l}} \\
        &\qquad \null + \beta_n \pen'(m) + O_{\pr}\rbr{k_n^{-1/2}}, \qquad n \to \infty.
    \end{align*}
    On the event $\cbr{0 < \widehat{m}_n < 1}$, the minimizer lies in the interior of the $m$-range, so the partial derivative evaluated in $(m, \Gamma) = (\widehat{m}_n,\widehat{\Gamma}_n)$ must be zero. Equations~\eqref{eq:alphahatrate} and~\eqref{eq:ellGammahatrate} then yield, on this event,
    \begin{align*}
        0 = Q_n'\rbr{\widehat{m}_n,\widehat{\Gamma}_n}
        &= \beta_n \pen'(\widehat{m}_n) + O_{\pr}\rbr{k_n^{-1/2}} \\
        &= \beta_n \rbr{\pen'(\widehat{m}_n) + O_{\pr}\rbr{1}},
        \qquad n \to \infty,
    \end{align*}
    in view of the assumption $\liminf_{n\to\infty} \sqrt{k_n} \beta_n > 0$.
    Since $\widehat{m}_n \xrightarrow{\pr} 1$ and $\pen'(m) \to -\infty$ as $m \uparrow 1$, the event on which the stated equality occurs has probability tending to zero. As also $\pr\sbr{\widehat{m}_n = 0} \to 0$, we find that $\pr\sbr{\widehat{m}_n < 1} \to 0$ as $n \to \infty$, as required.
\end{proof}

\paragraph{Identifiability.}

Proposition~\ref{propo:identpairs} below characterizes the grids that identify the parameters $(m, \Gamma)$ in the sense of~\eqref{eq:identparam}. Throughout, $\ell_{m,0}(\bx) = m \max(x_1,x_2) + (1-m)(x_1+x_2)$, in accordance with $\ell_0(\bx) = \max(x_1,x_2)$.

\begin{proposition}[Identifying grids]
    \label{propo:identpairs}
    Let $\bo{c}_1, \ldots, \bo{c}_q \in (0, \infty)^2$ and put $w_l = \log(c_{l1}/c_{l2})$ for $l \in \cbr{1,\ldots,q}$. The points $\bo{c}_1, \ldots, \bo{c}_q$ identify the parameters $(m, \Gamma)$ in the sense of~\eqref{eq:identparam} if and only if $|w_j| \ne |w_k|$ for some $j, k \in \cbr{1,\ldots,q}$.
\end{proposition}

In words, the grid should contain two points $\bo{c}_j$ and $\bo{c}_k$ such that $\bo{c}_k$ lies neither on the ray through $\bo{c}_j$ nor on the ray through its mirror image $(c_{j2}, c_{j1})$. For instance, the points $(1,1)$ and $(2,1)$ identify the parameters, and so do $(1,3)$ and $(2,1)$, but not $(1,2)$ and $(2,1)$. The proof relies on Lemma~\ref{lem:identg} below.

\begin{proof}
    Let $\varphi = \Phi'$ be the standard normal density and let $\bar{\Phi} = 1 - \Phi$. For $w \in \reals$ and $\sigma > 0$, define
    \begin{equation}
        \label{eq:identg}
        g(w,\sigma)
        = e^{w/2} \, \bar{\Phi}\rbr{\frac{\sigma}{2} + \frac{w}{\sigma}}
        + e^{-w/2} \, \bar{\Phi}\rbr{\frac{\sigma}{2} - \frac{w}{\sigma}},
    \end{equation}
    and put $g(w,0) = e^{-|w|/2}$. Note that $g(w,\sigma) = g(-w,\sigma)$, reflecting the symmetry $\ell_{m,\Gamma}(x_1,x_2) = \ell_{m,\Gamma}(x_2,x_1)$. Write $\bo{c}_l = \nu_l \, (e^{w_l/2}, e^{-w_l/2})$ with $\nu_l = \sqrt{c_{l1}c_{l2}}$. For $m \in [0, 1]$ and $\Gamma \in [0, \infty)$, put
    \[
        \delta_l(m,\Gamma)
        = \ell_\perp(\bo{c}_l) - \ell_{m,\Gamma}(\bo{c}_l)
        = m \, \cbr{\ell_\perp(\bo{c}_l) - \ell_\Gamma(\bo{c}_l)}
        = m \, \nu_l \, g(w_l, \sqrt{\Gamma}),
    \]
    where, for $\Gamma = 0$, we used $x_1 + x_2 - \max(x_1,x_2) = \min(x_1,x_2)$. Equality of the stdf values $\ell_{m,\Gamma,l}$ is equivalent to equality of the values $\delta_l(m,\Gamma)$.

    \emph{Sufficiency.} Suppose $|w_j| < |w_k|$, and let $(m_1,\Gamma_1), (m_2,\Gamma_2) \in [0,1] \times [0,\infty)$ yield the same stdf values in all grid points, in particular in $\bo{c}_j$ and $\bo{c}_k$. Put $\delta_j = \delta_j(m_1,\Gamma_1) = \delta_j(m_2,\Gamma_2)$ and similarly $\delta_k$. Since $g > 0$ by Lemma~\ref{lem:identg}(i), we have $\delta_j(m, \Gamma) = 0$ if and only if $m = 0$. If $\delta_j = 0$, then $m_1 = m_2 = 0$. Otherwise, $m_1$ and $m_2$ are both positive, and the function
    \[
        h(\sigma) = \frac{g(w_k,\sigma)}{g(w_j,\sigma)}, \qquad \sigma \in [0, \infty),
    \]
    satisfies $h(\sqrt{\Gamma_1}) = h(\sqrt{\Gamma_2}) = \nu_j \delta_k / (\nu_k \delta_j)$. By Lemma~\ref{lem:identg}(ii)--(iii),
    \[
        \frac{\diff}{\diff\sigma} \log h(\sigma)
        = \frac{1}{S(w_j,\sigma)} - \frac{1}{S(w_k,\sigma)} > 0,
        \qquad \sigma > 0,
    \]
    and $h$ is continuous on $[0,\infty)$ by Lemma~\ref{lem:identg}(i). Hence, $h$ is strictly increasing on $[0,\infty)$, and thus injective, so that $\Gamma_1 = \Gamma_2$. Then also $m_1 = \delta_j / \cbr{\nu_j \, g(w_j, \sqrt{\Gamma_1})} = m_2$.

    \emph{Necessity.} Suppose $|w_l| = w$ for all $l \in \cbr{1,\ldots,q}$. Then $g(w_l,\point) = g(w, \point)$ and thus $\delta_l(m,\Gamma) = (\nu_l/\nu_1) \, \delta_1(m,\Gamma)$ for all $l$ and all $(m,\Gamma)$. It suffices to find two parameter pairs with the same value of $\delta_1$ that violate the right-hand side of~\eqref{eq:identparam}. Take $(m_1, \Gamma_1) = (1, 1)$ and $(m_2, \Gamma_2) = (g(w,1)/g(w,0), 0)$. By Lemma~\ref{lem:identg}(i), we have $0 < m_2 < 1$, and $\delta_1(m_2,\Gamma_2) = m_2 \, \nu_1 \, g(w, 0) = \nu_1 \, g(w,1) = \delta_1(m_1,\Gamma_1)$, while $m_1 \ne m_2$.
\end{proof}

In the following lemma, $R = \bar{\Phi}/\varphi$ denotes Mills' ratio.

\begin{lemma}
    \label{lem:identg}
    The function $g$ in~\eqref{eq:identg} has the following properties.
    \begin{enumerate}[label=(\roman*)]
        \item For every $w \in \reals$, the function $\sigma \mapsto g(w,\sigma)$ is positive, continuous and strictly decreasing on $[0, \infty)$, with $\lim_{\sigma\to\infty} g(w,\sigma) = 0$.
        \item For $w \in \reals$ and $\sigma > 0$, we have
        \[
            g(w,\sigma) = \varphi(\sigma/2) \, e^{-w^2/(2\sigma^2)} \, S(w,\sigma)
            \quad\text{and}\quad
            \frac{\partial}{\partial\sigma} \log g(w,\sigma) = - \frac{1}{S(w,\sigma)},
        \]
        where $S(w,\sigma) = R(\sigma/2 + w/\sigma) + R(\sigma/2 - w/\sigma)$.
        \item For every $\sigma > 0$, the function $w \mapsto S(w,\sigma)$ is strictly increasing in $|w|$.
    \end{enumerate}
\end{lemma}

\begin{proof}
    The key is the identity
    \[
        e^{w/2} \, \varphi\rbr{\frac{\sigma}{2} + \frac{w}{\sigma}}
        = e^{-w/2} \, \varphi\rbr{\frac{\sigma}{2} - \frac{w}{\sigma}}
        = \varphi(\sigma/2) \, e^{-w^2/(2\sigma^2)}.
    \]
    Together with $\bar{\Phi} = R \varphi$, it yields the first formula in~(ii). Since the derivatives of $\sigma/2 \pm w/\sigma$ with respect to $\sigma$ add up to one, the identity also yields $\partial g(w,\sigma)/\partial\sigma = - \varphi(\sigma/2) \, e^{-w^2/(2\sigma^2)}$, and thus the second formula in~(ii), as well as~(i), the limits of $g(w,\sigma)$ as $\sigma \downarrow 0$ and $\sigma \to \infty$ being elementary. Finally, $R(x) = \int_0^\infty e^{-xu - u^2/2} \diff u$ is strictly convex on $\reals$, so that $R(\sigma/2 + h) + R(\sigma/2 - h)$ is strictly increasing in $h \ge 0$, which is~(iii).
\end{proof}

\subsection{Recovery of the forest and its extreme directions}
\label{appendix:proof_recovery}

\begin{proof}[Proof of Corollary~\ref{cor:forest_recovery}]
    By Proposition~\ref{propo:tree_mst}, applied to each connected component of $\mathcal{F}$, the costs $\rho$ satisfy $\rho_{st} = 1$ if $s$ and $t$ belong to different components and $\rho_{st} < 1$ otherwise, and $\mathcal{F}_{V_i}$ is the unique minimum spanning tree on $V_i$ with respect to $\rho$, for every $i \in \cbr{1,\ldots,p}$. The weights $w = 1 - \rho$ thus satisfy~\eqref{eq:wab}, and $\treeset_\rho = \treeset^{\max}_w$. By Lemma~\ref{lem:MST_blocks}, a tree $\mathcal{T} = (V, E_{\mathcal{T}})$ belongs to $\treeset_\rho$ if and only if $\mathcal{T}_{V_i} = \mathcal{F}_{V_i}$ for all $i \in \cbr{1,\ldots,p}$. For such a tree, we have $E \subset E_{\mathcal{T}}$, and every edge in $E_{\mathcal{T}} \setminus E$ joins two nodes in different connected components of $\mathcal{F}$. By Proposition~\ref{corollary:stability_MST}, the probability of the event $\Omega_{n,1}$ that the estimated tree $\hat{\mathcal{T}} = (V, \hat{E}^{(0)})$ in Step~\ref{step:est_tree} has these two properties tends to one.

    Next, consider the event $\Omega_{n,2}$ on which the following statements hold simultaneously:
    \begin{itemize}
        \item $\hat{m}_{st} = 0$ for every pair $(s,t)$ of nodes in different connected components of $\mathcal{F}$;
        \item $\hat{m}_{st} = 1$ for every edge $(s,t) \in E$ with $m_{st} = 1$;
        \item $0 < \hat{m}_{st} < 1$ for every edge $(s,t) \in E$ with $0 < m_{st} < 1$.
    \end{itemize}
    For a pair $(s,t)$ of nodes in different connected components, the variables $X_s$ and $X_t$ are asymptotically independent, so $m_{st} = 0$ and $\pr\sbr{\hat{m}_{st} = 0} \to 1$ by Proposition~\ref{prop:consistency}(iii). For an edge $(s,t) \in E$ with $m_{st} = 1$, we have $\pr\sbr{\hat{m}_{st} = 1} \to 1$ by the same proposition. For an edge $(s,t) \in E$ with $0 < m_{st} < 1$, we have $\hat{m}_{st} \xrightarrow{\pr} m_{st}$ by Proposition~\ref{prop:consistency}(i), and thus $\pr\sbr{0 < \hat{m}_{st} < 1} \to 1$. Since there are only finitely many pairs, $\pr\sbr{\Omega_{n,2}} \to 1$.

    On the event $\Omega_{n,1} \cap \Omega_{n,2}$, Step~\ref{item:step_extr_dir_constr} removes precisely the edges in $\hat{E}^{(0)} \setminus E$, so that $\hat{\mathcal{F}} = \mathcal{F}$, and the set of edges $(s,t)$ of $\hat{\mathcal{F}}$ with $\hat{m}_{st} = 1$ coincides with the set of edges $(s,t) \in E$ with $m_{st} = 1$. By Proposition~\ref{propo:tree_ext_indep1}, applied to each connected component of $\mathcal{F}$ (Remark~\ref{remark:extensions_mixHR}), the set of extreme directions is determined by the forest and by the set of edges with mixture coefficient equal to one, via~\eqref{equa:cond_tree_ext}. It follows that $\hat{\mathcal{J}} = \mathcal{J}(\Lambda_V)$ on $\Omega_{n,1} \cap \Omega_{n,2}$, an event whose probability tends to one.
\end{proof}

\begin{remark}[Unpenalized refit and cross-validation]
\label{remark:refit_cv}
Corollary~\ref{cor:forest_recovery} concerns the estimator~\eqref{equa:estimator} with a deterministic penalization coefficient $\beta_n$. In practice (Algorithm~\ref{alg:bi_estim_2}), $\beta$ is selected by cross-validation over a grid $\cbr{\beta_{n,1}, \ldots, \beta_{n,g}}$, and if $0 < \hat{m}_{st} < 1$, the estimate is recomputed with $\beta = 0$. The corollary continues to hold for this procedure if $\beta_{n,j} = b_j k_n^{-1/2}$ for fixed $b_1, \ldots, b_g > 0$, as in our simulations (Appendix~\ref{sec:simu}) and in the case study (Appendix~\ref{app:tuning_casestudy}).

Indeed, each sequence $(\beta_{n,j})_n$ satisfies $\beta_{n,j} \to 0$ and~\eqref{equa:penalization_assumption}. Let $\Omega_{n,2}^{(j)}$ be the event $\Omega_{n,2}$ in the proof of Corollary~\ref{cor:forest_recovery} for the estimator with $\beta = \beta_{n,j}$, and let $\Omega_{n,3}$ be the event that the estimator with $\beta = 0$, whose consistency follows from Proposition~\ref{prop:consistency}(i) with $\beta_n = 0$, satisfies $0 < \hat{m}_{st} < 1$ for every edge $(s,t) \in E$ with $0 < m_{st} < 1$. Each of these finitely many events has probability tending to one, and hence so does their intersection. On this intersection, the conclusions on $\Omega_{n,2}$ hold for the estimate with the selected coefficient, whichever $j$ is selected: the refit is not triggered for pairs with $m_{st} \in \cbr{0,1}$, and for edges with $0 < m_{st} < 1$, it gives $0 < \hat{m}_{st} < 1$ again. The rest of the proof is unchanged.

For a grid that does not scale with $k_n^{-1/2}$, or for a selection rule that may leave the grid, the theory does not apply directly.
\end{remark}

\section{Algorithms}
\subsection{Estimation of the mixture \HR~forest model}
\label{sec:algo_forest}
Algorithm~\ref{alg:forest_estim} gives the estimation procedure of Section~\ref{subsec:estimation_algo} in pseudo-code, and Table~\ref{table:method&params} lists its methodological choices and tuning parameters.

\begin{table}[htbp]
\centering
\caption{Methods and tuning parameters of minimum spanning tree estimation and bivariate mixture \HR~model fitting.
}
\label{table:method&params}
\begin{tabularx}{\textwidth}{@{}>{\raggedright\arraybackslash\leftskip=1em}Xl@{}}
\toprule
\multicolumn{1}{@{}l}{Choice} & Options or notation \\
\midrule
\multicolumn{2}{@{}l}{\textit{Step~\ref{step:est_tree}: minimum spanning tree estimation~\citep{engelke2022structure}}} \\
\addlinespace[2pt]
Costs used to fit the minimum spanning tree & \makecell[tl]{empirical extremal correlation or\\ extremal variogram} \\
Tail fraction used to construct the spanning tree & $k_{\text{tree}}/n \in [0,1]$ \\
\addlinespace
\multicolumn{2}{@{}l}{\textit{Step~\ref{step:bi_estim_pseudoalg}: bivariate mixture \HR~estimation~\eqref{equa:estimator}}} \\
\addlinespace[2pt]
Tail fraction used for bivariate extremal estimation & $k_{\text{pair}}/n \in [0,1]$ \\
Grid of bivariate evaluation points & $\bo{c}_1, \ldots, \bo{c}_q$ \\
Penalization coefficient (cross-validation grid, number of folds) & $\beta \in \cbr{\beta_1, \ldots, \beta_g}$, $K$ \\
Penalization exponent & $0 < \alpha < 1$ \\
Upper bound for the variogram parameter & $\Gamma_+ > 0$ \\
\bottomrule
\end{tabularx}
\end{table}

\begin{algorithm}[htbp]
\caption{Estimation of the mixture \HR~forest model}
\label{alg:forest_estim}
      \hspace*{\algorithmicindent} \textbf{Input:}
    integers $n,\, K \in \mathbb{N}$ and $k_{\text{tree}}, k_{\text{pair}} \leq n$, points $\bo{c}_1,\ldots, \bo{c}_q \in (0,\infty)^2$, sample $\bX_{1} , \ldots , \bX_{n} \in [0, \infty)^d$ as in Section~\ref{subsec:estimation_algo}, reals $0 < \alpha<1$, $\Gamma_+ > 0$, $\cbr{\beta_1,\ldots, \beta_g} \in [0,\infty)^g$ and starting point $(m_0 , \Gamma_0) \in [0,1] \times (0, \Gamma_+]$.\\
    \hspace*{\algorithmicindent} \textbf{Output:} estimated forest $\hat{\mathcal{F}}$ and extreme directions $\hat{\mathcal{J}}$.
\begin{algorithmic}[1]
\State \label{step:tree_recov} Let $\hat{\mathcal{T}} = (V, \hat{E}^{(0)})$ be the minimum spanning tree obtained as in~\citet{engelke2022structure}, with tail fraction $k_{\text{tree}}/n$. \Comment{See the \texttt{emst()} function from the \texttt{R} package \texttt{graphicalExtremes} \citep{engelke2024package}.}
\State Set $\hat{E} \leftarrow \hat{E}^{(0)}$.
\For {each edge $(s,t) \in \hat{E}^{(0)}$}
\State \label{step:bi_estim} Define the estimator $(\hat{m}_{st}, \hat{\Gamma}_{st})$ as the output of Algorithm~\ref{alg:bi_estim_2} with inputs: sample size $n \in \mathbb{N}$, integers $k_{\text{pair}} \leq n$ and $K  \in \mathbb{N}$, points $\bo{c}_1,\ldots, \bo{c}_q \in (0,\infty)^2$, sample $\bX_{1, st} , \ldots , \bX_{n,st} \in [0, \infty)^2$, reals $0 <\alpha<1$, $\Gamma_+ > 0$, $\cbr{\beta_1,\ldots, \beta_g} \in [0,\infty)^g$ and starting point $(m_0 , \Gamma_0)$.
\If {$\hat{m}_{st}=0$}
\State Remove the edge $(s,t)$, that is, $\hat{E} \leftarrow \hat{E} \setminus \cbr{\rbr{s,t}}$.
\EndIf
\EndFor
\State Set $\hat{\mathcal{F}} = (V, \hat{E})$ and let $\hat{\mathcal{T}}_1,\ldots , \hat{\mathcal{T}}_{\hat{p}}$ be its connected components, with edge sets $\hat{E}_1, \ldots, \hat{E}_{\hat{p}}$. \Comment{See the function \texttt{components()} from the \texttt{R} package \texttt{igraph}~\citep{csardi2013package}.}
\For{$i \in \cbr{1,\ldots , \hat{p}}$}
\[
\hat{\mathcal{J}}_i = \textsc{EDC}\rbr{\hat{\mathcal{T}}_i , (\hat{m}_{st} : \, (s,t) \in \hat{E}_i) }
\text{ (see Algorithm~\ref{alg:EDC})}
\]
\EndFor
\State Define $\hat{\mathcal{J}} = \bigcup_{i=1}^{\hat{p}} \hat{\mathcal{J}}_i$.
\State \Return($\hat{\mathcal{F}}, \hat{\mathcal{J}}$).
\end{algorithmic}
\end{algorithm}

\subsection{Sub-algorithms for Algorithm~\ref{alg:forest_estim}}
\label{sec:sub_alg_1}
\begin{algorithm}
\caption{Estimation of the bivariate mixture \HR~model for a single penalization parameter $\beta \geq 0$}
\label{alg:bi_estim}
      \hspace*{\algorithmicindent} \textbf{Input:}
    sample size $n \in \mathbb{N}$, integer $ k \leq n$, points $\bo{c}_1,\ldots, \bo{c}_q \in (0,\infty)^2$, bivariate sample $\mathcal{S}=\bX_{1} , \ldots , \bX_{n} \in [0, \infty)^2$, reals $0 <\alpha<1$, $\Gamma_+ > 0$, $\beta \geq 0$ and starting point $(m_0 , \Gamma_0) \in [0,1] \times (0, \Gamma_+]$.\\
    \hspace*{\algorithmicindent} \textbf{Output:} estimate $(\hat{m}, \hat{\Gamma}) \in [0,1] \times [0, \Gamma_+]$ of the bivariate mixture \HR~model.
\begin{algorithmic}[1]
\State Compute the bivariate empirical stdf estimates
$  \rbr{\hat{\ell}_{n,\, k}\rbr{\bo{c}_l} }_{l=1,\ldots,q}$ based on the sample $\mathcal{S}$. \Comment{See \citet[Eq.~(3.1)]{Ei12}.} \label{step:stdf_calculus3}
\State Compute $(\hat{m}, \, \hat{\Gamma} ) \in [0,1] \times [0, \Gamma_+]$ as the solution of the minimization problem~\eqref{equa:estimator} with upper bound $\Gamma_+$, penalization coefficient $\beta$, penalization exponent $\alpha$ and starting point $(m_0 , \Gamma_0)$.
\label{step:estim_1}
\State \Return($\hat{m}, \hat{\Gamma}$).
\end{algorithmic}
\end{algorithm}

\begin{algorithm}[H]
\caption{Bivariate $K$-fold cross-validation score for a penalization parameter $\beta \geq 0$}
\label{alg:cross_validation_1}
    \hspace*{\algorithmicindent} \textbf{Input:}
    integers $n, \, k \leq n$  and $K \in \mathbb{N}$, points $\bo{c}_1,\ldots, \bo{c}_q \in (0,\infty)^2$, bivariate sample $\mathcal{S}=\bX_{1} , \ldots , \bX_{n} \in [0, \infty)^2$, reals $0 < \alpha < 1$, $\Gamma_+ > 0$, $\beta \geq 0$ and starting point $(m_0 , \Gamma_0) \in [0,1] \times (0, \Gamma_+]$.\\
    \hspace*{\algorithmicindent} \textbf{Output:} cross-validation score associated with the penalization parameter $\beta$.
\begin{algorithmic}[1]
\State Split the sample $\mathcal{S}$ into $K$ approximately equal-sized folds $\mathcal{S}_1,\ldots,\mathcal{S}_K$.
\For {each fold $i \in \cbr{1,\ldots,K}$}
\State \textbf{Validation set:} set $\mathcal{S}_i$ as the validation set.
\State \textbf{Training set:} set $\mathcal{S} \setminus \mathcal{S}_i$ (all other folds) as the training set.
\State Compute the empirical stdf estimates
$  \rbr{\widehat{\ell}_{\lfloor n/K \rfloor,\, \lfloor k/K \rfloor}^{\,(i)}\rbr{\bo{c}_l} }_{l=1,\ldots,q}$ based on the sample $\mathcal{S}_i$. \Comment{See \citet[Eq.~(3.1)]{Ei12}.}
\State Compute $\rbr{\hat{m}^{(-i)}  , \hat{\Gamma}^{(-i)}}$ as the output of Algorithm~\ref{alg:bi_estim} with parameters: sample size $\lfloor n(K-1)/K \rfloor $, integer $\lfloor  k(K-1)/K \rfloor$, points $\bo{c}_1,\ldots, \bo{c}_q$, sample $\mathcal{S} \setminus \mathcal{S}_i$, reals $\alpha$, $\Gamma_+$ and $\beta$ and starting point $(m_0 , \Gamma_0)$.

\State Evaluate the trained model on the validation set via the $i$-th score
\begin{equation*}
    \CV^{\,(-i)}(\beta)= \sum_{l=1}^q
\cbr{\widehat{\ell}_{\lfloor n/K \rfloor ,\,\lfloor k/K \rfloor }^{\,(i)}\rbr{\bc_l}- \ell\rbr{\bc_l; \rbr{\widehat{m}^{(-i)}, \widehat{\Gamma}^{(-i)} }  }}^2.
\end{equation*}
\EndFor
\State Compute the average cross-validation score along all folds via
\begin{equation*}
\CV(\beta)= \sum_{i=1}^{K} \CV^{\,(-i)}(\beta)/K.
\end{equation*}
\State \Return($\CV(\beta)$).
\end{algorithmic}
\end{algorithm}

\begin{algorithm}[H]
\caption{Estimation of the bivariate mixture \HR~model for a grid $\cbr{\beta_1 ,\ldots, \beta_g}$ of penalization parameters}
\label{alg:bi_estim_2}
      \hspace*{\algorithmicindent} \textbf{Input:}
    sample size $n \in \mathbb{N}$, integers $ k \leq n$ and $K  \in \mathbb{N}$, points $\bo{c}_1,\ldots, \bo{c}_q \in (0,\infty)^2$, bivariate sample $\mathcal{S}=\bX_{1} , \ldots , \bX_{n} \in [0, \infty)^2$, reals $0 <\alpha<1$, $\Gamma_+ > 0$, $\cbr{\beta_1 ,\ldots , \beta_g} \in [0,\infty)^g $ and starting point $(m_0 , \Gamma_0) \in [0,1] \times (0, \Gamma_+]$.\\
    \hspace*{\algorithmicindent} \textbf{Output:} estimate $(\hat{m}, \hat{\Gamma}) \in [0,1] \times [0, \Gamma_+]$ of the bivariate mixture \HR~model.
\begin{algorithmic}[1]
\State Let $\CV(\beta)$ denote the cross-validation score for $\beta \in \cbr{\beta_1,\ldots, \beta_g}$ as defined in Algorithm~\ref{alg:cross_validation_1}.
\State Define $\beta^{*}= \argmin_{\beta \in \cbr{\beta_1,\ldots, \beta_g}} \CV(\beta) $.
\State Compute $(\hat{m}  , \hat{\Gamma})$ as the output of Algorithm~\ref{alg:bi_estim} with parameters: sample size $n $, integer $k$, points $\bo{c}_1,\ldots, \bo{c}_q$, bivariate sample $\mathcal{S}$, reals $\alpha$, $\Gamma_+$, $\beta^{*}$ and starting point $(m_0 , \Gamma_0)$.
\If{$0 < \hat{m} < 1$}
\State Recompute $(\hat{m}  , \hat{\Gamma})$ as the output of Algorithm~\ref{alg:bi_estim} with the same parameters, except $\beta = 0$ and starting point $(\hat{m}, \hat{\Gamma})$. \Comment{Unpenalized refit, which removes the shrinkage of $\beta^{*}$.}
\EndIf
\State \Return($\hat{m}, \hat{\Gamma}$).
\end{algorithmic}
\end{algorithm}

\subsection{Algorithm to simulate from a mixture \HR~forest max-stable random vector}
\label{sec:HR_forest_sim}
Let $\mathcal{F}=(V,E)$ be a forest and let $\{(m_{st},\Gamma_{st}):(s,t)\in E\}$ be the bivariate coefficients as in Section~\ref{sec:mix_HR_graph}. Denote by $\bY$ the mixture Hüsler–Reiss forest graphical model on $\mathcal{F}$ with coefficient matrix $A$ and variogram matrix $\Gamma$ constructed as in Corollary~\ref{cor:mixture_HR_block} and let $\Lambda_V$ be its exponent measure. In this section, we will simulate a max-stable random vector $\bM$ with unit \FR~margins and exponent measure $\Lambda_V$.

Write $V=V_1\cupdot V_2\cupdot\cdots\cupdot V_p$ for the partition of $V$ inducing the connected-component subtrees of $\mathcal{F}$. Since $\bY$ satisfies the global Markov property w.r.t.\ $\mathcal{F}$, one has $\Lambda_V\{\by \in \EE_V: \, \by_{V_i}\neq\bzero_{V_i}, \, \by_{V_j}\neq\bzero_{V_j}\}=0$ if $i\neq j$, and hence by \citet[Proposition~5.1 and Corollary~8.2]{engelke2025graphical} the subvectors $\bM_{V_1},\ldots, \bM_{V_p}$ are independent. Consequently, we may simulate each $\bM_{V_i}$ separately, reducing to the case where $\mathcal{F}$ is a single tree. From here on assume $\mathcal{F}$ is a tree.

Simulation of $\bM$ proceeds in two stages:
\begin{compactenum}
      \item construct the full coefficient matrix $A$ and variogram matrix $\Gamma$ from the edge-wise pairs $(m_{st},\Gamma_{st})$. The variogram is completed by the function \texttt{completeGamma()} in the \texttt{graphicalExtremes} package \citep{engelke2024package}, and $A$ is assembled by Algorithm~\ref{alg:coeff_matrix};
  \item given $A$ and $\Gamma$, simulate a mixture Hüsler–Reiss max-stable vector via Algorithm~\ref{alg:simulate_mix_HR}.
\end{compactenum}

\begin{algorithm}[H]
\caption{Simulation of a max-stable random vector with mixture \HR~exponent measure}
\label{alg:simulate_mix_HR}
\hspace*{\algorithmicindent} \textbf{Input:}
matrices \( A=\rbr{a_{jk}}_{j \leq d , \, k \leq r} \in \mathcal{M}_{d,r}([0,1]) \) and \( \Gamma \in \mathcal{M}_{d,d}([0,\infty)) \).\\
\hspace*{\algorithmicindent} \textbf{Output:}
max-stable random vector with unit-\FR~margins and mixture \HR~exponent measure $\Lambda_V$ with matrices $A$ and $\Gamma$.
\begin{algorithmic}[1]
\State Define the symmetric matrix $\Sigma \in \mathcal{M}_{d,d}(\mathbb{R})$, given by $\Sigma_{jk}= \Gamma_{jk}/4$, for each $j , k \leq d$.
\State Initialize a list \( \Tilde{Z}=\cbr{\Tilde{\bo{Z}}_1,\ldots, \Tilde{\bo{Z}}_r   } \), where each $\Tilde{\bo{Z}}_k \in \reals^d$ is initialized as a zero vector.
\For{each \( k \in \{1, \dots, r\} \)}
    \State Define \( J_k \gets \{ j \in V : a_{jk} > 0 \} \), the signature of the $k$-th column of $A$.
    \State Let \( l_k = |J_k| \) be the size of \( J_k \)
    \If{ $l_k=1$, that is, $J_k= \cbr{j}$ is a singleton}
        \State Set $\Tilde{Z}_{k,j}$, the $j$-th component of $\Tilde{\bo{Z}}_k$, to \( -a_{jk}/ \log(U)  \), where \( U \sim \mathcal{U}(0,1) \).
    \ElsIf{\( l_k > 1 \)}
        \State Extract the submatrix \( \Gamma_{J_k} \) from \( \Gamma \).
        \State Define a vector $\bo{Z}_k \in \reals^d$ and initialize it as the zero vector
        \State Set $\bo{Z}_{k,J_k} = (Z_{k,j})_{j \in J_k}$ to a max-stable \HR~random vector with unit-\FR~margins and variogram matrix $\Gamma_{J_k}$.
        \Comment{\textbf{Refer to Algorithms~1 and~2 in \citet{dombry2016asymptotic}, as well as the \texttt{rmev()} function from the \texttt{mev} \textsf{R} package, where the squared coefficient matrix \( \lambda^2 \) is defined as \( \lambda^2 = \Gamma / 4 \).
} }
        \State Set $\Tilde{Z}_{k,j}= a_{jk} Z_{k,j}$, for each $j \in J_k$
    \EndIf
\EndFor
\State Compute $M_j = \max \cbr{\Tilde{Z}_{1,j} , \ldots , \Tilde{Z}_{r,j}}$, for each $j \in \cbr{1,\ldots , d}$.
\State \Return \( \bM \).
\end{algorithmic}
\end{algorithm}

\begin{algorithm}[H]
\caption{\textsc{CoeffConstruction(CS)} - Computation of an extreme direction coefficient}
\label{alg:coeff_construction}
\hspace*{\algorithmicindent} \textbf{Input:}
tree $\mathcal{T}=(V , E)$, coefficient vector $\bo{m}=\rbr{m_{st} : \, (s,t) \in  E} \in (0,1]^{\lvert E \rvert}$, a non-empty set $J \subset V$ such that $\mathcal{T}_J$ is connected.\\
\hspace*{\algorithmicindent} \textbf{Output:} coefficient \( a_{\cdot J} \) as in~\eqref{equa:matrixA}.

\begin{algorithmic}[1]
\State Initialize \( a_{\cdot J} \gets 1 \).
\State Extract edge set $E \subset V \times V$ from $\mathcal{T}$.
\Comment{See for instance the function \texttt{E()} from the \texttt{R} package \texttt{igraph} \citep{csardi2013package}.}
\For{each edge \( (s,t) \in E \)}
    \If{ \( s \in J  \) or \( t \in J \) }
        \If{ \( s,t \in J \) }
            \State \( a_{\cdot J } \gets a_{\cdot J } \cdot m_{st} \).
        \Else
            \State \( a_{\cdot J } \gets a_{\cdot J } \cdot (1 - m_{st}) \).
        \EndIf
    \EndIf
\EndFor
\State \Return \( a_{\cdot J } \).
\end{algorithmic}
\end{algorithm}

\begin{algorithm}[H]
\caption{\textsc{GetAllConnectedSubgraphs (GACS)} - Extract the index sets of all connected subgraphs}
\label{alg:get_connected_subgraphs}
\hspace*{\algorithmicindent} \textbf{Input:} graph \( \cG = (V, E) \) with nodes $V = \cbr{v_1, \ldots, v_p}$. \\
\hspace*{\algorithmicindent} \textbf{Output:} list $\mathcal{S}$ of the sets $J \subset V$, $J \neq \emptyset$, such that $\cG_J$ is connected, each listed once.
\begin{algorithmic}[1]
\Procedure{Extend}{$J, N, F$} \Comment{$J$: current connected set; $N$: candidate neighbors of $J$; $F$: forbidden nodes.}
\State Append $J$ to $\mathcal{S}$.
\State $F' \gets F$ \Comment{Local copy: the updates below do not affect $F$ in the calling procedure.}
\For{each $u \in N$, in order}
    \If{$u \notin F'$}
        \State $N' \gets (N \setminus \cbr{u}) \cup \rbr{\mathrm{ne}(u) \setminus (J \cup F')}$ \Comment{$\mathrm{ne}(u)$: neighbors of $u$ in $\cG$.}
        \State \Call{Extend}{$J \cup \cbr{u}, N', F'$}
        \State $F' \gets F' \cup \cbr{u}$ \Comment{All connected sets containing $J \cup \cbr{u}$ have been listed.}
    \EndIf
\EndFor
\EndProcedure
\State Initialize an empty list $\mathcal{S}$ and $F \gets \emptyset$.
\For{$i = 1, \ldots, p$}
    \State \Call{Extend}{$\cbr{v_i}, \mathrm{ne}(v_i) \setminus F, F$}
    \State $F \gets F \cup \cbr{v_i}$ \Comment{All connected sets containing $v_i$ have been listed.}
\EndFor
\State \Return \( \mathcal{S} \).
\end{algorithmic}
\end{algorithm}

\begin{algorithm}[H]
\caption{\textsc{MatrixCoeffConstruction(MCS)} - Construction of the coefficient matrix \( A \)}
\label{alg:coeff_matrix}
\hspace*{\algorithmicindent} \textbf{Input:}
tree $\mathcal{T}=(V , E)$, coefficient vector $\bo{m}=\rbr{m_{st} : \, (s,t) \in  E} \in (0,1]^{\lvert E \rvert}$. \\
\hspace*{\algorithmicindent} \textbf{Output:}
coefficient matrix $A \in \mathcal{M}_{d,r}([0,1])$ as in Proposition~\ref{propo:tree_ext_indep1}.

\begin{algorithmic}[1]
\State Compute the index sets of all connected subgraphs \( \mathcal{S} = \textsc{GACS} (\mathcal{T}) \)  as defined in Algorithm~\ref{alg:get_connected_subgraphs}.
\State Initialize an empty ordered list \( \bo{a} \) to store nonzero coefficients.
\State Initialize an empty ordered list \( \mathcal{J} \) to store corresponding extreme directions.
\State Let \( k \gets 1 \).  \Comment{$k$ represents index for nonzero coefficients.}

\For{each  \( J \in \mathcal{S} \)}
    \State Compute \( a \gets \textsc{CS}(\mathcal{T}, \bo{m}, J) \) as defined in Algorithm~\ref{alg:coeff_construction}.
    \If{\( a \neq 0 \)}
        \State Append $a$ to $\bo{a}$.
        \State Append $J$ to $\mathcal{J}$.
        \State Update \( k \gets k + 1 \).
    \EndIf
\EndFor

\State Let \( r \gets k - 1 \) be the number of extreme directions.
\State Initialize a matrix \( A \in \mathcal{M}_{d,r}([0,1]) \) with zeros.

\For{each \( k \in \{1, \dots, r\} \)}
    \For{each \( j \in \mathcal{J}_k \)}
        \State Set \( A[j, k] \gets a_k \).
    \EndFor
\EndFor

\State \Return \( A \).
\end{algorithmic}
\end{algorithm}

\begin{algorithm}[H]
\caption{\textsc{ExtremeDirectionsConstruction(EDC)}: Construction of extreme directions associated with a mixture \HR~forest model}
\label{alg:EDC}
\hspace*{\algorithmicindent} \textbf{Input:} Tree $\mathcal{T}=(V , E)$ and coefficients $\rbr{\hat{m}_{st}: \, (s,t) \in E}$.\\
\hspace*{\algorithmicindent} \textbf{Output:} Set of extreme directions $\mathcal{J}$
\begin{algorithmic}[1]
\State Define $E_1 \gets \emptyset$ and $\mathcal{J} \gets \emptyset$
\For{$(s,t) \in E$}
    \If{$\hat{m}_{st} = 1$}
        \State Append $(s,t)$ to $E_1$
    \EndIf
\EndFor
\State Compute the list $\mathcal{S}$ of all subsets of $V$ inducing connected subgraphs of $\mathcal{T}$:
\[
\mathcal{S} \gets \textsc{GACS}(\mathcal{T}) \text{ (see Algorithm~\ref{alg:get_connected_subgraphs})}
\]
\For{$J \in \mathcal{S}$}
    \State $\text{Test} \gets \text{True}$
    \For{$(s,t) \in E_1$}
        \If{($s \in J$ and $t \notin J$) or ($s \notin J$ and $t \in J$)}
            \State $\text{Test} \gets \text{False}$
            \State \textbf{break} \Comment{Exit inner loop early}
        \EndIf
    \EndFor
    \If{$\text{Test} = \text{True}$}
        \State Append $J$ to $\mathcal{J}$
    \EndIf
\EndFor
\State \Return $\mathcal{J}$
\end{algorithmic}
\end{algorithm}

\section{Simulation study}
\label{sec:simu}
The estimation of the mixture \HR~forest model given in Section~\ref{sec:estimation} recovers asymptotically both the underlying forest structure and extreme directions. In this section, we study the finite sample behavior of this estimation on simulated data.

A random forest \(\mathcal{F}=(V,E)\) is generated by first randomly partitioning the \(d\) vertices into disjoint subsets of size at most \(d_{\max}\leq d\). For each subset of size \(1 < k  \leq d_{\max}\), a random tree is sampled uniformly from the set of all trees on \(k\) vertices. The resulting forest is obtained by taking the union of these trees, yielding a collection of disconnected tree components and possible isolated vertices. Throughout the whole section, we simulate $n$ samples $\bX_1, \ldots , \bX_n$ of i.i.d.~copies of a random vector $\bX$ in the domain of attraction of a max-stable random vector $\bM$ with \FR~margins and exponent measure density $\lambda_V$ which is a mixture \HR~forest model with respect to $\mathcal{F}$ with coefficient matrix $A \in \mathcal{M}_{d,r}([0,1])$ and generalized variogram matrix $\Gamma \in  \mathcal{M}_{d,d}([0,\infty])$; see  Section~\ref{sec:mix_HR_graph}. To do so, a common way is to add a lighter-tailed noise~\citep{engelke2022structure, einmahl2016m}. More precisely,
\begin{equation}
\label{equa:perturb_model}
    \bX_i = \bM_i + \bN_i , \quad \bN_i \indep \bM_i , \quad i = 1 , \ldots , n,
\end{equation}
where $\bM_i$ is a copy of $\bM$ and $\bN_i$ is a noise vector. We consider the case where $\bN_i$ has independent entries with \FR~margins. We choose $\pr(M_{ij} \leq x) = \exp(-1/x)$ and $\pr(N_{ij} \leq x) = \exp(-1/x^2), \, x > 0 , \, j \in V$.

As shown in Equations~\eqref{equa:varioij} and~\eqref{equa:matrixA},  the matrices $A$ and $\Gamma$ associated with $\lambda_V$ are determined by the bivariate coefficients on each edge of the random forest $\mathcal{F}$, that is, $\cbr{(m_{st} , \Gamma_{st}) : \, (s,t ) \in E}$. Here, these coefficients are generated as
\begin{equation}
    \Gamma_{st} \sim \Unif([0.2 ,\, 1]),
    \qquad
    m_{st} = U_{st} + (1 - U_{st})\, V_{st},
\end{equation}
where $U_{st} \sim \text{Bernoulli}(0.5)$ and $V_{st} \sim \Unif([0.2 ,\, 0.8])$, all independent over the edges; thus $m_{st} = 1$ with probability $0.5$. In the bivariate fits, $\Gamma$ is restricted to the interval $[0.2, 1]$; see the paragraph on the bounds on $\Gamma$ in Appendix~\ref{appendix:simu}.
As performance measures, we consider the initial tree recovery error, defined as the probability that the minimum spanning tree estimator $\hat{\mathcal{T}} = (V , \hat{E}^{(0)})$ at Step~\ref{step:tree_recov} of Algorithm~\ref{alg:forest_estim} does not recover all edges of the true forest $\mathcal{F} = (V,E)$
\begin{equation}
\label{equa:ITRE}
    \ITRE =\expec_{\mathcal{F}= (V , E)} \pr\big(E \not\subset \hat{E}^{(0)}\big).
\end{equation}
The second measure is the average proportion of wrongly estimated edges in the output forest $\hat{\mathcal{F}} = (V,\hat{E})$ of Algorithm~\ref{alg:forest_estim}, a normalized version of the structural Hamming distance (SHD) \citep[e.g.,][]{engelke2022structure,tsamardinos2006max}, which we call the structural Hamming distance for short,
\begin{equation}
\label{equa:SHD}
    \SHD = \expec_{\mathcal{F} = (V , E)}
    \expec \rbr{\frac{\lvert \hat{E} \symdif E \rvert}{\lvert \hat{E} \cup E \rvert}},
\end{equation}
with $A \symdif B = (A \cup B) \setminus (A \cap B)$ the symmetric difference between sets $A$ and $B$ and the convention $0/0 = 0$; the ratio inside the expectation is the Jaccard distance between $\hat{E}$ and $E$. The third measure is the average proportion of wrongly estimated extreme directions, called the extreme directions recovery distance \citep{mourahib2025penalized},
\begin{equation}
\label{equa:EDRD}
    \EDRD = \expec_{\mathcal{J} = \mathcal{J}(\mathcal{F} , A )}
    \expec \rbr{\frac{\lvert \hat{\mathcal{J}} \symdif \mathcal{J} \rvert}{\lvert \hat{\mathcal{J}} \cup \mathcal{J} \rvert}},
\end{equation}
where $\hat{\mathcal{J}}$ denotes the set of estimated extreme directions, and $\mathcal{J}(\mathcal{F}, A)$ denotes the set of extreme directions of $\lambda_V$. We recall that, by Proposition~\ref{propo:tree_ext_indep1}, this set is determined by $\mathcal{F}$ and $A$. Note that for each measure, the outer expectation signifies that the forest $\mathcal{F}$ and the coefficient matrix $A$ are randomly generated in each repetition. Each experiment is repeated $300$ times to estimate these measures empirically, except in the study of the dimension below, which is based on $297$ repetitions.

Note that the choice of the minimization algorithm used to solve~\eqref{equa:estimator}, the choice of starting points for this optimization, and the selection of tuning parameters (those not detailed here) are discussed in more detail in Section~\ref{appendix:simu}. Finally, the maximum number $d_{\max}$ of nodes on each connected component of $\mathcal{F}$ is set to $d_{\max} = 5$.

\begin{figure}[H]
    \centering
        \includegraphics[width=0.5\textwidth]{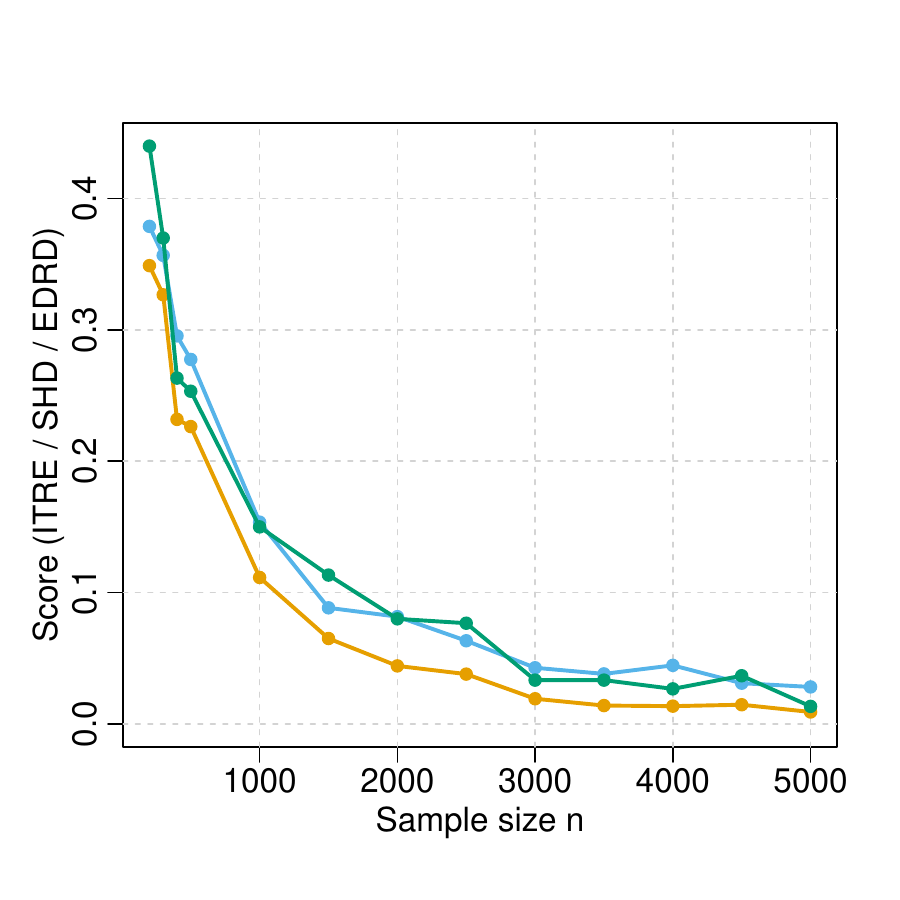}
  \caption{ \label{fig:effect_sample_size2}    Structural Hamming distance (orange), extreme directions recovery distance (blue), and initial tree recovery error (green) for a mixture \HR~forest model ($\mathbf{M}$) perturbed by independent noise ($\mathbf{N}$) as in~\eqref{equa:perturb_model}, in dimension $d=10$. The curves are shown as functions of the sample size $n$.
  }
\end{figure}

In what follows, the minimum spanning tree in Step~\ref{step:est_tree} is computed with the combined empirical extremal variogram~\citep[Section~4]{engelke2022structure} as costs. Table~\ref{table:method&params} lists alternative costs; in a preliminary simulation with a fixed $20$-dimensional forest, the minimum spanning tree based on the empirical extremal variogram missed fewer edges of the forest than the one based on the empirical extremal correlation, in line with \citet[Section~5]{engelke2022structure}.
Step~\ref{step:est_tree} only needs the minimum spanning tree to contain all edges of the forest $\mathcal F$, since edges between connected components are removed in the subsequent steps. By Lemma~\ref{lem:MST_blocks}, this holds when the costs between connected components exceed those within, and the restriction of the minimum spanning tree to each connected component is that component's tree. In the simulations of \citet[Section~5]{engelke2022structure} with independent noise, the structure recovery error of the combined empirical variogram remains close to zero up to $k/n = 1$, that is, when the whole sample is used, for sample sizes $n \geq 1000$. We therefore use nearly the whole sample, setting $k_{\text{tree}}/n = 1 - n^{-0.7}$; in our setting, the initial tree recovery error~\eqref{equa:ITRE} decreases from about $0.25$ at $n = 500$ to below $0.05$ for $n \geq 3\,000$ (Figure~\ref{fig:effect_sample_size2}), so that this choice is mainly suited to moderate and large samples.

\begin{figure}[H]
    \centering
        \begin{minipage}[t]{0.48\textwidth}
        \includegraphics[width=1\textwidth]{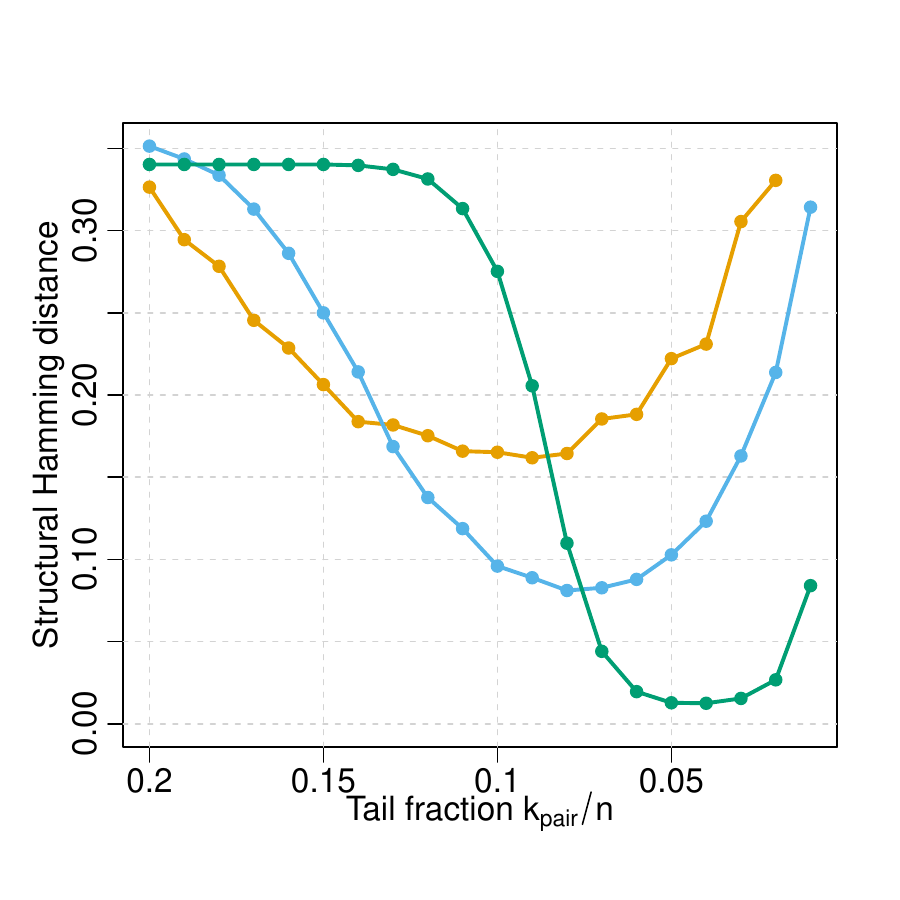}
    \end{minipage}
    \begin{minipage}[t]{0.48\textwidth}
        \includegraphics[width=1\textwidth]{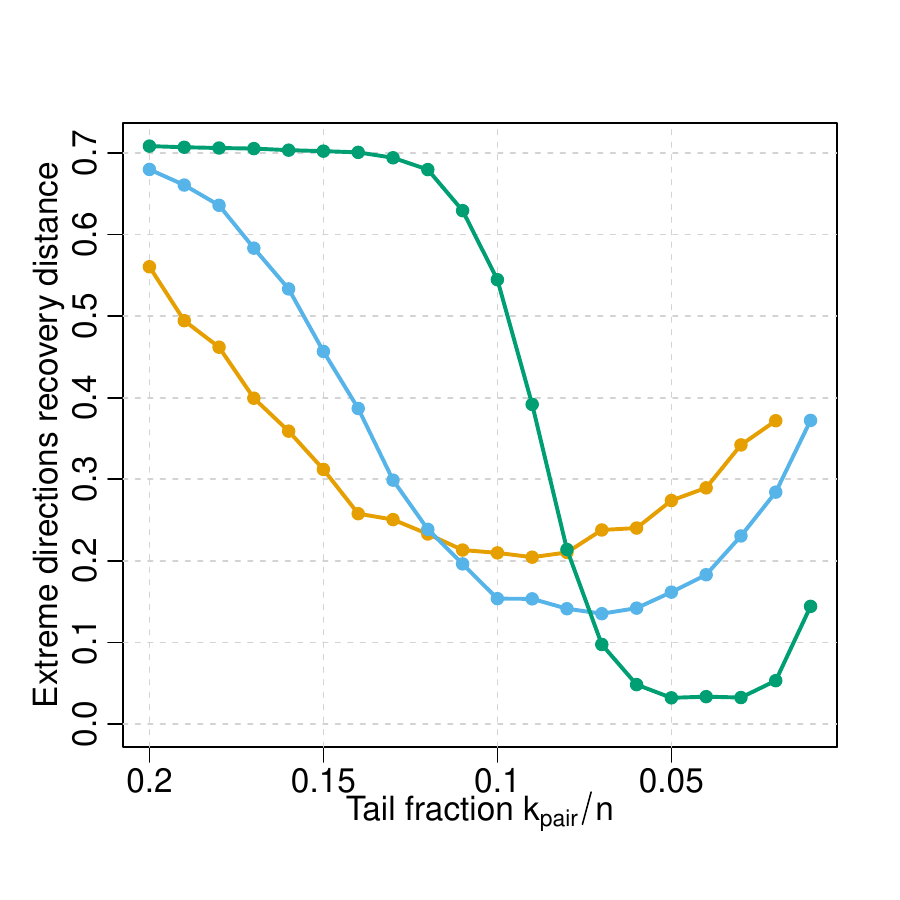}
    \end{minipage}%
    \caption{\label{Figure:effectkn1}
    Structural Hamming distance (left) and extreme directions recovery distance (right) of a mixture \HR~forest model ($\bM$) and independent noise ($\bN$) as in~\eqref{equa:perturb_model} in dimension $d = 10$. Curves are presented as a function of the tail fraction $k_{\text{pair}}/n$ with different sample sizes $n = 500$ (orange), $n = 1 \, 000$ (blue) and $n=5 \, 000$ (green).   }
\end{figure}

We first investigate the choice of the tail fraction $k_{\text{pair}}/n$, where we recall that $k_{\text{pair}}$ is the number of extreme observations used to compute the empirical stdf in~\eqref{equa:estimator}. See Figure~\ref{Figure:effectkn1}. In this study and the two below, the penalization parameter $\beta_n$ is selected by $K=10$-fold cross-validation over $30$ values, equally spaced on the logarithmic scale between $\beta_n^{*}/10$ and $10\beta_n^{*}$, where $\beta_n^{*}=0.1/\sqrt{k_{\text{pair}}}$ satisfies the assumption in~\eqref{equa:penalization_assumption}.

For each sample size, both distances in Figure~\ref{Figure:effectkn1} are U-shaped in $k_{\text{pair}}/n$. A small tail fraction leaves too few exceedances to estimate the bivariate parameters, whereas a large one includes observations in which the lighter-tailed noise $\bN$ is not negligible, which biases the empirical stdf away from that of $\bM$. As $n$ grows, the minimum decreases and moves to smaller tail fractions: the structural Hamming distance is smallest, at about $0.16$, for $k_{\text{pair}}/n \approx 0.09$ when $n = 500$, and at about $0.01$ for $k_{\text{pair}}/n \approx 0.04$ when $n = 5\,000$, in line with the requirements $k_{\text{pair}} \to \infty$ and $k_{\text{pair}}/n \to 0$ of Section~\ref{sec:estimation}. The extreme directions recovery distance is more sensitive to a too large tail fraction than the structural Hamming distance: for $n = 5\,000$ and $k_{\text{pair}}/n \geq 0.12$, it levels off at about $0.7$, against about $0.34$ for the structural Hamming distance, since a single wrongly estimated edge can change several extreme directions.

We evaluate the three performance measures as functions of the sample size $n$. For each value of $n$, the number of extreme observations is set to $k_{\text{pair}} = \lfloor n \cdot 0.05 \rfloor $. The penalization parameter $\beta_n$ is selected as described above. See Figure~\ref{fig:effect_sample_size2}.

All three measures decrease with $n$ in Figure~\ref{fig:effect_sample_size2}, from between $0.35$ and $0.44$ at $n = 200$ to below $0.05$ for $n \geq 3\,000$. The initial tree recovery error is the largest of the three for $n \leq 300$ and of the same order as the extreme directions recovery distance for larger $n$. Since the output forest is obtained by removing edges from the minimum spanning tree, an edge of $\mathcal F$ missed at Step~\ref{step:tree_recov} cannot be recovered in the subsequent steps, so errors of the tree step propagate to the output forest.

\begin{figure}[htbp]
    \centering
    \begin{minipage}[c]{0.45\textwidth}
        \centering
        \includegraphics[width=\textwidth]{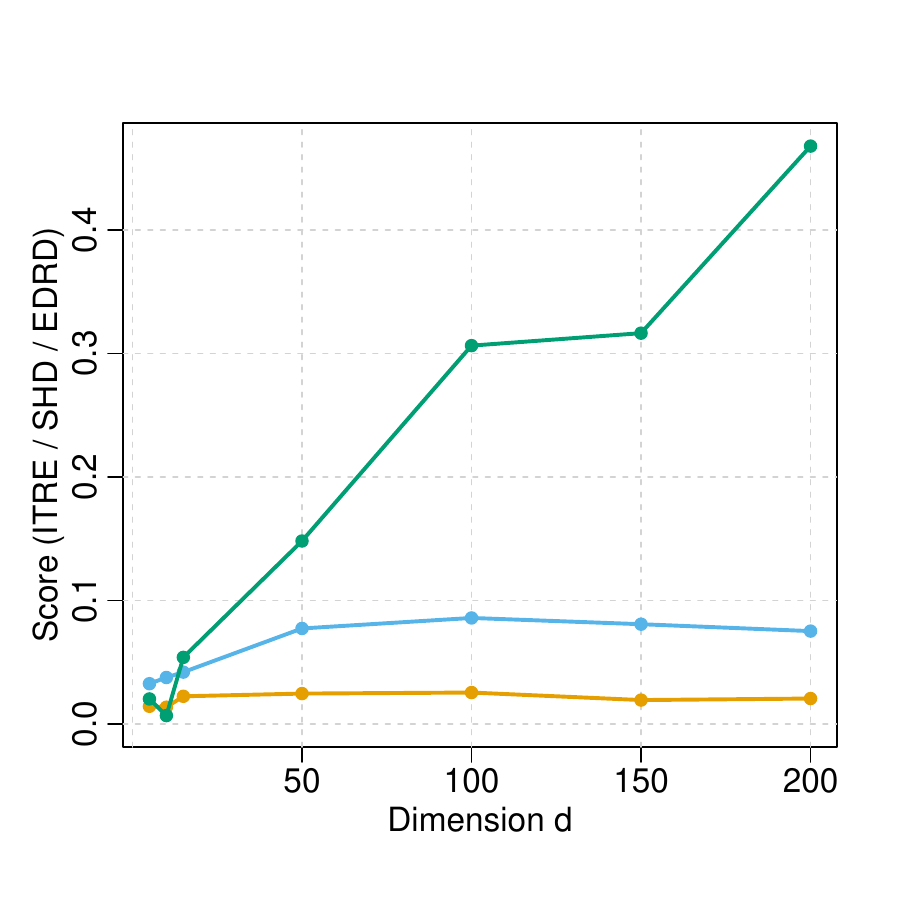}
    \end{minipage}
    \hfill
    \begin{minipage}[c]{0.48\textwidth}
        \centering
        \begin{tabular}{@{}r S[table-format=3.2]@{}}
        \toprule
        Dimension $d$ & {Computation time (s)} \\
        \midrule
        5   &   7.51 \\
        10  &  15.46 \\
        15  &  24.58 \\
        50  &  86.94 \\
        100 & 176.81 \\
        150 & 265.85 \\
        200 & 349.78 \\
        \bottomrule
        \end{tabular}
    \end{minipage}
    \caption{\label{Figure:effectdimension}
    Structural Hamming distance (orange), extreme directions recovery distance (blue), and initial tree recovery error (green) of a mixture \HR~forest model ($\bM$) and independent noise ($\bN$) as in~\eqref{equa:perturb_model}, shown as functions of the dimension $d$ (left). The average running time of the bivariate fits in Algorithm~\ref{alg:forest_estim}, with cross-validation on $9$ parallel workers, is reported in seconds (right).}
\end{figure}

We finally study the performance of Algorithm~\ref{alg:forest_estim} and its computation time for a growing dimension $d \in \{5, \,10 ,\, 15 ,\, 50 ,\, 100 ,\, 150 ,\, 200\}$, where we fix the sample size $n = 5000$ and number of exceedances $k_{\text{pair}}= \lfloor n \cdot 0.05 \rfloor = 250$ while again the penalization parameter $\beta_n$ is selected by cross-validation, here with $\beta_n^{*}=0.1/\sqrt{k_{\text{pair}}} \approx 0.006$; see Figure~\ref{Figure:effectdimension}.

For this study, the stored results comprise $297$ repetitions, $274$ with seeds in $\cbr{1, \ldots, 300}$ and $23$ with seeds in $\cbr{301, \ldots, 327}$; the runs with the other seeds left no result on the computing cluster. Figure~\ref{Figure:effectdimension} is based on these $297$ repetitions. Restricting to the $274$ repetitions with seeds $1, \ldots, 300$ changes none of the averages in the figure by more than $0.006$, and none of the computation times by more than $1\%$.

In Figure~\ref{Figure:effectdimension}, the structural Hamming distance and the extreme directions recovery distance remain small for all dimensions up to $d = 200$, below about $0.03$ and $0.09$, respectively. The initial tree recovery error, in contrast, increases with $d$, to about $0.47$ at $d = 200$: it is the probability that at least one edge of $\mathcal F$ is missed, and the number of edges grows with $d$, whereas the two other measures are proportions. The computation time grows linearly in $d$, at about $1.75$ seconds per dimension, in line with the bivariate estimation at Step~\ref{step:bi_estim} of Algorithm~\ref{alg:forest_estim} being carried out once for each of the $d - 1$ edges of the minimum spanning tree. The times cover these bivariate fits, including the cross-validation, which runs on $9$ parallel workers, and the removal of edges; they do not include the minimum spanning tree in Step~\ref{step:tree_recov} or the computation of the extreme directions.

\subsection{Details of the simulation study}
\label{appendix:simu}
\paragraph{Minimization algorithm.}
As in~\citet[Section~4]{mourahib2025penalized}, in order to solve the bivariate minimization problem~\eqref{equa:estimator}, we use the bounded limited-memory modification of the BFGS quasi-Newton method (L-BFGS-B algorithm from the function \texttt{optim()} in R), see \citet{byrd1995limited}.

\paragraph{Grid points, $\bo{c_1},\ldots, \bo{c}_q$.} Recall the bivariate points $\bc_1,\ldots, \bc_q$ at which both the stdf and the empirical stdf are evaluated during the estimation procedure within each edge; see Step~5 of Algorithm~\ref{alg:cross_validation_1}. The choice of the number \( q \) involves a trade-off: selecting a sufficiently large \( q \) ensures reliable estimation, while keeping \( q \) reasonably small reduces computational expense. In our case, we set \( q = 50 \) and sample \( q \) points uniformly from \( (0,1)^2 \).

\paragraph{Starting points.} In order to solve the minimization problem~\eqref{equa:estimator} using the L-BFGS-B algorithm, we sample randomly $(m_{0}, \Gamma_{0})$ from the set $[0.1 , 0.9] \times [0.2 , 1]$.

\paragraph{Penalization exponent $\alpha$.} As shown in~\citet[Section~4]{mourahib2025penalized}, the choice of the penalization exponent $\alpha \in (0,1)$ matters little as long as the penalization parameter $\beta$ is chosen by cross-validation (Algorithm~\ref{alg:cross_validation_1}). Here, we set $\alpha = 0.2$.

\paragraph{Bounds on $\Gamma$.} In~\eqref{equa:estimator}, we set $\Gamma_+ = 1$, and we also impose the lower bound $\Gamma \geq 0.2$, so that the L-BFGS-B algorithm minimizes over $(m, \Gamma) \in [0,1] \times [0.2, 1]$. This interval for $\Gamma$ is exactly the support of the true coefficients $\Gamma_{st} \sim \Unif([0.2, 1])$ of the simulation design. The bivariate fits thus use knowledge of the data-generating model that is not available in practice, and the estimator~\eqref{equa:estimator} itself has no lower bound on $\Gamma$. The errors reported in this section may therefore be somewhat optimistic. In the case study, the bounds are $(m, \Gamma) \in [0,1] \times [0.01, 10]$ (Appendix~\ref{app:tuning_casestudy}).
\section{Appendix for case study}
\subsection{Tuning parameters}
\label{app:tuning_casestudy}
\paragraph{Penalization.}
The penalization exponent is set to $\alpha = 0.4$, as for the equity data in~\citet[Section~5.2]{mourahib2025penalized}. The penalization coefficient $\beta$ is selected by cross-validation (Algorithm~\ref{alg:cross_validation_1}) over a grid of $40$ values, $\beta \in k_{\text{pair}}^{-1/2} \times \cbr{10^{-3}, \ldots, 10^{1}}$, equally spaced on the logarithmic scale. The bivariate fits minimize~\eqref{equa:estimator} over $(m, \Gamma) \in [0,1] \times [0.01, 10]$, that is, with $\Gamma_+ = 10$ and a lower bound $0.01$ on $\Gamma$.

\paragraph{Choice of $k_{\text{tree}}$.}
Following \citet{engelke2022structure}, we assess how well a tree $\mathcal{T}$ fits the data at tail fraction $k_{\text{tree}}/n_{\text{train}}$ by comparing the extremal correlations implied by an \HR~tree model on $\mathcal{T}$ with those of the data. Let $\hat\Gamma$ be the empirical extremal variogram at this tail fraction \citep{engelke2022structure}, let $\chi(\gamma) = 2 - 2\Phi(\sqrt{\gamma}/2)$ be the extremal correlation of a bivariate \HR~model with variogram coefficient $\gamma$, and let $\hat\Gamma^{\mathcal{T}}_{ij} = \sum_{(s,t) \in \path(i,j)} \hat\Gamma_{st}$, the sum over the edges of the path between $i$ and $j$ in $\mathcal{T}$, be the variogram of the \HR~tree model on $\mathcal{T}$ with edge coefficients $\hat\Gamma_{st}$. The deviation
\begin{equation}
\label{equa:Delta_k_tree}
    \hat{\Delta}_{\chi}(k_{\text{tree}}/n_{\text{train}})
    = \frac{2}{d(d-1)} \sum_{1 \leq i < j \leq d} \cbr{ \chi\rbr{\hat\Gamma^{\mathcal{T}}_{ij}} - \chi\rbr{\hat\Gamma_{ij}} }^2
\end{equation}
is computed for \TGICS{} and for the minimum spanning tree on a grid of $150$ equally spaced values of $k_{\text{tree}}/n_{\text{train}}$ between $0.01$ and $0.20$. Unlike in \citet{engelke2022structure}, $\hat{\Delta}_{\chi}$ decreases with the tail fraction without attaining an interior minimum (Figure~\ref{fig:chi_error_tree}). The minimum spanning tree is the same for all tail fractions in $[0.03, 0.20]$, where it also yields a smaller $\hat{\Delta}_{\chi}$ than \TGICS{}; we take $k_{\text{tree}}/n_{\text{train}} = 0.15$ in this range, giving \MSTb{}, and $k_{\text{tree}}/n_{\text{train}} = 0.015$ below it, giving \MSTa{}, as a robustness check.

\paragraph{Choice of $k_{\text{pair}}$.}
To guide the choice of the tail fraction $k_{\text{pair}}/n_{\text{train}}$ used in the bivariate fits (Step~\ref{step:bi_estim_pseudoalg}), we evaluate the discrepancy between the empirical and the fitted $d$-dimensional stdfs,
\begin{equation}
\label{equa:delta_stdf}
    \widehat{\mathrm{SSE}}_{\ell}(k_{\text{pair}}/n_{\text{train}})
    = \sum_{l=1}^{q'} \cbr{ \widehat{\ell}_{n_{\text{train}},k_{\text{pair}}}(\bo{c}'_l) - \ell\rbr{\bo{c}'_l; \hat{A}_{k_{\text{pair}}}, \hat{\Gamma}_{k_{\text{pair}}}} }^2,
\end{equation}
where $\widehat{\ell}_{n_{\text{train}},k_{\text{pair}}}$ is the $d$-dimensional empirical stdf of the training residuals with tail fraction $k_{\text{pair}}/n_{\text{train}}$, defined as in Section~\ref{subsec:estimation_algo}, $(\hat{A}_{k_{\text{pair}}}, \hat{\Gamma}_{k_{\text{pair}}})$ are the parameters of the fitted mixture \HR~forest, and $\bo{c}'_1,\ldots,\bo{c}'_{q'}$, with $q'=50$, are evaluation points different from those used in the bivariate fits. The criterion is reasonable because any stdf, and in particular the fitted one, is homogeneous of order one, $\ell(s\bo{x}) = s\,\ell(\bo{x})$ for $s>0$, whereas the empirical stdf at tail fraction $k_{\text{pair}}/n_{\text{train}}$ is so only approximately; $\widehat{\mathrm{SSE}}_{\ell}$ is therefore inflated by bias when $k_{\text{pair}}/n_{\text{train}}$ is too large, where the extreme-value approximation fails, and by estimation noise when it is too small. We compute~\eqref{equa:delta_stdf} on a grid of $50$ equally spaced values of $k_{\text{pair}}/n_{\text{train}}$ between $0.01$ and $0.20$. Based on the stabilization of $\widehat{\mathrm{SSE}}_{\ell}$ (Figure~\ref{fig:Delta_stdf}), we select tail fractions of $0.053$ for \TGICS{} ($k_{\text{pair}} = 205$), $0.045$ for \MSTa{} ($k_{\text{pair}} = 175$) and $0.138$ for \MSTb{} ($k_{\text{pair}} = 538$).

\paragraph{Bootstrap.}
To assess the variability of the estimates, we draw $B = 100$ bootstrap samples by resampling the $n_{\text{train}}$ days of the training residuals with replacement. Since the GARCH residuals are approximately independent over time, days are resampled individually. For each tree, the tree structure and $k_{\text{pair}}$ are kept fixed at the values selected on the training data, and the mixture \HR~model ($A$ and $\Gamma$) is re-estimated on each bootstrap sample.

\paragraph{\HR~tree benchmark.}
The \HR~tree model used for comparison is fitted on each bootstrap sample by computing the empirical variogram with the same threshold, $k_{\text{pair}}/n_{\text{train}}$, and completing it on the tree as in~\eqref{equa:varioij}.

\paragraph{Mixture model without graph.} As a benchmark without graph structure, we fit a mixture \HR~model with the penalized least-squares estimator of \citet{mourahib2025penalized}. For a given number of columns $r$, it estimates $A \in \mathcal{M}_{d,r}([0,1])$ with unit row sums and a variogram matrix $\Gamma$ by
\begin{equation}
\label{equa:PLS}
(\hat{A}, \hat{\Gamma}) \in \argmin_{A, \Gamma} \sum_{m=1}^{q} \bigl\{ \widehat{\ell}_{n_{\text{train}},k_{\text{pair}}}(\bx_m) - \ell(\bx_m; A, \Gamma) \bigr\}^2 + \beta \sum_{j=1}^{d} \Bigl( \sum_{l=1}^{r} a_{jl}^{\alpha} \Bigr)^{1/\alpha},
\end{equation}
where $\ell(\cdot\,; A, \Gamma)$ is the stable tail dependence function of the mixture \HR~model, $\bx_1, \ldots, \bx_q$ are points with two non-zero coordinates ($q = 315$, three per pair), and the penalty, with $\alpha = 0.4$, sets entries of $A$ to zero, so that the signatures of $\hat{A}$ estimate the extreme directions. The number of columns is chosen by increasing $r = 1, 2, \ldots$ until a column of $\hat{A}$ is zero and keeping the last fit without a zero column, and $\beta$ by five-fold cross-validation over the grid $\beta \in \sqrt{\log(dr)}\, k_{\text{pair}}^{-1/2} \cbr{10^{-4}, 10^{-4+4/9}, \ldots, 10^{0}}$, with $k_{\text{pair}} /n_{\text{train}} = 0.138$, that is, $k_{\text{pair}}= 538$ as for the mixture \HR~forest on \MSTb{}. To keep the bootstrap simple, we select both once on the training set, which gives $r^{*} = 9$ and $\beta^{*} = 2.66 \times 10^{-5}$, and keep them fixed in the $B = 100$ bootstrap refits. With $d = 15$, the model has $d(r^{*} - 1) + d(d-1)/2 = 225$ free parameters, against $2(d-1) = 28$ for the mixture \HR~forest.

\subsection{Computation of the probability of footprints}
\label{subsec:failure_event}
Here, for a non-empty set $J \subset V$, we show how to compute the fitted probability, $\hat{p}_J$ in~\eqref{eq:pJ_piJ} for a mixture \HR~model with matrix $A$ and variogram matrix $\Gamma$. The same computation applies to a \HR~model with variogram matrix $\Gamma$, which is the special case where $A$ has a single column with all entries equal to one. Let $\bZ^{*}$ denote a residual vector on the unit-Pareto scale of the training period, as in Section~\ref{sec:probs_local_failure}, so that $\bZ^{*} \geq \bone$ and, approximately, $\pr(Z^{*}_j > x) = 1/x$ for $x \geq 1$; the thresholds $100$ and $20$ are thus the $0.99$- and $0.95$-quantiles of each component. Put $c = 20/100 = 0.2$ and
\begin{equation*}
    B_J^{\dagger} = \cbr{\bx \geq \bzero  :\, x_j \geq 1, \; j \in J, \; x_j \leq c, \; j \notin J},
\end{equation*}
so that $\bZ^{*} \in B_J$ if and only if $\bZ^{*}/100 \in B_J^{\dagger}$. Using~\eqref{equa:mgp_Y_exponentmeasure}, we have
\begin{align*}
    \pr\rbr{\bZ^{*} \in B_J \mid \max(\bZ^{*}) \geq 100}
    &= \pr\rbr{\bZ^{*}/100 \in B_J^{\dagger} \mid \max(\bZ^{*}/100) \geq 1} \\
    &\approx \pr\rbr{\bY \in B_J^{\dagger}} \\
    &= \frac{\Lambda_{A, \Gamma}(B_J^{\dagger})}{\Lambda_{A, \Gamma}([\bzero, \bone]^c)},
\end{align*}
where $\bY$ is the multivariate generalized Pareto vector in~\eqref{equa:mgp_Y_exponentmeasure}, $\Lambda_{A,\Gamma}$ is the exponent measure of the mixture \HR~model, and $\Lambda_{A, \Gamma}({[\bzero, \bone]^c}) = \ell(\bone; A, \Gamma)$. It remains to compute $\Lambda_{A,\Gamma}(B_J^{\dagger} )$ and $\ell(\bone; A, \Gamma)$ for the fitted mixture \HR~forest and the fitted \HR~tree. Both are obtained by Monte Carlo from the following representation of the exponent measure, which we call the tail tree of the model, after \citet{segers2020one}.

\begin{lemma}[Tail tree of a mixture \HR~tree]
\label{lemma:tail_tree}
Let $\Lambda$ be the exponent measure of a mixture \HR~tree on $\mathcal{T} = (V,E)$ with edge parameters $0 < m_{st} \leq 1$ and $\Gamma_{st} > 0$, $(s,t) \in E$, as in Proposition~\ref{propo:tree_ext_indep1}, and let $j_0 \in V$. Then, for every Borel set $\mathcal{A} \subset \cbr{\bx \in \EE_V^{*} : x_{j_0} > 0}$,
\begin{equation}
\label{equa:tail_tree}
    \Lambda(\mathcal{A}) = \int_0^\infty \pr\rbr{r \bW \in \mathcal{A}} \, r^{-2} \, \mathrm{d}r,
    \qquad
    W_v = \prod_{(s,t) \in \pat(j_0, v)} B_{st} L_{st}, \quad v \in V,
\end{equation}
where $W_{j_0} = 1$ and the random variables $B_{st} \sim \text{Bernoulli}(m_{st})$ and $\log L_{st} \sim N(-\Gamma_{st}/2, \Gamma_{st})$, $(s,t) \in E$, are independent. For a \HR~tree, $m_{st} = 1$ and thus $B_{st} = 1$ for all $(s,t) \in E$.
\end{lemma}

The vector $\bW$ is the tail tree of \citet[Theorem~1]{segers2020one} with root $j_0$ and independent multiplicative increments $B_{st} L_{st}$ along the edges, which have an atom at zero if $m_{st} < 1$. In words, an extreme shock at $j_0$ spreads along the open edges, those with $B_{st} = 1$, and is multiplied by an independent lognormal factor $L_{st}$ along each edge; this is the percolation interpretation of the coefficients in~\eqref{equa:matrixA}. For a fitted forest, edges with $\hat{m}_{st} = 0$ are always closed, and~\eqref{equa:tail_tree} holds with $B_{st} = 0$ on these edges, since the exponent measure of a forest is the sum of the exponent measures of its trees, each concentrated on the coordinates of its tree.

\begin{proof}
\emph{Step 1: \HR~exponent measure.} Let $\Lambda_\Gamma$ be the \HR~exponent measure on $\EE_V^{*}$ with variogram matrix $\Gamma$ and density~\eqref{equa:HR_density}, which puts no mass outside $(0,\infty)^d$. Writing~\eqref{equa:HR_density} with $j = j_0$ and changing variables $y_{j_0} = r$ and $y_i = r w_i$, $i \neq j_0$, with Jacobian $r^{d-1}$, the factor $y_{j_0}^{-2} \prod_{i \neq j_0} y_i^{-1}$ becomes $r^{-2} r^{-(d-1)} \prod_{i \neq j_0} w_i^{-1}$, so that
\begin{equation*}
    \lambda(\by; \Gamma) \, \mathrm{d}\by
    = r^{-2} \, \mathrm{d}r \times \prod_{i \neq j_0} w_i^{-1} \, \phi_{d-1}\rbr{\rbr{\log w_i + \Gamma_{i j_0}/2}_{i \neq j_0} ; \Sigma^{(j_0)}} \, \mathrm{d}\bo{w}_{V \setminus \cbr{j_0}}.
\end{equation*}
The second factor is the density of a random vector $\bW$ with $W_{j_0} = 1$ and $\log \bW_{V \setminus \cbr{j_0}} \sim N\rbr{-\Gamma_{V \setminus \cbr{j_0}, j_0}/2, \, \Sigma^{(j_0)}}$. Hence~\eqref{equa:tail_tree} holds for $\Lambda_\Gamma$ with this $\bW$, for every Borel set $\mathcal{A} \subset \EE_V^{*}$ with $x_{j_0} > 0$ on $\mathcal{A}$.

\emph{Step 2: \HR~tree.} Let $\Gamma$ be given by~\eqref{equa:varioij}. For $i, k \in V$, the paths from $j_0$ to $i$ and from $j_0$ to $k$ share an initial segment $P_{ik}$ and are disjoint afterwards, so that $\Gamma_{i j_0} + \Gamma_{k j_0} - \Gamma_{ik} = 2 \sum_{(s,t) \in P_{ik}} \Gamma_{st}$, and therefore $\Sigma^{(j_0)}_{ik} = \sum_{(s,t) \in P_{ik}} \Gamma_{st}$ and $-\Gamma_{v j_0}/2 = \sum_{(s,t) \in \pat(j_0,v)} (-\Gamma_{st}/2)$. These are the mean and the covariance matrix of the Gaussian vector $\rbr{\sum_{(s,t) \in \pat(j_0,v)} \log L_{st}}_{v \neq j_0}$. Two Gaussian vectors with the same mean and covariance matrix have the same distribution, so~\eqref{equa:tail_tree} holds for the \HR~tree with $W_v = \prod_{(s,t) \in \pat(j_0,v)} L_{st}$.

\emph{Step 3: one column of $A$.} By Proposition~\ref{propo:tree_ext_indep1}, $\Lambda$ has density~\eqref{equa:mix_HR_density2} with columns $J \in \mathcal{J}(\Lambda)$, constant nonzero entries $a_J = a_{jJ}$ in~\eqref{equa:matrixA}, and \HR~factors with variogram matrices $\Gamma_J$. Hence $\Lambda = \sum_{J \in \mathcal{J}(\Lambda)} \Lambda_J$, where $\Lambda_J$ is the image of $\Lambda_{\Gamma_J}$ under the map that multiplies $\bz \in (0,\infty)^J$ by $a_J$ and sets the coordinates outside $J$ to zero. If $j_0 \notin J$, then $x_{j_0} = 0$ on the support of $\Lambda_J$, so that $\Lambda_J(\mathcal{A}) = 0$. If $j_0 \in J$, then Steps~1 and~2 on the subtree $\mathcal{T}_J$, which is connected and has variogram matrix $\Gamma_J$ given by~\eqref{equa:varioij} on $\mathcal{T}_J$, give, after the substitution $r' = a_J r$, for which $r^{-2} \, \mathrm{d}r = a_J \, r'^{-2} \, \mathrm{d}r'$,
\begin{equation*}
    \Lambda_J(\mathcal{A}) = \int_0^\infty \pr\rbr{r a_J \bW^{J} \in \mathcal{A}} \, r^{-2} \, \mathrm{d}r = a_J \int_0^\infty \pr\rbr{r' \bW^{J} \in \mathcal{A}} \, r'^{-2} \, \mathrm{d}r',
\end{equation*}
where $W^J_v = \prod_{(s,t) \in \pat(j_0, v)} L_{st}$ for $v \in J$ and $W^J_v = 0$ for $v \notin J$.

\emph{Step 4: summing over the columns.} Since $A$ has unit row sums and $a_{j_0 J} = 0$ for $j_0 \notin J$, the weights $a_J$, $J \in \mathcal{J}(\Lambda)$ with $j_0 \in J$, sum to one. Summing Step~3 over the finitely many columns gives~\eqref{equa:tail_tree} with $\bW = \bW^{K}$, where $K$ is a random column, independent of $(L_{st})_{(s,t) \in E}$, with $\pr(K = J) = a_J$.

\emph{Step 5: percolation.} Let $C$ be the set of nodes connected to $j_0$ by edges with $B_{st} = 1$. By~\eqref{equa:matrixA}, $\pr(C = J) = \prod_{\{s,t\} \subset J} m_{st} \prod_{|\{s,t\} \cap J| = 1} (1 - m_{st}) = a_J$ for every $J \in \mathcal{J}(\Lambda)$ containing $j_0$, and these probabilities sum to one. For $\bW$ in~\eqref{equa:tail_tree}, $W_v > 0$ if and only if $v \in C$, and $W_v = \prod_{(s,t) \in \pat(j_0,v)} L_{st}$ for $v \in C$. Since $C$ is independent of $(L_{st})_{(s,t) \in E}$, the vector $\bW$ in~\eqref{equa:tail_tree} has the same distribution as $\bW^{K}$ in Step~4, which proves the lemma.
\end{proof}

\paragraph{Monte Carlo computation.} For $j_0 \in V$, let $\bW^{(j_0)}$ denote the tail tree of Lemma~\ref{lemma:tail_tree} rooted at $j_0$. Since $\Lambda_{A,\Gamma}$ has a density on each face of $\EE_V^{*}$, it puts no mass on points with two equal positive coordinates, so that the sets $\cbr{\bx \in \EE_V^{*} : x_{j_0} > x_i, \; i \neq j_0}$, $j_0 \in V$, are disjoint and cover $\EE_V^{*}$ up to a $\Lambda_{A,\Gamma}$-null set. Each of these sets lies in $\cbr{x_{j_0} > 0}$, so Lemma~\ref{lemma:tail_tree} applies to it with root $j_0$; and since $W^{(j_0)}_{j_0} = 1$, the point $r \bW^{(j_0)}$ with $r > 0$ has largest coordinate $j_0$ if and only if $W^{(j_0)}_i < 1$ for all $i \neq j_0$. Hence, for every Borel set $\mathcal{A} \subset \EE_V^{*}$,
\begin{equation}
\label{equa:lambda_argmax}
    \Lambda_{A,\Gamma}(\mathcal{A}) = \sum_{j_0 \in V} \int_0^\infty \pr\rbr{r \bW^{(j_0)} \in \mathcal{A}, \; \max_{i \neq j_0} W^{(j_0)}_i < 1} \, r^{-2} \, \mathrm{d}r.
\end{equation}
For $\mathcal{A} = [\bzero, \bone]^c$, a point $r \bW^{(j_0)}$ with $\max_{i \neq j_0} W^{(j_0)}_i < 1$ lies in $\mathcal{A}$ if and only if $r > 1$, and integrating $r^{-2}$ over $(1, \infty)$ gives $\ell(\bone; A, \Gamma) = \sum_{j_0 \in V} \pr\rbr{\max_{i \neq j_0} W^{(j_0)}_i < 1}$.

For $\mathcal{A} = B_J^{\dagger}$, fix a realization $\bw$ of $\bW^{(j_0)}$ with $\max_{i \neq j_0} w_i < 1$, and let $1 = w_{(1)} > w_{(2)} \geq \cdots \geq w_{(d)}$ be its coordinates in decreasing order, with $w_{(d+1)} = 0$. If $r \bw \in B_J^{\dagger}$, then every coordinate of $r\bw$ in $J$ is at least $1$, whereas every coordinate outside $J$ is at most $c < 1$, so that $J$ is the set of the $k = |J|$ largest coordinates of $\bw$. Conversely, for this set, $r \bw \in B_J^{\dagger}$ if and only if $1/w_{(k)} \leq r \leq c/w_{(k+1)}$, with $c/0 = \infty$, and integrating $r^{-2}$ over this interval gives
\begin{equation}
\label{equa:lambda_mc}
    \Lambda_{A,\Gamma}\rbr{B_J^{\dagger}} = \sum_{j_0 \in V} \expec\sbr{\rbr{W^{(j_0)}_{(k)} - W^{(j_0)}_{(k+1)}/c}_+ \, \indicator\cbr{J = J_k(\bW^{(j_0)}), \; \max_{i \neq j_0} W^{(j_0)}_i < 1}},
\end{equation}
where $J_k(\bw)$ is the set of the $k$ largest coordinates of $\bw$; ties among these coordinates do not matter, since the integrand vanishes when $w_{(k)} = w_{(k+1)}$. A single draw of $\bW^{(j_0)}$ thus contributes to $\ell(\bone; A, \Gamma)$ and, for $k = 1, \ldots, d$, to $\Lambda_{A,\Gamma}(B_{J_k}^{\dagger})$, so that all footprints are estimated from the same draws. For each bootstrap sample, each model and each root $j_0 \in V$, we use $2 \cdot 10^5$ independent draws of $\bW^{(j_0)}$ and replace the expectations and probabilities by sample averages. The integrands lie in $[0,1]$, so that the estimators are unbiased with finite variance. Moreover, for a fixed draw the intervals $[1/w_{(k)}, c/w_{(k+1)}]$, $k = 1, \ldots, d$, are disjoint subsets of $[1,\infty)$, because $c/w_{(k+1)} < 1/w_{(k+1)}$; hence the estimated masses of the footprints sum to at most the estimate of $\ell(\bone; A, \Gamma)$, and the estimate of $\hat{p}_{\mathrm{amb}} = 1 - \sum_{\emptyset \neq J \subset V} \hat{p}_J$ lies in $[0,1]$.

For the mixture \HR~model without graph of \citet{mourahib2025penalized}, $\Lambda_{A,\Gamma} = \sum_{k=1}^{r} \Lambda_k$, where $\Lambda_k$ is the image of the \HR~exponent measure $\Lambda_{\Gamma_{S_k}}$ on the support $S_k = \cbr{j \in V : a_{jk} > 0}$ of column $k$ under the map that multiplies coordinate $j \in S_k$ by $a_{jk}$ and sets the coordinates outside $S_k$ to zero. For $j_0 \in S_k$, let $\bW$ be the vector of Step~1 of the proof of Lemma~\ref{lemma:tail_tree} on $S_k$ with root $j_0$, and let $V_j = a_{jk} W_j$ for $j \in S_k$ and $V_j = 0$ otherwise. Then $\Lambda_{A,\Gamma}(B_J^{\dagger})$ is given by~\eqref{equa:lambda_mc} with the sum running over the columns $k$ and the roots $j_0 \in S_k$, $\bW^{(j_0)}$ replaced by $\bV$ in the integrand and in $J_k(\cdot)$, and the indicator $\max_{i \neq j_0} W_i < 1$ kept on $\bW$; similarly, $\ell(\bone; A, \Gamma) = \sum_{k=1}^{r} \sum_{j_0 \in S_k} \expec\sbr{\max_{j} V_j \, \indicator\cbr{\max_{i \neq j_0} W_i < 1}}$.

\paragraph{Lower bound in the log score.} Some footprints observed in the test period receive a very small fitted probability, and the Monte Carlo estimate of $\hat{p}_{J}$ can then be zero, which would make the conditional log score $\sum_t \log \hat{p}_{J_t}$ in Section~\ref{sec:probs_local_failure} equal to $-\infty$. We therefore replace $\hat{p}_{J_t}$ by $\max(\hat{p}_{J_t}, 10^{-6})$. This affects few test failure days: per bootstrap sample, one or two of the $132$ for the mixture \HR~forest and the \HR~tree, whichever the tree, and between one and six for the model without graph. Among them is always 5 June 2026, with footprint $\{\text{S\&P500}, \text{Tech}, \text{HAL}, \text{Gold}, \text{NEM}\}$, whose Monte Carlo estimate is zero under both tree models on all three trees, and in $96$ of the $100$ bootstrap samples under the model without graph. Each such day contributes $\log 10^{-6} \approx -13.8$ to the log score.

\begin{remark}
\label{remark:local_failures}
Lemma~\ref{lemma:tail_tree} explains why the mixture \HR~forest assigns much larger probabilities than the \HR~tree to local footprints. Let $J = \cbr{j}$. In~\eqref{equa:lambda_mc}, the largest coordinate of $\bW^{(j_0)}$ is $j_0$, so only the root $j_0 = j$ contributes, and $\Lambda(B_{\cbr{j}}^{\dagger}) = \expec[(1 - W_{(2)}/c)_+ \, \indicator\cbr{\max_{i \neq j} W_i < 1}]$ with $\bW = \bW^{(j)}$. Since $\Lambda(\cbr{\bx : x_j > 1}) = 1$, this is the probability that the footprint is $\cbr{j}$ given that component $j$ is extreme. Under the mixture \HR~forest, if all edges at $j$ are closed, then $\bW = \bo{e}_j$ and the integrand equals $1$; since this happens with probability $\prod_{(j,t) \in E} (1 - m_{jt}) = a_{\cbr{j}}$, the coefficient of the extreme direction $\cbr{j}$ in~\eqref{equa:matrixA},
\begin{equation*}
    \Lambda(B_{\cbr{j}}^{\dagger}) \geq a_{\cbr{j}}.
\end{equation*}
Under a \HR~tree, all edges are open, and the integrand is positive only if $W_{(2)} < c$, hence only if $W_i = L_{ji} < c$ for every neighbor $i$ of $j$; since the integrand is at most $1$,
\begin{equation*}
    \Lambda(B_{\cbr{j}}^{\dagger}) \leq \pr(L_{ji} < c) = \Phi\rbr{\frac{\log c + \Gamma_{ji}/2}{\sqrt{\Gamma_{ji}}}}
\end{equation*}
for any neighbor $i$ of $j$. The lower bound under the mixture model does not depend on the ratio $c = 0.2$ of the two thresholds, whereas the upper bound under the \HR~tree tends to zero faster than any power of $c$ as $c \to 0$, that is, as the other components are required to be less extreme.
\end{remark}

\subsection{Figures and tables}
\label{app:figures_casestudy}
\begin{figure}[!htbp]
    \centering
    \includegraphics[width=0.5\linewidth]{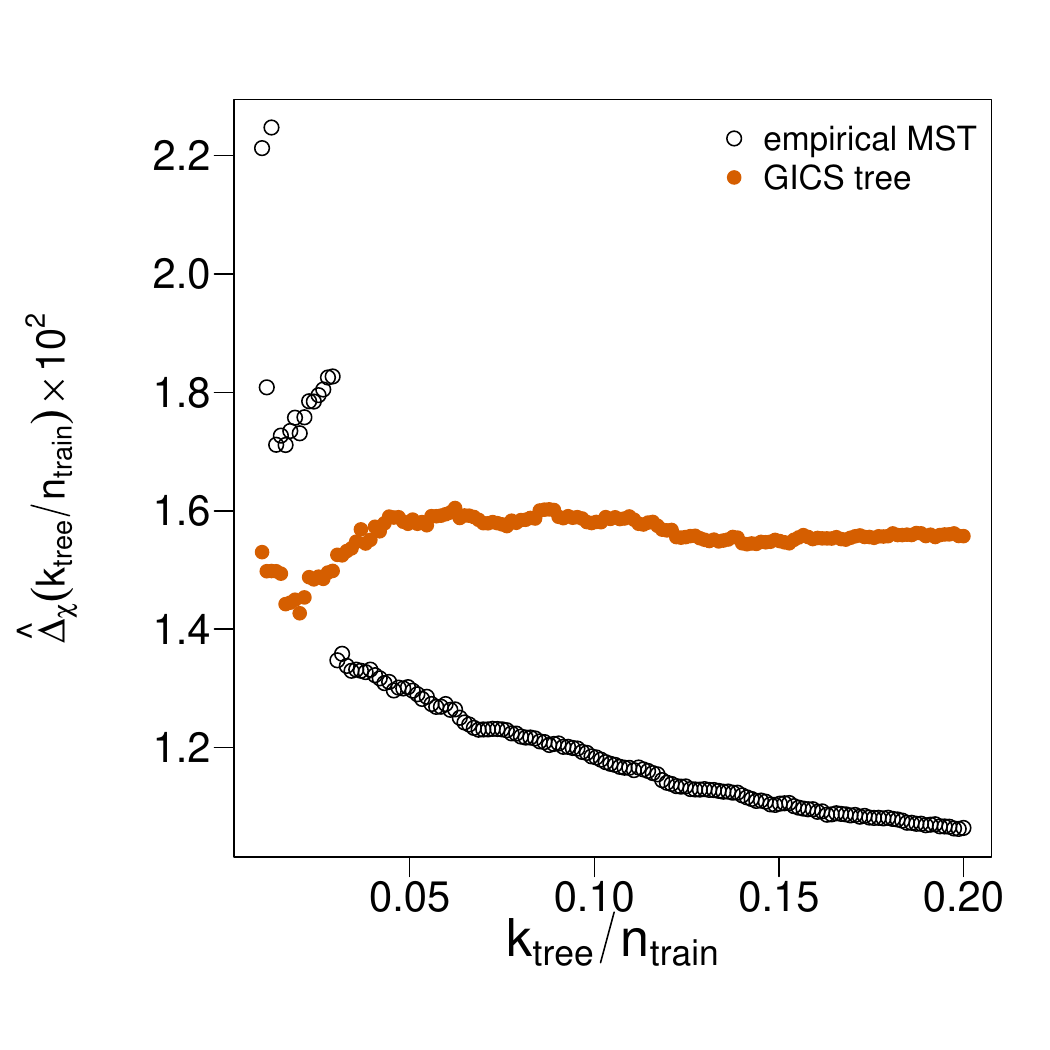}
    \caption{Deviation~\eqref{equa:Delta_k_tree} (multiplied by $10^2$) as a function of $k_{\text{tree}}/n_{\text{train}}$ for the GICS tree \TGICS{} (orange) and the minimum spanning tree (black).}
    \label{fig:chi_error_tree}
\end{figure}

\begin{figure}[!htbp]
    \centering
    \includegraphics[width=1\linewidth]{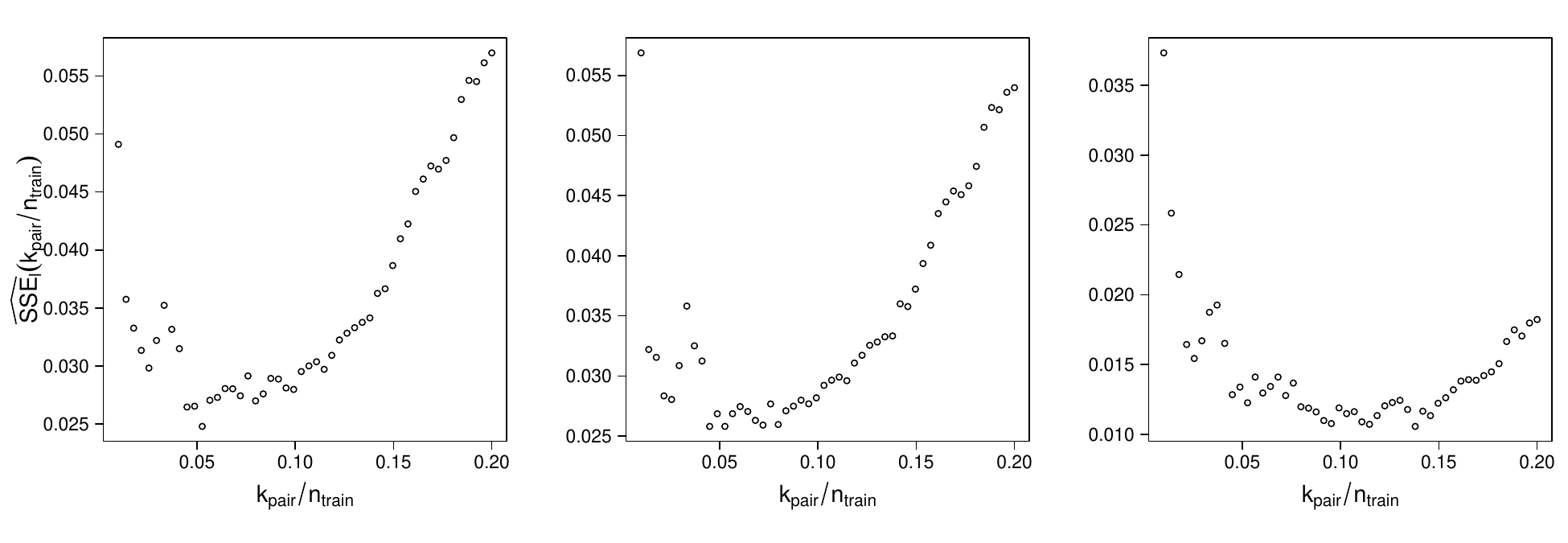}
    \caption{Sum of squared errors $\widehat{\mathrm{SSE}}_{\ell}$ in~\eqref{equa:delta_stdf} as a function of $k_{\text{pair}} / n_{\text{train}}$ for \TGICS{} (left), \MSTa{} (center) and \MSTb{} (right).}
    \label{fig:Delta_stdf}
\end{figure}

\begin{figure}[!htbp]
  \centering
  \begin{subfigure}{0.49\textwidth}
    \centering
    \includegraphics[width=\linewidth]{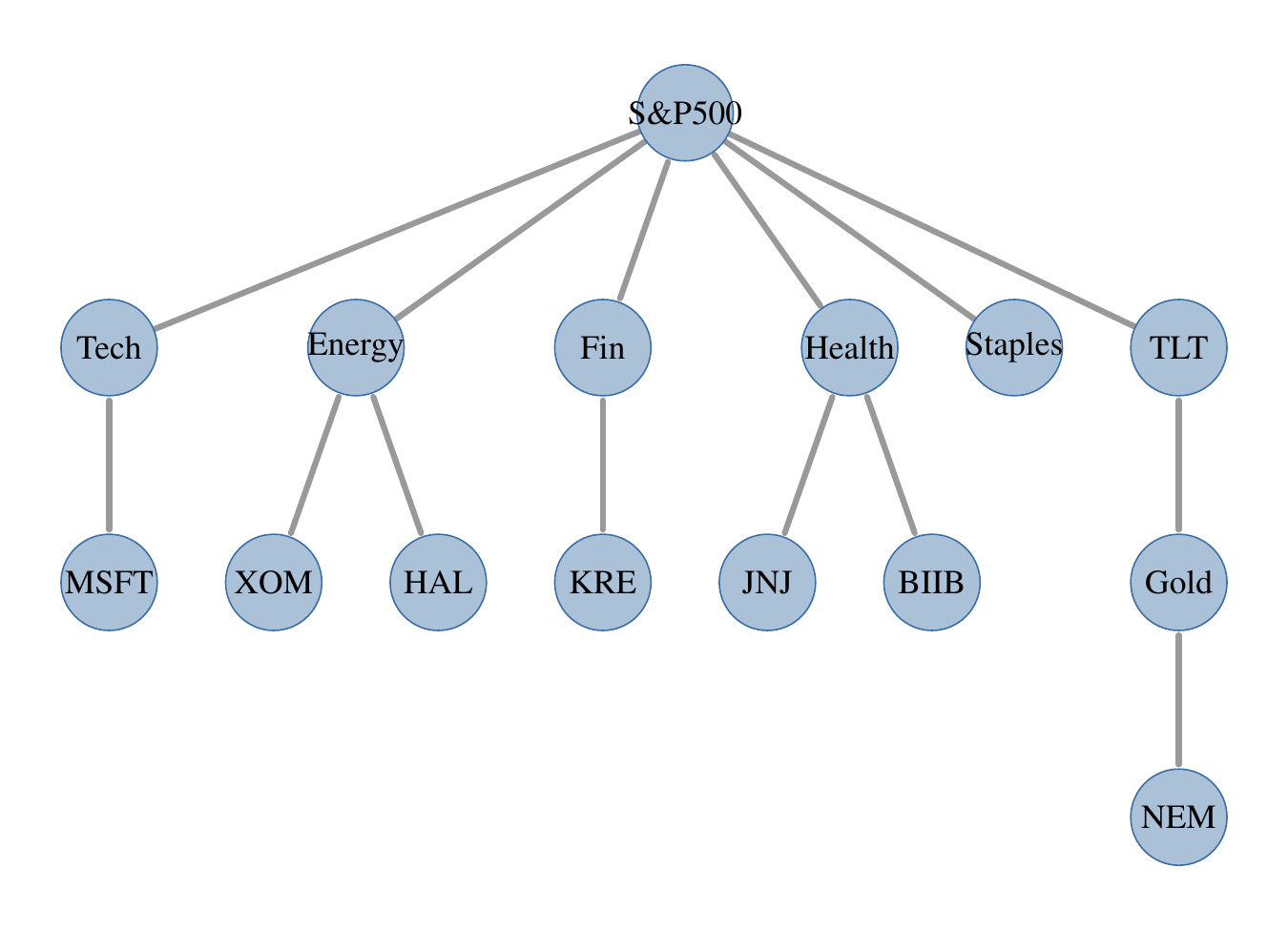}
    \caption{} \label{fig:tree_gics}
  \end{subfigure}\hfill
  \begin{subfigure}{0.49\textwidth}
     \centering
    \includegraphics[width=\linewidth]{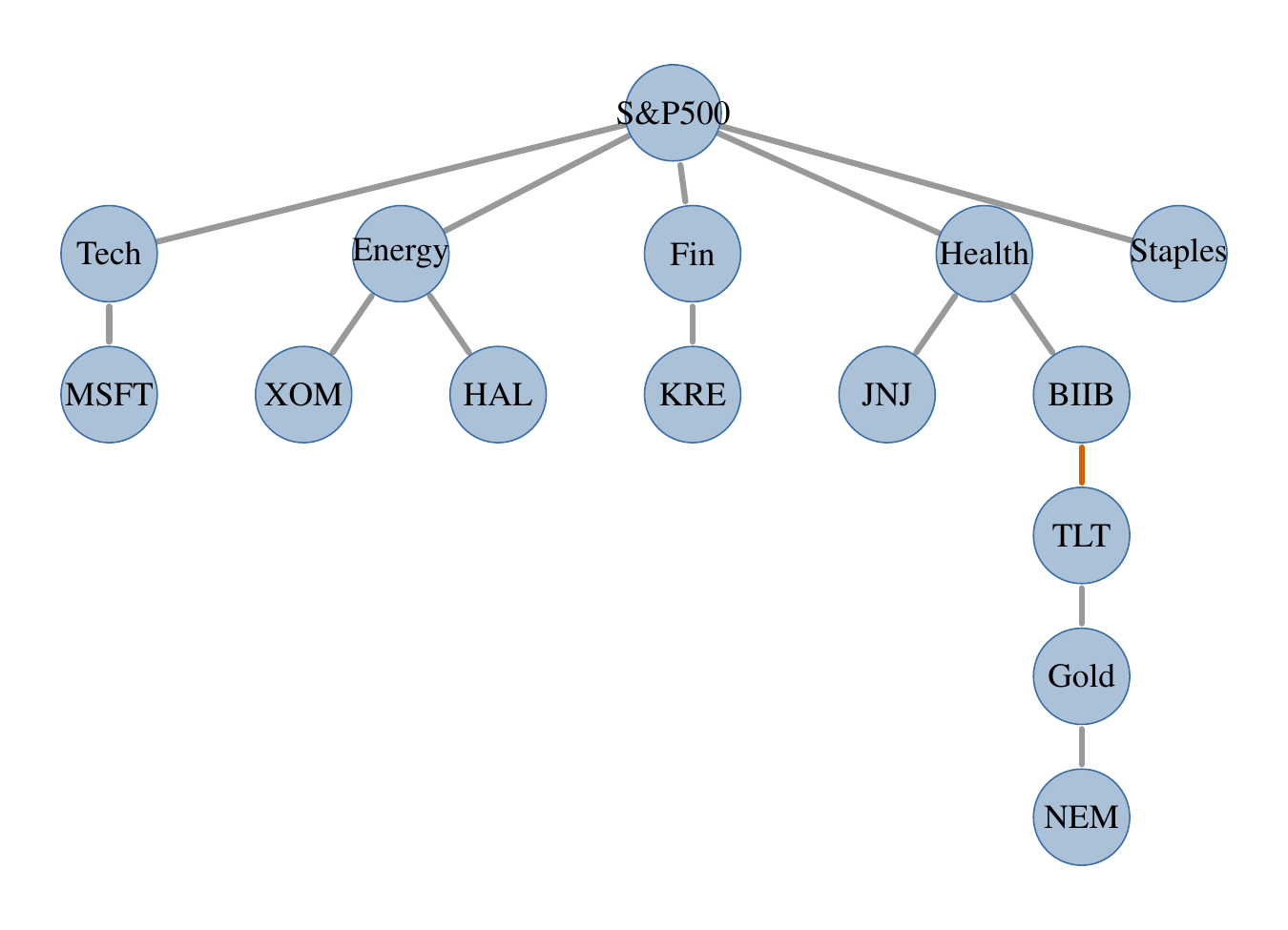}
    \caption{} \label{fig:tree_MST_015}
  \end{subfigure}\hfill

  \vspace{2mm}
  \begin{subfigure}{0.49\textwidth}
    \centering
    \includegraphics[width=\linewidth]{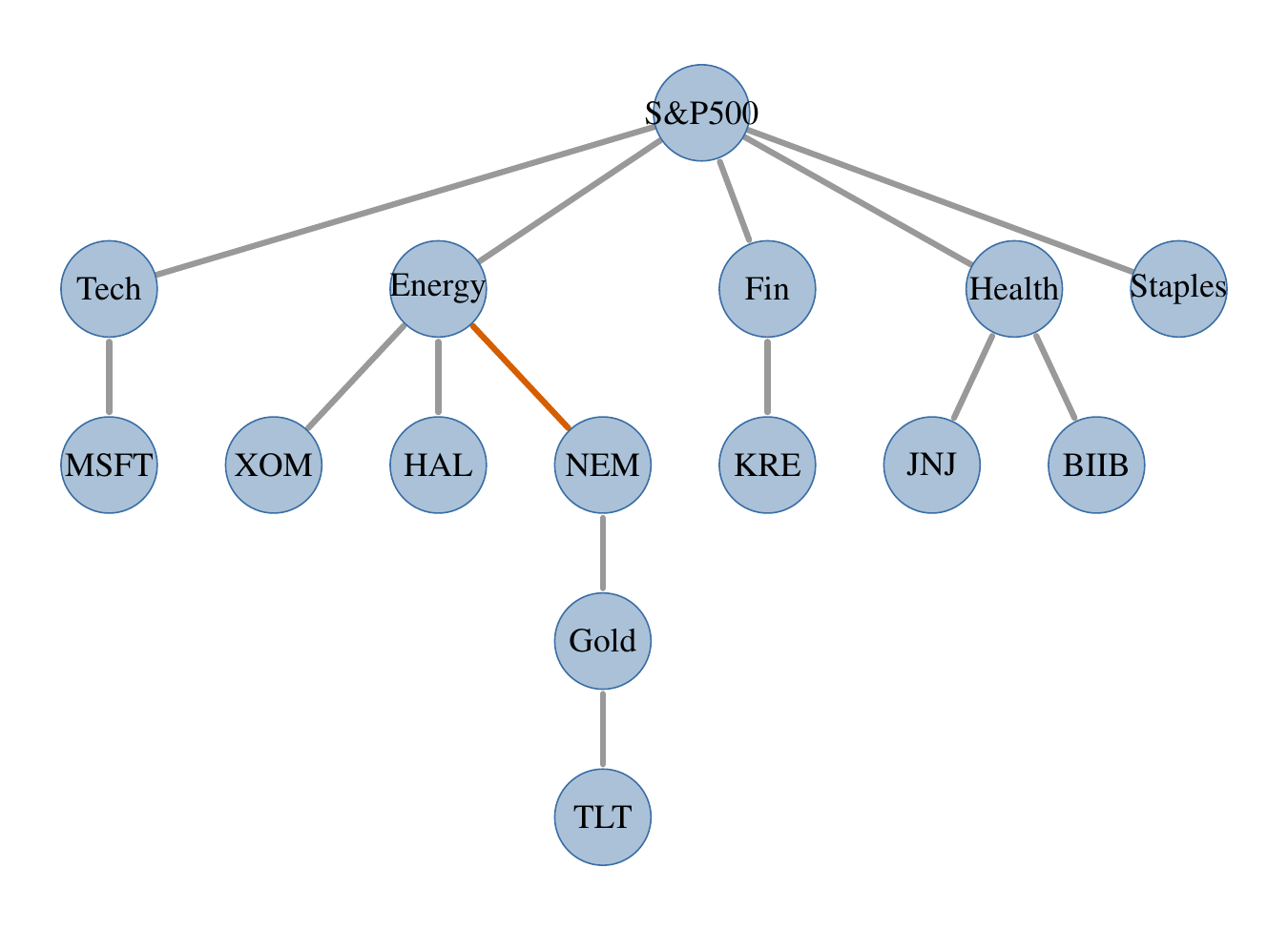}
    \caption{} \label{fig:tree_MST_04}
  \end{subfigure}\hfill
  \begin{subfigure}{0.49\textwidth}
    \centering
    \includegraphics[width=\linewidth]{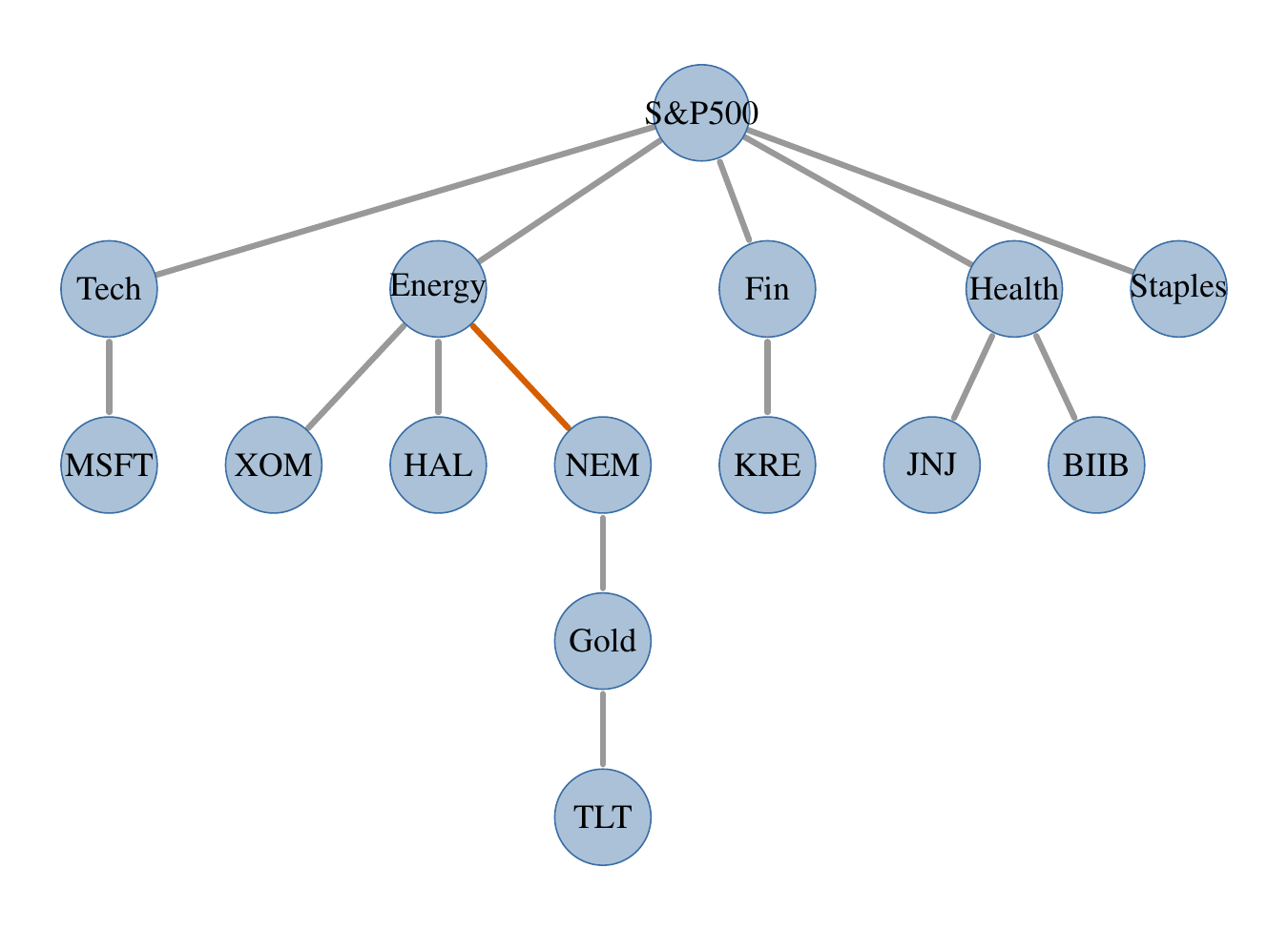}
    \caption{} \label{fig:tree_MST_15}
  \end{subfigure}

  \caption{The economic (GICS) tree \TGICS{} in (a) and the minimum spanning trees
  with (b) $k_{\text{tree}}/n_{\text{train}} = 0.015$, that is, \MSTa{}, (c) $k_{\text{tree}}/n_{\text{train}} = 0.04$ and (d) $k_{\text{tree}}/n_{\text{train}} = 0.15$, that is, \MSTb{}. Edges in orange on (b), (c) and (d) are those that did not appear in the GICS tree.}
  \label{fig:trees}
\end{figure}

\begin{figure}[!htbp]
    \centering
    \includegraphics[width=1\linewidth]{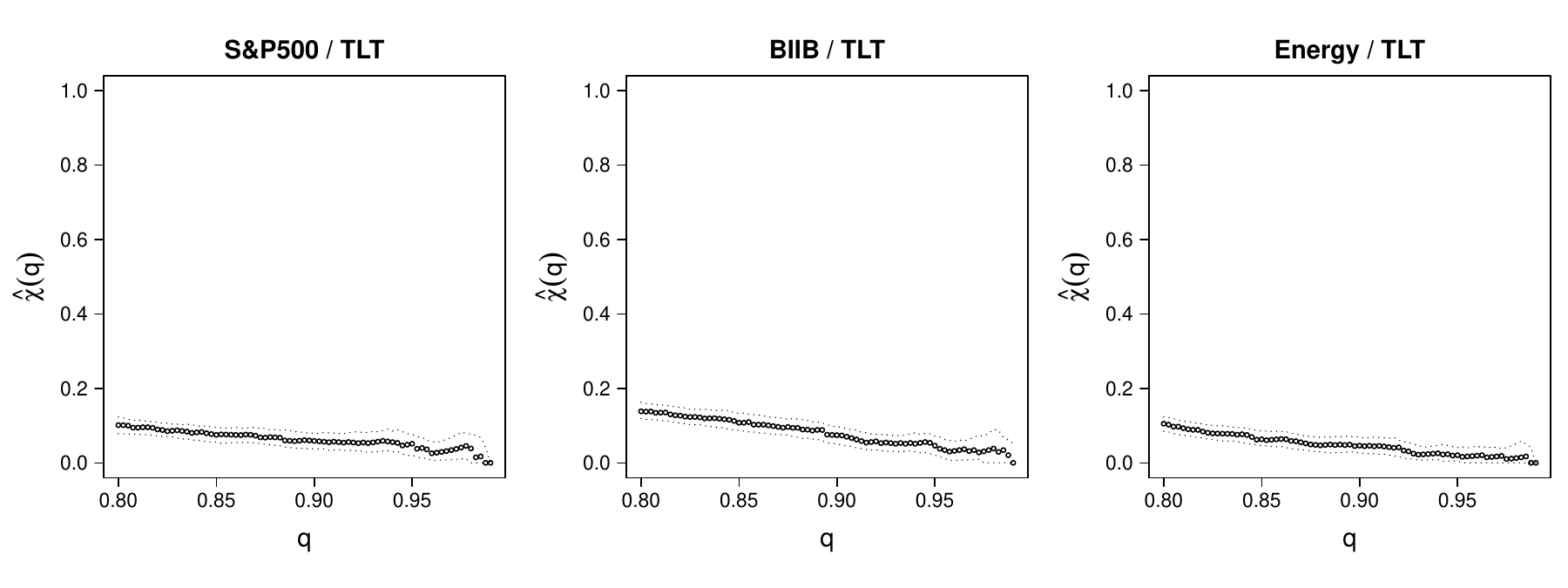}
    \caption{Empirical extremal correlations between Treasury (TLT) and the node separating the safe-haven block $\{\text{TLT}, \text{Gold}, \text{NEM}\}$ from the remaining variables in the GICS tree (left), minimum spanning tree with $k_{\text{tree}}/n_{\text{train}} = 0.015$ (center) and $k_{\text{tree}}/n_{\text{train}} = 0.15$ (right).}
    \label{fig:chi_pairs}
\end{figure}

\begin{figure}[!htbp]
    \centering
    \includegraphics[width=1\linewidth]{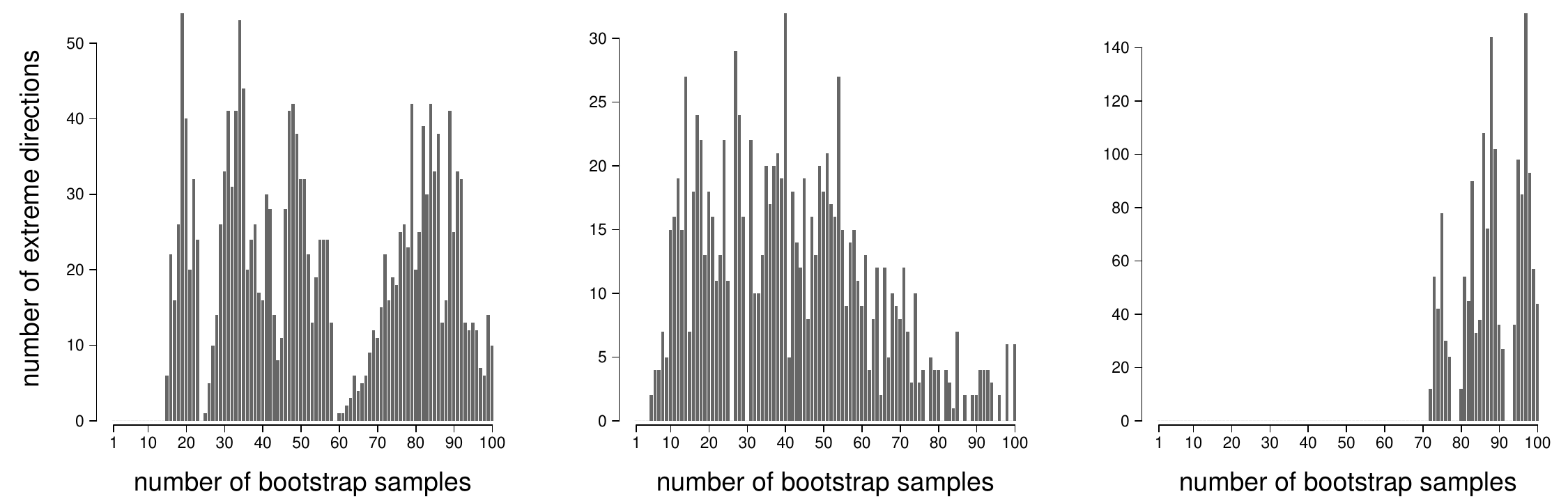}
    \caption{Stability of the estimated extreme directions over the $100$ bootstrap samples, for \TGICS{} (left), \MSTa{} (center) and \MSTb{} (right). For each $m = 1, \ldots, 100$, the bar gives the number of distinct extreme directions that appear in exactly $m$ bootstrap samples.}
    \label{fig:extreme_directions_counts}
\end{figure}

\begin{figure}[!htbp]
  \centering
  \includegraphics[width=0.49\linewidth]{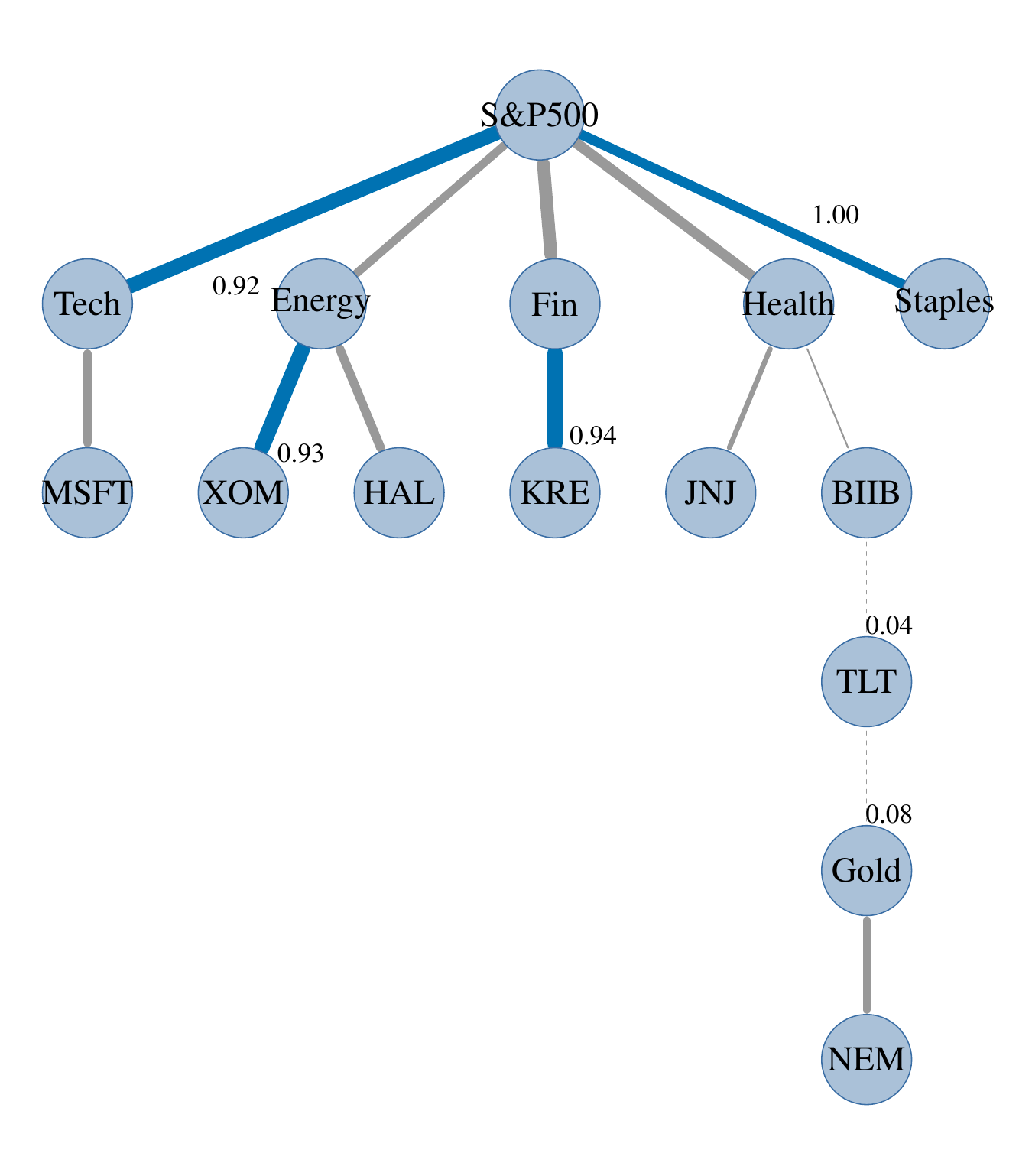}
  \caption{Estimated forest for the minimum spanning tree \MSTa, displayed as in Figure~\ref{fig:forests}. Values for all edges are in Table~\ref{tab:a_per_edge}.}
  \label{fig:forest_MST_015}
\end{figure}

\begin{figure}[!htbp]
    \centering
    \includegraphics[width=\linewidth]{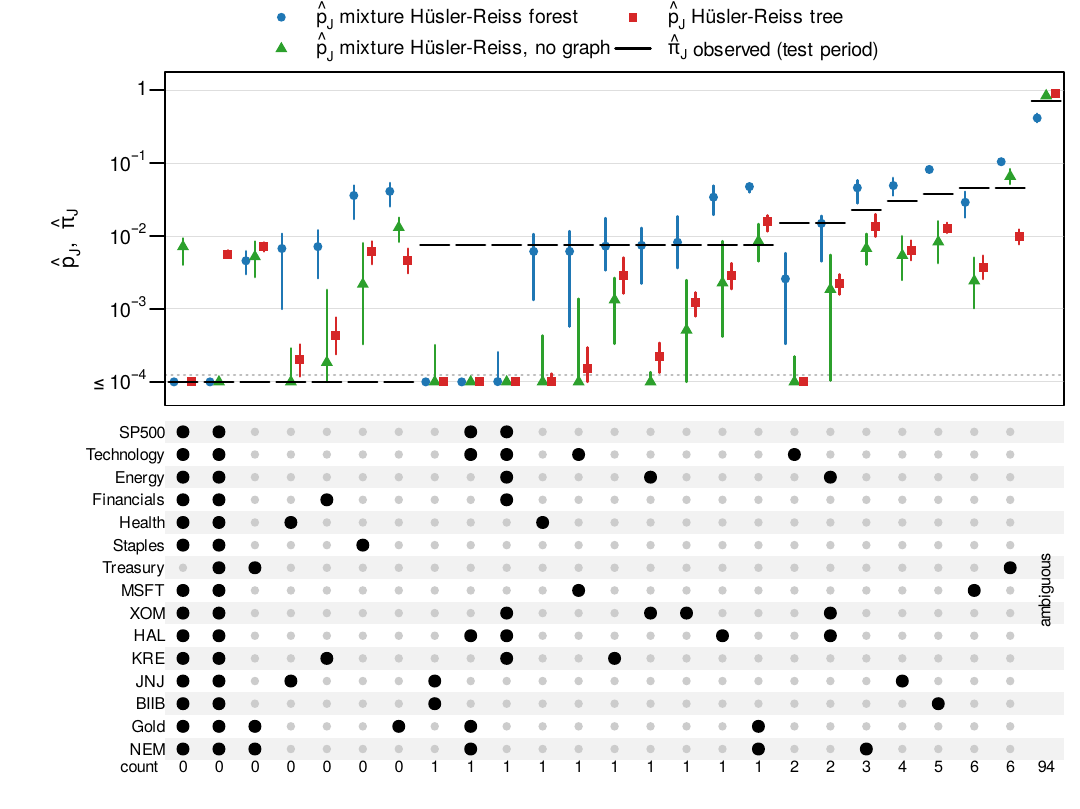}
    \includegraphics[width=\linewidth]{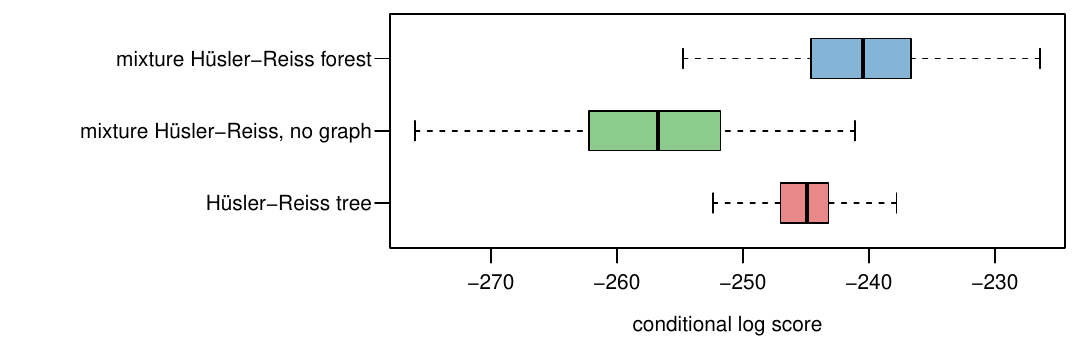}
    \caption{As Figure~\ref{fig:failure_patterns}, for the tree \TGICS. Median conditional log score with $5\%$--$95\%$ quantiles: $-240$ $[-251, -233]$ for the mixture \HR~forest and $-245$ $[-250, -241]$ for the \HR~tree; the forest scores higher in $74$ of the $100$ bootstrap samples.}
    \label{fig:failure_patterns_GICS}
\end{figure}

\begin{figure}[!htbp]
    \centering
    \includegraphics[width=\linewidth]{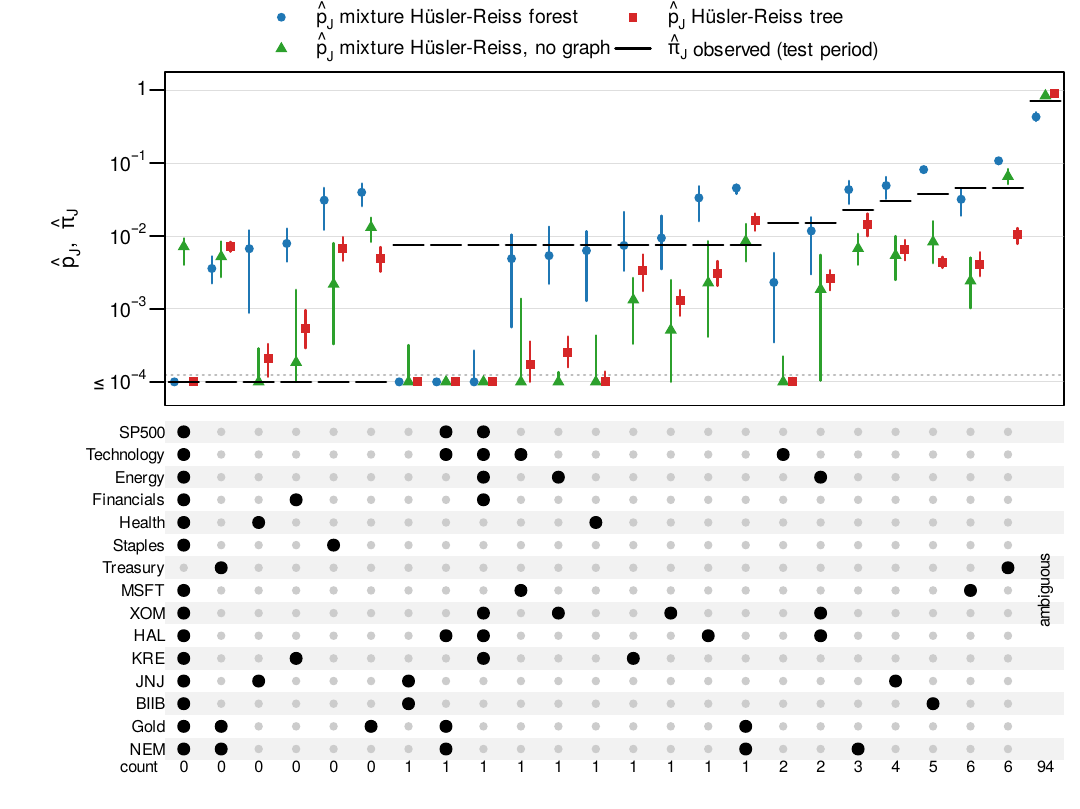}
    \includegraphics[width=\linewidth]{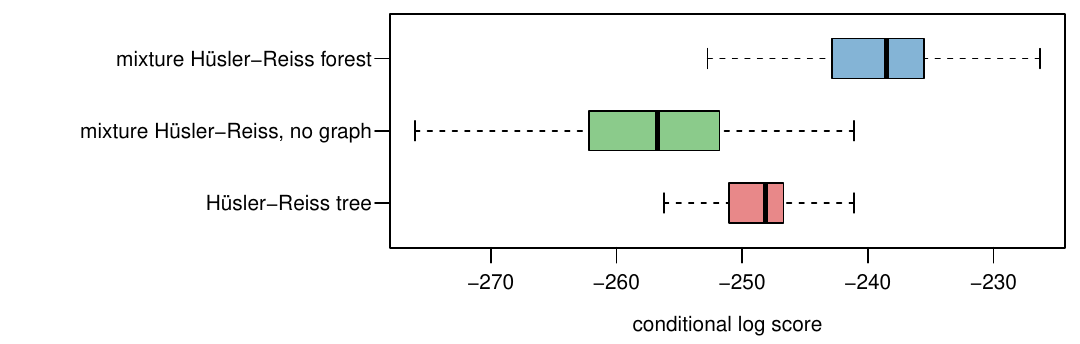}
    \caption{As Figure~\ref{fig:failure_patterns}, for the tree \MSTa. Median conditional log score with $5\%$--$95\%$ quantiles: $-239$ $[-249, -231]$ for the mixture \HR~forest and $-248$ $[-254, -244]$ for the \HR~tree; the forest scores higher in $94$ of the $100$ bootstrap samples.}
    \label{fig:failure_patterns_MST_015}
\end{figure}

Tables~\ref{tab:data} and~\ref{tab:garch} describe the components and their marginal models. Figures~\ref{fig:chi_error_tree} and~\ref{fig:Delta_stdf} concern the choice of the tail fractions (Appendix~\ref{app:tuning_casestudy}), and Figure~\ref{fig:trees} shows the trees. Figure~\ref{fig:chi_pairs} shows that the empirical extremal correlation between TLT and the node attaching the safe-haven block to the rest of each tree is small, about $0.1$ and decreasing towards zero at higher levels, in line with the weak links involving TLT in Section~\ref{sec:application_graphical_modeling}. Table~\ref{tab:a_per_edge} gives the estimates of the edge coefficients for the three trees, Figure~\ref{fig:extreme_directions_counts} shows how often the estimated extreme directions recur over the bootstrap samples, and Figure~\ref{fig:forest_MST_015} shows the estimated forest for \MSTa{}, displayed as in Figure~\ref{fig:forests}. Figure~\ref{fig:failure_patterns} is based on the tree models for \MSTb{}; Figures~\ref{fig:failure_patterns_GICS} and~\ref{fig:failure_patterns_MST_015} show the same results for \TGICS{} and \MSTa{}. For these trees too, the mixture \HR~forest has the higher median conditional log score, and it scores higher than the \HR~tree in $74$ and $94$ of the $100$ bootstrap samples, respectively.

\begin{table}[!htbp]
  \centering
  \small
  \caption{The $d = 15$ components of the case study. All series are daily prices from Yahoo Finance,
  adjusted for dividends and stock splits.}
  \label{tab:data}
  \begin{tabular}{@{}l p{0.33\textwidth} c l p{0.33\textwidth}@{}}
    \toprule
    Label & Description & & Label & Description \\
    \midrule
    S\&P~500 & S\&P~500 index                       & & XOM    & ExxonMobil, energy company \\
    Tech    & Technology sector ETF                & & HAL    & Halliburton, energy company \\
    Energy  & Energy sector ETF                    & & KRE    & Regional banks ETF \\
    Fin     & Financial sector ETF                 & & JNJ    & Johnson \& Johnson, health-care company \\
    Health  & Health care sector ETF               & & BIIB   & Biogen, health-care company \\
    Staples & Consumer staples sector ETF          & & TLT    & US Treasury bonds with 20+ years to maturity, ETF \\
    MSFT    & Microsoft, technology company        & & Gold   & Gold price, ETF \\
            &                                      & & NEM    & Newmont, gold-mining company \\
    \bottomrule
  \end{tabular}
\end{table}

\begin{table}[!htbp]
  \centering
  \small
  \caption{GARCH(1,1)-type model selected by BIC for each component. Mean: constant or AR(1) conditional mean.
Variance: standard GARCH~\citep{bollerslev1986generalized}, where volatility depends on the previous day's squared deviation and volatility,
or GJR-GARCH~\citep{glosten1993relation}, which in addition allows volatility to react differently to price increases and decreases.
Innovations: distribution of the standardized residuals, Student-$t$ (heavy tails) or skewed Student-$t$ (heavy tails and asymmetry).}
  \label{tab:garch}
  \begin{tabular}{@{}llll@{}}
    \toprule
    Node    & Mean     & Variance   & Innovations          \\
    \midrule
    S\&P~500 & AR(1)    & GJR-GARCH  & skewed Student-$t$   \\
    Tech    & AR(1)    & GJR-GARCH  & skewed Student-$t$   \\
    Energy  & constant & GJR-GARCH  & skewed Student-$t$   \\
    Fin     & AR(1)    & GJR-GARCH  & skewed Student-$t$   \\
    Health  & constant & GJR-GARCH  & skewed Student-$t$   \\
    Staples & AR(1)    & GJR-GARCH  & skewed Student-$t$   \\
    TLT     & constant & GARCH      & Student-$t$          \\
    Gold    & constant & GARCH      & skewed Student-$t$   \\
    MSFT    & AR(1)    & GJR-GARCH  & Student-$t$          \\
    XOM     & constant & GJR-GARCH  & Student-$t$          \\
    HAL     & constant & GJR-GARCH  & Student-$t$          \\
    KRE     & AR(1)    & GJR-GARCH  & skewed Student-$t$   \\
    JNJ     & constant & GJR-GARCH  & Student-$t$          \\
    BIIB    & AR(1)    & GJR-GARCH  & Student-$t$          \\
    NEM     & constant & GARCH      & Student-$t$          \\
    \bottomrule
  \end{tabular}
\end{table}

\begin{table}[!htbp]
  \centering
  \footnotesize
  \setlength{\tabcolsep}{4pt}
  \caption{Estimates of the edge coefficients $m_{st}$ for the three trees: estimate on the training data ($\hat{m}_{st}$),
  minimum and maximum (Range) and mean over the bootstrap samples. A dash indicates that the edge is not in the tree.}
  \label{tab:a_per_edge}
  \begin{tabular}{@{}r@{~--~}l ccc ccc ccc@{}}
    \toprule
    \multicolumn{2}{c}{} & \multicolumn{3}{c}{\TGICS} & \multicolumn{3}{c}{\MSTa} & \multicolumn{3}{c}{\MSTb} \\
    \cmidrule(lr){3-5} \cmidrule(lr){6-8} \cmidrule(l){9-11}
    \multicolumn{2}{c}{Edge} & $\hat{m}_{st}$ & Range & Mean & $\hat{m}_{st}$ & Range & Mean & $\hat{m}_{st}$ & Range & Mean \\
    \midrule
    Fin & KRE         & 1.00 & 0.82--1.00 & 0.97 & 0.94 & 0.74--1.00 & 0.95 & 0.89 & 0.82--0.96 & 0.89 \\
    Energy & XOM      & 0.94 & 0.84--1.00 & 0.95 & 0.93 & 0.83--1.00 & 0.94 & 0.91 & 0.85--1.00 & 0.92 \\
    S\&P500 & Fin     & 0.91 & 0.77--1.00 & 0.90 & 0.89 & 0.75--1.00 & 0.89 & 0.94 & 0.90--1.00 & 0.95 \\
    S\&P500 & Tech    & 0.90 & 0.78--1.00 & 0.91 & 0.92 & 0.76--1.00 & 0.93 & 0.91 & 0.86--0.95 & 0.92 \\
    S\&P500 & Health  & 0.82 & 0.63--1.00 & 0.82 & 0.78 & 0.62--1.00 & 0.82 & 0.85 & 0.78--1.00 & 0.85 \\
    Tech & MSFT       & 0.76 & 0.61--0.91 & 0.77 & 0.73 & 0.59--1.00 & 0.74 & 0.87 & 0.80--0.94 & 0.87 \\
    Energy & HAL      & 0.74 & 0.55--1.00 & 0.73 & 0.71 & 0.51--1.00 & 0.77 & 0.83 & 0.76--0.91 & 0.83 \\
    S\&P500 & Staples & 0.70 & 0.52--1.00 & 0.74 & 1.00 & 0.49--1.00 & 0.80 & 0.78 & 0.67--1.00 & 0.79 \\
    Gold & NEM        & 0.67 & 0.50--1.00 & 0.70 & 0.69 & 0.48--1.00 & 0.73 & 0.75 & 0.64--1.00 & 0.77 \\
    S\&P500 & Energy  & 0.63 & 0.48--1.00 & 0.67 & 0.66 & 0.45--1.00 & 0.75 & 0.80 & 0.71--0.90 & 0.80 \\
    Health & JNJ      & 0.61 & 0.47--1.00 & 0.62 & 0.58 & 0.43--1.00 & 0.62 & 0.79 & 0.71--1.00 & 0.79 \\
    Health & BIIB     & 0.34 & 0.28--1.00 & 0.35 & 0.30 & 0.22--0.38 & 0.30 & 0.63 & 0.56--0.74 & 0.64 \\
    TLT & Gold        & 0.10 & 0.06--0.34 & 0.12 & 0.08 & 0.03--0.55 & 0.10 & 0.23 & 0.17--1.00 & 0.26 \\
    S\&P500 & TLT     & 0.08 & 0.01--0.63 & 0.13 & --   & --         & --   & --   & --         & --   \\
    \midrule
    TLT & BIIB        & --   & --         & --   & 0.04 & 0.00--0.47 & 0.06 & --   & --         & --   \\
    Energy & NEM      & --   & --         & --   & --   & --         & --   & 0.48 & 0.32--1.00 & 0.49 \\
    \bottomrule
  \end{tabular}
\end{table}

\clearpage

\cleardoublepage
\phantomsection
\addcontentsline{toc}{section}{References}

\bibliographystyle{abbrvnat}%
\bibliography{biblio}

\end{document}